\documentclass[aps,prl,twocolumn,10pt,superscriptaddress,amsmath,amssymb]{revtex4-2}
\usepackage[T1]{fontenc}
\usepackage{lmodern}
\usepackage{amsmath,amssymb,amsthm,amsfonts,bm,graphicx,microtype}
\usepackage{bbm,dsfont,mathbbol}
\usepackage[caption=false]{subfig}
\usepackage{listings,enumerate,latexsym,psfrag,blkarray,array,enumitem,mathtools}
\usepackage[normalem]{ulem}
\usepackage{xcolor}
\usepackage[colorlinks=true,citecolor=blue!50!black,linkcolor=blue!50!black,urlcolor=blue!50!black]{hyperref}
\newcommand{\tk}{\tilde{\mathbf k}}
\newcommand{\tr}{\operatorname{tr}}
\newcommand{\ket}[1]{|#1\rangle}
\newcommand{\bra}[1]{\langle#1|}

\newcommand{\Cid}{C_{\mathrm{id}}}

\def\beq{\begin{equation}}
\def\eeq{\end{equation}}
\def\bal{\begin{aligned}}
\def\eal{\end{aligned}}

\allowdisplaybreaks
\begin{document}

\title{Two-Orbital Theory of Crystallization in Chern Bands}

\author{Siddhartha Sarkar}
\affiliation{Condensed Matter Theory Center and Joint Quantum Institute, Department of Physics, University of Maryland, College Park, Maryland 20742, USA}

\author{Kai Sun}
\affiliation{Department of Physics, University of Michigan, Ann Arbor, Michigan 48109, USA}

\author{Sankar Das Sarma}
\affiliation{Condensed Matter Theory Center and Joint Quantum Institute, Department of Physics, University of Maryland, College Park, Maryland 20742, USA}

\begin{abstract}
We identify the orbital building blocks of ordinary and Hall charge-density waves (CDWs) in flat Chern bands and show how their mixing controls electron localization and topology. Surprisingly, we find that just two of our localized orbitals per $N$-fold enlarged unit cell, constructed analytically from noninteracting Bloch wavefunctions, can already capture their many-body wavefunctions. In finite-system benchmarks against numerically exact ground states, two-orbital Hartree--Fock wavefunctions achieve overlaps above $99\%$ for ordinary CDWs and $97\%$ for Hall CDWs. We also prove that the second orbital remains essential even under arbitrarily sharp spatial modulation, while higher-orbital contributions vanish, providing an analytical foundation for this two-orbital picture. Using this orbital picture, we identify interactions and parent-band dispersions that invert the two individually trivial bands and stabilize a band-inverted Hall CDW. With threefold rotation symmetry, this state differs from a vacancy Hall CDW in its symmetry properties and fractional defect charges, despite identical Hall conductivity. We extend the construction to nonideal bands and twisted bilayer MoTe$_2$.
\end{abstract}
\maketitle
\makeatletter
\addtocontents{toc}{\string\tocdepth@munge}
\makeatother

\textit{Introduction.---}
In addition to fractional topological liquids~\cite{tsui1982,laughlin1983,haldane1983,tang2011,sun2011,neupert2011,sheng2011,qi2011,regnault2011}, topological flat bands also support unconventional electronic crystals, including topologically trivial Wigner crystals and charge-density waves (CDWs)~\cite{makizotos1983,koulakov1996,morales2026} and Hall crystals with a quantized Hall response~\cite{tknn1982,haldane1988,tan2024,dong2024,soejima2024,dongpatri2024,dongpatri2024b,zhou2024,huang2024,huang2025,tan2025}. Growing evidence for charge order in moir\'e materials~\cite{tang2020,regan2020,jin2021,aronson2025,su2025} makes understanding these crystals increasingly important: how does parent-band topology reshape them, and what new physics does it make possible?

Compared with conventional CDWs, crystallization in a flat Chern band presents two distinct challenges. (1) At filling $\nu=1/N$, an $N$-fold enlarged unit cell produces $N$ degenerate folded bands, with no kinetic-energy separation to justify retaining only a subset. (2) While localized Wannier orbitals provide natural building blocks for conventional CDWs~\cite{marzari1997}, a nonzero Chern number forbids a complete orthonormal basis of exponentially localized Wannier orbitals~\cite{brouder2007,roy2014}. Must all $N$ degenerate bands play an essential role in crystallization, or can just a few localized orbitals provide its fundamental building blocks? How many such orbitals are needed, and how do they determine the topology of the resulting crystal?

Remarkably, we find that, instead of retaining all $N$ folded bands, a theory with just two localized orbitals per enlarged unit cell can already accurately describe both ordinary and Hall CDWs. These orbitals are constructed analytically from noninteracting Bloch wavefunctions. For representative $\nu=1/3$ crystals, Hartree--Fock (HF) theory within this two-orbital basis achieves many-body wavefunction overlaps above $99\%$ and $97\%$ with finite-system exact-diagonalization (ED) ground states for ordinary and Hall CDWs, respectively. The theory also identifies two types of Hall CDW with distinct microscopic origins and physical properties despite identical Hall conductivity.

\begin{figure}[t]
\centering
\includegraphics[width=\columnwidth]{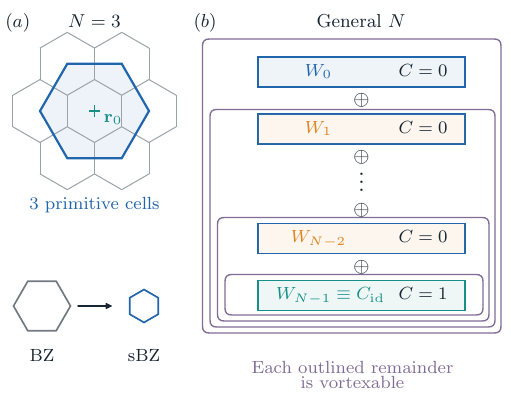}
\caption{Exact orbital decomposition of an ideal $C=1$ band. (a) Enlarged unit cell and Brillouin-zone folding for $N=3$, with the orbital center $\mathbf r_0$ marked. (b) Decomposition into $N-1$ mutually orthogonal trivial bands $W_0,\ldots,W_{N-2}$ and a remaining ideal Chern band $W_{N-1}\equiv\Cid$. Each nested outline encloses a vortexable combined subspace $W_m\oplus\cdots\oplus W_{N-1}$.}
\label{fig:construction}
\end{figure}

In this Letter, we begin by developing an analytical decomposition of any ideal $C=1$ flat band ($\tr g=|F_{xy}|$) upon an $N$-fold enlargement of the unit cell, building on coherent-state and variational descriptions~\cite{makizotos1983,tan2024,tan2025,valenti2025,smith2026ac}. The resulting bands $W_0,\ldots,W_{N-1}$ comprise $N-1$ trivial bands and one $C=1$ band, $\Cid\equiv W_{N-1}$ (Fig.~\ref{fig:construction}). We prove that successively removing the trivial bands in this order leaves a vortexable subspace at every step, so $\Cid$ retains ideal quantum geometry.

Filling $W_0$, whose Bloch states maximize the density at the chosen orbital center, gives a natural single-orbital CDW ansatz at $\nu=1/N$. However, we prove that the lowest band of the HF Hamiltonian generated by this ansatz retains finite $W_1$ weight near $\tilde\Gamma$ even as the spatial modulation becomes arbitrarily sharp, while higher-band contributions vanish. $W_1$ describes the leading independent spatial variation of the wavefunction near the orbital center, and the persistence of $W_1$, together with the suppression of higher-band contributions, singles out $W_0\oplus W_1$ as the natural two-orbital subspace for these crystals.

Although $W_0$ and $W_1$ are individually topologically trivial, we identify interactions and parent-band dispersions that drive band inversion between them and stabilize a \textit{band-inverted Hall CDW} at $\nu=1/3$. This state differs from a vacancy Hall CDW, in which vacancies occupy a trivial band and leave its electronic Chern-band complement filled~\cite{smith2026ac}. With threefold rotation symmetry, the two Hall CDWs have distinct rotation eigenvalues and fractional charges bound to rotational defects~\cite{li2020disclination}.

Finally, we extend the construction to nonideal bands and apply it to twisted MoTe$_2$, which hosts fractional quantum anomalous Hall states~\cite{cai2023,zeng2023,park2023,xu2023} and competing crystalline phases~\cite{reddy2023,sharma2024,zaklama2025,mishra2026,ouyang2026}. 

\textit{Exact orbital decomposition.---}
The wavefunctions of an ideal $C=1$ band can be written as~\cite{ledwith2020,ledwith2021,wang2021,mera2021,ledwith2023}
$
\psi_{\mathbf k}(\mathbf r)=\mathcal N_{\mathbf k}\,h(\mathbf r)\psi^{\mathrm{LLL}}_{\mathbf k}(\mathbf r),
$
where $\mathcal N_{\mathbf k}$ is the normalization factor, $\psi^{\mathrm{LLL}}_{\mathbf k}$ is a lowest-Landau-level (LLL) Bloch wavefunction with magnetic length $\ell_B$ and one flux quantum per primitive cell, and $h(\mathbf r)$ is a momentum-independent scalar or spinor. Constant $h$ corresponds to the uniform LLL, while in moir\'e Chern bands, $|h(\mathbf r)|^2$ encodes the intrinsic real-space density modulation with the periodicity of the moir\'e lattice~\cite{aharonov1979,shi2024,morales2024,estienne2023,sarkar2026prl}.

Introducing the complex coordinate $z=x+iy$, we rewrite the Bloch wavefunctions as
\begin{align}
\psi_{\mathbf k}(\mathbf r)=h(\mathbf r)e^{-|z|^2/(4\ell_B^2)}f_{\mathbf k}(z),
\end{align}
where $f_{\mathbf k}(z)$ is holomorphic. Upon an $N$-fold enlargement of the unit cell, the Bloch states at $N$ distinct momenta $\mathbf k_\alpha=\tk+\mathbf Q_\alpha$, $\alpha=0,\ldots,N-1$, in the original Brillouin zone fold onto the same momentum $\tk$ in the reduced Brillouin zone (sBZ). Here $\mathbf Q_\alpha$ are reciprocal vectors of the enlarged cell.

We then choose an orbital center $\mathbf r_0$ within the enlarged cell, with $z_0=(r_0)_x+i(r_0)_y$. The construction is valid for any $\mathbf r_0$ satisfying $h(\mathbf r_0)\neq0$, although particular choices provide a more natural description of the CDW, as discussed below. Using the values and successive derivatives of the holomorphic factors at this center, we define
\begin{align}
\ket{\eta_n(\tk)}=\sum_{\alpha=0}^{N-1}\left[f_{\mathbf k_\alpha}^{(n)}(z_0)\right]^*\ket{\psi_{\mathbf k_\alpha}},\;\; n=0,\ldots,N-1,
\label{eq:derivative_state}
\end{align}
where $f^{(n)}$ denotes the $n$th derivative with respect to $z$.

At each $\tk$, these $N$ states $\ket{\eta_n(\tk)}$ are generally not mutually orthogonal. We therefore apply Gram--Schmidt orthogonalization in increasing order of $n$:
\begin{align}
\ket{W_n(\tk)}=\mathcal N_n(\tk)\Biggl[\ket{\eta_n(\tk)}-\sum_{m=0}^{n-1}P_m(\tk)\ket{\eta_n(\tk)}\Biggr],
\label{eq:wn}
\end{align}
where $\mathcal N_n(\tk)>0$ is the normalization factor and $P_m(\tk)=\ket{W_m(\tk)}\bra{W_m(\tk)}$ is the projector onto the $m$th state.

For $n=0$, $\ket{W_0(\tk)}\propto P(\tk)\ket{\mathbf r_0,\hat h_0}$ is simply the projection of a state localized at $\mathbf r_0$ onto the folded bands at $\tk$, with $P(\tk)=\sum_{\alpha=0}^{N-1}\ket{\psi_{\mathbf k_\alpha}}\bra{\psi_{\mathbf k_\alpha}}$ being the projector. For scalar $h$, the localized wavefunction is simply $\delta(\mathbf r-\mathbf r_0)$. In the uniform LLL limit, $W_0$ corresponds to the topologically trivial band generated by a periodic array of $\delta$-function potentials, one at $\mathbf r_0$ in each enlarged unit cell~\cite{ippoliti2018}. If $h$ has multiple components, such as layer or sublattice indices, the delta function is multiplied by the unit vector $\hat h_0=h(\mathbf r_0)/\|h(\mathbf r_0)\|$. Since all constructed states lie within the folded bands, orthogonality to $W_0$ requires every $W_n$ with $n\geq1$ to vanish at $\mathbf r_0$. As shown in the Supplemental Material (SM)~\cite{supplement}, the construction ensures that the holomorphic factor of $W_n$ contains $(z-z_0)^n$, giving a zero of order exactly $n$ for $1\leq n\leq N-2$ and at least $N-1$ for the final band.

LLL zero counting further guarantees that the Gram--Schmidt residual has nonzero norm at every $\tk$ for the bands $W_0,\ldots,W_{N-2}$, providing a globally smooth and periodic gauge and establishing that these $N-1$ bands have $C=0$ (SM~\cite{supplement}).  The last band $W_{N-1}\equiv\Cid$ must therefore carry the parent Chern number $C=1$ (Fig.~\ref{fig:construction}). A key feature of this decomposition is that after removing the first $m$ bands, $W_0,\ldots,W_{m-1}$, the holomorphic factor of every remaining state has zeros of order at least $m$ at the equivalent orbital centers. Multiplication by a holomorphic function preserves both these zeros and the parent-band structure, so the remaining combined subspace $W_m\oplus\cdots\oplus W_{N-1}$ is vortexable for every $m=0,\ldots,N-1$. Consequently, the final band $\Cid$ retains ideal quantum geometry and satisfies $\tr g^{(\mathrm{id})}=|F_{xy}^{(\mathrm{id})}|$ (SM~\cite{supplement}).

In the uniform LLL limit, the trivial bands are generated by translating and orthogonalizing LLL orbitals of angular momenta $n=0,\ldots,N-2$ (SM~\cite{supplement}). The construction also extends to nonideal Chern bands through wavefunction values and spatial derivatives (End Matter).

\textit{Quantum geometry and real-space structure of the constructed bands.---}
To illustrate the physics, we now apply our general approach to a concrete example: $N=3$ zone folding of a $C=1$ band with threefold ($C_3$) rotational symmetry and ideal quantum geometry. We emphasize, however, that the same framework and physical concepts also apply to larger $N$ and nonideal bands. As discussed above, $|h(\mathbf r)|^2$ describes the intrinsic lattice-periodic density modulation, which plays a central role in selecting the many-body phases favored by interactions. Suitable density modulations with multiple peaks per primitive cell can enhance the stability of fractional Chern insulators (FCIs)~\cite{sarkar2026prl}. Recent studies in Refs.~\cite{morales2026,shi2026berry} demonstrated how increasing localization around a single density peak can favor crystallization over an FCI, providing a microscopic foundation for understanding this competition. Here we focus on the single-peak case and its CDW states. With only one peak of $|h(\mathbf r)|^2$ per primitive cell, $C_3$ symmetry requires that peak to lie at a rotation center, which we choose as both the orbital center and the origin, $\mathbf r_0=\mathbf 0$. This setting is motivated by the $C_3$ symmetry and density concentration at a rotation center in twisted bilayer graphene~\cite{wang2021}.

\begin{figure}[t]
\centering
\includegraphics[width=\columnwidth]{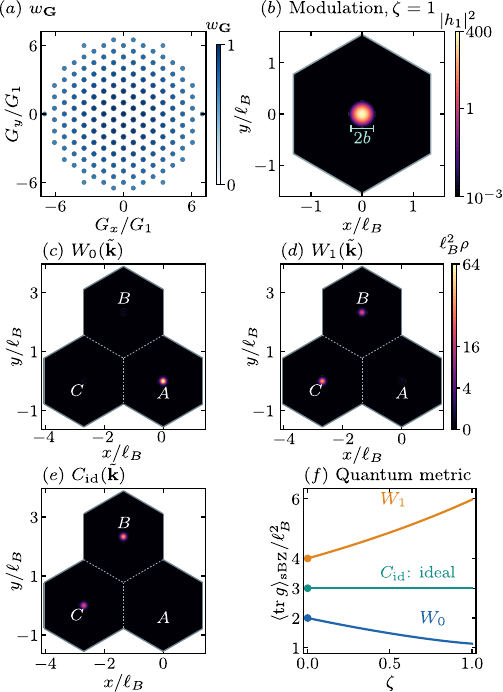}
\caption{Density modulation, real-space structure, and quantum geometry of the constructed bands. (a) Fourier coefficients $w_{\mathbf G}$ with $w_0=1$. This numerical profile additionally preserves $C_6$ symmetry. (b) Real-space modulation $|h_1(\mathbf r)|^2$ on a logarithmic color scale; $b$ denotes its peak width. (c--e) Real-space Bloch-state densities of $W_0$, $W_1$, and $\Cid$ at $\zeta=1$ and a representative reduced momentum away from $\tilde\Gamma$. The three primitive cells $A,B,C$ form one $\sqrt3\times\sqrt3$ supercell. We chose $\mathbf r_0$ to be at the center of cell $A$. (f) sBZ-averaged quantum-metric traces versus modulation strength $\zeta$.}
\label{fig:geometry}
\end{figure}

We control the strength of the density modulation through a parameter $0\leq\zeta\leq1$ by writing $|h_\zeta(\mathbf r)|^2=1+\zeta\sum_{\mathbf G\neq0}w_{\mathbf G}e^{i\mathbf G\cdot\mathbf r}$, where $\mathbf G$ are reciprocal vectors of the original lattice. At $\zeta=0$, this model recovers the uniform LLL limit. Increasing $\zeta$ makes the density peaks more pronounced. The Fourier coefficients $w_{\mathbf G}$ and the corresponding real-space density modulation $|h_1(\mathbf r)|^2$ are shown in Figs.~\ref{fig:geometry}(a,b), respectively, with further details in the SM~\cite{supplement}.

A $\sqrt{3}\times\sqrt{3}$ enlargement yields the three bands $W_0$, $W_1$, and $W_2=\Cid$. The three primitive cells within each supercell are labeled $A$, $B$, and $C$, with $\mathbf r_0$ chosen to be in cell $A$. The real-space wavefunctions reveal a simple physical picture. Figures~\ref{fig:geometry}(c--e) show their densities at a representative reduced momentum away from $\tilde\Gamma$: $W_0$ concentrates its density in cell $A$, whereas $W_1$ and $\Cid$ predominantly occupy cells $B$ and $C$. Filling $W_0$ at $\nu=1/3$ therefore gives a natural CDW trial state, with electrons preferentially occupying one primitive cell per supercell while the other two are depleted. This reproduces the conventional real-space picture of a CDW, corresponding to one occupied localized Wannier orbital per enlarged unit cell. However, this single-orbital picture of filling $W_0$ alone is insufficient to describe these Chern-band crystals, as we show in the next section.

We conclude this section by examining the sBZ-averaged metric traces of these bands, which give the gauge-invariant contributions to the Wannier spreads of the trivial bands. In the uniform LLL limit, we obtain the exact results
\begin{align}
\left\langle\tr g^{(n)}\right\rangle_{\mathrm{sBZ}}&=2(n+1)\ell_B^2,\qquad n=0,\ldots,N-2,\nonumber\\
\left\langle\tr g^{(\mathrm{id})}\right\rangle_{\mathrm{sBZ}}&=N\ell_B^2,
\label{eq:lll_metrics}
\end{align}
independent of the enlarged-cell shape (SM~\cite{supplement}). For $N=3$, the largest averaged metric trace thus belongs to the trivial band $W_1$, rather than the Chern band. Furthermore, increasing the modulation strength $\zeta$ localizes $W_0$ but broadens $W_1$, with their averaged metric traces decreasing and increasing, respectively [Fig.~\ref{fig:geometry}(f)]. We explain these opposite trends analytically by extending the $W_0$ localization analysis of Ref.~\cite{morales2026} to $W_1$ (SM~\cite{supplement}). Meanwhile, $\Cid$ remains ideal with a constant averaged metric trace of $N\ell_B^2$. For well-separated crystal orbitals, a smaller real-space spread reduces their intersite Coulomb repulsion~\cite{morales2026}. Since increasing $\zeta$ localizes $W_0$ while broadening $W_1$, one might therefore expect the crystal to be described by filling $W_0$ alone, making the essential role of the increasingly extended $W_1$ particularly striking.

\begin{figure}[t]
\centering
\includegraphics[width=\columnwidth]{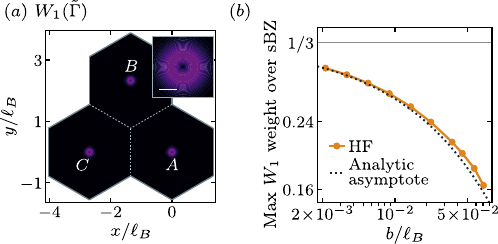}
\caption{The distinctive spatial structure and essential contribution of $W_1$. (a) Density of $W_1(\tilde\Gamma)$ at $\zeta = 1$, with equal integrated probabilities $P_A=P_B=P_C=1/3$ in the three primitive cells. The inset resolves the density around one peak and its zero at the center. (b) Maximum $W_1$ weight in the lowest band of the HF Hamiltonian generated by filling $W_0$, versus peak width $b$. As $b/\ell_B\to0$, the maximum $W_1$ weight approaches the analytically predicted limit of $1/3$. The HF field is evaluated using converged sBZ integration, with the maximum determined by varying the reduced momentum.
}
\label{fig:exceptional}
\end{figure}

\textit{The essential second orbital.---}
Although $W_1,\ldots,W_{N-1}$ exhibit similar
real-space density distributions at most momenta,
with weight concentrated outside cell $A$ where
the CDW density is largest, $W_1$ is exceptional
near $\tilde\Gamma$. For $N=3$, $C_{6}$ symmetry
and the construction in Eq.~\eqref{eq:derivative_state}
imply that $W_1(\tilde\Gamma)=\psi_\Gamma$ up to
an overall phase. Since $\psi_\Gamma$ is a Bloch
state of the original lattice, its density has
the periodicity of the primitive unit cell,
giving equal probabilities in $A$, $B$, and $C$
[Fig.~\ref{fig:exceptional}(a)].
By continuity, $W_1$ retains substantial weight
in cell $A$ at momenta near $\tilde\Gamma$,
although this momentum region becomes narrower
as the density peaks sharpen.

This distinctive spatial structure allows $W_1$ to reshape the electron density within the occupied cells. To establish its role in the interacting crystal, we consider a band-projected screened Coulomb interaction with screening distance $d_s=2\ell_B$. Starting from the filled-$W_0$ ansatz, an orthonormal generalization of the coherent-state Wigner crystal~\cite{makizotos1983}, we construct its HF Hamiltonian. Using only the zero structure of $W_n$ and the unique property of $W_1$ near $\tilde \Gamma$ described above, we analytically prove that, as the density-peak width $b/\ell_B\to0$, the lowest HF band retains a finite $W_1$ component near $\tilde\Gamma$, while its total weight in the higher bands $W_2,\ldots,W_{N-1}$ vanishes (SM~\cite{supplement}). For $N=3$, this higher-band sector consists solely of $\Cid$, while the maximum $W_1$ weight approaches $1/3$ [Fig.~\ref{fig:exceptional}(b)]. The mixing occurs around $\tilde\Gamma$ but vanishes exactly at that point because $W_0$ and $W_1$ have different $C_3$ eigenvalues. Thus, sharpening the density peaks does not eliminate the need for a second orbital.

\textit{Two-orbital theory of ordinary and Hall CDWs.---}
To test the two-orbital description, we study two interacting models at $\nu=1/3$ and compare their HF wavefunctions with ED. Both models use a band-projected screened Coulomb interaction with screening distance $d_s=2\ell_B$. The ordinary Hamiltonian $\hat H_{\mathrm{int}}$ is normal ordered relative to the empty band, while its particle--hole (PH)-symmetric counterpart is normal ordered relative to a uniformly half-filled band. They are related by
\begin{align}
\hat H_{\mathrm{int}}^{\mathrm{PH}}=\hat H_{\mathrm{int}}-\frac12\sum_{\mathbf k}\sigma_{\mathbf k}\hat n_{\mathbf k}+\mathrm{const},
\label{eq:ph_hamiltonian}
\end{align}
where $\sigma_{\mathbf k}$ is the HF self-energy of the completely filled parent band. Thus, the two models have identical two-body interactions but differ by the single-particle dispersion $-\sigma_{\mathbf k}/2$ (SM~\cite{supplement}).

\begin{figure}[t]
\centering
\includegraphics[width=\columnwidth]{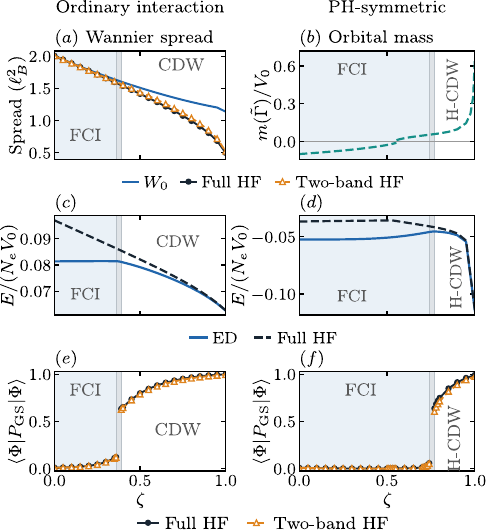}
\caption{Two-orbital HF description of ordinary and band-inverted Hall CDWs. For the ordinary interaction (left column): (a) Quadratic Wannier spreads of $W_0$ and the occupied bands from full and two-band HF. (c) Energies per electron from full HF and ED. (e) Many-body wavefunction overlaps between the HF states and the ED ground-state manifold. Here $P_{\mathrm{GS}}$ projects onto the ED ground-state triplet. For the PH-symmetric model (right column): (b) Orbital energy difference $m(\tilde\Gamma)=[h_{00}(\tilde\Gamma)-h_{11}(\tilde\Gamma)]/2$, where $h_{00}$ and $h_{11}$ are the diagonal HF matrix elements for $W_0$ and $W_1$, respectively. Its sign change marks the band inversion. (d) Energies per electron from full HF and ED. (f) Many-body wavefunction overlaps between the HF states and the ED ground-state manifold. Full HF retains all three folded bands, while two-band HF is performed self-consistently within $W_0\oplus W_1$. Energies are expressed in units of $V_0=e^2/(\varepsilon\ell_B)$. Shading indicates the FCI regimes identified by ED.  Panels (a,b) use $24\times24$ reduced-momentum meshes for HF. Panels (c--f) use $N_s=27$ primitive cells and $N_e=9$ electrons, corresponding to nine reduced momenta for HF.
}
\label{fig:hall}
\end{figure}

For each model, we perform self-consistent HF calculations within $W_0\oplus W_1$, allowing momentum-dependent mixing between the two analytically constructed orbitals and filling the lower resulting band. We benchmark these states against full HF calculations retaining all three folded bands and ED on a torus containing nine electrons in 27 primitive cells. ED identifies FCIs at weak modulation and crystalline phases at strong modulation; our focus is on the latter.

For the ordinary interaction, the occupied HF band is topologically trivial. Including $W_1$ substantially reduces the Wannier spread relative to $W_0$ alone, with the two-orbital result closely reproducing full HF [Fig.~\ref{fig:hall}(a)]. Thus, although $W_1$ is individually more extended, its admixture allows electrons to form a more localized crystal. The full HF energy approaches the ED ground-state energy in the crystalline regime [Fig.~\ref{fig:hall}(c)]. More importantly, the two-orbital theory captures the many-body wavefunction: its squared overlap with the ED ground-state manifold exceeds $99\%$ at $\zeta=1$ and closely follows the full HF result [Fig.~\ref{fig:hall}(e)]. These comparisons demonstrate how the second orbital improves the conventional CDW picture quantitatively.

The PH-symmetric model reveals a further consequence of retaining $W_1$: the formation of a Hall CDW. The additional dispersion in Eq.~\eqref{eq:ph_hamiltonian} favors $W_1$ relative to $W_0$ at $\tilde\Gamma$ (End Matter). As the modulation increases, the HF orbital ordering reverses, producing the band inversion shown in Fig.~\ref{fig:hall}(b). Because $W_0$ and $W_1$ have different $C_3$ eigenvalues, they cannot hybridize exactly at $\tilde\Gamma$. The inversion therefore changes the rotation character of the occupied state there, while its character at $\tilde K$ and $\tilde K'$ remains unchanged. The resulting rotation eigenvalues diagnose a change in Chern number~\cite{fang2012rotation}, and direct evaluation of the Berry curvature gives $C=1$ for the occupied band. We call the resulting crystal a band-inverted Hall CDW.

ED confirms this Hall crystal: its ground-state triplet has total many-body Chern number $3$, corresponding to a Hall conductivity of $e^2/h$ (SM~\cite{supplement}). The full HF energy again approaches the ED result in the crystalline regime [Fig.~\ref{fig:hall}(d)], while the two-orbital wavefunction achieves a squared overlap above $97\%$ at $\zeta=1$ [Fig.~\ref{fig:hall}(f)]. 
The HF band inversion precedes the ED transition out of the FCI, with the high wavefunction agreement developing in the crystalline regime.
For both crystals, including the remaining band in full three-band HF has very little effect on the many-body overlaps with ED [Fig.~\ref{fig:hall}(e,f)]. Thus, the same two analytically constructed orbitals capture both the topology and many-body wavefunctions of ordinary and Hall CDWs.

\textit{Two distinct Hall CDWs.---}
The band-inverted Hall CDW has a different origin from the vacancy Hall CDW obtained by PH conjugating the ordinary $\nu=1/3$ crystal. In the latter state, at $\nu=2/3$, vacancies occupy a topologically trivial band, leaving its electronic complement with Chern number $1$. Hall CDWs arising through vacancy ordering have also been found in recent variational calculations~\cite{smith2026ac}. By contrast, the band-inverted Hall CDW acquires its topology through inversion and hybridization of two individually trivial bands. Including the PH partners of both $\nu=1/3$ crystals gives four related states: two ordinary CDWs and two Hall CDWs.

Despite their identical Hall conductivity, the two Hall CDWs have distinct physical properties. Our orbital construction determines their occupied $C_3$ rotation eigenvalues and shows that they belong to different rotation symmetry representations. Consequently, the excess charges bound to a rotational defect formed by removing a $120^\circ$ sector about $\mathbf r_0$ differ by $e/3$ modulo $e$~\cite{li2020disclination}. Here the excess charge is measured relative to each state's bulk filling using the same geometric convention; the rotation eigenvalues and defect-charge calculation are given in the End Matter. This distinction survives departures from ideal quantum geometry as long as $C_3$ symmetry and the bulk gap remain intact.

\textit{Beyond ideal quantum geometry.---}
The orbital construction also extends to nonideal Chern bands by using wavefunction values and spatial derivatives at $\mathbf r_0$, without relying on holomorphicity (End Matter). We apply this approach to a dispersive continuum band of twisted MoTe$_2$ at $\theta=3.83^\circ$, retaining the band dispersion and using the interaction of Ref.~\cite{ouyang2026}. At $\nu=3/4$, or one-quarter vacancy filling, the system forms a $2\times2$ CDW. The construction yields three topologically trivial bands and a Chern-band complement, with their Chern numbers verified numerically. ED identifies an integer Hall response, consistent with a vacancy Hall CDW (End Matter, Fig.~\ref{fig:mote}).

The constructed orbitals also reveal the microscopic structure of this state. For the 28- and 36-cell clusters studied, approximately $91\%$ of the mean vacancy number lies in $W_0$, increasing to approximately $95\%$ when $W_1$ is also included. 
Beyond these mean vacancy occupations, projecting the charge-ordered ED states onto configurations with all vacancies in $W_0$ retains approximately $68$--$74\%$ of their squared norm. This increases to $72$--$78\%$ upon including $W_1$, and to $87$--$89\%$ upon including $W_2$. This substantially improves on the single determinant obtained by emptying $W_0$ and filling its complement. Thus, the generalized orbital construction captures the dominant vacancy configurations and provides a compact description of correlations beyond a single Slater determinant, even in a dispersive band with nonideal quantum geometry.

\textit{Conclusion.---}
Our interaction-independent orbital construction identifies microscopic building blocks for electronic crystals in flat Chern bands. Supported by analytical results, the $W_0\oplus W_1$ description achieves high many-body wavefunction agreement with ED and explains enhanced localization in ordinary crystals and the formation of a band-inverted Hall CDW. Comparison with full-band HF shows that higher bands provide only limited quantitative corrections. The extension to nonideal bands provides a systematic basis for incorporating additional orbital contributions and correlations in realistic moir\'e systems. These orbitals offer a starting point for studying doped carriers and their effective interactions, potentially clarifying the relation between charge order and nearby superconductivity~\cite{xu2025super,ouyang2026,wang2026sc,xia2026}.

\begin{acknowledgments}
\noindent \textit{Acknowledgments}.---We thank Yitong Zhang for helpful discussions. S.S. acknowledges support from the Laboratory for Physical Sciences through the Condensed Matter Theory Center. K.S. acknowledges support from the Office of Naval Research (Grant No. N00014-26-1-2565) and the Air Force Office of Scientific Research MURI program (Grant No. FA9550-23-1-0334).

S.S. used OpenAI’s ChatGPT and Codex (6, 6.1, and 6.2) to assist with analytical derivations, writing code, performing numerical analysis, preparing figures, and revising the manuscript. The authors take full responsibility for the content of this work.

\end{acknowledgments}

\bibliographystyle{apsrev4-2}
\bibliography{ref}

\setcounter{equation}{0}  
\setcounter{figure}{0}
\renewcommand{\theequation}{A\arabic{equation}}
\renewcommand{\thefigure}{A\arabic{figure}}
\renewcommand{\theHequation}{endmatter.\arabic{equation}}
\renewcommand{\theHfigure}{endmatter.\arabic{figure}}
\section*{End Matter}
\label{app:methods}

\textit{Construction for nonideal Chern bands.---}
The decomposition in the main text uses the holomorphic
structure of an ideal Chern band. For a general band, we
instead construct orthogonal states from the values and
spatial derivatives of its Bloch wavefunctions at the chosen
position $\mathbf r_0$. At reduced momentum $\tk$, let
$\mathbf k_\alpha=\tk+\mathbf Q_\alpha$ be the $N$ momenta
folded from the original Brillouin zone. We define the
$N\times N$ Hermitian matrix
\begin{equation}
M_{\alpha\beta}(\tk;\mathbf r)
=\sum_l\psi^*_{\mathbf k_\alpha,l}(\mathbf r)
\psi_{\mathbf k_\beta,l}(\mathbf r),
\label{eq:local_matrix}
\end{equation}
where $l$ labels internal components, such as layers. A
normalized coefficient vector $\mathbf u$ gives the state
$\sum_\alpha u_\alpha|\psi_{\mathbf k_\alpha}\rangle$,
whose density at $\mathbf r_0$ is
$\mathbf u^\dagger M(\tk;\mathbf r_0)\mathbf u$.
Thus the normalized eigenvector $\mathbf u_0$ with the
largest eigenvalue of $M(\tk;\mathbf r_0)$ defines the
combination with maximum density at this position,
$|W_0(\tk)\rangle=\sum_\alpha u_{0,\alpha}
|\psi_{\mathbf k_\alpha}\rangle$.

We construct the remaining bands successively from higher
spatial derivatives, removing components along the bands
already constructed:
\begin{equation}
\mathbf u_n\propto
\left(\mathbbm{1}-\sum_{j=0}^{n-1}
\mathbf u_j\mathbf u_j^\dagger\right)
\left.\partial_{\bar z}^{\,n}M(\tk;\mathbf r)
\right|_{\mathbf r_0}\mathbf u_0,
\label{eq:nonideal_construction}
\end{equation}
where $\partial_{\bar z}=(\partial_x+i\partial_y)/2$.
After normalization, each nonzero vector gives
$|W_n(\tk)\rangle=\sum_\alpha u_{n,\alpha}
|\psi_{\mathbf k_\alpha}\rangle$. The construction is
performed independently at each $\tk$ and remains within
the original folded-band Hilbert space. Unlike the ideal
case, holomorphic zero counting no longer guarantees that
these vectors are nonzero at all momenta or that their
Chern numbers vanish. Their regularity and topology must
therefore be checked for each nonideal band.

\textit{Orbital inversion from PH-symmetric normal ordering.---}
The ordinary and PH-symmetric models have identical
interaction form factors; the latter adds the dispersion
$-\sigma_{\mathbf k}/2$ in Eq.~\eqref{eq:ph_hamiltonian}.
Here $\sigma_{\mathbf k}$ is the Hartree--Fock (HF)
self-energy of the completely filled parent band, including
both direct and exchange contributions. For the $N=3$
folding, the parent momenta $\Gamma,K,K'$ map to
$\tilde\Gamma$. At this point $W_1=\psi_\Gamma$ and
$W_0,\Cid$ span the $K,K'$ subspace. Rotation symmetry
implies $\sigma_K=\sigma_{K'}$, so the added dispersion
shifts $W_0$ by $-\sigma_K/2$ and $W_1$ by
$-\sigma_\Gamma/2$. Its contribution to the orbital mass
$m(\tilde\Gamma)=(h_{00}-h_{11})/2$ is therefore
\begin{equation}
\Delta m_{\rm disp}(\tilde\Gamma)
=\frac{\sigma_\Gamma-\sigma_K}{4}.
\label{eq:em_mass_shift}
\end{equation}
This relation isolates the prescribed one-body term;
the full HF mass also changes when the occupied
wavefunctions are determined self-consistently.

For a sufficiently narrow density maximum at $\mathbf r_0$,
generic parent Bloch states have approximately the same
local shape, $\psi_{\mathbf k}(\mathbf r)\propto h(\mathbf r)$.
Their direct and exchange interactions near the same peak
therefore cancel to leading order. The parent $\Gamma$
state, however, has a simple zero at $\mathbf r_0$ and
varies locally as $(z-z_0)h(\mathbf r)$, so its interaction
with the other states has a weaker cancellation.
Consequently, the filled-band self-energy satisfies
$\sigma_\Gamma>\sigma_K$ in the sharp-peak limit
(SM~\cite{supplement}). Since
$W_1(\tilde\Gamma)=\psi_\Gamma$, while
$W_0(\tilde\Gamma)$ is formed from the parent $K,K'$
states, the PH-symmetric dispersion $-\sigma_{\mathbf k}/2$
lowers $W_1$ relative to $W_0$ at $\tilde\Gamma$ (see SM~\cite{supplement} for more details).
This favors the orbital inversion shown in
Fig.~\ref{fig:hall}(b), whose location is determined
by the full HF calculation.

\textit{Two-band HF and the ED comparison.---}
At $\nu=1/3$, one state is occupied at each reduced
momentum. In two-band HF, the occupied state is restricted
to $W_0\oplus W_1$, but its coefficients are varied
self-consistently to minimize the expectation value of the
original projected Hamiltonian. Specifically, the HF
matrix is first evaluated with the current two-band
occupied projector and the full interaction form factors;
its $W_0/W_1$ block is then diagonalized to update that
projector. This differs from simply taking the lower
$W_0/W_1$ block of a previously converged three-band HF
Hamiltonian. Full HF allows mixing with $\Cid$ as well.
The PH-symmetric calculations preserve the imposed
$C_{6z}$ symmetry.

For ED we use $N_e=9$ electrons in $N_s=27$ primitive
cells. If $|\Phi\rangle$ is an HF Slater determinant and
$|\Psi_a\rangle$, $a=1,2,3$, are the three low-energy ED
states, the reported squared overlap is
\begin{equation}
\langle\Phi|P_{\rm GS}|\Phi\rangle,
\qquad P_{\rm GS}=\sum_{a=1}^3
|\Psi_a\rangle\langle\Psi_a|.
\label{eq:em_overlap}
\end{equation}
The projector removes the dependence on a particular
linear combination of the three translated CDW states.
The overlap is shown only where this triplet is separated
from higher ED levels (SM~\cite{supplement}).

\textit{Rotation eigenvalues and disclination charge.---}
We compare the $\nu=1/3$ band-inverted Hall CDW with
the $\nu=2/3$ vacancy Hall CDW obtained by PH conjugating
the ordinary $\nu=1/3$ CDW. In the vacancy state,
$W_0$ is empty and $W_1\oplus\Cid$ is occupied; in the
band-inverted state, the occupied band has $W_1$ character
at $\tilde\Gamma$ and $W_0$ character at $\tilde K$ and
$\tilde K'$. Both have electronic Chern number $1$, but
their occupied $C_{3z}$ rotation representations differ.
Let $\omega=e^{2\pi i/3}$. After removing the common
microscopic rotation factor $\xi^2$, where $\xi$ is the
$C_{6z}$ eigenvalue of $W_0$ at $\tilde\Gamma$, the
occupied rotation eigenvalues are
\begin{equation}
\begin{array}{c|cc}
 & \text{vacancy} & \text{band-inverted} \\ \hline
\tilde\Gamma & \{1,\omega^2\} & \{\omega^2\}\\
\tilde K,\tilde K' & \{\omega,\omega^2\} & \{1\}
\end{array}.
\label{eq:occupied_c3}
\end{equation}
The braces list the rotation characters of all occupied
bands at the indicated momentum. Let $n_\Pi(\omega)$
count the number of occupied states with relative rotation
character $\omega$ at momentum $\Pi$. We define
\begin{equation}
I_3=n_{\tilde K}(\omega)+n_{\tilde K'}(\omega)
-2n_{\tilde\Gamma}(\omega)\pmod3.
\label{eq:em_c3_index}
\end{equation}
Equation~\eqref{eq:occupied_c3} gives $I_3^{\rm vac}=2$
and $I_3^{\rm inv}=0$. Their difference
$\Delta I_3\equiv I_3^{\rm vac}-I_3^{\rm inv}=2\pmod3$
is unchanged by restoring the common rotation factor.
Filling an additional localized orbital at $\mathbf r_0$
would match the number of occupied bands, but it would
not change $I_3$, since its rotation character is the
same at these three momenta.

Following Ref.~\cite{li2020disclination}, consider a pure
rotation defect about $\mathbf r_0$, with Frank angle
$\Omega$ and no additional translation or inserted flux.
The excess charge $Q$ is measured relative to each state's
bulk filling, with the same rotation center and unit-cell
convention. Since the Chern numbers are equal, their
contributions cancel in the difference of defect charges:
\begin{equation}
\frac{Q_{\rm vac}-Q_{\rm inv}}{e}
=\frac{\Omega}{2\pi}\Delta I_3
=\frac{2\Omega}{2\pi}\pmod1.
\label{eq:em_defect_charge}
\end{equation}
For a removed $120^\circ$ sector, the convention
$\Omega=-2\pi/3$ gives
$Q_{\rm vac}-Q_{\rm inv}=e/3\pmod e$.
The same geometric reference is needed when comparing
the two fillings; a different background subtraction
requires the corresponding filling contribution
\cite{zhang2025discrete}. The fractional difference
persists as long as $C_{3z}$ symmetry and the bulk gap
are preserved.

\textit{Vacancy CDW in twisted MoTe$_2$.---}

We apply Eq.~\eqref{eq:nonideal_construction} to the
topmost moir\'e valence band of twisted bilayer
MoTe$_2$ at twist angle $\theta=3.83^\circ$,
within a single spin--valley sector.
We use the continuum model of
Ref.~\cite{ouyang2026} (retaining the
noninteracting band dispersion) as well as the interaction 
$V(\mathbf q)=-V_1a_M^4|\mathbf q|^2$, with
$V_1=3.5\,\mathrm{meV}$. Here $a_M$ is the moir\'e
lattice constant and $\mathbf q$ is the momentum transfer.
At electron filling $\nu=3/4$, a $2\times2$ enlarged
unit cell contains one vacancy. We choose $\mathbf r_0$
at the rotation center of the continuum model, whose
sixfold symmetry exchanges the two layers. The constructed
bands $W_0,W_1,W_2,\mathcal C$ have numerically verified
Chern numbers $(0,0,0,1)$; the remaining band
$\mathcal C$ is not assumed to have ideal geometry.

\begin{figure}[t]
\centering
\includegraphics[width=\columnwidth]{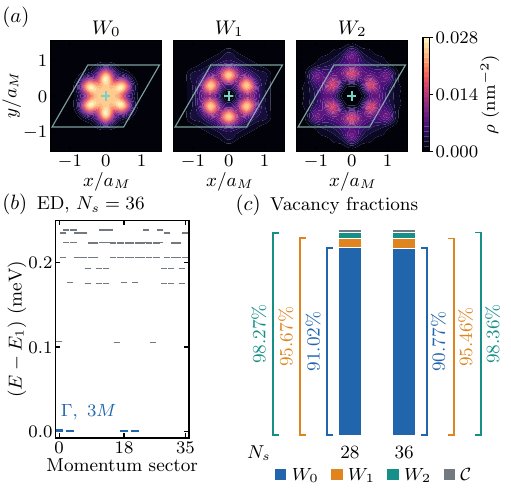}
\caption{Vacancy CDW in twisted MoTe$_2$ at $\nu=3/4$.
(a) Layer-summed Wannier densities of $W_0,W_1,W_2$.
(b) ED low-energy spectrum for $N_s=36$ primitive cells,
with states at $\Gamma$ and the three $M$ points.
(c) Fractions of the mean vacancy number in the
constructed bands for $N_s=28,36$. Brackets indicate the cumulative fractions in $W_0$, $W_0\oplus W_1$, and $W_0\oplus W_1\oplus W_2$. 
The interaction strength is $V_1=3.5\,\mathrm{meV}$.}
\label{fig:mote}
\end{figure}

The four lowest ED states lie at $\Gamma$ and the three
$M$ points, consistent with the four translated domains
of the $2\times2$ CDW [Fig.~\ref{fig:mote}(b)]. We choose
a charge-ordered linear combination of these states and
align its density pattern with $\mathbf r_0$. For
$N_s=28$ and $36$, respectively, $W_0$ contains $91.02\%$
and $90.77\%$ of the mean vacancy number. The fractions
increase to $98.27\%$ and $98.36\%$ when $W_1$ and $W_2$
are included [Fig.~\ref{fig:mote}(c)]. Thus most vacancies
occupy the constructed trivial-band sector even though
the original parent band is dispersive and nonideal.

To compare complete many-body states, define the simple
vacancy Slater determinant
\begin{equation}
|\Phi_0\rangle=\left(\prod_{\tilde{\mathbf a}}
d_{0,\tilde{\mathbf a}}\right)|\mathrm{Full}\rangle,
\label{eq:em_vacancy_trial}
\end{equation}
where $|\mathrm{Full}\rangle$ denotes the completely filled
parent band, $\tilde{\mathbf a}$ labels enlarged cells,
and $d_{0,\tilde{\mathbf a}}$ removes an electron from the
$W_0$ Wannier orbital centered in that cell. This state
empties $W_0$ and fills $W_1,W_2,\mathcal C$, and has
occupied Chern number $C_{\rm occ}=1$ because $W_0$ is
trivial. Without fitting any orbital to ED, its squared
overlap $\langle\Phi_0|P_4|\Phi_0\rangle$, where $P_4$
projects onto the four lowest ED states, is $0.7446$ for
$N_s=28$ and $0.6777$ for $N_s=36$.

We next allow all vacancy configurations within
$W_0\oplus W_1\oplus W_2$. For a normalized charge-ordered
ED state $|\Psi_{\rm CDW}\rangle$, let $P_{\rm triv}$ project
onto the many-body configurations with no vacancy in
$\mathcal C$. The squared norm
$\langle\Psi_{\rm CDW}|P_{\rm triv}|\Psi_{\rm CDW}\rangle$
is $0.8924$ and $0.8690$ for the two clusters,
respectively. Unlike the mean
vacancy fractions, these values measure the weight of
complete many-body configurations. The extra configurations
with vacancies in $W_1,W_2$ contribute approximately
$15\%$ and $19\%$ of the squared norm, respectively,
while configurations with a vacancy in $\mathcal C$
contribute about $11\%$ and $13\%$. The former account
for a substantial part of the ED wavefunction beyond
the single vacancy determinant. Finally, tracking
the four low-energy states
under boundary twists gives total many-body Chern number
$4$ for both clusters, corresponding to Hall conductivity
$e^2/h$ and consistent with a vacancy Hall CDW.

\clearpage
\onecolumngrid
\clearpage
\setcounter{section}{0}
\setcounter{subsection}{0}
\setcounter{subsubsection}{0}
\setcounter{equation}{0}
\setcounter{figure}{0}
\setcounter{table}{0}
\setcounter{secnumdepth}{3}
\setcounter{tocdepth}{2}
\renewcommand{\thesection}{S-\arabic{section}}
\renewcommand{\thesubsection}{\Alph{subsection}}
\renewcommand{\thesubsubsection}{\arabic{subsubsection}}
\renewcommand{\theequation}{S\arabic{equation}}
\renewcommand{\thefigure}{S\arabic{figure}}
\renewcommand{\thetable}{S\arabic{table}}
\renewcommand{\theHequation}{supplement.\arabic{equation}}
\renewcommand{\theHfigure}{supplement.\arabic{figure}}
\renewcommand{\theHtable}{supplement.\arabic{table}}

\makeatletter
\addtocontents{toc}{\string\tocdepth@restore}
\makeatother
\begin{center}
{\large\bfseries Supplemental Material}
\end{center}
\tableofcontents
 
\section{Ideal Chern bands with $|C|=1$}

The single-particle wavefunctions of a vortexable (ideal) Chern
band with $|C|=1$ can be factorized as~\cite{wang2021}
\begin{equation}
    \psi_{\mathbf{k}}(\mathbf{r})
    =
    \mathcal{N}_{\mathbf{k}}
    \psi^{\mathrm{LLL}}_{\mathbf{k}}(\mathbf{r})
    h(\mathbf{r}),
    \label{eq:ideal_wavefunction}
\end{equation}
where $\mathcal{N}_{\mathbf{k}}$ is a normalization factor,
$\psi^{\mathrm{LLL}}_{\mathbf{k}}(\mathbf{r})$ is a normalized
lowest-Landau-level (LLL) wavefunction in a uniform magnetic
field $B_0$, and $h(\mathbf{r})$ is a
$\mathbf{k}$-independent scalar function or multicomponent
spinor. We adopt the holomorphic convention appropriate to
one sign of the Chern number; the opposite chirality is
obtained by complex conjugation.
For discrete momentum sums, Bloch states are normalized over
the full finite periodic system of area $A$; position-space
integrals and projector kernels use the same normalization.
Localized LLL orbitals on the infinite plane will be identified
explicitly when introduced.

The auxiliary LLL is defined with one magnetic flux quantum
$\Phi_0=2\pi\hbar/e$ per unit cell. Thus, the primitive
lattice vectors $\mathbf{a}_1$ and $\mathbf{a}_2$ satisfy
\begin{equation}
    A_{\mathrm{uc}}
    =
    \mathbf{a}_1\times\mathbf{a}_2
    =
    2\pi\ell_B^2,
\end{equation}
where $\ell_B=\sqrt{\hbar/(eB_0)}$ is the magnetic length.
In the symmetric gauge, the LLL wavefunctions obey the
magnetic Bloch boundary conditions
\begin{equation}
    \psi^{\mathrm{LLL}}_{\mathbf{k}}
    (\mathbf{r}+\mathbf{a}_i)
    =
    -e^{i\mathbf{a}_i\times\mathbf{r}/(2\ell_B^2)}
    e^{i\mathbf{k}\cdot\mathbf{a}_i}
    \psi^{\mathrm{LLL}}_{\mathbf{k}}(\mathbf{r}).
    \label{eq:lll_bloch_condition}
\end{equation}

The function $h(\mathbf{r})$ depends on the physical
realization of the ideal band. For a Dirac particle in an
inhomogeneous magnetic field, $h(\mathbf{r})$ is a periodic
scalar function that determines the magnetic-field profile
through~\cite{aharonov1979,ledwith2020}
\begin{equation}
    B(\mathbf{r})
    =
    B_0
    \left[
    1-\ell_B^2\nabla^2\log|h(\mathbf{r})|
    \right].
\end{equation}
For ideal Chern bands realized at zero physical magnetic
field, $h(\mathbf{r})$ instead obeys the quasiperiodic
boundary conditions~\cite{guerci2025layer}
\begin{equation}
    h(\mathbf{r}+\mathbf{a}_i)
    =
    -e^{-i\mathbf{a}_i\times\mathbf{r}/(2\ell_B^2)}
    h(\mathbf{r}),
    \label{eq:h_boundary_condition}
\end{equation}
which cancel the magnetic translation phases of the
auxiliary LLL, ensuring ordinary Bloch periodicity of the
physical wavefunctions.

Bands of the form~\eqref{eq:ideal_wavefunction} satisfy
the ideal trace condition
\begin{equation}
    \operatorname{tr}g(\mathbf{k})
    =
    |F_{xy}(\mathbf{k})|,
    \label{eq:ideal_trace_condition}
\end{equation}
where $g_{\mu\nu}(\mathbf k)$ are the components of the
quantum metric tensor, $F_{xy}(\mathbf k)$ is the Berry
curvature, and $\operatorname{tr}g=g_{xx}+g_{yy}$ is the
metric trace in the $x,y$ coordinates.
Bands of the form~\eqref{eq:ideal_wavefunction} are also
vortexable: multiplication by a holomorphic
function $f(z)$, with $z=x+iy$, preserves the band-projected
subspace.

The factor $h(\mathbf{r})$ encodes the spatial modulation
associated with the underlying (moir\'e) lattice and gives
rise to Umklapp scattering in the projected interaction
Hamiltonian~\cite{wang2021}. Since $h(\mathbf{r})$
is periodic or quasiperiodic, its squared norm
$|h(\mathbf{r})|^2$ is always lattice periodic. For a
multicomponent spinor, the squared norm is understood as
$|h(\mathbf{r})|^2=h^\dagger(\mathbf{r})h(\mathbf{r})$.
The periodic function $|h(\mathbf{r})|^2$ can be expanded
in reciprocal lattice harmonics,
\begin{equation}
    |h(\mathbf{r})|^2
    =
    \sum_{\mathbf{G}}
    w_{\mathbf{G}}e^{i\mathbf{G}\cdot\mathbf{r}},
    \label{eq:h_fourier}
\end{equation}
where $\mathbf{G}=n_1\mathbf{b}_1+n_2\mathbf{b}_2$,
with integers $n_1,n_2$ and primitive reciprocal lattice
vectors satisfying
$\mathbf{b}_i\cdot\mathbf{a}_j=2\pi\delta_{ij}$.
The reality of $|h(\mathbf{r})|^2$ requires
\begin{equation}
    w_{-\mathbf{G}}=\overline{w_{\mathbf{G}}},
    \label{eq:w_reality}
\end{equation}
where an overline denotes complex conjugation. The corresponding periodic magnetic field is given by
\begin{equation}
    B(\mathbf{r})
    = B_0+\frac{\ell_B^2 B_0}{2w_{\mathbf{0}}} \sum_{\mathbf{G}\neq 0} |\mathbf{G}|^2 w_{\mathbf{G}} e^{i\mathbf{G}\cdot\mathbf{r}} + B_0\mathcal{O}\left(\left(\frac{w_{\mathbf{G}\neq \mathbf{0}}}{w_\mathbf{0}}\right)^2\right)
\end{equation}
for weak modulation, i.e., when $|w_{\mathbf{G}\neq \mathbf{0}}/w_{\mathbf{0}}|\ll 1$.

The normalization factor $\mathcal{N}_{\mathbf{k}}$ in
Eq.~\eqref{eq:ideal_wavefunction} can be expressed in terms of
the Fourier coefficients $w_{\mathbf{G}}$ as~\cite{wang2021}
\begin{equation}
    \mathcal{N}_{\mathbf{k}}^{-2}
    =
    \sum_{\mathbf{G}}
    \eta_{\mathbf{G}}w_{\mathbf{G}}
    \exp\left[
        \left(
        i\mathbf{G}\times\mathbf{k}
        -\frac{|\mathbf{G}|^2}{4}
        \right)\ell_B^2
    \right],
    \label{eq:ideal_normalization}
\end{equation}
where $\eta_{\mathbf{G}}=+1$ if $\mathbf{G}/2$ is a
reciprocal lattice vector and $\eta_{\mathbf{G}}=-1$
otherwise. The momentum dependence of
$\mathcal{N}_{\mathbf{k}}$ determines the Berry
curvature and quantum metric trace~\cite{wang2021}
\begin{equation}
    F_{xy}(\mathbf{k})
    =
    \ell_B^2
    -
    \nabla_{\mathbf{k}}^2
    \log\mathcal{N}_{\mathbf{k}},
    \label{eq:ideal_berry_curvature}
\end{equation}
We choose the convention in which the uniform LLL has
$F_{xy}^{\mathrm{LLL}}(\mathbf{k})=\ell_B^2$.

Importantly, notice the Gaussian factor $e^{-\frac{|\mathbf{G}|^2}{4}\ell_B^2}$ in the expression of $\mathcal{N}_\mathbf{k}^{-2}$ in Eq.~\eqref{eq:ideal_normalization}, which suppresses contributions from higher harmonics; and this is going to be a theme throughout the analysis of the ideal Chern band, even though the full set of Fourier coefficients $w_{\mathbf{G}}$ may be required for the nonnegativity of $|h(\mathbf{r})|^2$, only the first harmonic will be important for most physical observables.

Furthermore, the form factors of the ideal band
are directly related to those of the LLL:
\begin{equation}
\begin{aligned}
    \lambda_{\mathbf{q}}(\mathbf{k},\mathbf{k}')
    &=
    \int_A d^2\mathbf{r}\,
    e^{-i\mathbf{q}\cdot\mathbf{r}}
    \psi_{\mathbf{k}}^\dagger(\mathbf{r})
    \psi_{\mathbf{k}'}(\mathbf{r})
    \\
    &=
    \mathcal{N}_{\mathbf{k}}
    \mathcal{N}_{\mathbf{k}'}
    \sum_{\mathbf{G}}
    w_{\mathbf{G}}
    \lambda^{\mathrm{LLL}}_{\mathbf{q}-\mathbf{G}}
    (\mathbf{k},\mathbf{k}'),
\end{aligned}
\label{eq:idealbandLLLFFrelation}
\end{equation}
where
\begin{equation}
\begin{split}
    \lambda^{\mathrm{LLL}}_{\mathbf{q}}
    (\mathbf{k},\mathbf{k}')
    &=
    \int_A d^2\mathbf{r}\,
    e^{-i\mathbf{q}\cdot\mathbf{r}}
    \overline{\psi^{\mathrm{LLL}}_{\mathbf{k}}
    (\mathbf{r})}
    \psi^{\mathrm{LLL}}_{\mathbf{k}'}
    (\mathbf{r})\\
    &= \sum_{\mathbf G}\eta_{\mathbf G}\,
    \exp\left[
        -\frac{\ell_B^2}{4}
        |\mathbf k-\mathbf k'-\mathbf G|^2
        +\frac{i\ell_B^2}{2}\,
        \mathbf k\times\mathbf k'
        +\frac{i\ell_B^2}{2}\,
        (\mathbf k+\mathbf k')\times\mathbf G
    \right]\delta_{\mathbf{q},\mathbf{k}'-\mathbf{k}+\mathbf{G}},
\end{split}
\label{eq:LLLFF}
\end{equation}
is the LLL form factor in the basis of Eq.~\eqref{eq:lll_sigma}.
The sum runs over the original reciprocal lattice. For fixed
$\mathbf q,\mathbf k,\mathbf k'$, the Kronecker delta selects
at most one reciprocal vector,
$\mathbf G=\mathbf q-\mathbf k'+\mathbf k$; the form factor
vanishes if this vector is not in the original reciprocal lattice.

Equations~\eqref{eq:ideal_normalization}--%
\eqref{eq:idealbandLLLFFrelation} establish that
the quantum geometry and the form factors of an
ideal Chern band are completely determined by
the Fourier coefficients $w_{\mathbf{G}}$, or
equivalently by the real-space profile
$|h(\mathbf{r})|^2$.
Consequently, for interactions that couple only
to the total electron density, all matrix elements
of the band-projected interaction Hamiltonian
are determined by $w_{\mathbf{G}}$.
The phase and internal-component structure of
$h(\mathbf{r})$ do not enter these matrix elements.
We therefore specify numerical models through their Fourier
coefficients $w_{\mathbf G}$.

\subsection{Zeros of LLL and ideal-band wavefunctions
and $C_{6z}$ symmetry}

A fundamental property of LLL wavefunctions is
that a nonzero LLL wavefunction on a torus
threaded by $N_\phi$ flux quanta has exactly
$N_\phi$ zeros, counted with multiplicity.
The zero count follows from the holomorphic structure
of the wavefunctions and their magnetic
boundary conditions~\cite{haldane2018modular,
fremling2013coherent}.
Since our magnetic unit cell contains one flux quantum,
each magnetic Bloch wavefunction
$\psi^{\mathrm{LLL}}_{\mathbf{k}}(\mathbf{r})$
has exactly one zero per unit cell.

We focus on ideal bands with sixfold rotational symmetry
$C_{6z}$. We choose the origin $\mathbf{r}=0$ at a
$C_{6z}$ rotation center, so that the equivalent rotation
centers are located at
$\mathbf{r}=n_1\mathbf{a}_1+n_2\mathbf{a}_2$.

At the Brillouin-zone center $\Gamma$, the LLL Bloch
wavefunction $\psi^{\mathrm{LLL}}_\Gamma(\mathbf{r})$
is an eigenstate of $C_{6z}$. Consequently, its set
of zeros must be invariant under sixfold rotation.
Since there is only one zero per unit cell, its position
must itself be invariant under $C_{6z}$ modulo a lattice
translation. On a triangular lattice, the only such point
is the origin. Therefore,
\begin{equation}
    \psi^{\mathrm{LLL}}_\Gamma(\mathbf{r}=0)=0.
    \label{eq:lll_gamma_zero}
\end{equation}

An explicit realization of the LLL Bloch wavefunctions
satisfying these conditions is
\begin{equation}
\begin{aligned}
    \psi^{\mathrm{LLL}}_{\mathbf{k}}(\mathbf{r})
    &=
    C_0\,
    \sigma\!\left(
        z+ik\ell_B^2
        \,\middle|\,
        a_1,a_2
    \right)
    \exp\left(
        \frac{iz\overline{k}}{2}
        -\frac{|z|^2}{4\ell_B^2}
        -\frac{|k|^2\ell_B^2}{4}
    \right),
    \label{eq:lll_sigma}
\end{aligned}
\end{equation}
where $z=x+iy$, $k=k_x+ik_y$, and
$a_i=(\mathbf{a}_i)_x+i(\mathbf{a}_i)_y$ are the complex representations of
the real-space coordinates, momentum, and primitive
lattice vectors, respectively.
Here $C_0$ is a normalization constant independent of
$\mathbf{k}$, and
$\sigma(z|a_1,a_2)$ is the modified Weierstrass sigma
function~\cite{haldane2018modular,wang2021}. For any lattice vector
$\mathbf{a}=n_1\mathbf{a}_1+n_2\mathbf{a}_2$, the modified sigma function obeys
\begin{equation}
\begin{aligned}
    \sigma(z+a|a_1,a_2)
    &=
    (-1)^{n_1+n_2+n_1n_2}
    \exp\left[
        \frac{\overline{a}}{2\ell_B^2}
        \left(z+\frac{a}{2}\right)
    \right]
    \sigma(z|a_1,a_2).
    \label{eq:sigma_quasiperiodicity}
\end{aligned}
\end{equation}
Its zeros occur precisely at the lattice points
$z=n_1a_1+n_2a_2$. Equation~\eqref{eq:lll_sigma}
therefore shows that the unique zero of
$\psi^{\mathrm{LLL}}_{\mathbf{k}}$ within the unit cell
is located at
\begin{equation}
    z_0(\mathbf{k})
    =
    -ik\ell_B^2
    \qquad
    (\mathrm{mod}\ \mathbf{a}_1,\mathbf{a}_2).
    \label{eq:lll_zero_position}
\end{equation}
In particular, at $\mathbf{k}=\Gamma$ the zero lies at
$z=0$, consistent with the $C_{6z}$ symmetry argument
above. Furthermore, the LLL form factor given in
Eq.~\eqref{eq:LLLFF} corresponds to the  LLL wavefunction
in Eq.~\eqref{eq:lll_sigma}.

Since the ideal-band wavefunctions factorize as
$\psi_{\mathbf{k}}(\mathbf{r})
=\mathcal{N}_{\mathbf{k}}
\psi^{\mathrm{LLL}}_{\mathbf{k}}(\mathbf{r})
h(\mathbf{r})$, they inherit the momentum-dependent
zeros of the LLL, provided $h(\mathbf{r})$ is regular.
In particular,
\begin{equation}
    \boxed{
    \psi_\Gamma(\mathbf{r}=0)=0.
    }
    \label{eq:ideal_gamma_zero}
\end{equation}
Additional zeros may arise from $h(\mathbf{r})$, but
their positions are independent of $\mathbf{k}$.

Finally, $C_{6z}$ symmetry constrains the Fourier
coefficients of $|h(\mathbf{r})|^2$. Since the squared
norm is invariant under sixfold rotation,
\begin{equation}
    w_{C_{6z}\mathbf{G}}=w_{\mathbf{G}}.
    \label{eq:w_c6}
\end{equation}
In particular, because $C_{6z}^3=C_{2z}$,
\begin{equation}
    w_{-\mathbf{G}}
    =
    w_{C_{2z}\mathbf{G}}
    =
    w_{\mathbf{G}}.
\end{equation}
Combining this with the reality condition
$w_{-\mathbf{G}}=\overline{w_{\mathbf{G}}}$, we conclude that
\begin{equation}
    \boxed{
    w_{\mathbf{G}}\in\mathbb{R},
    \qquad
    w_{C_{6z}\mathbf{G}}=w_{\mathbf{G}}.
    }
    \label{eq:w_c6_real}
\end{equation}
Thus, all reciprocal lattice vectors belonging to the
same $C_{6z}$ symmetry orbit have identical real
Fourier coefficients when the $C_{6z}$ center is at $\mathbf{r}=0$.

Lastly, in the $C_{6z}$ symmetric case, if we only keep the first harmonic $w_\mathbf{G}$, both $|h(\mathbf{r})|^2$ and corresponding magnetic field $B(\mathbf{r})$ form triangular lattice (with peaks at the center of the symmetric Wigner-Seitz unit cell) or honeycomb lattice (with peaks at the corners of the symmetric Wigner-Seitz unit cell) for positive or negative first harmonic $w_\mathbf{G}$, respectively.

\section{$N$-fold folding of an ideal Chern band: decomposition into $N-1$ trivial bands and one ideal Chern band}
\label{sec:folding}

We consider an enlarged unit cell spanned by the
lattice vectors
\begin{equation}
    \tilde{\mathbf{a}}_i
    =
    \sum_{j=1}^2 n_{ij}\mathbf{a}_j,
\end{equation}
where $n_{ij}$ are integers and
$N=\det(n)=n_{11}n_{22}-n_{12}n_{21}>1$.
The enlarged unit cell has area
$\tilde{A}_{\mathrm{uc}}=NA_{\mathrm{uc}}
=2\pi N\ell_B^2$, and therefore contains
$N$ flux quanta of the auxiliary magnetic field.
The corresponding Brillouin zone, which we denote by
sBZ, has an area reduced by a factor of $N$.
Its primitive reciprocal lattice vectors are
\begin{equation}
    \tilde{\mathbf{b}}_i
    =
    \sum_{j=1}^2 (n^{-T})_{ij}\mathbf{b}_j,
    \label{eq:folded_reciprocal_vectors}
\end{equation}
where $n^{-T}$ denotes the inverse transpose of
the matrix $n$. The unbolded quantities
$\tilde a_i=(\tilde{\mathbf a}_i)_x+i(\tilde{\mathbf a}_i)_y$
denote the corresponding complex lattice vectors.

Under this enlargement of the unit cell, the
original ideal Chern band folds into $N$ bands
in the sBZ. More precisely, at each momentum
$\tilde{\mathbf{k}}$ in the sBZ, the folded
Hilbert space is spanned by the $N$ states
\begin{equation}
    \mathcal{H}_{\tilde{\mathbf{k}}}^N
    =
    \mathrm{span}
    \left\{
    \psi_{\tilde{\mathbf{k}}+\mathbf{Q}_\alpha}
    \right\}_{\alpha=0}^{N-1},
    \label{eq:folded_hilbert_space}
\end{equation}
where $\mathbf{Q}_\alpha$ are the $N$ inequivalent
reciprocal lattice vectors of the enlarged unit
cell, defined modulo the original reciprocal lattice.
Let $N_c$ be the number of enlarged unit cells, so that
$A=N_c\tilde A_{\mathrm{uc}}$. At each $\tilde{\mathbf k}$,
the folded states are orthonormal over $A$. 
Although the Brillouin zone is reduced, the total
Chern number of the $N$ folded bands remains
unchanged, $|C|= 1$.

\emph{In this section, we demonstrate that
the $N$-dimensional folded Hilbert space
can be decomposed into $N-1$ topologically
trivial bands (we denote them as $W_n$, $n=0,\ldots,N-2$) and one ideal Chern band with
Chern number $C=\pm 1$ (we denote it as $C_\mathrm{id}$).
We establish this result by explicitly constructing
$N-1$ orthonormal Bloch states that admit globally
smooth and periodic gauges over the sBZ, thereby
proving that each of these bands has zero Chern
number. The remaining band consequently carries
the entire Chern number of the original band.
We then show that this remaining band also
satisfies the ideal trace condition, completing
the decomposition.}

We emphasize that this decomposition is a
choice of mutually orthogonal subspaces of
the folded band manifold. The resulting
bands are not separated by energy gaps.
We refer to the topologically trivial bands $W_n$ as Wannier
bands, since they admit globally smooth, periodic Bloch gauges.
The following sections discuss their LLL orbital interpretation,
numerical construction, and quantum geometry.

\subsection{Projection of a position eigenstate:
Construction of band $W_0$}
\label{subsec:first_trivial_band}

We first show that projecting a position eigenstate onto the
$N$-band manifold produces a topologically trivial band in
the sBZ for $N>1$.

Consider the position eigenstate $|\mathbf{r}_0,l\rangle$,
representing a particle localized at $\mathbf{r}_0$ with
its internal wavefunction entirely in component $l$.
In the position representation, this state satisfies
\begin{equation}
    \langle\mathbf{r},l'|\mathbf{r}_0,l\rangle
    =
    \delta_{ll'}\delta_A^{(2)}(\mathbf{r}-\mathbf{r}_0),
\end{equation}
Here $\delta_A^{(2)}$ is the periodic delta function on the
full finite system, and $l,l'=1,\ldots,n_c$ label internal
components of the wavefunction.

Choosing a position $\mathbf{r}_0$ satisfying
$|h(\mathbf{r}_0)|^2>0$, we define a position state
whose internal spinor is aligned with $h(\mathbf{r}_0)$:
\begin{equation}
    |\mathbf{r}_0,\hat h_0\rangle
    =
    \frac{1}{|h(\mathbf{r}_0)|}
    \sum_{l=1}^{n_c}
    h_l(\mathbf{r}_0)|\mathbf{r}_0,l\rangle.
    \label{eq:position_spinor}
\end{equation}
Thus, $|\mathbf{r}_0,\hat h_0\rangle$ represents a
particle localized at $\mathbf{r}_0$, with a normalized
internal spinor proportional to $h(\mathbf{r}_0)$.
We call the bra $\langle\mathbf r_0,\hat h_0|$ the
point-evaluation functional. For each evaluation functional,
we call its adjoint ket the point-evaluation state.

The projector onto the $N$-dimensional folded Hilbert
space at momentum $\tilde{\mathbf{k}}$ in the sBZ is
\begin{equation}
    P(\tilde{\mathbf{k}})
    =
    \sum_{\alpha=0}^{N-1}
    |\psi_{\tilde{\mathbf{k}}+\mathbf{Q}_\alpha}\rangle
    \langle\psi_{\tilde{\mathbf{k}}+\mathbf{Q}_\alpha}|,
    \label{eq:folded_projector}
\end{equation}
The projector in Eq.~\eqref{eq:folded_projector} uses
the full-system inner product and a position kernel integrated
over $A$. Enlarged-cell representatives multiply that kernel
by $N_c$ and use enlarged-cell integration instead. We distinguish the fiber
$\mathcal H_{\tilde{\mathbf k}}^N$ from the complete parent-band
space $\mathcal H^N$ and its projector,
\begin{equation}
    \mathcal H^N=\bigoplus_{\tilde{\mathbf k}}\mathcal H_{\tilde{\mathbf k}}^N,
    \qquad
    \mathcal P_{\mathrm{parent}}=\bigoplus_{\tilde{\mathbf k}}P(\tilde{\mathbf k}).
\end{equation}
Here and below, sums over momenta refer to a finite periodic
system; the corresponding direct integral is understood in
the infinite-crystal limit. Coordinate-operator identities
are applied to wavepackets for which the operators are well defined.

Using Eq.~\eqref{eq:ideal_wavefunction}, the projection
of $|\mathbf{r}_0,\hat h_0\rangle$ onto the folded
Hilbert space is given by
\begin{equation}
\begin{aligned}
    &P(\tilde{\mathbf{k}})
    |\mathbf{r}_0,\hat h_0\rangle
    \\
    &=
    \sum_{\alpha=0}^{N-1}
    |\psi_{\tilde{\mathbf{k}}+\mathbf{Q}_\alpha}\rangle
    \langle\psi_{\tilde{\mathbf{k}}+\mathbf{Q}_\alpha}
    |\mathbf{r}_0,\hat h_0\rangle
    \\
    &=
    \frac{1}{|h(\mathbf{r}_0)|}
    \sum_{\alpha=0}^{N-1}
    \sum_{l=1}^{n_c}
    h_l(\mathbf{r}_0)
    \overline{
    \psi_{\tilde{\mathbf{k}}+\mathbf{Q}_\alpha,l}
    (\mathbf{r}_0)}
    |\psi_{\tilde{\mathbf{k}}+\mathbf{Q}_\alpha}\rangle
    \\
    &=
    |h(\mathbf{r}_0)|
    \sum_{\alpha=0}^{N-1}
    \mathcal{N}_{\tilde{\mathbf{k}}+\mathbf{Q}_\alpha}
    \overline{
    \psi^{\mathrm{LLL}}_{\tilde{\mathbf{k}}+\mathbf{Q}_\alpha}
    (\mathbf{r}_0)}
    |\psi_{\tilde{\mathbf{k}}+\mathbf{Q}_\alpha}\rangle,
\end{aligned}
\label{eq:projected_position_state}
\end{equation}
where $\psi_{\tilde{\mathbf{k}}+\mathbf{Q}_\alpha,l}(\mathbf{r}_0)$
is the $l$-th component of the wavefunction $\psi_{\tilde{\mathbf{k}}+\mathbf{Q}_\alpha}$. We define the corresponding normalized Bloch state
\begin{equation}
    |W_0(\tilde{\mathbf{k}})\rangle
    =
    \mathcal{N}_{\tilde{\mathbf{k}}}^{(0)}
    P(\tilde{\mathbf{k}})
    |\mathbf{r}_0,\hat h_0\rangle,
    \label{eq:W0_definition}
\end{equation}
where the normalization factor is
\begin{equation}
\begin{aligned}
    &\left(\mathcal{N}_{\tilde{\mathbf{k}}}^{(0)}
    \right)^{-2}
    \\
    &=
    \langle\mathbf{r}_0,\hat h_0|
    P(\tilde{\mathbf{k}})
    |\mathbf{r}_0,\hat h_0\rangle
    \\
    &=
    |h(\mathbf{r}_0)|^2
    \sum_{\alpha=0}^{N-1}
    \mathcal{N}_{\tilde{\mathbf{k}}+\mathbf{Q}_\alpha}^{\,2}
    \left|
    \psi^{\mathrm{LLL}}_{\tilde{\mathbf{k}}+\mathbf{Q}_\alpha}
    (\mathbf{r}_0)
    \right|^2.
\end{aligned}
\label{eq:W0_normalization}
\end{equation}

To show that $W_0$ is topologically trivial, first use
Eqs.~\eqref{eq:W0_definition} and~\eqref{eq:W0_normalization}
to obtain
\begin{equation}
\begin{aligned}
    &\langle\mathbf{r}_0,\hat h_0|
    W_0(\tilde{\mathbf{k}})\rangle
    \\
    &=
    \mathcal{N}_{\tilde{\mathbf{k}}}^{(0)}
    \langle\mathbf{r}_0,\hat h_0|
    P(\tilde{\mathbf{k}})
    |\mathbf{r}_0,\hat h_0\rangle
    \\
    &=
    \left(\mathcal{N}_{\tilde{\mathbf{k}}}^{(0)}
    \right)^{-1}.
\end{aligned}
\label{eq:W0_positive_gauge}
\end{equation}
Therefore, the amplitude of the wavefunction at
$\mathbf{r}_0$, projected onto the internal spinor
$\hat h_0$, is real and nonnegative. We next show
that it is strictly positive for every
$\tilde{\mathbf{k}}$ when $N>1$.

Recall from Eq.~\eqref{eq:lll_zero_position} that
the LLL wavefunction
$\psi^{\mathrm{LLL}}_{\mathbf{k}}(\mathbf{r})$
has exactly one zero per original unit cell,
located at
\begin{equation}
    z_0(\mathbf{k})=-ik\ell_B^2
\end{equation}
modulo the original lattice vectors.
Consequently, the zeros of the $N$ folded
LLL wavefunctions
$\psi^{\mathrm{LLL}}_{\tilde{\mathbf{k}}+\mathbf{Q}_\alpha}$
are located at
\begin{equation}
    z_\alpha(\tilde{\mathbf{k}})
    =
    -i(\tilde{k}+Q_\alpha)\ell_B^2,
    \qquad \alpha=0,\ldots,N-1,
\end{equation}
modulo the original lattice, where
$\tilde k=\tilde k_x+i\tilde k_y$ and
$Q_\alpha=(\mathbf Q_\alpha)_x+i(\mathbf Q_\alpha)_y$.
The folded zeros are distinct because
$\mathbf{Q}_\alpha-\mathbf{Q}_\beta$ is not a
reciprocal lattice vector of the original unit
cell for $\alpha\neq\beta$. Therefore, at most
one of the $N$ LLL wavefunctions can vanish at
a given position $\mathbf{r}_0$ for any
$\tilde{\mathbf{k}}$.
For $N>1$, at least one term in the sum in
Eq.~\eqref{eq:W0_normalization} is thus
strictly positive. Since
$|h(\mathbf{r}_0)|^2>0$ by construction,
we conclude that
\begin{equation}
    \boxed{
    \langle\mathbf{r}_0,\hat h_0|
    W_0(\tilde{\mathbf{k}})\rangle>0
    \quad
    \forall\,\tilde{\mathbf{k}}\in\mathrm{sBZ}.
    }
    \label{eq:W0_nonvanishing}
\end{equation}

Finally, the projector $P(\tilde{\mathbf{k}})$
is smooth and periodic over the sBZ, with the
usual identification of Bloch fibers across
reciprocal lattice translations. In particular,
shifting $\tilde{\mathbf{k}}$ by a reciprocal
lattice vector of the enlarged unit cell merely
permutes the $N$ folded momenta modulo reciprocal
lattice vectors of the original unit cell.
Since $P(\tilde{\mathbf{k}})$ is gauge invariant,
the normalized projected state
$|W_0(\tilde{\mathbf{k}})\rangle$ defines a globally
smooth and periodic Bloch wavefunction, whose
phase is fixed by the strictly positive amplitude
in Eq.~\eqref{eq:W0_nonvanishing}.
The existence of such a globally smooth and
periodic gauge implies that the corresponding
band is topologically trivial:
\begin{equation}
    \boxed{C_{W_0}=0.}
    \label{eq:W0_chern}
\end{equation}

\subsection{The orthogonal $(N-1)$-band subspace has
a common zero at $\mathbf{r}_0$}
\label{subsec:orthogonal_subspace_W0}

We now show that every wavefunction in the
$(N-1)$-dimensional subspace orthogonal to
$|W_0(\tilde{\mathbf{k}})\rangle$ must vanish at
$\mathbf{r}_0$.

At each momentum $\tilde{\mathbf{k}}$ in the sBZ,
let $\mathcal{H}^{N-1}_{\tilde{\mathbf{k}}}$
denote the subspace of the folded Hilbert space
$\mathcal{H}_{\tilde{\mathbf{k}}}^{N}$ that is orthogonal
to $|W_0(\tilde{\mathbf{k}})\rangle$.
Any normalized state
$|\psi\rangle\in\mathcal{H}^{N-1}_{\tilde{\mathbf{k}}}$
can be expanded as
\begin{equation}
    |\psi\rangle
    =
    \sum_{\alpha=0}^{N-1}
    c_\alpha
    |\psi_{\tilde{\mathbf{k}}+\mathbf{Q}_\alpha}\rangle,
    \qquad
    \sum_{\alpha=0}^{N-1}|c_\alpha|^2=1,
    \label{eq:orthogonal_state_expansion}
\end{equation}
with coefficients satisfying
\begin{equation}
    \langle W_0(\tilde{\mathbf{k}})|\psi\rangle=0.
    \label{eq:W0_orthogonality}
\end{equation}

Recall that $|W_0(\tilde{\mathbf{k}})\rangle$
was constructed by projecting the position state
$|\mathbf{r}_0,\hat h_0\rangle$ onto the folded
Hilbert space:
\begin{equation}
    |W_0(\tilde{\mathbf{k}})\rangle
    =
    \mathcal{N}_{\tilde{\mathbf{k}}}^{(0)}
    P(\tilde{\mathbf{k}})
    |\mathbf{r}_0,\hat h_0\rangle.
\end{equation}
Since $P(\tilde{\mathbf{k}})|\psi\rangle
=|\psi\rangle$, Eq.~\eqref{eq:W0_orthogonality}
immediately implies
\begin{equation}
\begin{aligned}
    0
    &=
    \langle W_0(\tilde{\mathbf{k}})|\psi\rangle
    \\
    &=
    \mathcal{N}_{\tilde{\mathbf{k}}}^{(0)}
    \langle\mathbf{r}_0,\hat h_0|\psi\rangle.
\end{aligned}
\label{eq:orthogonal_position_overlap}
\end{equation}
Thus, every state in
$\mathcal{H}^{N-1}_{\tilde{\mathbf{k}}}$
has vanishing overlap with the position state
$|\mathbf{r}_0,\hat h_0\rangle$.

To understand the implication of this condition,
we use the factorized form of the ideal-band
wavefunctions. From
Eq.~\eqref{eq:orthogonal_state_expansion},
we obtain
\begin{equation}
\begin{aligned}
    &\langle\mathbf{r}_0,\hat h_0|\psi\rangle
    \\
    &=
    \frac{1}{|h(\mathbf{r}_0)|}
    \sum_{\alpha=0}^{N-1}
    \sum_{l=1}^{n_c}
    c_\alpha
    \overline{h_l(\mathbf{r}_0)}
    \psi_{\tilde{\mathbf{k}}+\mathbf{Q}_\alpha,l}
    (\mathbf{r}_0)
    \\
    &=
    |h(\mathbf{r}_0)|
    \sum_{\alpha=0}^{N-1}
    c_\alpha
    \mathcal{N}_{\tilde{\mathbf{k}}+\mathbf{Q}_\alpha}
    \psi^{\mathrm{LLL}}_{\tilde{\mathbf{k}}+\mathbf{Q}_\alpha}
    (\mathbf{r}_0)
    =0.
\end{aligned}
\label{eq:orthogonal_lll_zero}
\end{equation}

Since $|h(\mathbf{r}_0)|^2>0$, the vanishing overlap in
Eq.~\eqref{eq:orthogonal_lll_zero} implies
\begin{equation}
    \boxed{
    \sum_{\alpha=0}^{N-1}
    c_\alpha
    \mathcal{N}_{\tilde{\mathbf{k}}+\mathbf{Q}_\alpha}
    \psi^{\mathrm{LLL}}_{\tilde{\mathbf{k}}+\mathbf{Q}_\alpha}
    (\mathbf{r}_0)
    =0.
    }
    \label{eq:orthogonal_holomorphic_zero}
\end{equation}

The zero at $\mathbf r_0$ belongs to the holomorphic LLL
factor, since $h(\mathbf r_0)$ is nonzero. To make this
explicit, write the LLL wavefunctions as
\begin{equation}
    \psi^{\mathrm{LLL}}_{\mathbf{k}}(\mathbf{r})
    =
    f_{\mathbf{k}}(z)
    e^{-|z|^2/(4\ell_B^2)},
\end{equation}
where $f_{\mathbf{k}}(z)$ is holomorphic in
$z=x+iy$, as follows from
Eq.~\eqref{eq:lll_sigma}.

Consequently, the real-space wavefunction
of any state
$|\psi\rangle\in\mathcal{H}^{N-1}_{\tilde{\mathbf{k}}}$
takes the form
\begin{equation}
    \langle\mathbf{r},l|\psi\rangle
    =
    h_l(\mathbf{r})
    e^{-|z|^2/(4\ell_B^2)}
    f(z),
    \label{eq:orthogonal_wavefunction_factorization}
\end{equation}
where
\begin{equation}
    f(z)
    =
    \sum_{\alpha=0}^{N-1}
    c_\alpha
    \mathcal{N}_{\tilde{\mathbf{k}}+\mathbf{Q}_\alpha}
    f_{\tilde{\mathbf{k}}+\mathbf{Q}_\alpha}(z)
\end{equation}
is holomorphic.

Equation~\eqref{eq:orthogonal_holomorphic_zero}
then implies
\begin{equation}
    f(z_0)=0,
    \qquad
    z_0=(\mathbf{r}_0)_x+i(\mathbf{r}_0)_y.
\end{equation}
Therefore, the holomorphic function $f(z)$
must contain at least one factor of $(z-z_0)$:
\begin{equation}
    \boxed{
    f(z)=(z-z_0)\tilde f(z),
    }
    \label{eq:orthogonal_zero_factor}
\end{equation}
where $\tilde f(z)$ is also holomorphic.

Thus, every wavefunction in the orthogonal
$(N-1)$-dimensional subspace has a common zero
at $\mathbf{r}_0$, originating from its
holomorphic LLL factor. The zero is at least
of first order, although particular states
may have zeros of higher multiplicity.
The common holomorphic zero permits the recursive
construction of additional trivial bands below.

\subsection{Construction of band $W_1$ for $N>2$}
\label{subsec:second_trivial_band}

We now construct a second topologically trivial band for $N>2$,
using the first holomorphic derivative of the wavefunctions at
$\mathbf{r}_0$.

As established in Sec.~\ref{subsec:orthogonal_subspace_W0},
every wavefunction in the $(N-1)$-dimensional subspace
$\mathcal{H}^{N-1}_{\tilde{\mathbf{k}}}$ orthogonal to
$|W_0(\tilde{\mathbf{k}})\rangle$ has a holomorphic factor
$f(z)$ satisfying $f(z_0)=0$, where
$z_0=(\mathbf{r}_0)_x+i(\mathbf{r}_0)_y$.
As we will see below, for $N>2$, we can always construct wavefunctions with holomorphic factor $f(z)$ such that $f(z_0)=0$ and $f'(z_0)\neq 0$.
Fixing its phase by requiring $f'(z_0)>0$ will give topologically trivial band $W_1$.

To extract the holomorphic derivative, consider a generic
wavefunction in the folded $N$-band manifold,
\begin{equation}
    \psi(\mathbf{r})
    =
    h(\mathbf{r})
    e^{-|z|^2/(4\ell_B^2)}
    f(z),
\end{equation}
where $f(z)$ is holomorphic.
We define the differential operator $\hat D_z$ through
its action on such a wavefunction:
\begin{equation}
\begin{aligned}
    \hat D_z\psi(\mathbf{r})
    &=
    \left(
    \partial_z+\frac{\bar z}{4\ell_B^2}
    \right)\psi(\mathbf{r})-
    \frac{
    h^\dagger(\mathbf{r})\psi(\mathbf{r})
    }{
    |h(\mathbf{r})|^2
    }\partial_z h(\mathbf{r}).
\end{aligned}
\label{eq:holomorphic_derivative_operator}
\end{equation}
The operator $\hat D_z$ is well defined in a neighborhood of
$\mathbf{r}_0$, where $|h(\mathbf{r})|^2>0$.
For a single-component wavefunction, it reduces to
$D_z=\partial_z+\bar z/(4\ell_B^2)-\partial_z\log h$.
More generally, Eq.~\eqref{eq:holomorphic_derivative_operator}
avoids singularities associated with zeros of individual
components of the spinor $h$.

Using the factorized form of $\psi(\mathbf{r})$,
we immediately obtain
\begin{equation}
    \boxed{
    \hat D_z\psi(\mathbf{r})
    =
    h(\mathbf{r})
    e^{-|z|^2/(4\ell_B^2)}
    f'(z).
    }
    \label{eq:Dz_action}
\end{equation}
Thus, $\hat D_z$ extracts the holomorphic derivative
while leaving the remaining factors unchanged.

We now consider a generic state
$|\psi\rangle\in\mathcal{H}_{\tilde{\mathbf{k}}}^{N}$,
expanded as
\begin{equation}
    |\psi\rangle
    =
    \sum_{\alpha=0}^{N-1}
    c_\alpha
    |\psi_{\tilde{\mathbf{k}}+\mathbf{Q}_\alpha}\rangle.
\end{equation}
For brevity, we denote
$\mathbf{k}_\alpha=\tilde{\mathbf{k}}+\mathbf{Q}_\alpha$.
Using Eq.~\eqref{eq:Dz_action}, we find
\begin{equation}
\begin{aligned}
    &\langle\mathbf{r}_0,\hat h_0|
    \hat D_z|\psi\rangle
    \\
    &=
    |h(\mathbf{r}_0)|
    \sum_{\alpha=0}^{N-1}
    c_\alpha\mathcal{N}_{\mathbf{k}_\alpha}
    D_z^{\mathrm{LLL}}
    \psi^{\mathrm{LLL}}_{\mathbf{k}_\alpha}
    (\mathbf{r}_0)
    \\
    &=
    \langle\eta_{\tilde{\mathbf{k}}}|\psi\rangle,
\end{aligned}
\label{eq:derivative_functional}
\end{equation}
where
\begin{equation}
    D_z^{\mathrm{LLL}}
    =
    \partial_z+\frac{\bar z}{4\ell_B^2},
\end{equation}
and we have defined the state
\begin{equation}
\begin{aligned}
    |\eta_{\tilde{\mathbf{k}}}\rangle
    &=
    |h(\mathbf{r}_0)|
    \sum_{\alpha=0}^{N-1}
    \mathcal{N}_{\mathbf{k}_\alpha}
    \overline{
    D_z^{\mathrm{LLL}}
    \psi^{\mathrm{LLL}}_{\mathbf{k}_\alpha}
    (\mathbf{r}_0)}
    |\psi_{\mathbf{k}_\alpha}\rangle.
\end{aligned}
\label{eq:eta_definition}
\end{equation}
We call $\langle\mathbf r_0,\hat h_0|\hat D_z$ the first
holomorphic-derivative evaluation functional.
Equation~\eqref{eq:derivative_functional} identifies
$|\eta_{\tilde{\mathbf k}}\rangle$ as the corresponding state
within the folded subspace. Since
$|\eta_{\tilde{\mathbf k}}\rangle$ need not be orthogonal to
$|W_0(\tilde{\mathbf k})\rangle$, we introduce the projector onto
$\mathcal{H}_{\tilde{\mathbf{k}}}^{N-1}$,
\begin{equation}
    P^{(1)}(\tilde{\mathbf{k}})
    =
    P(\tilde{\mathbf{k}})
    -
    |W_0(\tilde{\mathbf{k}})\rangle
    \langle W_0(\tilde{\mathbf{k}})|,
    \label{eq:P_perp_definition}
\end{equation}
and define the second Bloch state as
\begin{equation}
    \boxed{
    |W_1(\tilde{\mathbf{k}})\rangle
    =
    \mathcal{N}_{\tilde{\mathbf{k}}}^{(1)}
    P^{(1)}(\tilde{\mathbf{k}})
    |\eta_{\tilde{\mathbf{k}}}\rangle.
    }
    \label{eq:W1_definition}
\end{equation}
Here $\mathcal{N}_{\tilde{\mathbf{k}}}^{(1)}$
is chosen to be real and positive, with
\begin{equation}
\begin{aligned}
    &\left(
    \mathcal{N}_{\tilde{\mathbf{k}}}^{(1)}
    \right)^{-2}
    \\
    &=
    \langle\eta_{\tilde{\mathbf{k}}}|
    P^{(1)}(\tilde{\mathbf{k}})
    |\eta_{\tilde{\mathbf{k}}}\rangle
    \\
    &=
    \langle\eta_{\tilde{\mathbf{k}}}|
    \eta_{\tilde{\mathbf{k}}}\rangle
    -
    \left|
    \langle W_0(\tilde{\mathbf{k}})|
    \eta_{\tilde{\mathbf{k}}}\rangle
    \right|^2.
\end{aligned}
\label{eq:W1_normalization}
\end{equation}

Explicitly, the normalization is
\begin{equation}
\begin{aligned}
    \left(
    \mathcal{N}_{\tilde{\mathbf{k}}}^{(1)}
    \right)^{-2}=
    |h(\mathbf{r}_0)|^2
    \sum_{\alpha=0}^{N-1}
    \mathcal{N}_{\mathbf{k}_\alpha}^2
    \left|
    D_z^{\mathrm{LLL}}
    \psi^{\mathrm{LLL}}_{\mathbf{k}_\alpha}
    (\mathbf{r}_0)
    \right|^2-
    |h(\mathbf{r}_0)|^4
    \left(\mathcal{N}_{\tilde{\mathbf{k}}}^{(0)}\right)^2
    \left|
    \sum_{\alpha=0}^{N-1}
    \mathcal{N}_{\mathbf{k}_\alpha}^2
    \psi^{\mathrm{LLL}}_{\mathbf{k}_\alpha}
    (\mathbf{r}_0)
    \overline{
    D_z^{\mathrm{LLL}}
    \psi^{\mathrm{LLL}}_{\mathbf{k}_\alpha}
    (\mathbf{r}_0)}
    \right|^2.
\end{aligned}
\label{eq:W1_normalization_explicit}
\end{equation}

By construction,
$|W_1(\tilde{\mathbf{k}})\rangle$
is orthogonal to $|W_0(\tilde{\mathbf{k}})\rangle$.
Consequently, as shown in
Sec.~\ref{subsec:orthogonal_subspace_W0},
its wavefunction satisfies
\begin{equation}
    \langle\mathbf{r}_0,\hat h_0|
    W_1(\tilde{\mathbf{k}})\rangle=0.
    \label{eq:W1_zero}
\end{equation}

We now evaluate the first holomorphic derivative of
$|W_1(\tilde{\mathbf k})\rangle$ at $\mathbf r_0$.
Using Eqs.~\eqref{eq:derivative_functional}
and~\eqref{eq:W1_definition}, we obtain
\begin{equation}
\begin{aligned}
    &\langle\mathbf{r}_0,\hat h_0|
    \hat D_z|W_1(\tilde{\mathbf{k}})\rangle
    \\
    &=
    \langle\eta_{\tilde{\mathbf{k}}}|
    W_1(\tilde{\mathbf{k}})\rangle
    \\
    &=
    \mathcal{N}_{\tilde{\mathbf{k}}}^{(1)}
    \langle\eta_{\tilde{\mathbf{k}}}|
    P^{(1)}(\tilde{\mathbf{k}})
    |\eta_{\tilde{\mathbf{k}}}\rangle
    \\
    &=
    \left(
    \mathcal{N}_{\tilde{\mathbf{k}}}^{(1)}
    \right)^{-1}.
\end{aligned}
\label{eq:W1_positive_derivative}
\end{equation}

The first holomorphic derivative of $W_1$ at $\mathbf r_0$
is therefore real and nonnegative. To prove that $W_1$ is
topologically trivial, we must show that the derivative is
strictly positive throughout the sBZ, or equivalently that
\begin{equation}
    P^{(1)}(\tilde{\mathbf{k}})
    |\eta_{\tilde{\mathbf{k}}}\rangle
    \neq 0
    \qquad
    \forall\,\tilde{\mathbf{k}}\in\mathrm{sBZ}.
    \label{eq:eta_nonzero_condition}
\end{equation}

\subsubsection{Nonvanishing of the derivative for $N>2$.}

Suppose, for contradiction, that for $N>2$ there exists a momentum
$\tilde{\mathbf{k}}_*$ such that
\begin{equation}
    P^{(1)}(\tilde{\mathbf{k}}_*)
    |\eta_{\tilde{\mathbf{k}}_*}\rangle=0.
\end{equation}
The vanishing projection would imply
\begin{equation}
    \langle\eta_{\tilde{\mathbf{k}}_*}|\psi\rangle=0
    \qquad
    \forall\,|\psi\rangle
    \in\mathcal{H}_{\tilde{\mathbf{k}}_*}^{N-1}.
\end{equation}
Using Eq.~\eqref{eq:derivative_functional}, we see
that every wavefunction in
$\mathcal{H}_{\tilde{\mathbf{k}}_*}^{N-1}$
would then satisfy
\begin{equation}
    f(z_0)=f'(z_0)=0,
    \label{eq:double_zero_condition}
\end{equation}
i.e., every state in this $(N-1)$-dimensional
subspace would have a zero of multiplicity
at least two at $z_0$.

We show that this is impossible for $N>2$
using the properties of LLL wavefunctions on a
torus~\cite{haldane2018modular,fremling2013coherent}.
Recall that the enlarged unit cell contains
$N$ flux quanta, so every (magnetic) Bloch periodic LLL wavefunction
has exactly $N$ zeros in the enlarged unit cell, counting multiplicities.
Moreover, the positions of these zeros are
constrained by the magnetic Bloch boundary
conditions. Denoting their complex coordinates
by $z_1,\ldots,z_N$, their sum satisfies
\begin{equation}
    \sum_{j=1}^N z_j
    \equiv Z(\tilde{\mathbf{k}})
    \quad
    (\mathrm{mod}\ \tilde a_1,\tilde a_2),
    \label{eq:sum_of_zeros}
\end{equation}
where $Z(\tilde{\mathbf{k}})$ is determined by
the magnetic Bloch boundary conditions at
momentum $\tilde{\mathbf{k}}$.
In our convention, its momentum dependence is
\begin{equation}
    Z(\tilde{\mathbf{k}})
    =
    Z(\mathbf{0})-iN\ell_B^2\tilde k,
    \label{eq:zero_sum_momentum}
\end{equation}
where $\tilde k=\tilde k_x+i\tilde k_y$,
and $Z(\mathbf{0})$ is a constant fixed by
the boundary-condition convention.

Equation~\eqref{eq:sum_of_zeros} implies that
at fixed $\tilde{\mathbf{k}}$, we can choose
$N-1$ zeros independently, while the position
of the remaining zero is determined by their sum.
Conversely, any choice of $N$ zeros satisfying
Eq.~\eqref{eq:sum_of_zeros} specifies an allowed
LLL wavefunction, up to an overall normalization.

Now consider wavefunctions satisfying
$f(z_0)=0$, which constitute
$\mathcal{H}_{\tilde{\mathbf{k}}}^{N-1}$.
The condition $f(z_0)=0$ fixes one of the
$N$ zeros at $z_0$.
For $N>2$, there are at least two additional
zeros. We can choose the positions of $N-2$
of these zeros freely, and the last zero is
then fixed by Eq.~\eqref{eq:sum_of_zeros}.
In particular, we can always choose these
positions so that none of the remaining
zeros coincides with $z_0$.

Therefore, at every momentum
$\tilde{\mathbf{k}}$, there exists at least
one wavefunction in
$\mathcal{H}_{\tilde{\mathbf{k}}}^{N-1}$
whose zero at $z_0$ is simple, i.e.,
\begin{equation}
    f(z_0)=0,
    \qquad
    f'(z_0)\neq0.
\end{equation}
The existence of a simple zero contradicts the assumption
that the first-derivative functional vanishes on
the entire subspace
$\mathcal{H}_{\tilde{\mathbf{k}}_*}^{N-1}$.

Consequently,
\begin{equation}
    P^{(1)}(\tilde{\mathbf{k}})
    |\eta_{\tilde{\mathbf{k}}}\rangle\neq0
    \qquad
    \forall\,\tilde{\mathbf{k}}\in\mathrm{sBZ},
    \quad N>2.
\end{equation}
Equivalently,
\begin{equation}
    \boxed{
    \left(
    \mathcal{N}_{\tilde{\mathbf{k}}}^{(1)}
    \right)^{-1}>0
    \qquad
    \forall\,\tilde{\mathbf{k}}\in\mathrm{sBZ},
    \quad N>2.
    }
    \label{eq:W1_strictly_positive}
\end{equation}

Since $P^{(1)}(\tilde{\mathbf{k}})$ and
$|\eta_{\tilde{\mathbf{k}}}\rangle$ vary smoothly
over the sBZ, the normalized state
$|W_1(\tilde{\mathbf{k}})\rangle$ is smooth
and nowhere vanishing. Its phase is fixed
by requiring its first holomorphic derivative
at $z_0$ to be real and strictly positive,
as established above.
With the usual periodic identification of
Bloch fibers, this provides a globally smooth
and periodic gauge, proving that $W_1$ is
topologically trivial:
\begin{equation}
    \boxed{
    C_{W_1}=0,\qquad N>2.
    }
    \label{eq:W1_chern}
\end{equation}

\subsubsection{Why the construction fails for $N=2$.}

For $N=2$, the situation is different.
Every LLL wavefunction has exactly two zeros
within the enlarged unit cell.
After imposing $f(z_0)=0$, one of these zeros
is fixed at $z_0$, while the position of the
second zero, denoted by $z_1$, is completely
determined by the magnetic Bloch boundary
conditions:
\begin{equation}
    z_1(\tilde{\mathbf{k}})
    \equiv
    Z(\tilde{\mathbf{k}})-z_0
    \quad
    (\mathrm{mod}\ \tilde a_1,\tilde a_2).
    \label{eq:N2_second_zero}
\end{equation}

Importantly, as $\tilde{\mathbf{k}}$ varies
over the sBZ, $Z(\tilde{\mathbf{k}})$ traverses
the entire enlarged real-space unit cell,
as follows from
Eq.~\eqref{eq:zero_sum_momentum}.
Consequently, there must exist a momentum
$\tilde{\mathbf{k}}_*$ at which
\begin{equation}
    Z(\tilde{\mathbf{k}}_*)
    \equiv 2z_0
    \quad
    (\mathrm{mod}\ \tilde a_1,\tilde a_2),
\end{equation}
so that
\begin{equation}
    z_1(\tilde{\mathbf{k}}_*)=z_0.
\end{equation}

At this momentum, the two zeros coincide,
and the corresponding LLL wavefunction has
a double zero at $z_0$:
\begin{equation}
    f_{\tilde{\mathbf{k}}_*}(z_0)
    =
    f'_{\tilde{\mathbf{k}}_*}(z_0)
    =
    0.
\end{equation}

Since the subspace
$\mathcal{H}_{\tilde{\mathbf{k}}}^{N-1}$
is one-dimensional for $N=2$,
this wavefunction spans the entire
subspace at $\tilde{\mathbf{k}}_*$.
Therefore, the first-derivative functional
vanishes on this subspace, implying
\begin{equation}
    \boxed{
    P^{(1)}(\tilde{\mathbf{k}}_*)
    |\eta_{\tilde{\mathbf{k}}_*}\rangle=0,
    \qquad N=2.
    }
    \label{eq:W1_N2_failure}
\end{equation}

The normalization of $W_1$ thus becomes
singular at $\tilde{\mathbf{k}}_*$, and the
first-derivative construction cannot provide
a globally smooth gauge.

The failure of the first-derivative construction is consistent
with the topology of the folded manifold: after separating
the trivial band $W_0$, the remaining
band for $N=2$ must carry the entire
Chern number $|C|=1$ of the original band.

\subsection{Recursive construction of $N-1$ trivial bands}
\label{subsec:recursive_trivial_bands}

The preceding construction can be generalized to obtain
$N-1$ mutually orthogonal topologically trivial bands,
$|W_n(\tilde{\mathbf{k}})\rangle$, with
$n=0,\ldots,N-2$.

To see this, recall that after removing
$|W_0(\tilde{\mathbf{k}})\rangle$ and
$|W_1(\tilde{\mathbf{k}})\rangle$, every wavefunction
in the remaining $(N-2)$-dimensional subspace
satisfies
\begin{equation}
    f(z_0)=f'(z_0)=0.
\end{equation}
Thus, its holomorphic part has a zero of multiplicity
at least two at $z_0$, and can be written as
$f(z)=(z-z_0)^2\tilde f(z)$.
We can therefore construct $W_2$ in a similar way as $W_1$,
now using the second holomorphic derivative
$f''(z_0)$ instead of $f'(z_0)$.

More generally, suppose that we have constructed
$n$ mutually orthogonal trivial bands
$|W_0(\tilde{\mathbf{k}})\rangle,\ldots,
|W_{n-1}(\tilde{\mathbf{k}})\rangle$,
such that every wavefunction in the remaining
$(N-n)$-dimensional subspace satisfies
\begin{equation}
    f^{(j)}(z_0)=0,
    \qquad j=0,\ldots,n-1,
    \label{eq:recursive_zero_condition}
\end{equation}
where $f^{(j)}(z)=d^j f(z)/dz^j$.
Equivalently, every such wavefunction has
a holomorphic zero of multiplicity at least $n$
at $z_0$.

We denote the projector onto this remaining
subspace by
\begin{equation}
    P^{(n)}(\tilde{\mathbf{k}})
    =
    P(\tilde{\mathbf{k}})
    -
    \sum_{j=0}^{n-1}
    |W_j(\tilde{\mathbf{k}})\rangle
    \langle W_j(\tilde{\mathbf{k}})|,
    \label{eq:recursive_projector}
\end{equation}
Here $P^{(0)}(\tilde{\mathbf k})=P(\tilde{\mathbf k})$, and
$P^{(1)}$ is the projector in Eq.~\eqref{eq:P_perp_definition}.
For each trivial band, we write
\begin{equation}
    P_j(\tilde{\mathbf k})
    =|W_j(\tilde{\mathbf k})\rangle\langle W_j(\tilde{\mathbf k})|,
    \qquad
    \mathcal P_j=\bigoplus_{\tilde{\mathbf k}}P_j(\tilde{\mathbf k}).
\end{equation}
Thus $P^{(n)}=P-\sum_{j<n}P_j$ acts on a single fiber,
whereas the global residual projector is
\begin{equation}\label{eq:global_residual_projector}
    \mathcal P^{(n)}=\bigoplus_{\tilde{\mathbf k}}P^{(n)}(\tilde{\mathbf k})
    =\mathcal P_{\mathrm{parent}}-\sum_{j=0}^{n-1}\mathcal P_j.
\end{equation}
Its range is denoted by $\mathcal H^{N-n}$; the range of
$P^{(n)}(\tilde{\mathbf k})$ is $\mathcal H_{\tilde{\mathbf k}}^{N-n}$.

Following the construction of $W_1$, we define
the state corresponding to the $n$th holomorphic
derivative at $\mathbf{r}_0$:
\begin{equation}
\begin{aligned}
    |\eta_{\tilde{\mathbf{k}}}^{(n)}\rangle
    &=
    |h(\mathbf{r}_0)|
    \sum_{\alpha=0}^{N-1}
    \mathcal{N}_{\mathbf{k}_\alpha}
    \overline{
    (D_z^{\mathrm{LLL}})^n
    \psi^{\mathrm{LLL}}_{\mathbf{k}_\alpha}
    (\mathbf{r}_0)}
    |\psi_{\mathbf{k}_\alpha}\rangle,
\end{aligned}
\label{eq:recursive_eta}
\end{equation}
where $\mathbf{k}_\alpha=
\tilde{\mathbf{k}}+\mathbf{Q}_\alpha$.
For $n=0$, $|\eta_{\tilde{\mathbf k}}^{(0)}\rangle
=P(\tilde{\mathbf k})|\mathbf r_0,\hat h_0\rangle$ is the
projected position state; for $n=1$,
$|\eta_{\tilde{\mathbf k}}^{(1)}\rangle
=|\eta_{\tilde{\mathbf k}}\rangle$.

For any state $|\psi\rangle$ in the folded
Hilbert space, we have
\begin{equation}
\begin{aligned}
    \langle\eta_{\tilde{\mathbf{k}}}^{(n)}
    |\psi\rangle
    &=
    \langle\mathbf{r}_0,\hat h_0|
    \hat D_z^n|\psi\rangle
    \\
    &=
    |h(\mathbf{r}_0)|
    e^{-|z_0|^2/(4\ell_B^2)}
    f^{(n)}(z_0).
\end{aligned}
\label{eq:recursive_derivative_functional}
\end{equation}
We refer to $\langle\mathbf r_0,\hat h_0|\hat D_z^n$ as
the $n$th holomorphic-derivative evaluation functional.
Equation~\eqref{eq:recursive_derivative_functional} identifies
$|\eta_{\tilde{\mathbf k}}^{(n)}\rangle$ as the corresponding
state within the folded subspace.

We now define the next band by projecting
$|\eta_{\tilde{\mathbf{k}}}^{(n)}\rangle$
onto the remaining subspace:
\begin{equation}
    \boxed{
    |W_n(\tilde{\mathbf{k}})\rangle
    =
    \mathcal{N}_{\tilde{\mathbf{k}}}^{(n)}
    P^{(n)}(\tilde{\mathbf{k}})
    |\eta_{\tilde{\mathbf{k}}}^{(n)}\rangle,
    }
    \label{eq:recursive_Wn}
\end{equation}
where the normalization factor is real and
positive, with
\begin{equation}
\begin{aligned}
    \left(
    \mathcal{N}_{\tilde{\mathbf{k}}}^{(n)}
    \right)^{-2}=
    \langle\eta_{\tilde{\mathbf{k}}}^{(n)}|
    P^{(n)}(\tilde{\mathbf{k}})
    |\eta_{\tilde{\mathbf{k}}}^{(n)}\rangle.
\end{aligned}
\label{eq:recursive_normalization}
\end{equation}

By construction, $|W_n(\tilde{\mathbf{k}})\rangle$
is orthogonal to all the previously constructed
bands. Moreover,
\begin{equation}
\begin{aligned}
    &\langle\mathbf{r}_0,\hat h_0|
    \hat D_z^n|W_n(\tilde{\mathbf{k}})\rangle
    \\
    &=
    \langle\eta_{\tilde{\mathbf{k}}}^{(n)}
    |W_n(\tilde{\mathbf{k}})\rangle
    \\
    &=
    \left(
    \mathcal{N}_{\tilde{\mathbf{k}}}^{(n)}
    \right)^{-1}.
\end{aligned}
\label{eq:recursive_positive_derivative}
\end{equation}

We now show that the right-hand side is strictly
positive at every momentum for $n\le N-2$.

As discussed above, an LLL wavefunction on the
enlarged unit cell has exactly $N$ zeros,
counting multiplicities, whose sum is fixed
by the magnetic Bloch boundary conditions
at each $\tilde{\mathbf{k}}$~\cite{fremling2013coherent}.

Suppose we require a wavefunction to have
$n$ zeros at $z_0$.
For $n\le N-2$, there are at least two
additional zeros.
We can freely choose the positions of
$N-n-1$ of these zeros, while the last
zero is determined by the constraint
on their sum.
In particular, we can always choose their
positions such that none of the remaining
zeros coincides with $z_0$.

Therefore, at every momentum
$\tilde{\mathbf{k}}$, there exists a
wavefunction with a zero of multiplicity
exactly $n$ at $z_0$, satisfying
\begin{equation}
    f^{(j)}(z_0)=0
    \quad (j<n),
    \qquad
    f^{(n)}(z_0)\neq0.
\end{equation}
Consequently, the $n$th derivative functional
cannot vanish identically on the remaining
$(N-n)$-dimensional subspace, implying
\begin{equation}
    \boxed{
    \left(
    \mathcal{N}_{\tilde{\mathbf{k}}}^{(n)}
    \right)^{-1}>0,
    \qquad
    0\le n\le N-2,
    }
    \label{eq:recursive_nonzero}
\end{equation}
for every $\tilde{\mathbf{k}}$ in the sBZ.

Thus, the state $|W_n(\tilde{\mathbf{k}})\rangle$
is well defined and smooth throughout the sBZ,
with its phase fixed by the positive
$n$th holomorphic derivative at $z_0$.
As in the preceding constructions, this
provides a globally smooth and periodic gauge,
and hence
\begin{equation}
    \boxed{
    C_{W_n}=0,
    \qquad n=0,\ldots,N-2.
    }
    \label{eq:recursive_trivial_chern}
\end{equation}

Furthermore, any state $|\psi\rangle$
orthogonal to $|W_n(\tilde{\mathbf{k}})\rangle$
within the remaining subspace satisfies
\begin{equation}
    \langle\eta_{\tilde{\mathbf{k}}}^{(n)}
    |\psi\rangle=0,
\end{equation}
which, by
Eq.~\eqref{eq:recursive_derivative_functional},
implies $f^{(n)}(z_0)=0$.
Together with Eq.~\eqref{eq:recursive_zero_condition},
this establishes that the remaining subspace
has a common zero of multiplicity at least
$n+1$ at $z_0$, completing the recursive
construction.

After constructing $N-1$ mutually orthogonal
trivial bands $W_0,\ldots,W_{N-2}$,
we are left with a one-dimensional subspace
whose wavefunctions satisfy
\begin{equation}
    f^{(j)}(z_0)=0,
    \qquad j=0,\ldots,N-2.
    \label{eq:remaining_Nminus1_zeros}
\end{equation}
Thus, every wavefunction in this remaining
band has at least $N-1$ zeros at $z_0$.

As in the $N=2$ case discussed above,
attempting to construct one more trivial
band using the $(N-1)$th derivative fails:
the position of the remaining zero is
completely fixed by the magnetic Bloch
boundary conditions and coincides with
$z_0$ at a special momentum.

We therefore obtain the decomposition
\begin{equation}
    \boxed{
    \mathcal{H}_{\tilde{\mathbf{k}}}^{N}
    =
    \bigoplus_{n=0}^{N-2}
    \mathrm{span}\{|W_n(\tilde{\mathbf{k}})\rangle\}
    \oplus
    \mathcal{H}_{\tilde{\mathbf{k}}}^{1},
    }
    \label{eq:folded_band_decomposition}
\end{equation}
where $\mathcal{H}_{\tilde{\mathbf{k}}}^{1}$
denotes the remaining one-dimensional subspace.

Since all $N-1$ bands $W_n$ have vanishing
Chern number, the remaining band must carry
the entire Chern number of the original
ideal band:
\begin{equation}
    \boxed{
    C_{\mathcal{H}^{1}}=C=\pm1.
    }
    \label{eq:remaining_chern}
\end{equation}
In the following subsection, we show that
this remaining Chern band is ideal.

\subsection{The remaining band is an ideal Chern band}
\label{subsec:remaining_ideal_band}

Having constructed $N-1$ mutually orthogonal
topologically trivial bands, the remaining band
must carry the entire Chern number $C=\pm1$ of
the original ideal band. We now show that this
remaining band is also ideal.

To establish this, we use the vortexability
criterion~\cite{ledwith2020,ledwith2022family,
ledwith2023,fujimoto2024higher}.
Using the global residual projector $\mathcal P^{(N-1)}$ defined in Eq.~\eqref{eq:global_residual_projector}, we must demonstrate that
\begin{equation}
    \boxed{
    (\mathbb{1}-\mathcal P^{(N-1)})z\mathcal P^{(N-1)}=0,
    }
    \label{eq:remaining_band_vortexability}
\end{equation}
where $z=x+iy$. In other words, multiplication
of any wavefunction in the remaining band by $z$
must produce another wavefunction entirely within
the same band.

Recall from the preceding subsection that every
wavefunction in the remaining one-dimensional
subspace $\mathcal{H}_{\tilde{\mathbf{k}}}^{1}$
has a holomorphic factor satisfying
\begin{equation}
    f^{(j)}(z_0)=0,
    \qquad j=0,\ldots,N-2.
    \label{eq:remaining_zero_condition}
\end{equation}
Every such wavefunction has a zero of multiplicity at least
$N-1$ at $z_0$. The converse characterization also holds:
\emph{within the folded $N$-band manifold,
any wavefunction with a holomorphic zero of
multiplicity at least $N-1$ at $z_0$ must
belong to the remaining band.}

To prove this, recall that the holomorphic factor
$f_n(z)$ of the wavefunction
$|W_n(\tilde{\mathbf{k}})\rangle$ satisfies
\begin{equation}
    f_n^{(j)}(z_0)=0 \quad (j<n),
    \qquad
    f_n^{(n)}(z_0)\neq0,
    \label{eq:Wn_derivative_property}
\end{equation}
for $n=0,\ldots,N-2$, as guaranteed by
our recursive construction.

Consider an arbitrary linear combination of
these $N-1$ trivial-band wavefunctions,
with holomorphic factor
\begin{equation}
    f(z)=\sum_{n=0}^{N-2}a_n f_n(z).
\end{equation}
Suppose that $f(z)$ has a zero of multiplicity
at least $N-1$ at $z_0$, so that
$f^{(j)}(z_0)=0$ for $j=0,\ldots,N-2$.

Using Eq.~\eqref{eq:Wn_derivative_property},
the condition $f(z_0)=0$ immediately gives
\begin{equation}
    a_0 f_0(z_0)=0
    \quad\Longrightarrow\quad a_0=0.
\end{equation}
With $a_0=0$, the condition $f'(z_0)=0$
similarly gives
\begin{equation}
    a_1 f_1'(z_0)=0
    \quad\Longrightarrow\quad a_1=0.
\end{equation}
Repeating this argument for successive derivatives,
we obtain
\begin{equation}
    a_0=a_1=\cdots=a_{N-2}=0.
\end{equation}

Therefore, no nonzero linear combination of
the trivial-band wavefunctions can have a
holomorphic zero of multiplicity at least $N-1$ at $z_0$.
Since the trivial bands together with the
remaining band span the entire folded Hilbert
space, we conclude that
\begin{equation}
    \boxed{
    |\psi\rangle\in\mathcal{H}_{\tilde{\mathbf{k}}}^{1}
    \quad\Longleftrightarrow\quad
    f_\psi^{(j)}(z_0)=0,
    \quad j=0,\ldots,N-2.
    }
    \label{eq:remaining_band_characterization}
\end{equation}
Thus, the presence of $N-1$ zeros at $z_0$
uniquely characterizes the remaining band
within the folded $N$-band manifold.

We can now establish vortexability of this remaining band.
Since the original ideal band is vortexable,
and the remaining band is a subspace of it,
multiplication by $z$ cannot take a wavefunction
in the remaining band outside the original
ideal-band Hilbert space.
Furthermore, the magnetic Bloch boundary
conditions ensure that the $N-1$ zeros at
$z_0$ are repeated at every equivalent point
$z_0+\tilde a$, where
$\tilde a=n_1\tilde a_1+n_2\tilde a_2$ is a lattice
vector of the enlarged unit cell.

To make the vortexability argument precise,
consider an arbitrary wavepacket $\Psi(\mathbf{r})$
in the remaining band, rather than an individual
Bloch state, since multiplication by $z$ does
not preserve Bloch momentum.
Its real-space wavefunction has the form
\begin{equation}
    \Psi(\mathbf{r})
    =
    h(\mathbf{r})
    e^{-|z|^2/(4\ell_B^2)}F(z),
\end{equation}
where $F(z)$ is holomorphic and satisfies
\begin{equation}
    F^{(j)}(z_0+\tilde a)=0,
    \qquad j=0,\ldots,N-2,
    \label{eq:remaining_zeros_all_cells}
\end{equation}
for every enlarged lattice vector $\tilde a$.

Multiplication by $z$ preserves these zeros.
Indeed,
\begin{equation}
\begin{aligned}
    &\left.
    \frac{d^j}{dz^j}\bigl[zF(z)\bigr]
    \right|_{z=z_0+\tilde a}
    \\
    &=
    (z_0+\tilde a)F^{(j)}(z_0+\tilde a)
    +jF^{(j-1)}(z_0+\tilde a)
    =0,
\end{aligned}
\label{eq:z_preserves_zeros}
\end{equation}
for $j=0,\ldots,N-2$, where the second
term is absent for $j=0$.

Thus, $z\Psi(\mathbf{r})$ remains within the
original ideal-band Hilbert space and retains
the required $N-1$ zeros at every enlarged
lattice site. Upon decomposing it into
reduced-Bloch-momentum components, these
conditions imply, through
Eq.~\eqref{eq:remaining_band_characterization},
that each component lies entirely within
$\mathcal{H}_{\tilde{\mathbf{k}}}^{1}$.

Consequently, multiplication by $z$
preserves the remaining band:
\begin{equation}
    z\mathcal P^{(N-1)}=\mathcal P^{(N-1)}z\mathcal P^{(N-1)},
\end{equation}
which proves
\begin{equation}
    \boxed{
    (\mathbb{1}-\mathcal P^{(N-1)})z\mathcal P^{(N-1)}=0.
    }
\end{equation}

The remaining band is therefore vortexable and satisfies
the line-band ideal trace condition~\eqref{eq:ideal_trace_condition}
at each reduced momentum.
Combined with the vanishing Chern numbers of
$W_0,\ldots,W_{N-2}$, this completes the proof
that an ideal Chern band folded into $N$ bands
can be decomposed into $N-1$ topologically
trivial bands and one ideal Chern band with
Chern number $C=\pm1$.
We henceforth denote this remaining ideal Chern band by
$C_{\mathrm{id}}$, a locally defined normalized Bloch state by
$|C_{\mathrm{id}}(\tilde{\mathbf k})\rangle$, and its projectors by
\begin{equation}
    P_{\mathrm{id}}(\tilde{\mathbf k})=P^{(N-1)}(\tilde{\mathbf k}),
    \qquad
    \mathcal P_{\mathrm{id}}=\mathcal P^{(N-1)}.
\end{equation}

\subsection{Vortexability of the remaining multiband subspaces}
\label{subsec:remaining_multiband_vortexability}

The preceding argument can be generalized to show that
every subspace remaining after the recursive construction
of the first $n_0$ trivial bands is also vortexable.
For $1\leq n_0\leq N-1$, consider the $(N-n_0)$-band
subspace
\begin{equation}
    \mathcal H^{N-n_0}
    =
    \left(\bigoplus_{n=n_0}^{N-2}W_n\right)
    \oplus C_{\mathrm{id}},
    \label{eq:remaining_multiband_subspace}
\end{equation}
where the sum over $W_n$ is empty for $n_0=N-1$.
As shown in Sec.~\ref{subsec:recursive_trivial_bands},
$\mathcal H^{N-n_0}$ consists precisely of the parent-band wavefunctions
whose holomorphic factors have a zero of multiplicity
at least $n_0$ at $\mathbf r_0$.
For an arbitrary wavepacket in this subspace,
the holomorphic factor $F(z)$ therefore satisfies
\begin{equation}
    F^{(j)}(z_0+\tilde a)=0,
    \qquad j=0,\ldots,n_0-1,
    \label{eq:multiband_common_zeros}
\end{equation}
at every equivalent position of the enlarged lattice.

Since the original ideal band is vortexable,
multiplication by $z$ preserves the original
band Hilbert space.
Furthermore,
\begin{equation}
    \frac{d^j}{dz^j}[zF(z)]
    =
    zF^{(j)}(z)+jF^{(j-1)}(z),
\end{equation}
with the second term absent for $j=0$. Multiplication by $z$
therefore preserves all the zeros in
Eq.~\eqref{eq:multiband_common_zeros}.
Consequently, it preserves the entire
subspace $\mathcal H^{N-n_0}$.

The global projector $\mathcal P^{(n_0)}$ therefore satisfies
\begin{equation}
    \boxed{
    (\mathbb 1-\mathcal P^{(n_0)})
    z\mathcal P^{(n_0)}=0,
    \qquad 1\leq n_0\leq N-1.
    }
    \label{eq:multiband_vortexability}
\end{equation}
Every residual subspace $\mathcal H^{N-n_0}$ is therefore
vortexable and retains the total
Chern number $C=\pm1$, since all the removed
bands $W_0,\ldots,W_{n_0-1}$ have vanishing
Chern number. For $n_0=N-1$, the result reproduces the ideality
of $C_{\mathrm{id}}$ proved in the preceding
subsection. In particular, for $N=3$ and
$n_0=1$, the two-band subspace
$W_1\oplus C_{\mathrm{id}}$ is also vortexable.
Here vortexability refers to the complete
multiband subspace; it does not imply that
the individual bands $W_n$ are themselves ideal.

Here we summarize the notation used throughout the paper for the various Hilbert spaces, projectors, and related quantities.
\begin{center}
\small
\begin{tabular}{ll}
\hline
Notation & Physical or mathematical object \\
\hline
\parbox[t]{0.30\textwidth}{$\mathcal{H}^{N-n},\mathcal{H}^{N-n}(\tilde{\mathbf k})$} &
\parbox[t]{0.60\textwidth}{The complete remaining $(N-n)$-band subspace after peeling off the first $n$ trivial bands, for $0\leq n\leq N-1$, and its $(N-n)$-dimensional subspace at $\tilde{\mathbf k}$.} \\
\parbox[t]{0.30\textwidth}{$\mathcal P_{\mathrm{parent}}$, $P(\tilde{\mathbf k})$} &
\parbox[t]{0.60\textwidth}{Projectors onto the full original ideal band and its
$N$-dimensional folded subspace at $\tilde{\mathbf k}$.} \\
\parbox[t]{0.30\textwidth}{$\mathcal P_n$, $P_n(\tilde{\mathbf k})$} &
\parbox[t]{0.60\textwidth}{Projectors onto band $W_n$ and its one-dimensional subspace
at $\tilde{\mathbf k}$, for $0\leq n\leq N-2$.} \\
\parbox[t]{0.30\textwidth}{$\mathcal P_{\mathrm{id}}$, $P_{\mathrm{id}}(\tilde{\mathbf k})$} &
\parbox[t]{0.60\textwidth}{Projectors onto $C_{\mathrm{id}}$ and its one-dimensional
subspace at $\tilde{\mathbf k}$.} \\
\parbox[t]{0.30\textwidth}{$\mathcal P^{(n)}$, $P^{(n)}(\tilde{\mathbf k})$} &
\parbox[t]{0.60\textwidth}{Projectors onto the complete remaining $(N-n)$-band subspace
$\mathcal H^{N-n}$ and its $(N-n)$-dimensional subspace at
$\tilde{\mathbf k}$, for $0\leq n\leq N-1$.} \\
\parbox[t]{0.30\textwidth}{$\mathcal{P}_{\mathrm{LLL}}$} &
\parbox[t]{0.60\textwidth}{Projector onto the entire uniform LLL, distinguished from
the spatially modulated parent band.} \\
\parbox[t]{0.30\textwidth}{$v_n$, $\tilde P^{(n)}$} &
\parbox[t]{0.60\textwidth}{Normalized $N$-component coefficient column of $W_n$ and
the $N\times N$ matrix representing the residual fiber
projector in the folded basis (Sec.~\ref{sec:numerical_trivial_bands}).} \\
\parbox[t]{0.30\textwidth}{$g_{\mu\nu}^{(n)}$, $\operatorname{tr}g^{(n)}$} &
\parbox[t]{0.60\textwidth}{Components of the quantum metric tensor of $W_n$ and their
trace $g_{xx}^{(n)}+g_{yy}^{(n)}$. Omit the superscript for
the parent; use $(\mathrm{id})$ for $C_{\mathrm{id}}$.} \\
\parbox[t]{0.30\textwidth}{$\Omega_{W_n}$} &
\parbox[t]{0.60\textwidth}{Full quadratic spread of a normalized Wannier function of
$W_n$, distinct from the normalized sBZ-averaged trace
$\langle\operatorname{tr}g^{(n)}\rangle_{\mathrm{sBZ}}$.} \\
\hline
\end{tabular}
\end{center}

\section{Interpretation
of the trivial bands}
\label{sec:Wannier_properties}

Section~\ref{sec:folding} constructed the trivial bands $W_n$.
We now interpret these bands in terms of localized orbitals
in the uniform LLL limit. Numerical extraction is described
in Sec.~\ref{sec:numerical_trivial_bands}.

\subsection{Band $W_0$ and $s$-type LLL coherent states}

Recall that $W_0$ was obtained by projecting a
position eigenstate onto the folded ideal-band
manifold. To understand the physical meaning of
this construction, we first consider the uniform
LLL limit, corresponding to $h(\mathbf{r})=1$.

Instead of projecting a position eigenstate in
momentum space, as we did previously, we can
equivalently perform the projection in real space.
Projection of a position
eigenstate $|\mathbf{r}_0\rangle$ onto the LLL
on the infinite plane produces a coherent state,
which we denote by $|s_{\mathbf{r}_0}\rangle$:
\begin{equation}
    |s_{\mathbf{r}_0}\rangle
    =
    \sqrt{2\pi\ell_B^2}\,
    \mathcal{P}_{\mathrm{LLL}}^{(\infty)}|\mathbf{r}_0\rangle,
\end{equation}
where the superscript $(\infty)$ of the projector indicates that the projection is performed on the infinite plane. Here the factor $\sqrt{2\pi\ell_B^2}$ ensures
that the coherent state is normalized.
Its real-space wavefunction is~\cite{makizotos1983}
\begin{equation}
\begin{aligned}
    \langle\mathbf{r}|s_{\mathbf{r}_0}\rangle
    &=
    \sqrt{2\pi\ell_B^2}
    \sum_{m=0}^{\infty}
    \langle\mathbf{r}|m\rangle
    \langle m|\mathbf{r}_0\rangle
    \\
    &=
    \frac{1}{\sqrt{2\pi\ell_B^2}}
    \exp\left(
    \frac{i\mathbf{r}_0\times\mathbf{r}}
    {2\ell_B^2}
    \right)
    \exp\left(
    -\frac{|z-z_0|^2}{4\ell_B^2}
    \right),
\end{aligned}
\label{eq:LLL_coherent_state}
\end{equation}
where $|m\rangle$ are the usual LLL angular
momentum eigenstates on the infinite plane,
\begin{equation}
    \langle\mathbf{r}|m\rangle
    =
    \frac{1}{\sqrt{2\pi\ell_B^2m!}}
    \left(
    \frac{z}{\sqrt{2}\ell_B}
    \right)^m
    e^{-|z|^2/(4\ell_B^2)}.
\label{eq:lll_angularmomentum_basis}
\end{equation}

The probability density of $|s_{\mathbf r_0}\rangle$ is
an isotropic Gaussian centered at $\mathbf r_0$, so we refer
to $|s_{\mathbf r_0}\rangle$ as an $s$-type coherent state.

We can now generate a lattice of such coherent
states by applying magnetic translations
corresponding to the enlarged unit cell.
Using the magnetic translation operator
\begin{equation}
    \tilde t_{\tilde{\mathbf{a}}}
    =
    e^{-i\tilde{\mathbf{a}}\times\mathbf{r}/(2\ell_B^2)}
    e^{\tilde{\mathbf{a}}\cdot\nabla_{\mathbf{r}}},
\end{equation}
where
$\tilde{\mathbf{a}}
=n_1\tilde{\mathbf{a}}_1+n_2\tilde{\mathbf{a}}_2$,
we obtain coherent states centered at the
equivalent sites of the enlarged lattice.
With this convention,
\begin{equation}
    \tilde t_{\tilde{\mathbf{a}}}
    |s_{\mathbf{r}_0}\rangle
    =
    e^{i\mathbf{r}_0\times\tilde{\mathbf{a}}/(2\ell_B^2)}
    |s_{\mathbf{r}_0-\tilde{\mathbf{a}}}\rangle.
\end{equation}

For a finite periodic system, the normalized counterpart
of the plane coherent state is
\begin{equation}
\begin{aligned}
    |s_{\mathbf r_0}^{(A)}\rangle
    &=\mathcal C_A(\mathbf r_0)
      \mathcal{P}_{\mathrm{LLL}}^{(A)}|\mathbf r_0\rangle,\\
    \mathcal C_A(\mathbf r_0)
    &=\bigl[\langle\mathbf r_0|\mathcal{P}_{\mathrm{LLL}}^{(A)}
      |\mathbf r_0\rangle\bigr]^{-1/2}.
\end{aligned}
\end{equation}
The superscript $(A)$ specifies the finite periodic system LLL
projector and coherent state. On the infinite plane,
$\langle\mathbf r_0|\mathcal{P}_{\mathrm{LLL}}^{(\infty)}|\mathbf r_0\rangle
=1/(2\pi\ell_B^2)$, giving the factor in
Eq.~\eqref{eq:LLL_coherent_state}. The finite-system kernel
gives the magnetic periodization of that Gaussian.
Bloch sums of the finite-system states are
\begin{equation}
    |s_{\tilde{\mathbf{k}}}^{(A)}\rangle
    =
    \frac{1}{\sqrt{N_c}}
    \sum_{\tilde{\mathbf{a}}}
    \chi(\tilde{\mathbf{a}})
    e^{-i\tilde{\mathbf{k}}\cdot\tilde{\mathbf{a}}}
    \tilde t_{\tilde{\mathbf{a}}}
    |s_{\mathbf{r}_0}^{(A)}\rangle,
    \label{eq:coherent_Bloch_sum}
\end{equation}
where the sum contains the $N_c$ enlarged-lattice translations
modulo the finite-system periods. Here $\chi(\tilde{\mathbf{a}})=\pm1$ is the
magnetic translation sign determined by the
Bloch boundary conditions. In the convention
of Eq.~\eqref{eq:lll_bloch_condition},
$\chi(\tilde{\mathbf{a}})
=(-1)^{m_1+m_2+m_1m_2}$
when
$\tilde{\mathbf{a}}=m_1\mathbf{a}_1+m_2\mathbf{a}_2$.

We now show that the Bloch states in
Eq.~\eqref{eq:coherent_Bloch_sum} are precisely
the states $W_0$ constructed in the preceding
sections, up to normalization.

To see this, recall that the finite periodic system LLL projector can be expressed in the momentum basis as:
\begin{equation}
\begin{aligned}
    \mathcal{P}_{\mathrm{LLL}}^{(A)}&=
    \sum_{\tilde{\mathbf{k}}\in \text{sBZ}}
    \sum_{\alpha=0}^{N-1}
    |\psi^{\mathrm{LLL}}_{
    \tilde{\mathbf{k}}+\mathbf{Q}_\alpha}\rangle
    \langle\psi^{\mathrm{LLL}}_{
    \tilde{\mathbf{k}}+\mathbf{Q}_\alpha}|.
\end{aligned}
\end{equation}

The normalized finite-system projected position state is therefore
\begin{equation}
\begin{aligned}
    |s_{\mathbf{r}_0}^{(A)}\rangle
    &=
    \mathcal C_A(\mathbf r_0)
    \mathcal{P}_{\mathrm{LLL}}^{(A)}|\mathbf{r}_0\rangle
    \\
    &=
    \mathcal C_A(\mathbf r_0)
    \sum_{\tilde{\mathbf{k}}}
    \sum_{\alpha=0}^{N-1}
    \overline{
    \psi^{\mathrm{LLL}}_{
    \tilde{\mathbf{k}}+\mathbf{Q}_\alpha}
    (\mathbf{r}_0)}
    |\psi^{\mathrm{LLL}}_{
    \tilde{\mathbf{k}}+\mathbf{Q}_\alpha}\rangle.
\end{aligned}
\label{eq:coherent_momentum_expansion}
\end{equation}

Furthermore, the magnetic Bloch boundary
conditions imply
\begin{equation}
\begin{aligned}
    &\tilde t_{\tilde{\mathbf{a}}}
    |\psi^{\mathrm{LLL}}_{
    \tilde{\mathbf{k}}+\mathbf{Q}_\alpha}\rangle
    \\
    &=
    \chi(\tilde{\mathbf{a}})
    e^{i(\tilde{\mathbf{k}}+\mathbf{Q}_\alpha)
    \cdot\tilde{\mathbf{a}}}
    |\psi^{\mathrm{LLL}}_{
    \tilde{\mathbf{k}}+\mathbf{Q}_\alpha}\rangle
    \\
    &=
    \chi(\tilde{\mathbf{a}})
    e^{i\tilde{\mathbf{k}}\cdot\tilde{\mathbf{a}}}
    |\psi^{\mathrm{LLL}}_{
    \tilde{\mathbf{k}}+\mathbf{Q}_\alpha}\rangle,
\end{aligned}
\label{eq:coherent_magnetic_translation}
\end{equation}
where we used the fact that
$\mathbf{Q}_\alpha$ is a reciprocal lattice
vector of the enlarged unit cell.

Substituting Eqs.~\eqref{eq:coherent_momentum_expansion}
and~\eqref{eq:coherent_magnetic_translation}
into Eq.~\eqref{eq:coherent_Bloch_sum}, we find
\begin{equation}
\begin{aligned}
    |s_{\tilde{\mathbf{k}}}^{(A)}\rangle
    &=
    \frac{\mathcal C_A(\mathbf r_0)}{\sqrt{N_c}}
    \sum_{\tilde{\mathbf{k}}'}
    \sum_{\alpha=0}^{N-1}
    \overline{
    \psi^{\mathrm{LLL}}_{
    \tilde{\mathbf{k}}'+\mathbf{Q}_\alpha}
    (\mathbf{r}_0)}
    |\psi^{\mathrm{LLL}}_{
    \tilde{\mathbf{k}}'+\mathbf{Q}_\alpha}\rangle
    \\
    &\quad\times
    \sum_{\tilde{\mathbf{a}}}
    e^{i(\tilde{\mathbf{k}}'-\tilde{\mathbf{k}})
    \cdot\tilde{\mathbf{a}}}
    \\
    &=
    \mathcal C_A(\mathbf r_0)\sqrt{N_c}
    \sum_{\alpha=0}^{N-1}
    \overline{
    \psi^{\mathrm{LLL}}_{
    \tilde{\mathbf{k}}+\mathbf{Q}_\alpha}
    (\mathbf{r}_0)}
    |\psi^{\mathrm{LLL}}_{
    \tilde{\mathbf{k}}+\mathbf{Q}_\alpha}\rangle,
\end{aligned}
\label{eq:coherent_W0_relation}
\end{equation}
where we used
\begin{equation}
    \sum_{\tilde{\mathbf{a}}}
    e^{i(\tilde{\mathbf{k}}'-\tilde{\mathbf{k}})
    \cdot\tilde{\mathbf{a}}}
    =
    N_c\delta_{\tilde{\mathbf{k}}',
    \tilde{\mathbf{k}}}.
\end{equation}

Comparing Eq.~\eqref{eq:coherent_W0_relation}
with Eqs.~\eqref{eq:projected_position_state}
and~\eqref{eq:W0_definition}, and recalling
that $\mathcal{N}_{\mathbf{k}}$ is constant
in the uniform LLL limit, we obtain
\begin{equation}
    \boxed{
    |s_{\tilde{\mathbf{k}}}^{(A)}\rangle
    \propto
    |W_0(\tilde{\mathbf{k}})\rangle.
    }
    \label{eq:coherent_W0_equivalence}
\end{equation}

Thus, in the uniform LLL limit, the band
$W_0$ is precisely the band obtained by
forming Bloch superpositions of coherent states centered at
the enlarged-lattice sites. In the infinite-crystal limit,
$\mathcal C_A(\mathbf r_0)\to\sqrt{2\pi\ell_B^2}$ and the
finite-system states recover the plane coherent states.
The Bloch sums are normalized at each momentum to obtain
$|W_0(\tilde{\mathbf k})\rangle$, so the common scalar
$\mathcal C_A(\mathbf r_0)$ does not affect the band.
From now on, for analytical derivation we will not distinguish between the finite-system and infinite-system normalizations, therefore take the infinite crystal limit, and will use the same notation for both.

Coherent states at different enlarged-lattice sites are
generally not orthogonal. Although their Bloch sums span
$W_0$, the orthonormal Wannier functions of $W_0$ need not
coincide with the original Gaussian coherent states.

For a general ideal Chern band, the same
position-state projection applies,
but the spatial modulation encoded in
$h(\mathbf{r})$ and the momentum-dependent
normalization factors $\mathcal{N}_{\mathbf{k}}$
modify the resulting localized orbitals.
The band $W_0$ can therefore be regarded
as a generalization of the coherent-state
band of the uniform LLL to an ideal Chern
band with nonuniform quantum geometry.

\subsection{Band $W_1$ and $p$-type LLL orbitals}

We now show that the second trivial band $W_1$ has a
similar interpretation in terms of LLL orbitals
with nonzero angular momentum.

Recall that $W_1$ was constructed by projecting
$|\eta_{\tilde{\mathbf k}}\rangle$, the state corresponding
to the first-derivative functional within the folded subspace,
onto the subspace orthogonal to $W_0$.
To understand the physical meaning of this
construction, we construct it in real space in the uniform
LLL limit, $h(\mathbf{r})=1$.

In the LLL, the projected coordinate operator
$\mathcal{P}_{\mathrm{LLL}}\bar z\mathcal{P}_{\mathrm{LLL}}$ implements
$2\ell_B^2D_z^{\mathrm{LLL}}$. Expanding the projected operator
in the angular-momentum basis of
Eq.~\eqref{eq:lll_angularmomentum_basis} gives
\begin{equation}
\begin{aligned}
    \mathcal{P}_{\mathrm{LLL}}\bar z \mathcal{P}_{\mathrm{LLL}}
    &=
    \sum_{m,n=0}^{\infty}
    |m\rangle\langle m|\bar z|n\rangle
    \langle n|
    \\
    &=
    \sqrt{2}\ell_B
    \sum_{m=0}^{\infty}
    \sqrt{m+1}\,
    |m\rangle\langle m+1|.
\end{aligned}
\label{eq:projected_zbar}
\end{equation}
Using the angular-momentum wavefunctions gives
\begin{equation}
\begin{split}
     \langle \mathbf{r}|\mathcal{P}_{\mathrm{LLL}}\bar z \mathcal{P}_{\mathrm{LLL}}|n\rangle &= \begin{cases}\sqrt{2}\ell_B \sqrt{n}\frac{1}{\sqrt{2\pi\ell_B^2(n-1)!}}
    \left(
    \frac{z}{\sqrt{2}\ell_B}
    \right)^{n-1}
    e^{-|z|^2/(4\ell_B^2)}, &n>0\\
    0, & n=0
    \end{cases}\\
    &=\frac{2\ell_B^2}{\sqrt{2\pi\ell_B^2 n!}}
    \left[\frac{d}{dz}\left(
    \frac{z}{\sqrt{2}\ell_B}
    \right)^{n}\right]e^{-|z|^2/(4\ell_B^2)}\\
    &= 2\ell_B^2 \langle \mathbf{r}|\hat{D}_z|n\rangle = 2\ell_B^2
    D_z^{\mathrm{LLL}}\langle \mathbf{r}|n\rangle,
\end{split}
\end{equation}
where $D_z^{\mathrm{LLL}}=\partial_z+\bar z/(4\ell_B^2)$.
Since the angular-momentum states span the LLL, we conclude that
\begin{equation}
    \boxed{
    \langle\mathbf{r}|
    \mathcal{P}_{\mathrm{LLL}}\bar z \mathcal{P}_{\mathrm{LLL}}
    |\psi\rangle
    =
    2\ell_B^2
    D_z^{\mathrm{LLL}}\psi(\mathbf{r}),
    }
    \label{eq:projected_zbar_derivative}
\end{equation}
for any LLL wavefunction $|\psi\rangle$.
Thus $D_z^{\mathrm{LLL}}$ equals the projected $\bar z$
operator divided by $2\ell_B^2$.

Taking the Hermitian conjugate of
Eq.~\eqref{eq:projected_zbar_derivative}, the state
corresponding to the first-derivative functional within
the LLL is proportional to
$\mathcal{P}_{\mathrm{LLL}}z\mathcal{P}_{\mathrm{LLL}}|\mathbf r_0\rangle$.
Since multiplication by $z$ preserves the LLL and
$\mathcal{P}_{\mathrm{LLL}}|\mathbf r_0\rangle$ is proportional
to $|s_{\mathbf r_0}\rangle$, the corresponding state is
proportional to $z|s_{\mathbf r_0}\rangle$.
In particular, for $\mathbf r_0=0$,
the resulting wavefunction is proportional to
\begin{equation}
    z e^{-|z|^2/(4\ell_B^2)},
\end{equation}
which is precisely the LLL orbital with
angular momentum $m=1$.
We therefore refer to this as a $p$-type
orbital, in analogy with the $s$-type
coherent state used to construct $W_0$.
For an arbitrary center $\mathbf{r}_0$,
we can define the normalized $p$-type
LLL orbital as
\begin{equation}
    \boxed{
    \langle\mathbf{r}|p_{\mathbf{r}_0}\rangle
    =
    \frac{z-z_0}{\sqrt{2}\ell_B}
    \langle\mathbf{r}|s_{\mathbf{r}_0}\rangle.
    }
    \label{eq:LLL_p_orbital}
\end{equation}
The orbital $|p_{\mathbf r_0}\rangle$ is centered at $\mathbf{r}_0$
and is orthogonal to the corresponding
$s$-type coherent state:
\begin{equation}
    \langle s_{\mathbf{r}_0}
    |p_{\mathbf{r}_0}\rangle=0
\end{equation}
since
\begin{equation}
\begin{aligned}
    &\left(
    \mathbb{1}
    -
    |s_{\mathbf{r}_0}\rangle
    \langle s_{\mathbf{r}_0}|
    \right)
    z|s_{\mathbf{r}_0}\rangle=
    (z-z_0)|s_{\mathbf{r}_0}\rangle
    =
    \sqrt{2}\ell_B|p_{\mathbf{r}_0}\rangle.
\end{aligned}
\label{eq:p_orbital_orthogonalization}
\end{equation}

For a finite periodic system, let
$|p_{\mathbf r_0}^{(A)}\rangle$ be the magnetic periodization
of the plane orbital in Eq.~\eqref{eq:LLL_p_orbital}.
The periodized orbital need not retain unit norm; an overall
normalization cancels when the final Bloch state is normalized.
Using the same finite translation sum as for $W_0$, define
\begin{equation}
    |p_{\tilde{\mathbf{k}}}^{(A)}\rangle
    =
    \frac{1}{\sqrt{N_c}}
    \sum_{\tilde{\mathbf{a}}}
    \chi(\tilde{\mathbf{a}})
    e^{-i\tilde{\mathbf{k}}\cdot\tilde{\mathbf{a}}}
    \tilde t_{\tilde{\mathbf{a}}}
    |p_{\mathbf{r}_0}^{(A)}\rangle,
    \label{eq:p_Bloch_sum}
\end{equation}
using the same magnetic translation conventions
as in Eq.~\eqref{eq:coherent_Bloch_sum}.

As in the preceding subsection, this Bloch
superposition is proportional to the projection
of $|p_{\mathbf{r}_0}^{(A)}\rangle$ onto the folded
LLL manifold at momentum $\tilde{\mathbf{k}}$.

Although the plane $s$- and $p$-type orbitals at the same
center are orthogonal, their Bloch superpositions
are not necessarily orthogonal at every
$\tilde{\mathbf{k}}$.
Therefore, to obtain $W_1$, we must additionally
project out the $W_0$ component:
\begin{equation}
    \boxed{
    |W_1(\tilde{\mathbf{k}})\rangle
    \propto
    \left[
    P(\tilde{\mathbf{k}})
    -
    |W_0(\tilde{\mathbf{k}})\rangle
    \langle W_0(\tilde{\mathbf{k}})|
    \right]
    |p_{\tilde{\mathbf{k}}}^{(A)}\rangle.
    }
    \label{eq:W1_p_orbital_relation}
\end{equation}
The projected Bloch state in
Eq.~\eqref{eq:W1_p_orbital_relation} is equivalent to the
derivative construction of $W_1$ in
Eq.~\eqref{eq:W1_definition}, since the
difference between the $p$-type orbital
and the state corresponding to the first-derivative functional
is proportional
to the $s$-type coherent state and is removed
by the projection.

Thus, in the uniform LLL limit, $W_1$
is the band obtained from Bloch superpositions
of $p$-type LLL orbitals, after orthogonalizing
them against band $W_0$.

For a general ideal Chern band, this
construction is modified by the spatial
dressing $h(\mathbf{r})$ and the
momentum-dependent normalization factors
$\mathcal{N}_{\mathbf{k}}$.
Band $W_1$ is still constructed by projecting the state
corresponding to the first-derivative functional orthogonally
to $W_0$ within the folded subspace. The $p$-type orbital
interpretation is exact in the uniform LLL limit.

Similarly, in the uniform LLL limit, the higher
trivial bands $W_n$ ($n=2,\ldots,N-2$) can be
understood as Bloch superpositions of LLL orbitals $(\mathcal{P}_{\mathrm{LLL}}z\mathcal{P}_{\mathrm{LLL}})^n|\mathbf{r}_0\rangle$
with angular momentum $n$, whose wavefunctions
are proportional to
$z^n e^{-|z|^2/(4\ell_B^2)}$ when centered at
the origin, followed by orthogonalization
against the previously constructed bands
$W_0,\ldots,W_{n-1}$.

\section{Numerical extraction of the trivial bands}
\label{sec:numerical_trivial_bands}

In this section, we describe how to numerically obtain
the bands $|W_n(\tilde{\mathbf{k}})\rangle$ from the Fourier
coefficients $w_{\mathbf{G}}$ defined in
Eq.~\eqref{eq:h_fourier}.
Recall that the normalization factors and form factors
of an ideal Chern band can be computed from
$w_{\mathbf{G}}$ using
Eqs.~\eqref{eq:ideal_normalization},
\eqref{eq:idealbandLLLFFrelation},
and~\eqref{eq:LLLFF}.
We now show that these quantities are sufficient to
extract the coefficients of
$|\psi_{\tilde{\mathbf{k}}+\mathbf{Q}_\alpha}\rangle$
in the expansions of $|W_n(\tilde{\mathbf{k}})\rangle$,
without explicitly evaluating the real-space LLL
wavefunctions or the modified Weierstrass sigma function.

\subsection{Numerical extraction of band $W_0$}

We first consider $|W_0(\tilde{\mathbf{k}})\rangle$.
From Eq.~\eqref{eq:projected_position_state}, its
coefficients in the folded-band basis are proportional
to
$\mathcal{N}_{\tilde{\mathbf{k}}+\mathbf{Q}_\alpha}
\overline{\psi^{\mathrm{LLL}}_{
\tilde{\mathbf{k}}+\mathbf{Q}_\alpha}(\mathbf{r}_0)}$.
Naively, one might therefore expect that the LLL
wavefunctions must be explicitly evaluated at
$\mathbf{r}_0$.
We show below that these coefficients can instead
be extracted from the LLL form factors.

To this end, we define the $N\times N$ matrix
\begin{equation}
\begin{aligned}
    M_{\alpha\beta}
    (\tilde{\mathbf{k}};\mathbf{r})
    &=
    \mathcal{N}_{\tilde{\mathbf{k}}+\mathbf{Q}_\alpha}
    \mathcal{N}_{\tilde{\mathbf{k}}+\mathbf{Q}_\beta}
    \\
    &\quad\times
    \overline{
    \psi^{\mathrm{LLL}}_{
    \tilde{\mathbf{k}}+\mathbf{Q}_\alpha}
    (\mathbf{r})}
    \psi^{\mathrm{LLL}}_{
    \tilde{\mathbf{k}}+\mathbf{Q}_\beta}
    (\mathbf{r}).
\end{aligned}
\label{eq:numerical_M}
\end{equation}

Clearly, $M(\tilde{\mathbf{k}};\mathbf{r}_0)$
is a Hermitian, positive-semidefinite, rank-one
matrix, since it is the outer product of the
vector whose components are
$\mathcal{N}_{\tilde{\mathbf{k}}+\mathbf{Q}_\alpha}
\overline{\psi^{\mathrm{LLL}}_{
\tilde{\mathbf{k}}+\mathbf{Q}_\alpha}(\mathbf{r}_0)}$
with its Hermitian conjugate.

Consequently, its only nonzero eigenvalue is
$\mathrm{tr}\,M$, and the corresponding normalized
eigenvector, denoted by
$v_0(\tilde{\mathbf{k}};\mathbf{r}_0)$, satisfies
\begin{equation}
    v_0(\tilde{\mathbf{k}};\mathbf{r}_0)
    \propto
    \left\{
    \mathcal{N}_{\tilde{\mathbf{k}}+\mathbf{Q}_\alpha}
    \overline{
    \psi^{\mathrm{LLL}}_{
    \tilde{\mathbf{k}}+\mathbf{Q}_\alpha}
    (\mathbf{r}_0)}
    \right\}_{\alpha=0}^{N-1}.
    \label{eq:numerical_v}
\end{equation}

Comparing with Eq.~\eqref{eq:projected_position_state},
we see that the components of this eigenvector
are precisely the normalized coefficients of
$|W_0(\tilde{\mathbf{k}})\rangle$, up to an
overall phase:
\begin{equation}
    \boxed{
    |W_0(\tilde{\mathbf{k}})\rangle
    =
    \sum_{\alpha=0}^{N-1}
    v_{0,\alpha}(\tilde{\mathbf{k}};\mathbf{r}_0)
    |\psi_{\tilde{\mathbf{k}}+\mathbf{Q}_\alpha}\rangle.
    }
    \label{eq:numerical_W0}
\end{equation}
The factor $|h(\mathbf{r}_0)|$ appearing in
Eq.~\eqref{eq:projected_position_state}
cancels upon normalization.

Therefore, the numerical construction of $W_0$
reduces to evaluating
$M(\tilde{\mathbf{k}};\mathbf{r}_0)$
and finding its normalized nonzero eigenvector.

Importantly, the matrix $M$ can be evaluated
directly from the LLL form factors.
Using the Fourier representation of the
position delta function, we obtain
\begin{equation}
\begin{aligned}
    &M_{\alpha\beta}
    (\tilde{\mathbf{k}};\mathbf{r}_0)
    \\
    &=
    \mathcal{N}_{\tilde{\mathbf{k}}+\mathbf{Q}_\alpha}
    \mathcal{N}_{\tilde{\mathbf{k}}+\mathbf{Q}_\beta}
    \left\langle
    \psi^{\mathrm{LLL}}_{\tilde{\mathbf{k}}+\mathbf{Q}_\alpha}
    \left|
    \delta_A^{(2)}(\mathbf{r}-\mathbf{r}_0)
    \right|
    \psi^{\mathrm{LLL}}_{\tilde{\mathbf{k}}+\mathbf{Q}_\beta}
    \right\rangle
    \\
    &=
    \frac{
    \mathcal{N}_{\tilde{\mathbf{k}}+\mathbf{Q}_\alpha}
    \mathcal{N}_{\tilde{\mathbf{k}}+\mathbf{Q}_\beta}
    }{A}
    \sum_{\mathbf{q}}
    e^{i\mathbf{q}\cdot\mathbf{r}_0}
    \left\langle
    \psi^{\mathrm{LLL}}_{\tilde{\mathbf{k}}+\mathbf{Q}_\alpha}
    \left|
    e^{-i\mathbf{q}\cdot\mathbf{r}}
    \right|
    \psi^{\mathrm{LLL}}_{\tilde{\mathbf{k}}+\mathbf{Q}_\beta}
    \right\rangle
    \\
    &=
    \frac{
    \mathcal{N}_{\tilde{\mathbf{k}}+\mathbf{Q}_\alpha}
    \mathcal{N}_{\tilde{\mathbf{k}}+\mathbf{Q}_\beta}
    }{A}
    \sum_{\mathbf{q}}
    e^{i\mathbf{q}\cdot\mathbf{r}_0}
    \lambda^{\mathrm{LLL}}_{\mathbf{q}}
    (\tilde{\mathbf{k}}+\mathbf{Q}_\alpha,
    \tilde{\mathbf{k}}+\mathbf{Q}_\beta),
\end{aligned}
\label{eq:numerical_M_formfactor}
\end{equation}
Here $\mathbf q$ runs over the reciprocal mesh of the full
finite system, and
$\delta_A^{(2)}(\mathbf r-\mathbf r_0)
=A^{-1}\sum_{\mathbf q}e^{-i\mathbf q\cdot(\mathbf r-\mathbf r_0)}$
is the periodic delta function. 
Note that the form factor is nonzero only when
\begin{equation}
    \mathbf{q}
    =
    \mathbf{Q}_\beta-\mathbf{Q}_\alpha
    +\mathbf{G},
\end{equation}
where $\mathbf{G}$ is a reciprocal lattice
vector of the original unit cell.
Therefore, Eq.~\eqref{eq:numerical_M_formfactor}
can be evaluated as a sum over reciprocal
lattice vectors. Since the normalized eigenvector
$v_0(\tilde{\mathbf{k}};\mathbf{r}_0)$
already contains the normalization of
$|W_0(\tilde{\mathbf{k}})\rangle$,
there is no need to separately evaluate
$\mathcal{N}_{\tilde{\mathbf{k}}}^{(0)}$.

Furthermore, the projector onto the
$(N-1)$-dimensional subspace
$\mathcal{H}_{\tilde{\mathbf{k}}}^{N-1}$
orthogonal to $W_0$ can be written as
\begin{equation}
\begin{aligned}
    P^{(1)}(\tilde{\mathbf{k}})
    &=
    P(\tilde{\mathbf{k}})
    -
    |W_0(\tilde{\mathbf{k}})\rangle
    \langle W_0(\tilde{\mathbf{k}})|
    \\
    &=
    \sum_{\alpha,\beta=0}^{N-1}
    |\psi_{\tilde{\mathbf{k}}+\mathbf{Q}_\alpha}\rangle
    \left[
    \mathbb{1}
    -
    v_0v_0^\dagger
    \right]_{\alpha\beta}
    \langle\psi_{\tilde{\mathbf{k}}+\mathbf{Q}_\beta}|
    \\
    &=
    \sum_{\alpha,\beta=0}^{N-1}
    |\psi_{\tilde{\mathbf{k}}+\mathbf{Q}_\alpha}\rangle
    \left[
    \mathbb{1}
    -
    \frac{M(\tilde{\mathbf{k}};\mathbf{r}_0)}
    {\mathrm{tr}\,M(\tilde{\mathbf{k}};\mathbf{r}_0)}
    \right]_{\alpha\beta}
    \langle\psi_{\tilde{\mathbf{k}}+\mathbf{Q}_\beta}|.
\end{aligned}
\end{equation}
Here $v_0$ is shorthand for
$v_0(\tilde{\mathbf{k}};\mathbf{r}_0)$.
We therefore define the $N\times N$ matrix
representing this projector in the folded-band
basis as
\begin{equation}
    \boxed{
    \tilde P^{(1)}(\tilde{\mathbf{k}})
    =
    \mathbb{1}
    -
    \frac{
    M(\tilde{\mathbf{k}};\mathbf{r}_0)
    }{
    \mathrm{tr}\,M(\tilde{\mathbf{k}};\mathbf{r}_0)
    }.
    }
    \label{eq:numerical_Pperp}
\end{equation}
For any state
$|\psi\rangle=
\sum_{\alpha=0}^{N-1}
c_\alpha|\psi_{\tilde{\mathbf{k}}+\mathbf{Q}_\alpha}\rangle$,
the action of $P^{(1)}(\tilde{\mathbf{k}})$
is equivalent to applying the matrix
$\tilde P^{(1)}(\tilde{\mathbf{k}})$
to its coefficient vector:
\begin{equation}
\begin{aligned}
    P^{(1)}(\tilde{\mathbf{k}})|\psi\rangle
    &=
    \sum_{\alpha=0}^{N-1}
    \left[
    \tilde P^{(1)}(\tilde{\mathbf{k}})
    \{c_0,\ldots,c_{N-1}\}^T
    \right]_\alpha
    |\psi_{\tilde{\mathbf{k}}+\mathbf{Q}_\alpha}\rangle.
\end{aligned}
\end{equation}

\subsection{Numerical extraction of band $W_1$}

Next, we construct the coefficients of
$|W_1(\tilde{\mathbf{k}})\rangle$
in the same folded-band basis.

Recall from Eq.~\eqref{eq:W1_definition} that $W_1$ is
obtained by projecting the state
$|\eta_{\tilde{\mathbf k}}\rangle$ corresponding to the
first-derivative functional onto the subspace orthogonal to
$W_0$. From Eq.~\eqref{eq:eta_definition}, its coefficients
are proportional to
\begin{equation}
    \left\{
    \mathcal{N}_{\tilde{\mathbf{k}}+\mathbf{Q}_\alpha}
    \overline{
    D_z^{\mathrm{LLL}}
    \psi^{\mathrm{LLL}}_{\tilde{\mathbf{k}}+\mathbf{Q}_\alpha}
    (\mathbf{r}_0)}
    \right\}_{\alpha=0}^{N-1},
\end{equation}
where
$D_z^{\mathrm{LLL}}=
\partial_z+\bar z/(4\ell_B^2)$.
Therefore, if we can obtain these coefficients
numerically, we can construct $W_1$ simply by
projecting out its $W_0$ component using
$\tilde P^{(1)}(\tilde{\mathbf{k}})$, as
established in the preceding section.

To extract these derivative coefficients,
we make use of the point-evaluation matrix
$M(\tilde{\mathbf{k}};\mathbf{r})$
introduced in Eq.~\eqref{eq:numerical_M}.
Recall that its matrix elements contain
the product of two LLL wavefunctions,
$\mathcal{N}_{\tilde{\mathbf{k}}+\mathbf{Q}_\alpha}\mathcal{N}_{\tilde{\mathbf{k}}+\mathbf{Q}_\beta}\overline{\psi^{\mathrm{LLL}}_{
\tilde{\mathbf{k}}+\mathbf{Q}_\alpha}}
\psi^{\mathrm{LLL}}_{
\tilde{\mathbf{k}}+\mathbf{Q}_\beta}$.
Suppose we could construct a similar matrix,
but with $\overline{\psi^{\mathrm{LLL}}_{
\tilde{\mathbf{k}}+\mathbf{Q}_\alpha}}$ replaced by its holomorphic derivative,
$\overline{D_z^{\mathrm{LLL}}
\psi^{\mathrm{LLL}}_{
\tilde{\mathbf{k}}+\mathbf{Q}_\alpha}}$.
Multiplying this matrix from the right by
$v_0(\tilde{\mathbf{k}};\mathbf{r}_0)$,
the normalized nonzero eigenvector of
$M(\tilde{\mathbf{k}};\mathbf{r}_0)$,
would then give precisely the desired
derivative coefficients, up to an overall factor
\begin{equation}
\begin{aligned}
    &\left|
    \sum_{\beta=0}^{N-1}
    \mathcal{N}_{\tilde{\mathbf{k}}+\mathbf{Q}_\beta}
    \psi^{\mathrm{LLL}}_{
    \tilde{\mathbf{k}}+\mathbf{Q}_\beta}
    (\mathbf{r}_0)
    v_{0,\beta}(\tilde{\mathbf{k}};\mathbf{r}_0)
    \right|
    \\
    &=
    \sqrt{\mathrm{tr}\,
    M(\tilde{\mathbf{k}};\mathbf{r}_0)}
    >0.
\end{aligned}
\end{equation}
since the components of
$v_0(\tilde{\mathbf{k}};\mathbf{r}_0)$
are proportional to
$\mathcal{N}_{\tilde{\mathbf{k}}+\mathbf{Q}_\beta}
\overline{\psi^{\mathrm{LLL}}_{
\tilde{\mathbf{k}}+\mathbf{Q}_\beta}(\mathbf{r}_0)}$.
Multiplication by $v_0$ contracts the
ordinary LLL wavefunction factor into a
nonzero scalar, leaving the desired derivative
coefficients.

We now show that the required matrix can be
obtained directly from the derivative
$\partial_{\bar z}M(\tilde{\mathbf{k}};\mathbf{r})$,
without explicitly differentiating the LLL
wavefunctions.

Since the LLL wavefunctions have the form
$\psi^{\mathrm{LLL}}_{\mathbf{k}}(\mathbf{r})
=f_{\mathbf{k}}(z)e^{-|z|^2/(4\ell_B^2)}$,
with $f_{\mathbf{k}}(z)$ holomorphic, we have
\begin{equation}
\begin{aligned}
    \partial_{\bar z}
    \overline{\psi^{\mathrm{LLL}}_{\mathbf{k}}}
    &=
    \overline{
    D_z^{\mathrm{LLL}}
    \psi^{\mathrm{LLL}}_{\mathbf{k}}}
    -
    \frac{z}{4\ell_B^2}
    \overline{\psi^{\mathrm{LLL}}_{\mathbf{k}}},
    \\
    \partial_{\bar z}
    \psi^{\mathrm{LLL}}_{\mathbf{k}}
    &=
    -\frac{z}{4\ell_B^2}
    \psi^{\mathrm{LLL}}_{\mathbf{k}},
\end{aligned}
\end{equation}
where
$\partial_{\bar z}=(\partial_x+i\partial_y)/2$.
Using these identities to differentiate
Eq.~\eqref{eq:numerical_M}, we obtain
\begin{equation}
\begin{aligned}
    &\partial_{\bar z}
    M_{\alpha\beta}(\tilde{\mathbf{k}};\mathbf{r})
    \\
    &=
    \mathcal{N}_{\tilde{\mathbf{k}}+\mathbf{Q}_\alpha}
    \mathcal{N}_{\tilde{\mathbf{k}}+\mathbf{Q}_\beta}
    \overline{
    D_z^{\mathrm{LLL}}
    \psi^{\mathrm{LLL}}_{\tilde{\mathbf{k}}+\mathbf{Q}_\alpha}
    (\mathbf{r})}
    \psi^{\mathrm{LLL}}_{\tilde{\mathbf{k}}+\mathbf{Q}_\beta}
    (\mathbf{r})
    \\
    &\quad-
    \frac{z}{2\ell_B^2}
    M_{\alpha\beta}(\tilde{\mathbf{k}};\mathbf{r}).
\end{aligned}
\label{eq:numerical_derivative_M}
\end{equation}
The first term contains the required derivative. Multiplying
that term by $v_0(\tilde{\mathbf k};\mathbf r_0)$ gives the
coefficients of $|\eta_{\tilde{\mathbf k}}\rangle$ up to a
nonzero factor. The second term comes from the two Gaussian
envelopes and is removed by the projection orthogonal to
$W_0$: recall that
$v_0(\tilde{\mathbf{k}};\mathbf{r}_0)$
is the normalized nonzero eigenvector of
$M(\tilde{\mathbf{k}};\mathbf{r}_0)$,
while $\tilde P^{(1)}(\tilde{\mathbf{k}})$
projects onto the subspace orthogonal to it.
Consequently,
\begin{equation}
    \tilde P^{(1)}(\tilde{\mathbf{k}})
    M(\tilde{\mathbf{k}};\mathbf{r}_0)
    v_0(\tilde{\mathbf{k}};\mathbf{r}_0)
    =0.
\end{equation}
Therefore, multiplying
$\left.\partial_{\bar z}
M(\tilde{\mathbf{k}};\mathbf{r})\right|_{\mathbf{r}_0}$
by $v_0(\tilde{\mathbf{k}};\mathbf{r}_0)$
and subsequently applying
$\tilde P^{(1)}(\tilde{\mathbf{k}})$
eliminates the Gaussian contribution,
while retaining the desired derivative
coefficients projected onto the subspace
orthogonal to $W_0$.
The resulting vector is proportional to
\begin{equation}
\begin{aligned}
    &\tilde P^{(1)}(\tilde{\mathbf{k}})
    \left\{
    \mathcal{N}_{\tilde{\mathbf{k}}+\mathbf{Q}_\alpha}
    \overline{
    D_z^{\mathrm{LLL}}
    \psi^{\mathrm{LLL}}_{\tilde{\mathbf{k}}+\mathbf{Q}_\alpha}
    (\mathbf{r}_0)}
    \right\}_{\alpha=0}^{N-1},
\end{aligned}
\end{equation}
which is exactly the coefficient vector of
$P^{(1)}(\tilde{\mathbf{k}})
|\eta_{\tilde{\mathbf{k}}}\rangle$,
up to an overall factor.
Thus, after normalization, the coefficient
vector of $W_1$ is given by
\begin{equation}
    \boxed{
    v_1(\tilde{\mathbf{k}};\mathbf{r}_0)
    =
    \frac{
    \tilde P^{(1)}(\tilde{\mathbf{k}})
    \left.
    \partial_{\bar z}
    M(\tilde{\mathbf{k}};\mathbf{r})
    \right|_{\mathbf{r}_0}
    v_0(\tilde{\mathbf{k}};\mathbf{r}_0)
    }{
    \left\|
    \tilde P^{(1)}(\tilde{\mathbf{k}})
    \left.
    \partial_{\bar z}
    M(\tilde{\mathbf{k}};\mathbf{r})
    \right|_{\mathbf{r}_0}
    v_0(\tilde{\mathbf{k}};\mathbf{r}_0)
    \right\|
    }.
    }
    \label{eq:numerical_v1}
\end{equation}
The corresponding Bloch state is
\begin{equation}
    \boxed{
    |W_1(\tilde{\mathbf{k}})\rangle
    =
    \sum_{\alpha=0}^{N-1}
    v_{1,\alpha}(\tilde{\mathbf{k}};\mathbf{r}_0)
    |\psi_{\tilde{\mathbf{k}}+\mathbf{Q}_\alpha}\rangle.
    }
    \label{eq:numerical_W1}
\end{equation}
As established in
Sec.~\ref{subsec:second_trivial_band},
the denominator in
Eq.~\eqref{eq:numerical_v1}
is nonzero for every momentum in the sBZ
when $N>2$.

Finally, $\partial_{\bar z}
M_{\alpha\beta}(\tilde{\mathbf{k}};\mathbf{r})$ can be
evaluated directly from its Fourier
representation in
Eq.~\eqref{eq:numerical_M_formfactor}.
Using
\begin{equation}
    \partial_{\bar z}
    e^{i\mathbf{q}\cdot\mathbf{r}}
    =
    \frac{i}{2}(q_x+iq_y)
    e^{i\mathbf{q}\cdot\mathbf{r}},
\end{equation}
we obtain
\begin{equation}
\boxed{
\begin{aligned}
    &\left.
    \partial_{\bar z}
    M_{\alpha\beta}
    (\tilde{\mathbf{k}};\mathbf{r})
    \right|_{\mathbf{r}_0}=
    \frac{
    \mathcal{N}_{\tilde{\mathbf{k}}+\mathbf{Q}_\alpha}
    \mathcal{N}_{\tilde{\mathbf{k}}+\mathbf{Q}_\beta}
    }{A}
    \sum_{\mathbf{q}}
    \frac{i}{2}(q_x+iq_y)
    e^{i\mathbf{q}\cdot\mathbf{r}_0}
    \lambda^{\mathrm{LLL}}_{\mathbf{q}}
    (\tilde{\mathbf{k}}+\mathbf{Q}_\alpha,
    \tilde{\mathbf{k}}+\mathbf{Q}_\beta).
\end{aligned}
}
\label{eq:numerical_derivative_M_formfactor}
\end{equation}
As before, only momenta satisfying
$\mathbf{q}=\mathbf{Q}_\beta-\mathbf{Q}_\alpha
+\mathbf{G}$ contribute.

Therefore, both
$M(\tilde{\mathbf{k}};\mathbf{r}_0)$
and its derivative
$\left.\partial_{\bar z}M\right|_{\mathbf{r}_0}$
can be evaluated directly from the
LLL form factors and normalization factors
$\mathcal{N}_{\mathbf{k}}$.
Together with
Eqs.~\eqref{eq:numerical_Pperp}
and~\eqref{eq:numerical_v1},
this provides a numerical construction
of $W_1$ without explicitly evaluating
the real-space LLL wavefunctions or
their derivatives.
\subsection{Direct construction from ideal-band form factors}

Finally, we note that the same construction
can be performed using the physical ideal-band
form factors
$\lambda_{\mathbf{q}}(\mathbf{k},\mathbf{k}')$,
without separately evaluating
$\mathcal{N}_{\mathbf{k}}$ and
$\lambda^{\mathrm{LLL}}_{\mathbf{q}}$.

Indeed, using the factorized form of the
ideal-band wavefunctions, we have
\begin{equation}
\begin{aligned}
    &\frac{1}{A}
    \sum_{\mathbf{q}}
    e^{i\mathbf{q}\cdot\mathbf{r}}
    \lambda_{\mathbf{q}}
    (\tilde{\mathbf{k}}+\mathbf{Q}_\alpha,
    \tilde{\mathbf{k}}+\mathbf{Q}_\beta)
    \\
    &=
    \sum_{l=1}^{n_c}
    \overline{
    \psi_{\tilde{\mathbf{k}}+\mathbf{Q}_\alpha,l}
    (\mathbf{r})}
    \psi_{\tilde{\mathbf{k}}+\mathbf{Q}_\beta,l}
    (\mathbf{r})
    \\
    &=
    |h(\mathbf{r})|^2
    M_{\alpha\beta}(\tilde{\mathbf{k}};\mathbf{r}).
\end{aligned}
\label{eq:physical_M_relation}
\end{equation}

Since $|h(\mathbf{r}_0)|^2>0$, multiplying
$M(\tilde{\mathbf{k}};\mathbf{r}_0)$
by this positive scalar does not change its
normalized nonzero eigenvector.
Hence, the construction of $W_0$ is unchanged.

Furthermore, differentiating the right-hand
side of Eq.~\eqref{eq:physical_M_relation}
with respect to $\bar z$ produces
\begin{equation}
    |h|^2\partial_{\bar z}M
    +
    (\partial_{\bar z}|h|^2)M.
\end{equation}
The second term is annihilated by
$\tilde P^{(1)}(\tilde{\mathbf{k}})$,
because
$\tilde P^{(1)} M=0$.
The remaining factor $|h(\mathbf{r}_0)|^2$
cancels upon normalization.

Therefore, the same numerical procedure
also extracts $W_1$ directly from the
physical ideal-band form factors.
In particular, the phase and
internal-component structure of
$h(\mathbf{r})$ are not required.

\subsection{Numerical extraction of higher trivial bands}

The matrix-derivative construction of $W_1$ can be
generalized to obtain all the remaining trivial bands
$W_n$, with $n=2,\ldots,N-2$.

Recall from Eq.~\eqref{eq:recursive_Wn} that $W_n$ is
constructed by projecting the state
$|\eta_{\tilde{\mathbf k}}^{(n)}\rangle$ corresponding to the
$n$th-derivative functional onto the subspace orthogonal to
$W_0,\ldots,W_{n-1}$. From Eq.~\eqref{eq:recursive_eta},
its coefficients in the folded-band basis are proportional to
\begin{equation}
    \left\{
    \mathcal{N}_{\tilde{\mathbf{k}}+\mathbf{Q}_\alpha}
    \overline{
    (D_z^{\mathrm{LLL}})^n
    \psi^{\mathrm{LLL}}_{\tilde{\mathbf{k}}+\mathbf{Q}_\alpha}
    (\mathbf{r}_0)}
    \right\}_{\alpha=0}^{N-1}.
\end{equation}
As in the construction of $W_1$, our goal is
to extract these coefficients directly from
the point-evaluation matrix
$M(\tilde{\mathbf{k}};\mathbf{r})$.

To this end, consider taking $n$ derivatives
of $M$ with respect to $\bar z$.
Using the holomorphic structure of the LLL
wavefunctions and the product rule, we obtain
\begin{equation}
\begin{aligned}
    &\partial_{\bar z}^{\,n}
    M_{\alpha\beta}(\tilde{\mathbf{k}};\mathbf{r})
    \\
    &=
    \mathcal{N}_{\tilde{\mathbf{k}}+\mathbf{Q}_\alpha}
    \mathcal{N}_{\tilde{\mathbf{k}}+\mathbf{Q}_\beta}
    \psi^{\mathrm{LLL}}_{\tilde{\mathbf{k}}+\mathbf{Q}_\beta}
    (\mathbf{r})
    \\
    &\quad\times
    \sum_{j=0}^{n}
    \binom{n}{j}
    \left(-\frac{z}{2\ell_B^2}\right)^{n-j}
    \overline{
    (D_z^{\mathrm{LLL}})^j
    \psi^{\mathrm{LLL}}_{\tilde{\mathbf{k}}+\mathbf{Q}_\alpha}
    (\mathbf{r})}.
\end{aligned}
\label{eq:numerical_higher_M_derivative}
\end{equation}

The term with $j=n$ contains precisely
the desired $n$th holomorphic derivative,
while the terms with $j<n$ involve
lower-order derivatives arising from
differentiating the Gaussian envelope.

As in the $W_1$ construction, multiplying
this matrix from the right by
$v_0(\tilde{\mathbf{k}};\mathbf{r}_0)$,
the normalized nonzero eigenvector of
$M(\tilde{\mathbf{k}};\mathbf{r}_0)$,
contracts the ordinary LLL wavefunction
in the $\beta$ index into a nonzero scalar.
The resulting vector therefore contains
the desired $n$th derivative coefficients,
together with contributions from
lower-order derivatives.

Importantly, these unwanted contributions
can be removed by projecting out the
previously constructed trivial bands.
Indeed, the coefficient vectors associated
with derivatives of orders $0,\ldots,n-1$
span the same subspace as
$W_0,\ldots,W_{n-1}$, by the recursive
Gram--Schmidt construction described
in Sec.~\ref{subsec:recursive_trivial_bands}.

Denoting the normalized coefficient vector
of $W_j$ by $v_j(\tilde{\mathbf{k}};\mathbf{r}_0)$, we define the projector
onto the remaining subspace as
\begin{equation}
    \tilde P^{(n)}(\tilde{\mathbf{k}})
    =
    \mathbb{1}
    -
    \sum_{j=0}^{n-1}
    v_j(\tilde{\mathbf{k}};\mathbf{r}_0)
    v_j^\dagger(\tilde{\mathbf{k}};\mathbf{r}_0).
    \label{eq:numerical_recursive_projector}
\end{equation}
The matrix $\tilde P^{(n)}$ acts on folded coefficient
vectors and represents the physical fiber projector $P^{(n)}$.
For $n=1$, the definition agrees with
Eq.~\eqref{eq:numerical_Pperp}.

Applying $\tilde P^{(n)}(\tilde{\mathbf{k}})$
to
$\left.\partial_{\bar z}^{\,n}
M(\tilde{\mathbf{k}};\mathbf{r})\right|_{\mathbf{r}_0}
v_0(\tilde{\mathbf{k}};\mathbf{r}_0)$
eliminates all the lower-order derivative
contributions in
Eq.~\eqref{eq:numerical_higher_M_derivative}.
The remaining vector is proportional to
\begin{equation}
\begin{aligned}
    &\tilde P^{(n)}(\tilde{\mathbf{k}})
    \left\{
    \mathcal{N}_{\tilde{\mathbf{k}}+\mathbf{Q}_\alpha}
    \overline{
    (D_z^{\mathrm{LLL}})^n
    \psi^{\mathrm{LLL}}_{\tilde{\mathbf{k}}+\mathbf{Q}_\alpha}
    (\mathbf{r}_0)}
    \right\}_{\alpha=0}^{N-1},
\end{aligned}
\end{equation}
which is exactly the coefficient vector
of the projected state
$P^{(n)}(\tilde{\mathbf{k}})
|\eta_{\tilde{\mathbf{k}}}^{(n)}\rangle$,
up to an overall nonzero factor.

Therefore, after normalization, the
coefficient vector of $W_n$ is given by
\begin{equation}
    \boxed{
    v_n(\tilde{\mathbf{k}};\mathbf{r}_0)
    =
    \frac{
    \tilde P^{(n)}(\tilde{\mathbf{k}})
    \left.
    \partial_{\bar z}^{\,n}
    M(\tilde{\mathbf{k}};\mathbf{r})
    \right|_{\mathbf{r}_0}
    v_0(\tilde{\mathbf{k}};\mathbf{r}_0)
    }{
    \left\|
    \tilde P^{(n)}(\tilde{\mathbf{k}})
    \left.
    \partial_{\bar z}^{\,n}
    M(\tilde{\mathbf{k}};\mathbf{r})
    \right|_{\mathbf{r}_0}
    v_0(\tilde{\mathbf{k}};\mathbf{r}_0)
    \right\|
    }.
    }
    \label{eq:numerical_recursive_Wn}
\end{equation}
The corresponding Bloch state is
\begin{equation}
    |W_n(\tilde{\mathbf{k}})\rangle
    =
    \sum_{\alpha=0}^{N-1}
    v_{n,\alpha}(\tilde{\mathbf{k}};\mathbf{r}_0)
    |\psi_{\tilde{\mathbf{k}}+\mathbf{Q}_\alpha}\rangle.
\end{equation}

Finally, the higher derivatives of $M$
can also be evaluated directly from its
Fourier representation in
Eq.~\eqref{eq:numerical_M_formfactor}.
Using
\begin{equation}
    \partial_{\bar z}^{\,n}
    e^{i\mathbf{q}\cdot\mathbf{r}}
    =
    \left[
    \frac{i}{2}(q_x+iq_y)
    \right]^n
    e^{i\mathbf{q}\cdot\mathbf{r}},
\end{equation}
we obtain
\begin{equation}
\boxed{
\begin{aligned}
    &\left.
    \partial_{\bar z}^{\,n}
    M_{\alpha\beta}(\tilde{\mathbf{k}};\mathbf{r})
    \right|_{\mathbf{r}_0}=
    \frac{
    \mathcal{N}_{\tilde{\mathbf{k}}+\mathbf{Q}_\alpha}
    \mathcal{N}_{\tilde{\mathbf{k}}+\mathbf{Q}_\beta}
    }{A}
    \sum_{\mathbf{q}}
    \left[
    \frac{i}{2}(q_x+iq_y)
    \right]^n
    e^{i\mathbf{q}\cdot\mathbf{r}_0}
    \lambda^{\mathrm{LLL}}_{\mathbf{q}}
    (\tilde{\mathbf{k}}+\mathbf{Q}_\alpha,
    \tilde{\mathbf{k}}+\mathbf{Q}_\beta).
\end{aligned}
}
\label{eq:numerical_higher_derivatives}
\end{equation}
Thus, the coefficients of all $N-1$ trivial
bands can be constructed recursively using
only the normalization factors and form factors,
without explicitly evaluating the LLL
wavefunctions or their derivatives.
As established in
Sec.~\ref{subsec:recursive_trivial_bands},
the normalization in
Eq.~\eqref{eq:numerical_recursive_Wn}
is nonzero at every momentum in the sBZ
for $n\le N-2$.

\section{Geometry of the Wannier bands}

\subsection{Quantum geometry of the Wannier bands in the LLL limit}
\label{subsec:Wannier_geometry_LLL}

We now calculate the quantum geometry of the bands obtained
from the uniform LLL, $h(\mathbf{r})=1$, using the orbital
interpretation established in Sec.~\ref{sec:Wannier_properties}.
We show that the sBZ-averaged metric trace of $W_n$ is exactly
$2(n+1)\ell_B^2$ for $n=0,\ldots,N-2$, while that of the
remaining ideal Chern band is $N\ell_B^2$.
The exact averaged traces apply to the point-evaluation
and holomorphic-derivative construction above, and do not assume that the
translated localized orbitals have negligible overlap.
Throughout this subsection, $\mathcal{P}_{\mathrm{LLL}}$ denotes the
projector onto the entire LLL, whose decomposition at each
$\tilde{\mathbf{k}}$ is the full $N$-band manifold
$P(\tilde{\mathbf{k}})$. Thus
$\mathcal P_{\mathrm{parent}}=\mathcal{P}_{\mathrm{LLL}}$ in this limit;
$\mathcal{P}_{\mathrm{LLL}}$ is kept distinct from the modulated parent.

\subsubsection{Wannier band subspaces under multiplication by $z$ and $\bar{z}$.}

The orbital interpretation in Sec.~\ref{sec:Wannier_properties}
relates the bands $W_n$ to localized LLL angular-momentum
states. To state the corresponding subspace relation,
let $|m,\mathbf{r}_0+\tilde{\mathbf{a}}\rangle$ denote the
normalized LLL orbital with angular momentum $m$ about its
center $\mathbf{r}_0+\tilde{\mathbf{a}}$:
\begin{equation}
    \langle\mathbf{r}|m,\mathbf{r}_0+\tilde{\mathbf{a}}\rangle
    =
    \frac{(z-z_0-\tilde a)^m}{\sqrt{m!}(\sqrt{2}\ell_B)^m}
    \langle\mathbf{r}|s_{\mathbf{r}_0+\tilde{\mathbf{a}}}\rangle.
    \label{eq:LLL_geometry_local_orbitals}
\end{equation}
Here $\tilde{\mathbf{a}}$ runs over the enlarged lattice,
$\tilde a$ is its complex representation, and
$|s_{\mathbf{r}_0+\tilde{\mathbf{a}}}\rangle$ includes the
magnetic phase in Eq.~\eqref{eq:LLL_coherent_state}.
Thus, $|0,\mathbf{r}_0+\tilde{\mathbf{a}}\rangle
=|s_{\mathbf{r}_0+\tilde{\mathbf{a}}}\rangle$ and
$|1,\mathbf{r}_0+\tilde{\mathbf{a}}\rangle
=|p_{\mathbf{r}_0+\tilde{\mathbf{a}}}\rangle$.
The index $m$ labels angular momentum within the LLL,
not a higher Landau level.

Within the LLL, Eq.~\eqref{eq:projected_zbar_derivative} shows
that the state corresponding to the $m$th-derivative functional
at $\mathbf r_0+\tilde{\mathbf a}$ is proportional to
$z^m\mathcal{P}_{\mathrm{LLL}}|\mathbf{r}_0+\tilde{\mathbf{a}}\rangle$,
or equivalently to
$z^m|s_{\mathbf{r}_0+\tilde{\mathbf{a}}}\rangle$.
Expanding $z^m=[(z-z_0-\tilde a)+(z_0+\tilde a)]^m$ shows
that the corresponding state is a linear combination of
$|0,\mathbf{r}_0+\tilde{\mathbf{a}}\rangle,\ldots,
|m,\mathbf{r}_0+\tilde{\mathbf{a}}\rangle$, with a nonzero
coefficient of $|m,\mathbf{r}_0+\tilde{\mathbf{a}}\rangle$.
The states corresponding to derivative functionals of orders
$0,\ldots,n$ therefore span
the same space as these centered angular-momentum orbitals
of orders $0,\ldots,n$.
Taking their Bloch superpositions and applying the recursive
orthogonalization in Eq.~\eqref{eq:recursive_Wn} changes the
basis but not this span. Consequently,
\begin{equation}
    \boxed{
    \bigoplus_{j=0}^{n}W_j
    =
    \overline{\mathrm{span}}\left\{
    |m,\mathbf{r}_0+\tilde{\mathbf{a}}\rangle:
    0\leq m\leq n
    \right\},
    \qquad 0\leq n\leq N-2.
    }
    \label{eq:LLL_geometry_seed_span}
\end{equation}
The span includes all enlarged-lattice translations
$\tilde{\mathbf{a}}$.
In this equation, $W_j$ denotes the full band subspace,
including all reduced Bloch momenta; the overline includes
limits of normalizable superpositions.

The coordinate operators act simply on the localized
orbitals. Multiplication by $z$ gives
\begin{equation}
\begin{aligned}
    z|m,\mathbf{r}_0+\tilde{\mathbf{a}}\rangle
    &=(z_0+\tilde a)|m,\mathbf{r}_0+\tilde{\mathbf{a}}\rangle
    \\
    &\quad+\sqrt{2(m+1)}\ell_B
    |m+1,\mathbf{r}_0+\tilde{\mathbf{a}}\rangle.
\end{aligned}
\label{eq:LLL_geometry_seed_raising}
\end{equation}
Similarly, applying
$\mathcal{P}_{\mathrm{LLL}}\bar z\mathcal{P}_{\mathrm{LLL}}
=2\ell_B^2D_z^{\mathrm{LLL}}$ to
Eq.~\eqref{eq:LLL_geometry_local_orbitals} yields
\begin{equation}
\begin{aligned}
    &\mathcal{P}_{\mathrm{LLL}}\bar z\mathcal{P}_{\mathrm{LLL}}
    |m,\mathbf{r}_0+\tilde{\mathbf{a}}\rangle
    \\
    &=(\bar z_0+\overline{\tilde a})
    |m,\mathbf{r}_0+\tilde{\mathbf{a}}\rangle
    +\sqrt{2m}\ell_B
    |m-1,\mathbf{r}_0+\tilde{\mathbf{a}}\rangle,
\end{aligned}
\label{eq:LLL_geometry_seed_lowering}
\end{equation}
where the second term is absent for $m=0$.
The first term follows from differentiating the coherent-state
holomorphic factor
$\exp[z(\bar z_0+\overline{\tilde a})/(2\ell_B^2)]$ in
Eq.~\eqref{eq:LLL_coherent_state}, with center
$\mathbf{r}_0+\tilde{\mathbf{a}}$, and the second from
differentiating $(z-z_0-\tilde a)^m$.
The holomorphic factor combines the magnetic phase with
the position-dependent part of the displaced Gaussian;
it is not the magnetic phase alone.

Equations~\eqref{eq:LLL_geometry_seed_span}
and~\eqref{eq:LLL_geometry_seed_lowering} imply that
$\mathcal{P}_{\mathrm{LLL}}\bar z\mathcal{P}_{\mathrm{LLL}}$ preserves every
partial span $W_0\oplus\cdots\oplus W_n$.
Equation~\eqref{eq:LLL_geometry_seed_raising} implies that
$z$ takes this span into $W_0\oplus\cdots\oplus W_{n+1}$,
for $n\leq N-3$.
Moreover, $zW_n$ cannot contain any lower band $W_j$,
$j<n$: for $|\phi\rangle\in W_j$ and $|\psi\rangle\in W_n$,
\begin{equation}
    \langle\phi|z|\psi\rangle
    =
    \langle \mathcal{P}_{\mathrm{LLL}}\bar z\mathcal{P}_{\mathrm{LLL}}
    \phi|\psi\rangle=0,
    \label{eq:LLL_geometry_no_lower_raising}
\end{equation}
since the ket on the left of the inner product belongs to
$W_0\oplus\cdots\oplus W_j$.

Multiplication by $z$ preserves the parent LLL and also
preserves $C_{\mathrm{id}}$ by
Eq.~\eqref{eq:remaining_band_vortexability}.
Together with the preceding argument, this gives
\begin{equation}
\begin{aligned}
    zW_n&\subseteq W_n\oplus W_{n+1},
        &&0\leq n\leq N-3,\\
    zW_{N-2}&\subseteq W_{N-2}\oplus C_{\mathrm{id}},\\
    zC_{\mathrm{id}}&\subseteq C_{\mathrm{id}}.
\end{aligned}
\label{eq:LLL_geometry_raising_selection}
\end{equation}
The second inclusion follows from the absence of lower-band
components and the completeness of the $N$-band decomposition.
Taking Hermitian conjugates of the interband matrix elements
gives the reverse subspace inclusions,
\begin{equation}
\begin{aligned}
    \mathcal{P}_{\mathrm{LLL}}\bar z\mathcal{P}_{\mathrm{LLL}}W_0
        &\subseteq W_0,\\
    \mathcal{P}_{\mathrm{LLL}}\bar z\mathcal{P}_{\mathrm{LLL}}W_n
        &\subseteq W_{n-1}\oplus W_n,
        \qquad 1\leq n\leq N-2,\\
    \mathcal{P}_{\mathrm{LLL}}\bar z\mathcal{P}_{\mathrm{LLL}}C_{\mathrm{id}}
        &\subseteq W_{N-2}\oplus C_{\mathrm{id}}.
\end{aligned}
\label{eq:LLL_geometry_lowering_selection}
\end{equation}
Thus, within the LLL, the coordinate operators connect only
neighboring bands: $z$ connects $W_n$ to $W_{n+1}$ for
$n=0,\ldots,N-3$ and $W_{N-2}$ to $C_{\mathrm{id}}$, while
$\mathcal{P}_{\mathrm{LLL}}\bar z\mathcal{P}_{\mathrm{LLL}}$ supplies the reverse
transitions, in addition to their within-band matrix elements.
The nearest-band coupling pattern follows from the exact
subspace relation
\eqref{eq:LLL_geometry_seed_span}, rather than an
approximation that neglects overlaps between different sites.

\subsubsection{Quantum geometry from coordinate matrix elements.}

We next express the quantum metric and Berry curvature
through the allowed coordinate matrix elements. Let
$|u_n(\tilde{\mathbf{k}})\rangle
=e^{-i\tilde{\mathbf{k}}\cdot\mathbf{r}}
|W_n(\tilde{\mathbf{k}})\rangle$
denote a locally smooth, normalized cell-periodic state of
$W_n$, $n=0,\ldots,N-2$.
For the remaining band, we similarly write
$|u_{\mathrm{id}}(\tilde{\mathbf{k}})\rangle
=e^{-i\tilde{\mathbf{k}}\cdot\mathbf{r}}
|C_{\mathrm{id}}(\tilde{\mathbf{k}})\rangle$.
The definitions and general interband relations below also
apply to $C_{\mathrm{id}}$, with $\mathrm{id}$ used as its band index.
These cell-periodic states have unit norm over $A$.
Equivalently, one may multiply them by $\sqrt{N_c}$ and use
the enlarged-cell inner product; all geometric quantities
below are unchanged.
In the magnetic setting, the remaining real-space boundary
conditions are independent of $\tilde{\mathbf{k}}$.
All momentum derivatives below act on these full
cell-periodic wavefunctions, including the momentum dependence
of the folded LLL basis, not merely on their mixing coefficients.
The tensor components and Berry curvature are defined by~\cite{ledwith2023}
\begin{equation}
\begin{aligned}
    g_{\mu\nu}^{(n)}
    &=
    \operatorname{Re}\langle\partial_{\tilde k_\mu}u_n|
    (\mathbb{1}-|u_n\rangle\langle u_n|)
    |\partial_{\tilde k_\nu}u_n\rangle,\\
    F_{xy}^{(n)}
    &=
    2\operatorname{Im}\langle\partial_{\tilde k_x}u_n|
    (\mathbb{1}-|u_n\rangle\langle u_n|)
    |\partial_{\tilde k_y}u_n\rangle,
\end{aligned}
\label{eq:LLL_geometry_definitions}
\end{equation}
where $\mu,\nu=x,y$, and the derivatives are with respect
to the components of $\tilde{\mathbf{k}}$. We use
$\operatorname{tr}g^{(n)}=g_{xx}^{(n)}+g_{yy}^{(n)}$
for the scalar metric trace, including $n=\mathrm{id}$.
The curvature sign corresponds to the Berry connection
$-i\langle u_n|\nabla_{\tilde{\mathbf{k}}}u_n\rangle$,
consistent with $F_{xy}^{\mathrm{LLL}}=+\ell_B^2$ used above.
We suppress the common argument $\tilde{\mathbf{k}}$ where
no ambiguity arises.

To connect Eq.~\eqref{eq:LLL_geometry_definitions} to position,
differentiate the full Bloch state:
\begin{equation}
    r_\mu|W_n\rangle
    =
    -i\partial_{\tilde k_\mu}|W_n\rangle
    +i e^{i\tilde{\mathbf{k}}\cdot\mathbf{r}}
    |\partial_{\tilde k_\mu}u_n\rangle.
    \label{eq:LLL_geometry_position_derivative}
\end{equation}
When applied to a Bloch wavepacket, the first term can be
integrated by parts and differentiates the wavepacket
coefficient within the same band.
The wavepacket-derivative term therefore does not enter an
interband matrix element.
For $m\neq n$, the off-diagonal block of the position
operator in the Bloch representation is consequently
\begin{equation}
    (r_\mu)_{mn}
    =i\langle u_m|\partial_{\tilde k_\mu}u_n\rangle.
    \label{eq:LLL_geometry_interband_position}
\end{equation}
Here the states $u_m$ are taken from a complete orthonormal
basis at the same reduced momentum, including states outside
the LLL. The symbols $z_{mn}$ and $\bar z_{mn}$ below denote
the corresponding interband blocks of $z=x+iy$ and
$\bar z=x-iy$; in particular,
$\bar z_{mn}=\overline{z_{nm}}$.
The interband blocks are distinct from diagonal position
expectation values of extended Bloch states.

Inserting this complete basis into
Eq.~\eqref{eq:LLL_geometry_definitions} gives
\begin{equation}
\begin{aligned}
    \operatorname{tr}g^{(n)}
    &=\sum_{m\neq n}
    \left(|x_{mn}|^2+|y_{mn}|^2\right),\\
    F_{xy}^{(n)}
    &=2\operatorname{Im}\sum_{m\neq n}
    \overline{x_{mn}}\,y_{mn}.
\end{aligned}
\label{eq:LLL_geometry_xy_matrix_elements}
\end{equation}
Substituting $x=(z+\bar z)/2$ and
$y=(z-\bar z)/(2i)$, we obtain
\begin{equation}
    \boxed{
    \begin{aligned}
        \operatorname{tr}g^{(n)}
        &=\frac12\sum_{m\neq n}
        \left(|z_{mn}|^2+|\bar z_{mn}|^2\right),\\
        F_{xy}^{(n)}
        &=\frac12\sum_{m\neq n}
        \left(|\bar z_{mn}|^2-|z_{mn}|^2\right).
    \end{aligned}
    }
    \label{eq:LLL_geometry_complex_matrix_elements}
\end{equation}
The metric trace receives a positive weight from both coordinate
operators. A transition supplied only by $z$ contributes
the negative of this weight to the curvature, whereas a
transition supplied only by $\bar z$ contributes the same
weight with a positive sign.

\subsubsection{Separating contributions outside and inside the LLL.}

For a selected band $W_n$, its orthogonal complement contains
two distinct parts: states outside the entire $N$-band LLL
manifold, and the other $N-1$ bands inside that manifold.
Both parts must be retained in
Eq.~\eqref{eq:LLL_geometry_complex_matrix_elements}.
We denote the contributions from outside the LLL by
\begin{equation}
\begin{aligned}
    \operatorname{tr}g_n^{\mathrm{out}}
    &=\frac12\sum_{m\notin\mathrm{LLL}}
    \left(|z_{mn}|^2+|\bar z_{mn}|^2\right),\\
    F_n^{\mathrm{out}}
    &=\frac12\sum_{m\notin\mathrm{LLL}}
    \left(|\bar z_{mn}|^2-|z_{mn}|^2\right).
\end{aligned}
\label{eq:LLL_geometry_out_definitions}
\end{equation}
The scalar $\operatorname{tr}g_n^{\mathrm{out}}$ is the outside-parent
contribution to $\operatorname{tr}g^{(n)}$, with the full
uniform LLL as the parent in this subsection. It is not a
tensor component. The same definition applies to
$\operatorname{tr}g_{\mathrm{id}}^{\mathrm{out}}$ for $C_{\mathrm{id}}$.
For a trivial band $W_n$, the required decomposition is
\begin{equation}
    \boxed{
    \begin{aligned}
        \operatorname{tr}g^{(n)}
        &=\operatorname{tr}g_n^{\mathrm{out}}
        +\frac12\sum_{\substack{m=0\\m\neq n}}^{N-2}
        \left(|z_{mn}|^2+|\bar z_{mn}|^2\right)
        +\frac12\left(|z_{\mathrm{id},n}|^2
        +|\bar z_{\mathrm{id},n}|^2\right),\\
        F_{xy}^{(n)}
        &=F_n^{\mathrm{out}}
        +\frac12\sum_{\substack{m=0\\m\neq n}}^{N-2}
        \left(|\bar z_{mn}|^2-|z_{mn}|^2\right)
        +\frac12\left(|\bar z_{\mathrm{id},n}|^2
        -|z_{\mathrm{id},n}|^2\right),
    \end{aligned}
    }
    \label{eq:LLL_geometry_out_in_split}
\end{equation}
where $n=0,\ldots,N-2$.
The sum runs over the other trivial bands, while the last
term is the contribution from $C_{\mathrm{id}}$.
For the ideal Chern band itself,
\begin{equation}
\begin{aligned}
    \operatorname{tr}g^{(\mathrm{id})}
    &=\operatorname{tr}g_{\mathrm{id}}^{\mathrm{out}}
    +\frac12\sum_{m=0}^{N-2}
    \left(|z_{m,\mathrm{id}}|^2+|\bar z_{m,\mathrm{id}}|^2\right),\\
    F_{xy}^{(\mathrm{id})}
    &=F_{\mathrm{id}}^{\mathrm{out}}
    +\frac12\sum_{m=0}^{N-2}
    \left(|\bar z_{m,\mathrm{id}}|^2-|z_{m,\mathrm{id}}|^2\right).
\end{aligned}
\label{eq:LLL_geometry_complement_split}
\end{equation}
For matrix elements between states inside the LLL,
$z$ and $\bar z$ can be replaced by
$\mathcal{P}_{\mathrm{LLL}}z\mathcal{P}_{\mathrm{LLL}}$ and
$\mathcal{P}_{\mathrm{LLL}}\bar z\mathcal{P}_{\mathrm{LLL}}$.
However, these projected operators alone omit
$\operatorname{tr}g_n^{\mathrm{out}}$ and $F_n^{\mathrm{out}}$.
We evaluate the two parts separately below.

\subsubsection{Universal contribution from outside the LLL.}

From the angular-momentum basis in
Eq.~\eqref{eq:lll_angularmomentum_basis},
\begin{equation}
\begin{aligned}
    \mathcal{P}_{\mathrm{LLL}}z\mathcal{P}_{\mathrm{LLL}}|m\rangle
    &=\sqrt{2}\ell_B\sqrt{m+1}\,|m+1\rangle,\\
    \mathcal{P}_{\mathrm{LLL}}\bar z\mathcal{P}_{\mathrm{LLL}}|m\rangle
    &=\sqrt{2}\ell_B\sqrt{m}\,|m-1\rangle.
\end{aligned}
\label{eq:LLL_geometry_angular_momentum_ladder}
\end{equation}
Thus, applying the two products in opposite orders gives
$2\ell_B^2(m+1)$ and $2\ell_B^2m$, respectively, and hence
\begin{equation}
    [\mathcal{P}_{\mathrm{LLL}}\bar z\mathcal{P}_{\mathrm{LLL}},
     \mathcal{P}_{\mathrm{LLL}}z\mathcal{P}_{\mathrm{LLL}}]
    =2\ell_B^2\mathcal{P}_{\mathrm{LLL}}.
    \label{eq:LLL_geometry_coordinate_commutator}
\end{equation}
On the other hand, $(\mathbb{1}-\mathcal{P}_{\mathrm{LLL}})z\mathcal{P}_{\mathrm{LLL}}=0$,
since multiplication by $z$ preserves the LLL.
Using this identity and $[z,\bar z]=0$, we find
\begin{equation}
\begin{aligned}
    &2\ell_B^2\mathcal{P}_{\mathrm{LLL}}\\
    &\quad=[\mathcal{P}_{\mathrm{LLL}}\bar z\mathcal{P}_{\mathrm{LLL}},
      \mathcal{P}_{\mathrm{LLL}}z\mathcal{P}_{\mathrm{LLL}}]\\
    &\quad=
    \mathcal{P}_{\mathrm{LLL}}\bar z z\mathcal{P}_{\mathrm{LLL}}
    -\mathcal{P}_{\mathrm{LLL}}z\mathcal{P}_{\mathrm{LLL}}\bar z\mathcal{P}_{\mathrm{LLL}}\\
    &\quad=
    \mathcal{P}_{\mathrm{LLL}}z(\mathbb{1}-\mathcal{P}_{\mathrm{LLL}})
    \bar z\mathcal{P}_{\mathrm{LLL}}.
\end{aligned}
\label{eq:LLL_geometry_out_operator_identity}
\end{equation}
Therefore, the squared coordinate matrix elements leaving
the LLL satisfy
\begin{equation}
    \sum_{m\notin\mathrm{LLL}}|z_{mn}|^2=0,
    \qquad
    \sum_{m\notin\mathrm{LLL}}|\bar z_{mn}|^2
    =2\ell_B^2.
    \label{eq:LLL_geometry_out_strengths}
\end{equation}
Because Eq.~\eqref{eq:LLL_geometry_out_operator_identity}
is proportional to the identity within the LLL, these
relations hold for every normalized subband state at every
$\tilde{\mathbf{k}}$, not only after averaging.
Substitution into Eq.~\eqref{eq:LLL_geometry_out_definitions}
gives
\begin{equation}
    \boxed{
    \operatorname{tr}g_n^{\mathrm{out}}=F_n^{\mathrm{out}}=\ell_B^2,
    \qquad n=0,\ldots,N-2,\mathrm{id}.
    }
    \label{eq:LLL_geometry_out_result}
\end{equation}
Equivalently, for these outside-LLL matrix elements,
$x_{mn}=\bar z_{mn}/2$ and $y_{mn}=i\bar z_{mn}/2$.
Their metric trace is consequently
$\frac12\sum|\bar z_{mn}|^2=\ell_B^2$, and their curvature
is $2\operatorname{Im}\sum i|\bar z_{mn}|^2/4=\ell_B^2$.
The universal outside contribution reflects the embedding
of the LLL in the full single-particle Hilbert space.

\subsubsection{Contributions from the other folded bands.}

The subspace inclusions in
Eqs.~\eqref{eq:LLL_geometry_raising_selection} and
\eqref{eq:LLL_geometry_lowering_selection}
now determine which terms in the inside-LLL sums survive.
For the transition $W_n\to W_{n+1}$, $0\leq n\leq N-3$,
$\bar z_{n+1,n}=0$, so
\begin{equation}
\begin{aligned}
    |x_{n+1,n}|^2+|y_{n+1,n}|^2
    &=\frac12|z_{n+1,n}|^2,\\
    2\operatorname{Im}
    \bigl(\overline{x_{n+1,n}}\,y_{n+1,n}\bigr)
    &=-\frac12|z_{n+1,n}|^2.
\end{aligned}
\label{eq:LLL_geometry_upward_curvature}
\end{equation}
For the reverse transition, $z_{n,n+1}=0$ and
$\bar z_{n,n+1}=\overline{z_{n+1,n}}$; it contributes the
same contribution to the metric trace but positive curvature.
The last step, $W_{N-2}\to C_{\mathrm{id}}$, obeys the
same relations with $n+1$ replaced by $\mathrm{id}$.
All matrix elements between non-neighboring bands vanish.
Thus, for the intermediate trivial bands,
Eq.~\eqref{eq:LLL_geometry_out_in_split} becomes
\begin{equation}
    \boxed{
    \begin{aligned}
        \operatorname{tr}g^{(n)}
        &=\ell_B^2+\frac12|z_{n,n-1}|^2
        +\frac12|z_{n+1,n}|^2,\\
        F_{xy}^{(n)}
        &=\ell_B^2+\frac12|z_{n,n-1}|^2
        -\frac12|z_{n+1,n}|^2,
    \end{aligned}
    }
    \qquad 1\leq n\leq N-3.
    \label{eq:LLL_geometry_pointwise_ladder}
\end{equation}
Equation~\eqref{eq:LLL_geometry_pointwise_ladder} holds
pointwise in the sBZ.
For $N>2$, the first and last trivial bands instead satisfy
\begin{equation}
\begin{aligned}
    \operatorname{tr}g^{(0)}
        &=\ell_B^2+\frac12|z_{1,0}|^2,\\
    F_{xy}^{(0)}
        &=\ell_B^2-\frac12|z_{1,0}|^2,\\
    \operatorname{tr}g^{(N-2)}
        &=\ell_B^2+\frac12|z_{N-2,N-3}|^2
        +\frac12|z_{\mathrm{id},N-2}|^2,\\
    F_{xy}^{(N-2)}
        &=\ell_B^2+\frac12|z_{N-2,N-3}|^2
        -\frac12|z_{\mathrm{id},N-2}|^2.
\end{aligned}
\label{eq:LLL_geometry_endpoint_geometry}
\end{equation}
For $N=2$, there is only one trivial band, and its only
inside-LLL contribution comes from $C_{\mathrm{id}}$:
\begin{equation}
    \operatorname{tr}g^{(0)}
    =\ell_B^2+\frac12|z_{\mathrm{id},0}|^2,
    \qquad
    F_{xy}^{(0)}
    =\ell_B^2-\frac12|z_{\mathrm{id},0}|^2.
    \label{eq:LLL_geometry_N2_geometry}
\end{equation}
For every $N>1$, the remaining Chern band satisfies
\begin{equation}
    \boxed{
    \operatorname{tr}g^{(\mathrm{id})}
    =F_{xy}^{(\mathrm{id})}
    =\ell_B^2+\frac12|z_{\mathrm{id},N-2}|^2.
    }
    \label{eq:LLL_geometry_complement_geometry}
\end{equation}
The last equality reproduces the ideal trace condition
for the remaining Chern band.

\subsubsection{Exact sBZ averages.}

We use the normalized continuum average
\begin{equation}
    \langle\cdots\rangle_{\mathrm{sBZ}}
    =\frac{1}{A_{\mathrm{sBZ}}}
    \int_{\mathrm{sBZ}}d^2\tilde{k}\,(\cdots),
    \qquad
    A_{\mathrm{sBZ}}
    =\frac{(2\pi)^2}{\tilde A_{\mathrm{uc}}}
    =\frac{2\pi}{N\ell_B^2}.
    \label{eq:LLL_geometry_sBZ_average}
\end{equation}
The Chern number fixes the averaged curvature,
\begin{equation}
\begin{aligned}
    \langle F_{xy}^{(n)}\rangle_{\mathrm{sBZ}}
    &=\frac{2\pi C_{W_n}}{A_{\mathrm{sBZ}}}
    =N\ell_B^2C_{W_n},
    \qquad n=0,\ldots,N-2,\\
    \langle F_{xy}^{(\mathrm{id})}\rangle_{\mathrm{sBZ}}
    &=\frac{2\pi}{A_{\mathrm{sBZ}}}
    =N\ell_B^2.
\end{aligned}
\label{eq:LLL_geometry_average_curvature}
\end{equation}
Since $C_{W_n}=0$ for $n=0,\ldots,N-2$, averaging the
curvature of $W_0$ in Eq.~\eqref{eq:LLL_geometry_endpoint_geometry}
gives $\frac12\langle|z_{1,0}|^2\rangle_{\mathrm{sBZ}}=\ell_B^2$
for $N>2$.
For the intermediate trivial bands, the second line of
Eq.~\eqref{eq:LLL_geometry_pointwise_ladder} gives the recurrence
\begin{equation}
    \frac12\langle|z_{n+1,n}|^2\rangle_{\mathrm{sBZ}}
    =\ell_B^2+
    \frac12\langle|z_{n,n-1}|^2\rangle_{\mathrm{sBZ}},
    \qquad 1\leq n\leq N-3.
    \label{eq:LLL_geometry_weight_recurrence}
\end{equation}
The zero Chern number of $W_{N-2}$ fixes the final
matrix element to $C_{\mathrm{id}}$ in the same way.
We therefore obtain
\begin{equation}
\begin{aligned}
    \frac12\langle|z_{n+1,n}|^2\rangle_{\mathrm{sBZ}}
    &=(n+1)\ell_B^2,
    &&n=0,\ldots,N-3,\\
    \frac12\langle|z_{\mathrm{id},N-2}|^2\rangle_{\mathrm{sBZ}}
    &=(N-1)\ell_B^2.
\end{aligned}
\label{eq:LLL_geometry_weight_averages}
\end{equation}
For $N=2$, only the second line is needed; it follows
directly by averaging Eq.~\eqref{eq:LLL_geometry_N2_geometry}
and using $C_{W_0}=0$.

Substituting into the first line of
Eq.~\eqref{eq:LLL_geometry_pointwise_ladder}, the averaged
metric trace of each intermediate trivial band is
\begin{equation}
\begin{aligned}
    \langle\operatorname{tr}g^{(n)}\rangle_{\mathrm{sBZ}}
    &=\ell_B^2+
    \frac12\langle|z_{n,n-1}|^2\rangle_{\mathrm{sBZ}}
    +\frac12\langle|z_{n+1,n}|^2\rangle_{\mathrm{sBZ}}\\
    &=\ell_B^2+n\ell_B^2+(n+1)\ell_B^2.
\end{aligned}
\end{equation}
For $W_0$, the downward contribution is absent; for
$W_{N-2}$, the upward contribution instead involves
$z_{\mathrm{id},N-2}$.
Equations~\eqref{eq:LLL_geometry_endpoint_geometry}--%
\eqref{eq:LLL_geometry_N2_geometry} and
\eqref{eq:LLL_geometry_weight_averages} therefore give the
same expression for the first and last trivial bands.
The ideal Chern band has no upward contribution, so its average
is $\ell_B^2+(N-1)\ell_B^2$.
We conclude that
\begin{equation}
    \boxed{
    \begin{aligned}
        \langle\operatorname{tr}g^{(n)}\rangle_{\mathrm{sBZ}}
        &=2(n+1)\ell_B^2,
        &&n=0,\ldots,N-2,\\
        \langle\operatorname{tr}g^{(\mathrm{id})}\rangle_{\mathrm{sBZ}}
        &=N\ell_B^2.
    \end{aligned}
    }
    \label{eq:LLL_geometry_metric_averages}
\end{equation}
For example, for $N=3$ these averages are
\begin{equation}
    \left(
    \langle\operatorname{tr}g^{(0)}\rangle_{\mathrm{sBZ}},
    \langle\operatorname{tr}g^{(1)}\rangle_{\mathrm{sBZ}},
    \langle\operatorname{tr}g^{(\mathrm{id})}\rangle_{\mathrm{sBZ}}
    \right)
    =(2,4,3)\ell_B^2.
    \label{eq:LLL_geometry_N3_example}
\end{equation}
The averaged metric traces do not depend on the enlarged-cell shape
or the chosen position $\mathbf r_0$. Both choices affect
the momentum dependence of the coordinate matrix elements,
while leaving their averaged squared magnitudes in
Eq.~\eqref{eq:LLL_geometry_weight_averages} unchanged.

\subsubsection{Pointwise identities and scope of the result.}

The same recurrence can be used before taking the sBZ
average. Starting from the curvature of $W_0$ and using
Eqs.~\eqref{eq:LLL_geometry_pointwise_ladder}--%
\eqref{eq:LLL_geometry_N2_geometry}, we obtain
\begin{equation}
\begin{aligned}
    \frac12|z_{n+1,n}|^2
    &=(n+1)\ell_B^2-\sum_{j=0}^{n}F_{xy}^{(j)},
    &&0\leq n\leq N-3,\\
    \frac12|z_{\mathrm{id},N-2}|^2
    &=(N-1)\ell_B^2-\sum_{j=0}^{N-2}F_{xy}^{(j)}.
\end{aligned}
\label{eq:LLL_geometry_weights_from_curvature}
\end{equation}
Consequently, the metric trace of each trivial band obeys
\begin{equation}
    \boxed{
    \operatorname{tr}g^{(n)}(\tilde{\mathbf{k}})
    =2(n+1)\ell_B^2
    -2\sum_{j=0}^{n-1}F_{xy}^{(j)}(\tilde{\mathbf{k}})-F_{xy}^{(n)}(\tilde{\mathbf{k}}),
    \qquad 0\leq n\leq N-2,
    }
    \label{eq:LLL_geometry_metric_curvature_identity}
\end{equation}
with an empty sum for $n=0$.
In particular,
$\operatorname{tr}g^{(0)}=2\ell_B^2-F_{xy}^{(0)}$ and,
for $N>2$,
$\operatorname{tr}g^{(1)}=4\ell_B^2-2F_{xy}^{(0)}-F_{xy}^{(1)}$.
The momentum-dependent corrections integrate to zero
because the corresponding bands have zero Chern number.
For the remaining ideal Chern band,
\begin{equation}
    \operatorname{tr}g^{(\mathrm{id})}(\tilde{\mathbf{k}})
    =F_{xy}^{(\mathrm{id})}(\tilde{\mathbf{k}})
    =N\ell_B^2-\sum_{j=0}^{N-2}F_{xy}^{(j)}(\tilde{\mathbf{k}}).
    \label{eq:LLL_geometry_complement_curvature}
\end{equation}
Thus, as a consistency check,
$\sum_{n=0}^{N-2}F_{xy}^{(n)}(\tilde{\mathbf{k}})+F_{xy}^{(\mathrm{id})}(\tilde{\mathbf{k}})
=N\ell_B^2$ pointwise, which integrates to the Chern number
$+1$ of the folded LLL.

The values in Eq.~\eqref{eq:LLL_geometry_metric_averages}
are exact continuum sBZ averages of the metric traces of
$W_n$ and $C_{\mathrm{id}}$,
not estimates based on the widths of isolated orbitals.
The exact averages follow from the coordinate matrix elements
and the zero Chern numbers of the trivial bands, including
lattice orthogonalization. The orthonormal Wannier functions
can nevertheless differ from the localized LLL orbitals.
Moreover, the averaged metric trace contains only position
matrix elements to other bands; the full Wannier spread can
also contain off-diagonal position matrix elements within
the same band.

The universal outside contribution
\eqref{eq:LLL_geometry_out_result} uses the uniform-LLL
commutator \eqref{eq:LLL_geometry_coordinate_commutator}.
The outside contribution need not equal $\ell_B^2$ for a
spatially modulated ideal band, so
the trivial-band averages need not remain
$2(n+1)\ell_B^2$ when $h(\mathbf{r})$ is nonconstant.
By contrast, $C_{\mathrm{id}}$ remains ideal by
Sec.~\ref{subsec:remaining_ideal_band}; at fixed enlarged-cell
area its averaged metric trace is still
$2\pi/A_{\mathrm{sBZ}}=N\ell_B^2$, as follows directly
from its ideal trace condition and $|C|=1$.
For the opposite LLL chirality, complex conjugation reverses
the Berry curvatures and interchanges $z$ with $\bar z$,
while leaving the averaged metric traces unchanged.

\subsubsection{Wannier functions versus LLL angular-momentum eigenstates.}

The Wannier functions of the trivial bands $W_n$ are
obtained by inverse Fourier transformation of their
normalized Bloch wavefunctions.
As shown in Sec.~\ref{sec:Wannier_properties}, $W_0$
is obtained from Bloch sums of LLL coherent states,
while the higher bands $W_n$ are obtained from Bloch
sums of localized angular-momentum orbitals, followed
by orthogonalization against the previously constructed
bands $W_0,\ldots,W_{n-1}$.
Since orbitals centered at different lattice sites
are generally not orthogonal, the resulting orthonormal
Wannier functions are not identical to the original
localized orbitals.
In the following comparison, we use the Bloch phases
inherited from these orbital Bloch sums and their
recursive orthogonalization.

For the normalized LLL coherent states,
Eq.~\eqref{eq:LLL_coherent_state} gives
\begin{equation}
    \left|
    \langle s_{\mathbf{r}_0}|
    s_{\mathbf{r}_0+\tilde{\mathbf{a}}}\rangle
    \right|
    =
    \exp\left(
    -\frac{|\tilde{\mathbf{a}}|^2}{4\ell_B^2}
    \right).
    \label{eq:LLL_geometry_coherent_overlap}
\end{equation}
Their overlaps therefore become exponentially small
when the separation between enlarged-lattice sites
is large compared with $\ell_B$.
For a triangular enlarged lattice with area
$2\pi N\ell_B^2$, the nearest-neighbor vectors satisfy
$|\tilde{\mathbf{a}}_1|^2=4\pi N\ell_B^2/\sqrt{3}$.
Consequently,
\begin{equation}
    \left|
    \langle s_{\mathbf{r}_0}|
    s_{\mathbf{r}_0+\tilde{\mathbf{a}}_1}\rangle
    \right|
    =
    e^{-\pi N/\sqrt{3}}
    \simeq 4.33\times10^{-3}
    \qquad (N=3).
    \label{eq:LLL_geometry_triangular_overlap}
\end{equation}
Thus, even for $N=3$, the coherent states centered
at neighboring sites are nearly orthogonal.
Orthonormalization then produces only small corrections,
and the Wannier functions of $W_0$ are well approximated
by the LLL coherent states.

For the higher bands $W_n$, the corresponding localized
angular-momentum orbitals are
$|n,\mathbf{r}_0+\tilde{\mathbf{a}}\rangle$.
Their overlaps contain polynomial factors multiplying
the same Gaussian decay.
For fixed $n$, the Wannier functions similarly approach
these localized angular-momentum orbitals when all
enlarged-lattice spacings become large compared with
their spatial extent.
The small-overlap approximation concerns fixed low-order orbitals;
it is not uniform over all $n\leq N-2$ as $N$ increases,
nor does a large supercell area alone ensure small
overlaps for a highly elongated lattice.

Another noteworthy relation is that the quadratic spread
of each normalized angular-momentum eigenstate in
Eq.~\eqref{eq:LLL_geometry_local_orbitals} is exactly
equal to the sBZ-averaged quantum metric trace of the
corresponding trivial band:
\begin{equation}
    \boxed{
    \langle n,\mathbf{r}_0|
    |\mathbf{r}-\mathbf{r}_0|^2
    |n,\mathbf{r}_0\rangle
    =
    2(n+1)\ell_B^2
    =
    \langle\operatorname{tr}g^{(n)}\rangle_{\mathrm{sBZ}},
    \qquad n=0,\ldots,N-2.
    }
    \label{eq:LLL_geometry_seed_spread}
\end{equation}
The first equality follows by integrating the radial
probability density of the angular-momentum eigenstate,
while the second is the exact result established in
Eq.~\eqref{eq:LLL_geometry_metric_averages}.
Unlike the approximate resemblance between the
Wannier functions and the corresponding localized
angular-momentum orbitals, this equality between
the orbital spread and the averaged metric trace
does not require small off-site overlaps.
The equality follows from the allowed coordinate matrix
elements and the zero Chern numbers of the trivial bands.
However, it does not imply that the full quadratic
spread of an orthonormal Wannier function is exactly
$2(n+1)\ell_B^2$: that spread can contain an additional
nonnegative, gauge-dependent contribution beyond
the averaged metric trace.

\subsection{Quantum geometry and localization away from the LLL limit}
\label{subsec:Wannier_geometry_modulated}

We now specialize to $N=3$ and a triangular
$\sqrt{3}\times\sqrt{3}$ enlarged unit cell that preserves
$C_{6z}$ symmetry. The decomposition then consists of the
two trivial bands $W_0,W_1$ and the ideal Chern band
$C_{\mathrm{id}}$. To make the bands $W_n$ and $C_{\mathrm{id}}$ symmetric under $C_{6z}$, we choose $\mathbf r_0=0$
at a sixfold rotation center with $|h(\mathbf{0})|^2>0$.

\begin{figure}[tbp]
    \centering
    \includegraphics[width=\textwidth]
    {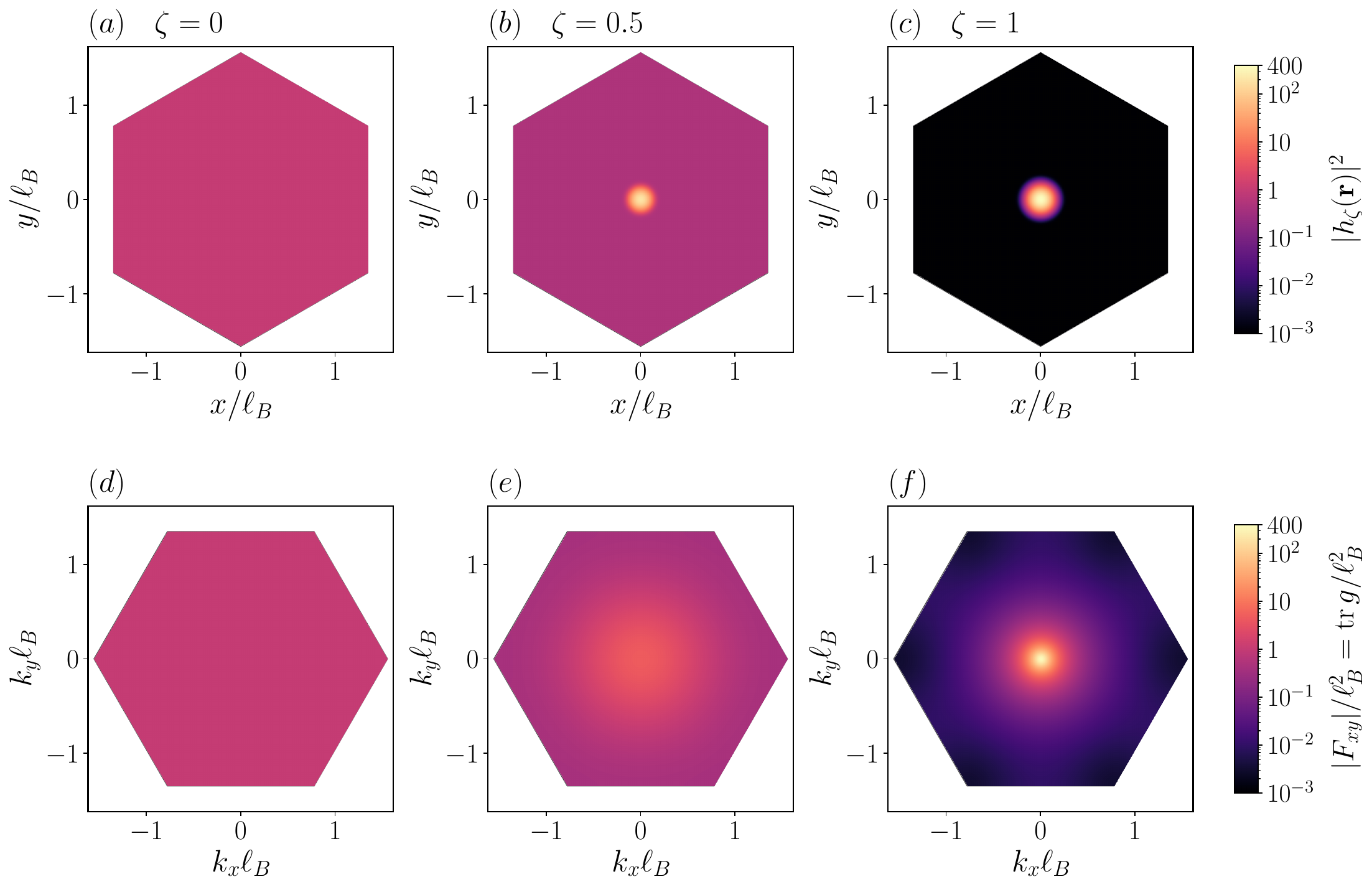}
    \caption{
    Real-space modulation and quantum geometry of the
    original ideal band.
    (a)--(c) $|h_\zeta(\mathbf r)|^2$ at
    $\zeta=0$, $0.5$, and $1$, respectively,
    for the Fourier coefficients specified in
    Table~\ref{tab:modulation_coefficients}.
    (d)--(f) Corresponding momentum distributions
    of the parent-band quantum metric trace,
    $\operatorname{tr}g=|F_{xy}|$, in units of
    $\ell_B^2$, over the original hexagonal BZ.
    The color scales are logarithmic.
    }
    \label{fig:modulation_profile}
\end{figure}

To study how the parent-band modulation affects $W_0$,
$W_1$, and $C_{\mathrm{id}}$, we normalize the spatial average
of the endpoint profile to unity and interpolate from the
uniform LLL according to
\begin{equation}
\begin{aligned}
    |h_\zeta(\mathbf r)|^2
    &=1+\zeta\sum_{\mathbf G\neq0}
      w_{\mathbf G}e^{i\mathbf G\cdot\mathbf r}
      \\
    &=(1-\zeta)+\zeta|h_1(\mathbf r)|^2,
    \qquad 0\leq\zeta\leq1.
\end{aligned}
\label{eq:modulated_profile_path}
\end{equation}
Here $w_{\mathbf G}$ are the Fourier coefficients of the
fixed endpoint profile, with $w_{\mathbf0}=1$.
The interpolation preserves positivity whenever the endpoint
profile is positive and preserves $C_{6z}$ symmetry,
which requires $w_{C_{6z}\mathbf G}=w_{\mathbf G}$ and,
with the origin chosen as above, $w_{\mathbf G}\in\mathbb R$.
For later numerical calculations, we consider a
$C_{6z}$-symmetric modulation $|h_1(\mathbf r)|^2$,
whose Fourier coefficients $w_{\mathbf G}$ are given
for the first few reciprocal-lattice shells in
Table~\ref{tab:modulation_coefficients}.
Here $G_1$ is the magnitude of the shortest nonzero
reciprocal vector. We write $w_{G_1}$ for the common coefficient
$w_{\mathbf G}$ on $|\mathbf G|=G_1$; the endpoint has
$w_{G_1}=0.99$ and $w_{\mathbf0}=1$.
The same coefficient is assigned to all reciprocal
vectors related by $C_{6z}$ symmetry.
\begin{table}[h]
\caption{
Fourier coefficients $w_{\mathbf G}$ of the
$C_{6z}$-symmetric modulation used in this work,
normalized such that $w_{\mathbf 0}=1$.
Here $G_1$ is the magnitude of the shortest nonzero
reciprocal-lattice vector.
Symmetry-related reciprocal vectors have identical
coefficients. Only the first 20 shells are listed;
all higher harmonics are retained in the numerical
calculations.
}
\label{tab:modulation_coefficients}
\begin{ruledtabular}
\begin{tabular}{cccc}
$|\mathbf G|/G_1$ & $w_{\mathbf G}$ &
$|\mathbf G|/G_1$ & $w_{\mathbf G}$ \\
\hline
$0$           & $1.000000$ & $\sqrt{21}$  & $0.826094$ \\
$1$           & $0.990000$ & $5$          & $0.796725$ \\
$\sqrt{3}$    & $0.972243$ & $3\sqrt{3}$  & $0.782434$ \\
$2$           & $0.963484$ & $2\sqrt{7}$  & $0.775385$ \\
$\sqrt{7}$    & $0.937678$ & $\sqrt{31}$  & $0.754617$ \\
$3$           & $0.920859$ & $6$          & $0.721231$ \\
$2\sqrt{3}$   & $0.896195$ & $\sqrt{37}$  & $0.714733$ \\
$\sqrt{13}$   & $0.888121$ & $\sqrt{39}$  & $0.701913$ \\
$4$           & $0.864333$ & $\sqrt{43}$  & $0.676958$ \\
$\sqrt{19}$   & $0.841183$ & $4\sqrt{3}$  & $0.647007$
\end{tabular}
\end{ruledtabular}
\end{table}
The Fourier coefficients are constrained by the
requirement that $|h_1(\mathbf r)|^2$ be positive
throughout the unit cell. We have verified that
the complete profile satisfies this condition,
with $|h_1(\mathbf r)|^2\geq 10^{-3}$.
Consequently, the interpolation in
Eq.~\eqref{eq:modulated_profile_path} remains
strictly positive for all $0\leq\zeta\leq1$.
Figure~\ref{fig:modulation_profile}(a)--(c) shows the
real-space distribution of $|h_\zeta(\mathbf r)|^2$
at $\zeta=0$, $0.5$, and $1$.
Starting from the uniform LLL at $\zeta=0$,
increasing $\zeta$ produces an increasingly
inhomogeneous density profile, with pronounced
maxima at the sixfold rotation centers. The parent-band Berry
curvature likewise becomes increasingly inhomogeneous in the
original BZ, with a pronounced maximum at $\Gamma$.

\subsubsection{Choice of the rotation center.}

In the uniform LLL, magnetic translation symmetry makes
all choices of $\mathbf r_0$ equivalent. A spatially
modulated $|h|^2$ removes this equivalence.
Choosing the point-evaluation and first-derivative functionals at a
$C_{6z}$ center preserves the rotation symmetry of each
constructed band and separates the local $s$- and
$p$-type angular characters. In the corresponding
symmetry-adapted Wannier gauge, the probability densities
are sixfold symmetric about the chosen center, so their
first moments remain at that center. The sBZ-averaged
metric tensor also satisfies
\begin{equation}
    \langle g_{xx}^{(n)}\rangle_{\mathrm{sBZ}}
    =\langle g_{yy}^{(n)}\rangle_{\mathrm{sBZ}}
    =\frac12\langle\operatorname{tr}g^{(n)}\rangle_{\mathrm{sBZ}},
    \qquad
    \langle g_{xy}^{(n)}\rangle_{\mathrm{sBZ}}=0,
    \quad n=0,1.
    \label{eq:modulated_C6_average_metric}
\end{equation}
The averaged tensor is isotropic, although the metric at a
generic momentum need not be. Rotation symmetry also makes
a smooth scalar Wannier spread stationary as a function of
$\mathbf r_0$ at a sixfold center, but the stationary point
can be a minimum or a maximum.

\subsubsection{An exact relation between the geometry of $W_0$ and the parent band.}

Although the uniform-LLL values of the trivial-band
averaged metric traces need not survive modulation, the
band $W_0$ obeys a useful exact identity.
Here $F_{xy}(\mathbf k;\zeta)$ without a band superscript
denotes the Berry curvature of the original unfolded
ideal band. The superscripts $(0),(1),(\mathrm{id})$
continue to label the geometry of $W_0,W_1,C_{\mathrm{id}}$.
We will show that
\begin{equation}
    \boxed{
    \operatorname{tr}g^{(0)}(\tilde{\mathbf k};\zeta)
    +F_{xy}^{(0)}(\tilde{\mathbf k};\zeta)
    =2\sum_{\alpha=0}^{2}
      |v_{0,\alpha}(\tilde{\mathbf k};\mathbf r_0;\zeta)|^2
      F_{xy}(\tilde{\mathbf k}+\mathbf Q_\alpha;\zeta).
    }
    \label{eq:modulated_W0_weighted_curvature}
\end{equation}
The coefficients $v_{0,\alpha}$ specify the normalized
state of $W_0$ in Eq.~\eqref{eq:numerical_W0}; their additional
argument $\zeta$ makes the modulation dependence explicit.
Neither $C_{6z}$ symmetry nor $N=3$ is needed for this
identity: for general folding, the sum extends over all
$N$ folded momenta.

To prove Eq.~\eqref{eq:modulated_W0_weighted_curvature},
use the global parent-band projector $\mathcal P_{\mathrm{parent}}$
defined in Sec.~\ref{subsec:first_trivial_band}.
Its rank-three fiber projector is $P(\tilde{\mathbf k})$.
The parent remains vortexable~\cite{ledwith2023},
\begin{equation}
    (\mathbb1-\mathcal P_{\mathrm{parent}})z\mathcal P_{\mathrm{parent}}=0.
    \label{eq:modulated_parent_vortexability}
\end{equation}
The subspace $W_1\oplus C_{\mathrm{id}}$ is precisely the
subspace of parent-band wavefunctions whose holomorphic
factors vanish at every $\mathbf r_0+\tilde{\mathbf a}$.
Multiplication by $z$ preserves these zeros, so (as proven in Sec.~\ref{subsec:remaining_multiband_vortexability})
\begin{equation}
    z(W_1\oplus C_{\mathrm{id}})
    \subseteq W_1\oplus C_{\mathrm{id}}.
    \label{eq:modulated_simple_zero_invariance}
\end{equation}
For $|\phi\rangle\in W_1\oplus C_{\mathrm{id}}$ and
$|\psi\rangle\in W_0$, this implies
\begin{equation}
    \langle\phi|\mathcal P_{\mathrm{parent}}\bar z\mathcal P_{\mathrm{parent}}|\psi\rangle
    =\langle z\phi|\psi\rangle=0.
    \label{eq:modulated_W0_lowering_invariance}
\end{equation}
Consequently, the projected $\bar z$ operator preserves
$W_0$. In the interband notation of the preceding subsection,
\begin{equation}
    \bar z_{1,0}=\bar z_{\mathrm{id},0}=0.
    \label{eq:modulated_W0_forbidden_elements}
\end{equation}
The invariant-subspace statements apply to complete band
subspaces and wavepackets on the coordinate-operator domain.

The separation into outside-parent and inside-parent
contributions can now be made exactly as in
Eq.~\eqref{eq:LLL_geometry_out_in_split}, with the modulated
parent replacing the uniform LLL:
\begin{equation}
\begin{aligned}
    \operatorname{tr}g^{(0)}
    &=\operatorname{tr}g_0^{\mathrm{out}}
      +\frac12|z_{1,0}|^2+\frac12|z_{\mathrm{id},0}|^2,\\
    F_{xy}^{(0)}
    &=F_0^{\mathrm{out}}
      -\frac12|z_{1,0}|^2-\frac12|z_{\mathrm{id},0}|^2.
\end{aligned}
\label{eq:modulated_W0_out_in}
\end{equation}
Here $\operatorname{tr}g_0^{\mathrm{out}}$ is the outside-parent contribution
to $\operatorname{tr}g^{(0)}$; ``out'' now means outside
the full modulated parent band. The analogous scalar
$\operatorname{tr}g_1^{\mathrm{out}}$ contributes to $\operatorname{tr}g^{(1)}$.
Equation~\eqref{eq:modulated_parent_vortexability} gives
$z_{m0}=0$ for states $m$ outside that parent, and therefore
\begin{equation}
    \operatorname{tr}g_0^{\mathrm{out}}=F_0^{\mathrm{out}}
    =\frac12\sum_{m\notin\mathrm{parent}}
      |\bar z_{m0}|^2.
    \label{eq:modulated_out_equality}
\end{equation}
The inside-parent terms cancel when the two lines of
Eq.~\eqref{eq:modulated_W0_out_in} are added.
To evaluate the outside contribution, consider the operator $\mathcal P_{\mathrm{parent}}z(\mathbb1-\mathcal P_{\mathrm{parent}})\bar z\mathcal P_{\mathrm{parent}}$
commutes with the original lattice translations.
Indeed, translation shifts each coordinate by a constant,
and all such extra terms vanish because
$(\mathbb1-\mathcal P_{\mathrm{parent}})\mathcal P_{\mathrm{parent}}=0$.
Its matrix elements between the distinct unfolded
momenta in a folded block are therefore diagonal.
For a normalized original-band state, the diagonal element
is twice its Berry curvature: the parent is ideal, and
all its interband transitions are supplied by $\bar z$.
Thus, in the folded block,
\begin{equation}
\begin{aligned}
    &\frac12
    \langle\psi_{\tilde{\mathbf k}+\mathbf Q_\alpha}|
    z(\mathbb1-\mathcal P_{\mathrm{parent}})\bar z
    |\psi_{\tilde{\mathbf k}+\mathbf Q_\beta}\rangle
    \\
    &\qquad=
    \delta_{\alpha\beta}
    F_{xy}(\tilde{\mathbf k}+\mathbf Q_\alpha;\zeta).
\end{aligned}
\label{eq:modulated_parent_external_diagonal}
\end{equation}
The matrix elements here are the momentum-diagonal blocks
of the indicated translation-invariant operator.
Writing $W_0$ in the folded basis as in Eq.~\eqref{eq:numerical_W0} then gives
\begin{equation}
    \operatorname{tr}g_0^{\mathrm{out}}=F_0^{\mathrm{out}}
    =\sum_{\alpha=0}^{2}|v_{0,\alpha}|^2
      F_{xy}(\tilde{\mathbf k}+\mathbf Q_\alpha;\zeta).
    \label{eq:modulated_W0_external_weight}
\end{equation}
Combining Eqs.~\eqref{eq:modulated_W0_out_in}
and~\eqref{eq:modulated_W0_external_weight} proves
Eq.~\eqref{eq:modulated_W0_weighted_curvature}.
The absence of momentum derivatives of
$v_{0,\alpha}$ in
Eq.~\eqref{eq:modulated_W0_external_weight}
can also be understood directly from the
quantum metric.
Writing the cell-periodic part of
$|W_0(\tilde{\mathbf k})\rangle$ as
\begin{equation}
    |u_0(\tilde{\mathbf k})\rangle
    =
    \sum_\alpha v_{0,\alpha}
    |\tilde u_\alpha(\tilde{\mathbf k})\rangle,
    \qquad
    |\tilde u_\alpha(\tilde{\mathbf k})\rangle
    =
    e^{i\mathbf Q_\alpha\cdot\mathbf r}
    |u(\tilde{\mathbf k}+\mathbf Q_\alpha)\rangle,
\end{equation}
where $|\tilde u_\alpha(\tilde{\mathbf k})\rangle$
are the cell-periodic states of the folded
parent band, we have
\begin{equation}
\begin{aligned}
&(1-\Pi_{\mathrm{parent}})
\partial_{\tilde k_\mu}|u_0\rangle\\
&=
\sum_\alpha
\Big[
v_{0,\alpha}(1-\Pi_{\mathrm{parent}})
\partial_{\tilde k_\mu}|\tilde u_\alpha\rangle
+
(\partial_{\tilde k_\mu}v_{0,\alpha})
(1-\Pi_{\mathrm{parent}})
|\tilde u_\alpha\rangle
\Big]\\
&=
\sum_\alpha v_{0,\alpha}
(1-\Pi_{\mathrm{parent}})
\partial_{\tilde k_\mu}|\tilde u_\alpha\rangle,
\end{aligned}
\end{equation}
since
$(1-\Pi_{\mathrm{parent}})
|\tilde u_\alpha\rangle=0$.
Terms containing
$\partial_{\tilde k_\mu}v_{0,\alpha}$
can therefore contribute only to the
geometry associated with transitions
between the folded bands within the
parent ideal-band manifold.
As shown above, these contributions cancel
in $\operatorname{tr}g^{(0)}+F_{xy}^{(0)}$.

Since $W_0$ has zero Chern number, its averaged curvature
vanishes. We therefore obtain the exact average
\begin{equation}
    \boxed{
    \langle\operatorname{tr}g^{(0)}\rangle_{\mathrm{sBZ}}
    =2\left\langle
       \sum_{\alpha=0}^{2}|v_{0,\alpha}|^2
       F_{xy}(\tilde{\mathbf k}+\mathbf Q_\alpha;\zeta)
      \right\rangle_{\mathrm{sBZ}}.
    }
    \label{eq:modulated_W0_metric_average}
\end{equation}
In the uniform LLL, $F_{xy}=\ell_B^2$ and
$\sum_\alpha|v_{0,\alpha}|^2=1$, recovering $2\ell_B^2$.
Away from that limit, Eq.~\eqref{eq:modulated_W0_metric_average}
relates the averaged metric trace to the curvature sampled by
the coefficients of $W_0$, without taking numerical
derivatives of the $W_0$ wavefunction.
Both the coefficients and the parent curvature change
with $\zeta$; the equation does not imply monotonic
narrowing for an arbitrary profile.
At $\zeta=0$, however, the coefficient derivatives
cancel because the parent curvature is constant, giving the exact result
\begin{equation}
    \left.\frac{d}{d\zeta}
    \langle\operatorname{tr}g^{(0)}\rangle_{\mathrm{sBZ}}
    \right|_{\zeta=0}
    =2\left\langle
       \sum_{\alpha=0}^{2}|v_{0,\alpha}(\zeta=0)|^2
       \left.\partial_\zeta
       F_{xy}(\tilde{\mathbf k}+\mathbf Q_\alpha;\zeta)
       \right|_0
      \right\rangle_{\mathrm{sBZ}}.
    \label{eq:modulated_W0_exact_metric_slope}
\end{equation}

At the sBZ center, denoted by $\tilde\Gamma$, the folded
momenta in the original BZ are $\Gamma,K,K'$. Since
$\psi_\Gamma^{\mathrm{LLL}}(0)=0$ in Eq.~\eqref{eq:lll_sigma}, writing $W_0$ in the folded basis as in Eq.~\eqref{eq:numerical_W0}
we immediately obtain
\begin{equation}
    \langle\psi_\Gamma|W_0(\tilde\Gamma)\rangle=0.
    \label{eq:modulated_W0_Gamma_exclusion}
\end{equation}
Band $W_0$ thus has no unfolded-$\Gamma$ component at
$\tilde\Gamma$, whereas band $W_1$ lies entirely in that component, $|W_1(\tilde\Gamma)\rangle\propto|\psi_\Gamma\rangle$.

\subsubsection{Numerical results for quantum geometry of the Wannier bands}

\begin{figure}[h]
    \centering
    \includegraphics[width=0.75\textwidth]{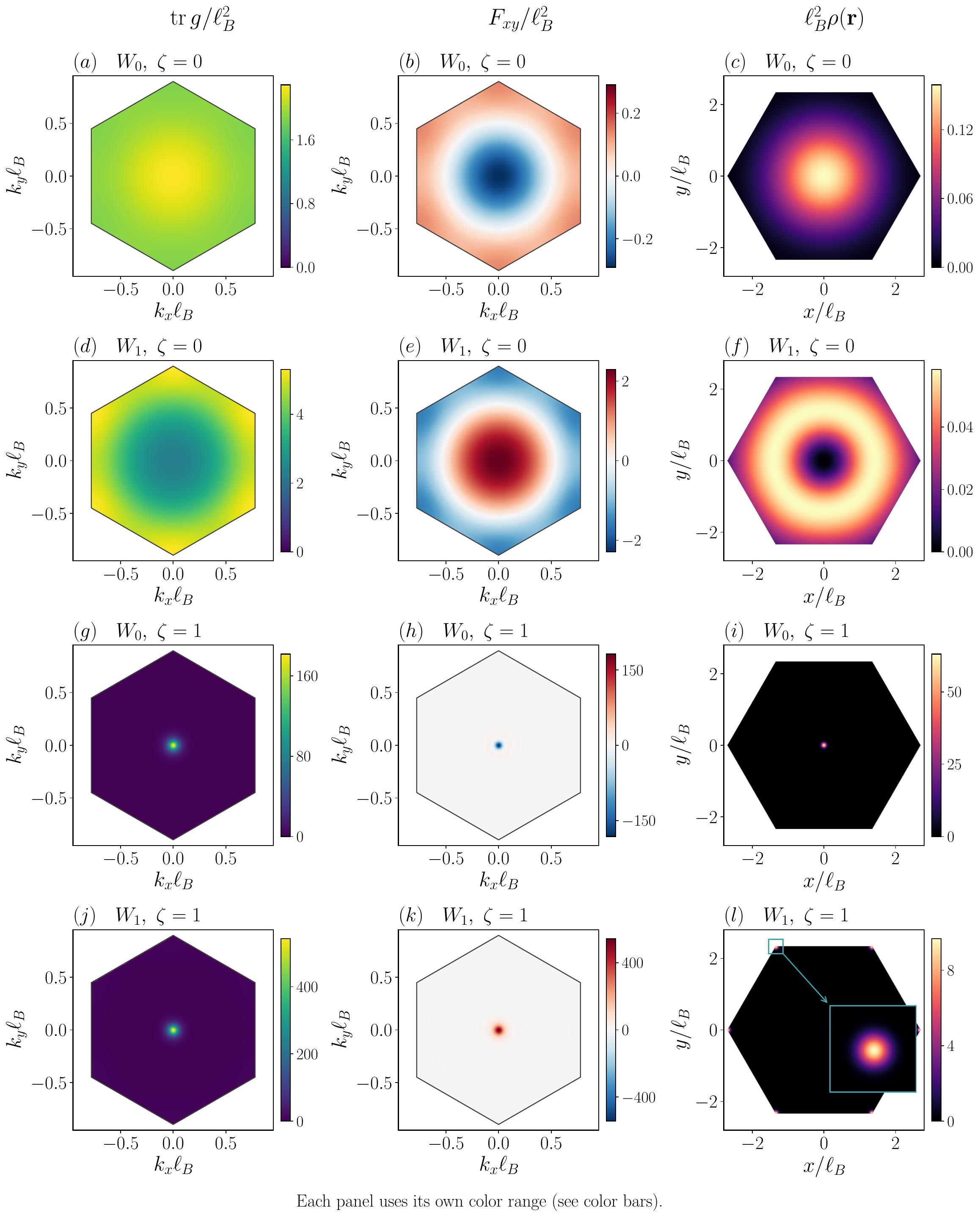}
    \caption{
Quantum geometry and real-space Wannier
probability densities of $W_0$ and $W_1$.
Rows (a)--(c) and (d)--(f) correspond to
$W_0$ and $W_1$ at $\zeta=0$, respectively;
rows (g)--(i) and (j)--(l) show the
corresponding results at $\zeta=1$.
The first two columns show the quantum
metric trace $\operatorname{tr}g^{(n)}$
and signed Berry curvature $F_{xy}^{(n)}$,
respectively, in units of $\ell_B^2$,
over the hexagonal sBZ.
The third column shows the real-space
Wannier probability density
$\ell_B^2\rho_n(\mathbf r)$, where
$\rho_n(\mathbf r)
=\sum_l|\langle\mathbf r,l|W_{n,\mathbf0}\rangle|^2$,
within one enlarged unit cell.
The inset in (l) magnifies the density
near a corner of the enlarged unit cell.
Color scales are chosen independently
for each panel, as indicated by the
corresponding color bars.
}
    \label{fig:Wannier_B099_endpoints}
\end{figure}

\begin{figure}[h]
    \centering
    \includegraphics[width=\textwidth]{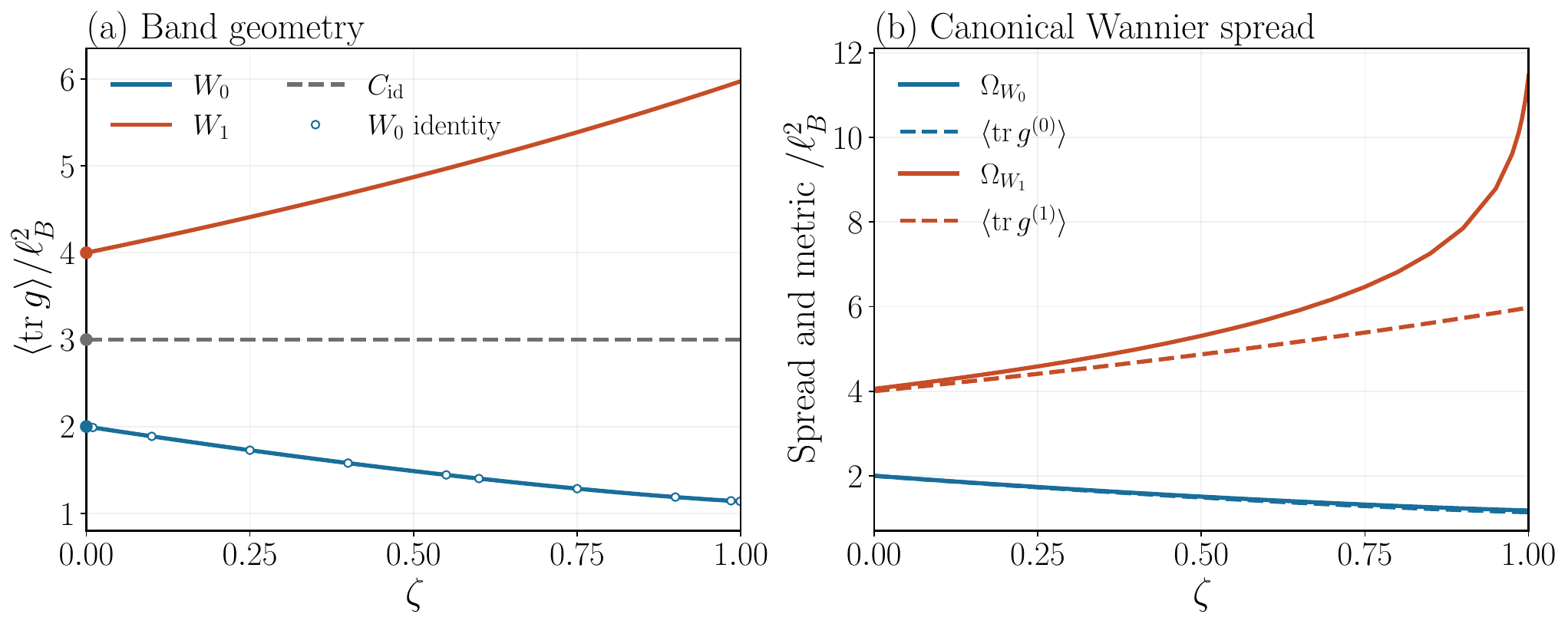}
    \caption{
Evolution of the quantum metric trace and
Wannier spread with modulation strength $\zeta$,
using the Fourier coefficients in
Table~\ref{tab:modulation_coefficients}.
(a) sBZ-averaged metric traces of $W_0$,
$W_1$, and $C_{\mathrm{id}}$ in units of
$\ell_B^2$. The open symbols show the
independent evaluation of
Eq.~\eqref{eq:modulated_W0_metric_average}
for $W_0$. The averaged metric trace of
$C_{\mathrm{id}}$ remains fixed at
$3\ell_B^2$.
(b) Quadratic Wannier spreads
$\Omega_{W_0}$ and $\Omega_{W_1}$
(solid curves), compared with their
sBZ-averaged metric traces (dashed curves),
in units of $\ell_B^2$.
The Wannier functions are constructed
using the phase conventions established
in Sec.~\ref{subsec:Wannier_geometry_modulated}.
}
    \label{fig:Wannier_B099_zeta_sweep}
\end{figure}

The first two columns of
Fig.~\ref{fig:Wannier_B099_endpoints} show the
momentum distributions of the quantum metric trace
and Berry curvature of $W_0$ and $W_1$ at
$\zeta=0$ and $\zeta=1$.
With increasing modulation, both quantities
develop sharp features near $\tilde\Gamma$.
At $\zeta=1$, the metric traces of $W_0$ and
$W_1$ attain maxima of approximately
$181.64\ell_B^2$ and $542.96\ell_B^2$,
respectively, at $\tilde\Gamma$.
The corresponding Berry curvatures are
$-181.63\ell_B^2$ and $+542.96\ell_B^2$.
In particular, although $W_0$ has no contribution
from the original $\Gamma$ state at $\tilde\Gamma$,
its metric trace can nevertheless be large.
This is consistent with
Eq.~\eqref{eq:modulated_W0_weighted_curvature},
which constrains the sum
$\operatorname{tr}g^{(0)}+F_{xy}^{(0)}$,
rather than the two quantities separately.

Figure~\ref{fig:Wannier_B099_zeta_sweep}(a)
shows the sBZ-averaged metric traces of
$W_0$, $W_1$, and $C_{\mathrm{id}}$ as
functions of $\zeta$.
At $\zeta=0$, the averages are
$(2,4,3)\ell_B^2$, in agreement with the
exact uniform-LLL results derived in
Sec.~\ref{subsec:Wannier_geometry_LLL}.
As $\zeta$ increases, the averaged metric trace
of $W_0$ decreases monotonically, reaching
$1.1391\ell_B^2$ at $\zeta=1$, whereas that
of $W_1$ increases to $5.9742\ell_B^2$.
The averaged metric trace of $C_{\mathrm{id}}$
remains exactly $3\ell_B^2$, as required by
its ideal quantum geometry.
We also evaluate
Eq.~\eqref{eq:modulated_W0_metric_average}
using the parent-band Berry curvature and the
coefficients of $W_0$. The resulting values,
shown by open symbols in
Fig.~\ref{fig:Wannier_B099_zeta_sweep}(a),
agree with the directly calculated metric trace
within numerical precision.

Finally, fitting the numerical results near
$\zeta=0$ gives initial slopes
$(-1.1555,+1.5522)\ell_B^2$ for the averaged
metric traces of $(W_0,W_1)$.
For $W_0$, the independent evaluation of
Eq.~\eqref{eq:modulated_W0_exact_metric_slope}
gives $-1.1555\ell_B^2$, in agreement
with the numerical fit.

\subsubsection{Coordinate matrix elements under modulation.}

The nearest-band coordinate couplings in the uniform LLL,
Eqs.~\eqref{eq:LLL_geometry_raising_selection} and
\eqref{eq:LLL_geometry_lowering_selection}, need not all
survive modulation. The fixed-zero constraints and the
adjoint argument used in
Eqs.~\eqref{eq:modulated_simple_zero_invariance} and
\eqref{eq:modulated_W0_lowering_invariance} still imply
\begin{equation}
\begin{aligned}
    z(W_1\oplus C_{\mathrm{id}})&\subseteq W_1\oplus C_{\mathrm{id}},
    &zC_{\mathrm{id}}&\subseteq C_{\mathrm{id}},\\
    \mathcal P_{\mathrm{parent}}\bar z\mathcal P_{\mathrm{parent}} W_0&\subseteq W_0,
    &\mathcal P_{\mathrm{parent}}\bar z\mathcal P_{\mathrm{parent}}(W_0\oplus W_1)
      &\subseteq W_0\oplus W_1.
\end{aligned}
\label{eq:modulated_triangular_selection}
\end{equation}
The inclusions in Eq.~\eqref{eq:modulated_triangular_selection}
forbid $z_{0,1}$, $z_{0,\mathrm{id}}$, and $z_{1,\mathrm{id}}$.
The stronger uniform-LLL inclusion
$zW_0\subseteq W_0\oplus W_1$ can fail under modulation:
$z_{\mathrm{id},0}$ is allowed at a generic momentum,
although $z_{0,\mathrm{id}}=0$.
The contribution of $z_{\mathrm{id},0}$ to the metric trace is
\begin{equation}
    \sum_{\mu=x,y}
    |\langle u_{\mathrm{id}}|\partial_{\tilde k_\mu}u_0\rangle|^2
    =\frac12|z_{\mathrm{id},0}|^2.
    \label{eq:modulated_direct_complement_weight}
\end{equation}
$z_{\mathrm{id},0}$ vanishes identically in the uniform LLL. For a smooth
perturbation away from that limit, the leading contribution to $|z_{\mathrm{id},0}|^2$ is $\mathcal{O}(\zeta^2)$; symmetry or a special profile may
suppress it further. For the profile shown in Fig.~\ref{fig:modulation_profile}(c), we verified that this contribution is indeed nonzero.

For $W_1$, the invariant subspaces in
Eq.~\eqref{eq:modulated_triangular_selection} give
\begin{equation}
\begin{aligned}
    \operatorname{tr}g^{(1)}
    &=\operatorname{tr}g_1^{\mathrm{out}}
      +\frac12|z_{1,0}|^2+\frac12|z_{\mathrm{id},1}|^2,\\
    F_{xy}^{(1)}
    &=\operatorname{tr}g_1^{\mathrm{out}}
      +\frac12|z_{1,0}|^2-\frac12|z_{\mathrm{id},1}|^2,\\
    \operatorname{tr}g_1^{\mathrm{out}}
    &=\sum_{\alpha=0}^{2}|v_{1,\alpha}|^2
      F_{xy}(\tilde{\mathbf k}+\mathbf Q_\alpha;\zeta).
\end{aligned}
\label{eq:modulated_W1_geometry}
\end{equation}
Consequently,
\begin{equation}
    \langle\operatorname{tr}g^{(1)}\rangle_{\mathrm{sBZ}}
    =2\left\langle\sum_{\alpha=0}^{2}|v_{1,\alpha}|^2
       F_{xy}(\tilde{\mathbf k}+\mathbf Q_\alpha;\zeta)
      \right\rangle_{\mathrm{sBZ}}
      +\langle|z_{1,0}|^2\rangle_{\mathrm{sBZ}}.
    \label{eq:modulated_W1_metric_average}
\end{equation}
Unlike the uniform-LLL result, this expression is not
fixed to $4\ell_B^2$. The remaining Chern band, however,
is still ideal, and therefore
\begin{equation}
    \boxed{
    \langle\operatorname{tr}g^{(\mathrm{id})}\rangle_{\mathrm{sBZ}}
    =\langle F_{xy}^{(\mathrm{id})}\rangle_{\mathrm{sBZ}}
    =\frac{2\pi}{A_{\mathrm{sBZ}}}=3\ell_B^2.
    }
    \label{eq:modulated_complement_average}
\end{equation}
The fixed ideal-band average provides a reference for the curves in
Fig.~\ref{fig:Wannier_B099_zeta_sweep}(a).
There is no corresponding conservation law fixing the
sum of the averaged metric traces of the two trivial bands.

A further consequence of these identities is an exact upper
bound on $\langle\operatorname{tr}g^{(1)}\rangle_{\mathrm{sBZ}}$. Since
$W_0,W_1,C_{\mathrm{id}}$ form an orthonormal basis of the
folded parent, their outside-parent contributions satisfy
\begin{equation}
    \operatorname{tr}g_0^{\mathrm{out}}+\operatorname{tr}g_1^{\mathrm{out}}+\operatorname{tr}g_{\mathrm{id}}^{\mathrm{out}}
    =\sum_{\alpha=0}^{2}F_{xy}(\tilde{\mathbf k}+\mathbf Q_\alpha;\zeta).
    \label{eq:modulated_sum_external_geometry}
\end{equation}
The sBZ average of the right-hand side is $3\ell_B^2$,
since the unfolded parent band has Chern number one.
Moreover, the vanishing Chern number of $W_0$ gives
\begin{equation}
    \langle|z_{1,0}|^2\rangle_{\mathrm{sBZ}}
    =2\langle \operatorname{tr}g_0^{\mathrm{out}}\rangle_{\mathrm{sBZ}}
     -\langle|z_{\mathrm{id},0}|^2\rangle_{\mathrm{sBZ}}.
\end{equation}
Substituting the averaged $|z_{1,0}|^2$ relation into
Eq.~\eqref{eq:modulated_W1_metric_average},
we obtain
\begin{equation}
    \boxed{
    \langle\operatorname{tr}g^{(1)}\rangle_{\mathrm{sBZ}}
    =6\ell_B^2
     -2\langle \operatorname{tr}g_{\mathrm{id}}^{\mathrm{out}}\rangle_{\mathrm{sBZ}}
     -\langle|z_{\mathrm{id},0}|^2\rangle_{\mathrm{sBZ}}
    \leq6\ell_B^2.
    }
    \label{eq:modulated_W1_upper_bound}
\end{equation}
The outside contribution and squared coordinate matrix
element are nonnegative. Thus the
value $\langle\operatorname{tr}g^{(1)}\rangle_{\mathrm{sBZ}}
\simeq5.974193\ell_B^2$ (see Fig.~\ref{fig:Wannier_B099_zeta_sweep}(a)) at $\zeta = 1$ for the $w_\mathbf{G}$'s in Tab.~\ref{tab:modulation_coefficients} is close to an exact upper bound
for this particular threefold decomposition, rather than
an unconstrained averaged metric trace. At $\zeta=0$,
$\operatorname{tr}g_{\mathrm{id}}^{\mathrm{out}}=\ell_B^2$ and
$z_{\mathrm{id},0}=0$, recovering $4\ell_B^2$.

\subsubsection{Wannier spreads.}

To compare the averaged metric traces with real-space
localization, we form $|W_{n,\mathbf0}\rangle$ by inverse
Fourier transformation of the normalized Bloch states
in their point/derivative phase convention and evaluate
\begin{equation}
    \Omega_{W_n}
    =\langle W_{n,\mathbf0}|\mathbf r^2|W_{n,\mathbf0}\rangle
      -|\langle W_{n,\mathbf0}|\mathbf r|W_{n,\mathbf0}\rangle|^2,
    \qquad n=0,1.
    \label{eq:modulated_Wannier_spread}
\end{equation}
The center is $\mathbf r_0=0$ in the symmetry-adapted gauge.
The spread is not generally equal to the averaged metric trace~\cite{vanderbilt2018berry}:
\begin{equation}
    \Omega_{W_n}
    =\langle\operatorname{tr}g^{(n)}\rangle_{\mathrm{sBZ}}
    +\sum_{\tilde{\mathbf a}\neq0}
      |\langle W_{n,\mathbf0}|\mathbf r|
      W_{n,\tilde{\mathbf a}}\rangle|^2.
    \label{eq:modulated_spread_metric_difference}
\end{equation}
The second term is nonnegative and depends on the
within-band Wannier gauge. Figure~\ref{fig:Wannier_B099_zeta_sweep}(b)
therefore compares $\Omega_{W_n}$ with
$\langle\operatorname{tr}g^{(n)}\rangle_{\mathrm{sBZ}}$ in the same units.

\subsubsection{Phase optimality of the $W_0$ and $W_1$ band Wannier gauges.}

We now show that the phases chosen in constructing
$W_0$ and $W_1$ already minimize the quadratic
Wannier spread within each band. Consequently, the
nonzero difference in
Eq.~\eqref{eq:modulated_spread_metric_difference}
cannot be reduced by a further phase optimization.

For $W_0$ and $W_1$, respectively, consider the
cell-periodic projectors
\begin{equation}
\begin{aligned}
    \Pi_{\mathrm{parent}}(\tilde{\mathbf k})
    &=e^{-i\tilde{\mathbf k}\cdot\mathbf r}
      P(\tilde{\mathbf k})
      e^{i\tilde{\mathbf k}\cdot\mathbf r},\\
    \Pi^{(1)}(\tilde{\mathbf k})
    &=e^{-i\tilde{\mathbf k}\cdot\mathbf r}
      P^{(1)}(\tilde{\mathbf k})
      e^{i\tilde{\mathbf k}\cdot\mathbf r}.
\end{aligned}
\end{equation}
As established above, both the original ideal band
and the remaining subspace $W_1\oplus C_{\mathrm{id}}$
are vortexable. Using the relation between position
operators and momentum derivatives in
Eq.~\eqref{eq:LLL_geometry_interband_position},
vortexability implies
\begin{equation}
    (\mathbb 1-\Pi)
    (\partial_{\tilde k_x}+i\partial_{\tilde k_y})
    \Pi=0,
    \label{eq:modulated_holomorphic_projector}
\end{equation}
where $\Pi$ denotes either of the two projectors.

Recall that the Bloch states of $W_0$ and $W_1$ are constructed
by projecting the associated states of the point-evaluation
and first-derivative functionals, respectively,
\begin{equation}
    |\chi_0\rangle=|\mathbf0,\hat h_0\rangle,
    \qquad
    |\chi_1\rangle=
    \hat D_z^\dagger|\mathbf0,\hat h_0\rangle.
\end{equation}
Both states are independent of $\tilde{\mathbf k}$,
although the projectors and the resulting Bloch
wavefunctions depend on momentum.

When passing to cell-periodic wavefunctions, the
state $|\chi_0\rangle$ remains unchanged because
the Bloch factor equals unity at $\mathbf r=0$.
For $W_1$, differentiating the Bloch factor gives
\begin{equation}
\begin{aligned}
    \left.\hat D_z W_1\right|_{\mathbf r=0}
    &=
    \left.\hat D_z u_1\right|_{\mathbf r=0}
    +\frac{i}{2}(\tilde k_x-i\tilde k_y)
      u_1(\tilde{\mathbf k},0)\\
    &=\left.\hat D_z u_1\right|_{\mathbf r=0},
\end{aligned}
\end{equation}
where we used $u_1(\tilde{\mathbf k},0)=0$.
Equivalently, the transformation of $|\chi_1\rangle$
to the cell-periodic representation introduces a
term proportional to $|\chi_0\rangle$, which is
annihilated by $\Pi^{(1)}$ because
$\Pi^{(1)}|\chi_0\rangle=0$.
Therefore the same momentum-independent states
$|\chi_0\rangle$ and $|\chi_1\rangle$ can be used
in the cell-periodic construction.

For either band $W_n$, with $n=0,1$, we can
consequently write
\begin{equation}
    |u_n\rangle
    =\mathcal N_{\tilde{\mathbf k}}^{(n)}
      \Pi|\chi_n\rangle,
    \qquad
    \left(\mathcal N_{\tilde{\mathbf k}}^{(n)}\right)^{-2}
    =\langle\chi_n|\Pi|\chi_n\rangle,
\end{equation}
where $\Pi=\Pi_{\mathrm{parent}}$ for $n=0$
and $\Pi=\Pi^{(1)}$ for $n=1$.
The normalization factor
$\mathcal N_{\tilde{\mathbf k}}^{(n)}$ is chosen real
and positive, so that
$\langle\chi_n|u_n\rangle>0$.
This reproduces the phase conventions used in
constructing the two bands.

We next calculate the Berry connection in these
phase conventions. Differentiating the normalized
state with respect to $\tilde k_\mu$ gives
\begin{equation}
\begin{aligned}
    \langle u_n|\partial_{\tilde k_\mu}u_n\rangle
    ={}&
    \partial_{\tilde k_\mu}
    \log\mathcal N_{\tilde{\mathbf k}}^{(n)}\\
    &+
    \left(\mathcal N_{\tilde{\mathbf k}}^{(n)}\right)^2
    \langle\chi_n|
    \Pi(\partial_{\tilde k_\mu}\Pi)
    |\chi_n\rangle.
\end{aligned}
\label{eq:modulated_Berry_connection_derivative}
\end{equation}
Since $|\chi_n\rangle$ is independent of momentum,
differentiating the normalization gives
\begin{equation}
\begin{aligned}
    &\langle\chi_n|
    (\partial_{\tilde k_\mu}\Pi)
    |\chi_n\rangle\\
    &\qquad=
    \partial_{\tilde k_\mu}
    \left(\mathcal N_{\tilde{\mathbf k}}^{(n)}\right)^{-2}
    =
    -2\left(\mathcal N_{\tilde{\mathbf k}}^{(n)}\right)^{-2}
    \partial_{\tilde k_\mu}
    \log\mathcal N_{\tilde{\mathbf k}}^{(n)}.
\end{aligned}
\label{eq:modulated_normalization_derivative}
\end{equation}

Equation~\eqref{eq:modulated_holomorphic_projector}
implies
\begin{equation}
    \Pi(\partial_{\tilde k_x}+i\partial_{\tilde k_y})
    \Pi
    =
    (\partial_{\tilde k_x}+i\partial_{\tilde k_y})
    \Pi.
\end{equation}
Taking its Hermitian conjugate and using
$\Pi^2=\Pi$ also gives
$\Pi(\partial_{\tilde k_x}-i\partial_{\tilde k_y})
\Pi=0$.
Combining these two relations, we obtain
\begin{equation}
\begin{aligned}
    \Pi(\partial_{\tilde k_x}\Pi)
    &=\frac12
      (\partial_{\tilde k_x}
      +i\partial_{\tilde k_y})\Pi,\\
    \Pi(\partial_{\tilde k_y}\Pi)
    &=\frac{1}{2i}
      (\partial_{\tilde k_x}
      +i\partial_{\tilde k_y})\Pi.
\end{aligned}
\label{eq:modulated_projector_derivative_identity}
\end{equation}

Substituting the first of these relations into
Eq.~\eqref{eq:modulated_Berry_connection_derivative},
and then using
Eq.~\eqref{eq:modulated_normalization_derivative},
we find
\begin{equation}
\begin{aligned}
    \langle u_n|\partial_{\tilde k_x}u_n\rangle
    &=
    \partial_{\tilde k_x}
    \log\mathcal N_{\tilde{\mathbf k}}^{(n)}
    +\frac{
      \left(\mathcal N_{\tilde{\mathbf k}}^{(n)}\right)^2
    }{2}
    \langle\chi_n|
    (\partial_{\tilde k_x}
    +i\partial_{\tilde k_y})\Pi
    |\chi_n\rangle\\
    &=-i\partial_{\tilde k_y}
    \log\mathcal N_{\tilde{\mathbf k}}^{(n)}.
\end{aligned}
\end{equation}
Similarly,
\begin{equation}
    \langle u_n|\partial_{\tilde k_y}u_n\rangle
    =
    i\partial_{\tilde k_x}
    \log\mathcal N_{\tilde{\mathbf k}}^{(n)}.
\end{equation}
Therefore, using
$\mathcal A_\mu^{(n)}
=-i\langle u_n|\partial_{\tilde k_\mu}u_n\rangle$,
the Berry connection is
\begin{equation}
    \boxed{
    \begin{aligned}
        \mathcal A_x^{(n)}
        &=-\partial_{\tilde k_y}
          \log\mathcal N_{\tilde{\mathbf k}}^{(n)},\\
        \mathcal A_y^{(n)}
        &=\phantom{-}\partial_{\tilde k_x}
          \log\mathcal N_{\tilde{\mathbf k}}^{(n)},
    \end{aligned}
    \qquad n=0,1.
    }
    \label{eq:modulated_canonical_Berry_connection}
\end{equation}

An immediate consequence is
\begin{equation}
\begin{aligned}
    \nabla_{\tilde{\mathbf k}}\cdot
    \boldsymbol{\mathcal A}^{(n)}
    &=
    -\partial_{\tilde k_x}\partial_{\tilde k_y}
      \log\mathcal N_{\tilde{\mathbf k}}^{(n)}
    +\partial_{\tilde k_y}\partial_{\tilde k_x}
      \log\mathcal N_{\tilde{\mathbf k}}^{(n)}\\
    &=0.
\end{aligned}
\label{eq:modulated_divergence_free_connection}
\end{equation}
For an isolated topologically trivial band, the
quadratic Wannier spread is~\cite{vanderbilt2018berry}
\begin{equation}
    \Omega_{W_n}
    =
    \langle\operatorname{tr}g^{(n)}
    \rangle_{\mathrm{sBZ}}
    +
    \left\langle
    \left|
    \boldsymbol{\mathcal A}^{(n)}
    -\langle\boldsymbol{\mathcal A}^{(n)}
    \rangle_{\mathrm{sBZ}}
    \right|^2
    \right\rangle_{\mathrm{sBZ}}.
\end{equation}
Under a smooth change of Bloch phase,
$u_n\rightarrow e^{i\theta_n}u_n$,
the Berry connection changes as
$\boldsymbol{\mathcal A}^{(n)}
\rightarrow\boldsymbol{\mathcal A}^{(n)}
+\nabla_{\tilde{\mathbf k}}\theta_n$,
while the quantum metric is unchanged.
Since
$\nabla_{\tilde{\mathbf k}}\cdot
\boldsymbol{\mathcal A}^{(n)}=0$,
integration by parts gives
\begin{equation}
\begin{aligned}
    \Omega_{W_n}[\theta_n]-\Omega_{W_n}[0]
    &=
    \left\langle
    \left|
    \nabla_{\tilde{\mathbf k}}\theta_n
    -
    \left\langle
    \nabla_{\tilde{\mathbf k}}\theta_n
    \right\rangle_{\mathrm{sBZ}}
    \right|^2
    \right\rangle_{\mathrm{sBZ}}\\
    &\geq0.
\end{aligned}
\label{eq:modulated_spread_phase_optimality}
\end{equation}
Thus, provided the Bloch phases are smooth and
compatible with the sBZ boundary conditions,
the phases chosen in constructing $W_0$ and
$W_1$ minimize their quadratic Wannier spreads
within the respective bands.
The nonzero difference between the Wannier
spread and the averaged metric trace therefore
remains even in these minimizing phase conventions.

\subsubsection{Small $\zeta$ expansion of the Wannier spread}
A simple way to understand the initial change in the
Wannier spreads of $W_0$ and $W_1$ is to approximate
their Wannier functions by the corresponding
$n=0$ and $n=1$ LLL angular-momentum eigenstates,
respectively, multiplied by $h_\zeta(\mathbf r)$.
The quadratic spread of the resulting normalized
orbital is
\begin{equation}
    \langle r^2\rangle_{n,\zeta}
    =
    \frac{
    \langle n,\mathbf0|
    r^2|h_\zeta(\mathbf r)|^2
    |n,\mathbf0\rangle
    }{
    \langle n,\mathbf0|
    |h_\zeta(\mathbf r)|^2
    |n,\mathbf0\rangle
    },
    \qquad n=0,1,
    \label{eq:modulated_local_orbital_spread}
\end{equation}
where $|n,\mathbf0\rangle$ denotes $n$-th angular momentum eigenstate of LLL centered at $\mathbf{r}=\mathbf{0}$. Here the first moment vanishes because $|h_\zeta(\mathbf r)|^2$ is $C_{6z}$ symmetric about $\mathbf r=0$.
Also, note here that since the $n=0$ and $n=1$ LLL orbitals have different
$C_{6z}$ eigenvalues and both $|h_\zeta(\mathbf r)|^2$
and $r^2|h_\zeta(\mathbf r)|^2$ are invariant under
$C_{6z}$, their off-diagonal matrix elements vanish:
\begin{equation}
\begin{aligned}
    \langle1,\mathbf0|
    |h_\zeta(\mathbf r)|^2
    |0,\mathbf0\rangle&=0,\\
    \langle1,\mathbf0|
    r^2|h_\zeta(\mathbf r)|^2
    |0,\mathbf0\rangle&=0.
\end{aligned}
\end{equation}
Thus, the modulation does not mix these two
angular-momentum orbitals in the local approximation.
The orthogonalization between orbitals centered at
different enlarged-lattice sites is neglected here.

Substituting Eq.~\eqref{eq:modulated_profile_path}
into Eq.~\eqref{eq:modulated_local_orbital_spread}
and expanding to first order in $\zeta$, with
$\langle n,\mathbf0|r^2|n,\mathbf0\rangle
=2(n+1)\ell_B^2$, gives
\begin{equation}
\begin{aligned}
    \left.\frac{d\langle r^2\rangle_{n,\zeta}}
    {d\zeta}\right|_0
    =\sum_{\mathbf G\neq0}w_{\mathbf G}
    \Big[
    &\langle n,\mathbf0|
    r^2e^{i\mathbf G\cdot\mathbf r}
    |n,\mathbf0\rangle\\
    &-2(n+1)\ell_B^2
    \langle n,\mathbf0|
    e^{i\mathbf G\cdot\mathbf r}
    |n,\mathbf0\rangle
    \Big].
\end{aligned}
\label{eq:modulated_local_width_covariance}
\end{equation}
The normalized $m=0$ and $m=1$ LLL densities obey
\begin{equation}
\begin{aligned}
    \langle0,\mathbf0|e^{i\mathbf G\cdot\mathbf r}|0,\mathbf0\rangle
    &=e^{-G^2\ell_B^2/2},\\
    \langle1,\mathbf0|e^{i\mathbf G\cdot\mathbf r}|1,\mathbf0\rangle
    &=\left(1-\frac{G^2\ell_B^2}{2}\right)e^{-G^2\ell_B^2/2}.
\end{aligned}
\label{eq:modulated_local_density_fourier}
\end{equation}
The $r^2$-weighted matrix elements follow by applying
$-\nabla_{\mathbf G}^2$ to these expressions. Substitution
into Eq.~\eqref{eq:modulated_local_width_covariance} yields
\begin{equation}
    \boxed{
    \begin{aligned}
    \left.\frac{d\langle r^2\rangle_{0,\zeta}}{d\zeta}\right|_0
    &=-\ell_B^4\sum_{\mathbf G\neq0}G^2w_{\mathbf G}
      e^{-G^2\ell_B^2/2},\\
    \left.\frac{d\langle r^2\rangle_{1,\zeta}}{d\zeta}\right|_0
    &=\ell_B^4\sum_{\mathbf G\neq0}G^2w_{\mathbf G}
      \left(\frac{G^2\ell_B^2}{2}-2\right)
      e^{-G^2\ell_B^2/2}.
    \end{aligned}
    }
    \label{eq:modulated_local_width_slopes}
\end{equation}
Equation~\eqref{eq:modulated_local_width_slopes} gives exact
first-order results for the specified isolated projected
orbitals. The slopes approximate the lattice Wannier-spread
response and do not give exact derivatives of the band
averaged metric traces.

The $m=0$ slope also explains why the rotation center
can favor localization of the corresponding orbital.
Repeating the local calculation about a general
$\mathbf r_0$ gives the initial variance response
\begin{equation}
    -\ell_B^4\sum_{\mathbf G\neq0}G^2w_{\mathbf G}
      e^{-G^2\ell_B^2/2}\cos(\mathbf G\cdot\mathbf r_0).
    \label{eq:modulated_center_dependence}
\end{equation}
For a dominant positive first reciprocal shell, this
expression is most negative at $\mathbf r_0=0$ modulo
original-lattice translations. More generally, it probes
the spatial curvature of the Gaussian-smoothed modulation,
not merely the value of $|h(\mathbf r_0)|^2$.
The local response supports choosing a $C_{6z}$ center to
localize $W_0$ at weak modulation. 

For the six shortest reciprocal vectors of the original
one-flux triangular lattice,
$G^2\ell_B^2=4\pi/\sqrt3$.
With the common first-shell coefficient $w_{G_1}$ defined above, their
contributions to Eq.~\eqref{eq:modulated_local_width_slopes}
are
\begin{equation}
    \frac1{\ell_B^2}
    \left.\frac{d\langle r^2\rangle_{0,\zeta}}{d\zeta}\right|_0
    \simeq-1.1571\,w_{G_1},
    \qquad
    \frac1{\ell_B^2}
    \left.\frac{d\langle r^2\rangle_{1,\zeta}}{d\zeta}\right|_0
    \simeq+1.8832\,w_{G_1},
    \label{eq:modulated_first_star_slopes}
\end{equation}
when only this shell is included in the slope calculation.
\emph{A positive (negative) first reciprocal-lattice harmonic
therefore initially narrows (broadens) the $m=0$ LLL orbital
but broadens (narrows) the $m=1$ orbital.}

Importantly, Eq.~\eqref{eq:modulated_local_width_slopes}
shows that the contribution from each reciprocal
vector is weighted by the Gaussian factor
$e^{-G^2\ell_B^2/2}$, multiplied by polynomial
factors in $G^2\ell_B^2$.
For the triangular lattice, the second reciprocal
shell has $G^2=3G_1^2$, so its Gaussian factor
is suppressed relative to the first shell by
\begin{equation}
    \exp\left[
    -\frac{(3G_1^2-G_1^2)\ell_B^2}{2}
    \right]
    =
    e^{-4\pi/\sqrt3}
    \simeq 7.1\times10^{-4}.
\end{equation}
Consequently, higher reciprocal-lattice harmonics
have a much smaller effect on the initial spread
response, even when their Fourier coefficients
$w_{\mathbf G}$ are comparable to $w_{G_1}$.

This suppression is particularly evident for
the modulation considered here, where
$w_{G_1}=0.99$.
Keeping only the first reciprocal shell in
Eq.~\eqref{eq:modulated_local_width_slopes}
gives the initial slopes
$(-1.1455,+1.8644)\ell_B^2$ for the
$m=0$ and $m=1$ orbitals, respectively.
Including all reciprocal-lattice harmonics
changes these values only to
$(-1.1480,+1.8866)\ell_B^2$.
Thus, the first reciprocal shell accounts for
approximately $99.8\%$ and $98.8\%$ of the
initial spread responses of the two orbitals,
despite the substantial higher harmonics
present in $|h_\zeta(\mathbf r)|^2$.

\subsubsection{Numerical results for the Wannier functions and their spreads.}

The third column of
Fig.~\ref{fig:Wannier_B099_endpoints} shows the
real-space probability densities of the Wannier
functions of $W_0$ and $W_1$ at $\zeta=0$ and
$\zeta=1$. In the uniform LLL limit, the
Wannier function of $W_0$ has an approximately
Gaussian density profile centered at
$\mathbf r=0$, whereas that of $W_1$ has an
annular distribution, consistent with their
respective $m=0$ and $m=1$ LLL
angular-momentum orbital character.
Recall that the quadratic spreads of the isolated $m=0$
and $m=1$ LLL orbitals are exactly
$2\ell_B^2$ and $4\ell_B^2$, respectively.
We find that the corresponding numerically obtained Wannier functions have
spreads $2.0006\ell_B^2$ and $4.0556\ell_B^2$
at $\zeta=0$, which are very close to these
values. This agreement reflects the small
overlap between LLL angular-momentum orbitals
centered at neighboring enlarged-lattice
sites, so that orthogonalization has only a
small effect on their quadratic spreads.

At $\zeta=1$, the two Wannier functions
develop markedly different spatial structures.
The probability density of $W_0$ becomes
sharply concentrated at the $C_{6z}$ center,
whereas that of $W_1$ is strongly concentrated
near the vertices of the hexagonal enlarged
unit cell. In particular, the Wannier function
of $W_1$ retains a zero at $\mathbf r=0$,
as required by its construction.

Figure~\ref{fig:Wannier_B099_zeta_sweep}(b)
shows the quadratic Wannier spreads
$\Omega_{W_0}$ and $\Omega_{W_1}$ as functions
of $\zeta$, together with their corresponding
sBZ-averaged metric traces.
As the modulation increases from $\zeta=0$
to $\zeta=1$, the spread of $W_0$ decreases
from $2.0006\ell_B^2$ to $1.1805\ell_B^2$,
while that of $W_1$ increases from
$4.0556\ell_B^2$ to $11.4574\ell_B^2$.
Thus, the same modulation that enhances the
localization of $W_0$ substantially broadens
the Wannier function of $W_1$.
Note also that the sBZ averaged metric trace closely follow the Wannier spread for $W_0$, the Wannier spread being slight larger than the averaged metric trace for all $\zeta$. For the $W_1$ the situation is different.
Although the averaged metric trace exhibit
the same qualitative trend, the increase
in $\Omega_{W_1}$ with increasing $\zeta$ is considerably larger than corresponding average metric trace.
At $\zeta=1$, the difference
$\Omega_{W_1}-
\langle\operatorname{tr}g^{(1)}\rangle_{\mathrm{sBZ}}$
is approximately $5.4832\ell_B^2$, compared
with only $0.0413\ell_B^2$ for $W_0$.
As established in
Eq.~\eqref{eq:modulated_spread_phase_optimality},
the phases used in constructing these bands
already minimize their individual Wannier
spreads. The nonzero differences between
the spreads and averaged metric traces
therefore cannot be removed by further
within-band phase optimization. Also, note that the real-space panels of
Fig.~\ref{fig:Wannier_B099_endpoints}
display the Wannier densities within one
enlarged unit cell, whereas the spreads in
Fig.~\ref{fig:Wannier_B099_zeta_sweep}(b)
are evaluated using the full Wannier functions.
Weak probability-density tails outside the
displayed region can therefore make appreciable
contributions to the quadratic spreads.

We can also compare the numerical spread
responses with the local LLL calculation
in Eq.~\eqref{eq:modulated_local_width_slopes}.
Using the complete set of Fourier coefficients $w_\mathbf{G}$,
the approximate analytical expression in Eq.~\eqref{eq:modulated_local_width_slopes} predicts initial slopes
$(-1.148,+1.887)\ell_B^2$ for
the $m=0$ and $m=1$ orbitals, respectively.
The corresponding numerical slopes of the
Wannier spreads are
$(-1.142,+1.856)\ell_B^2$ for $(W_0,W_1)$,
in agreement within approximately $0.6\%$
and $1.6\%$.
The local angular-momentum orbitals therefore
provide an accurate description of the initial
spread response, even though the Wannier
functions develop considerably different
spatial structures at strong modulation.
The close agreement also shows that the initial
Wannier-spread response is governed predominantly
by the first reciprocal-lattice harmonic, despite
the substantial higher harmonics required to
describe the strongly modulated real-space profile; as we explained above, this is due to the Gaussian suppression of the higher harmonics.

Finally, we examine how the localization depends
on the chosen position $\mathbf r_0$.
For $\zeta=1$, the sixfold rotation center
$\mathbf r_0=0$ minimizes
$\langle\operatorname{tr}g^{(0)}\rangle_{\mathrm{sBZ}}$
within the numerically examined positions,
and is a local minimum of $\Omega_{W_0}$.
However, the same position is a local maximum
of $\Omega_{W_1}$ with respect to variations
of $\mathbf r_0$.
Thus, choosing $\mathbf r_0=0$ preserves
$C_{6z}$ symmetry and favors localization
of $W_0$, but does not simultaneously minimize
the individual spread of $W_1$.

\section{Rotation eigenvalues of the Wannier bands in the $C_{6z}$ symmetric case for $N=3$}
\label{sec:Wannier_rotation_symmetry}

We now discuss the rotation symmetries of $W_0$, $W_1$,
and $C_{\mathrm{id}}$ for the $C_{6z}$-symmetric
$\sqrt{3}\times\sqrt{3}$ enlarged unit cell.
Although the absolute rotation eigenvalues depend
on the microscopic orbital and spin content of the
original ideal band, their relative values are fixed
by our construction.

Let $\xi$ denote the $C_{6z}$ eigenvalue of
$|\mathbf0,\hat h_0\rangle$,
\begin{equation}
    C_{6z}|\mathbf0,\hat h_0\rangle
    =\xi|\mathbf0,\hat h_0\rangle.
\end{equation}
Since the projector onto the folded parent band
commutes with the rotation at invariant momenta,
the $C_{6z}$ eigenvalue of $W_0$ at
$\tilde\Gamma$ is $\xi$.
On the other hand, the first holomorphic derivative
transforms with an additional angular factor
$e^{-i\pi/3}$.
Consequently, $W_1$ has $C_{6z}$ eigenvalue
$\xi e^{-i\pi/3}$ at $\tilde\Gamma$.
The corresponding $C_{3z}$ eigenvalues at
$\tilde K$ and $\tilde K'$ are $\xi^2$ and
$\xi^2e^{-2i\pi/3}$ for $W_0$ and $W_1$,
respectively.

The rotation eigenvalues of $C_{\mathrm{id}}$
can be determined from the folded momentum states.
At $\tilde\Gamma$, the three original momenta
are $\Gamma,K,K'$.
As established in
Eq.~\eqref{eq:lll_gamma_zero},
the original LLL wavefunction at $\Gamma$
vanishes at $\mathbf r=0$.
The construction then gives
$W_1(\tilde\Gamma)=\psi_\Gamma$ up to a phase,
while $W_0(\tilde\Gamma)$ and
$C_{\mathrm{id}}(\tilde\Gamma)$ span the
remaining $K,K'$ subspace.
Since $C_{6z}$ exchanges the original
$K$ and $K'$ momenta, its representation
within this two-dimensional subspace has
zero trace.
As $W_0$ has eigenvalue $\xi$, the
remaining eigenvalue must be $-\xi$.

At $\tilde K$ and $\tilde K'$, the $C_{3z}$
rotation cyclically permutes the three
original momenta within each folded subspace.
The trace of its representation in the
three-dimensional folded subspace therefore
vanishes.
Together with the $C_{3z}$ eigenvalues
of $W_0$ and $W_1$ established above,
this fixes the eigenvalue of $C_{\mathrm{id}}$
to be $\xi^2e^{+2i\pi/3}$.
The resulting rotation eigenvalues are
summarized in Table~\ref{tab:Wannier_rotation_eigenvalues}.

\begin{table}[h]
\caption{
Rotation eigenvalues of $W_0$, $W_1$, and
$C_{\mathrm{id}}$ at the high-symmetry momenta
of the sBZ. The overall factor $\xi$ depends
on the microscopic orbital and spin representation
of the original ideal band.
}
\label{tab:Wannier_rotation_eigenvalues}
\begin{ruledtabular}
\begin{tabular}{cccc}
Momentum & $W_0$ & $W_1$ & $C_{\mathrm{id}}$ \\
\hline
$\tilde\Gamma$ ($C_{6z}$)
& $\xi$
& $\xi e^{-i\pi/3}$
& $-\xi$ \\
$\tilde K,\tilde K'$ ($C_{3z}$)
& $\xi^2$
& $\xi^2e^{-2i\pi/3}$
& $\xi^2e^{+2i\pi/3}$
\end{tabular}
\end{ruledtabular}
\end{table}

These relative rotation eigenvalues are independent
of the modulation $h(\mathbf r)$, provided that
$C_{6z}$ symmetry is preserved.
In particular, all three bands transform according
to different rotation eigenvalues at
$\tilde\Gamma$, $\tilde K$, and $\tilde K'$.
Consequently, a rotation-symmetric one-body
Hamiltonian cannot mix these bands at those momenta,
although hybridization is generally allowed away
from the high-symmetry points.

\section{Projected interaction and Hartree--Fock theory}
\label{sec:projected_interaction_HF}

In the lowest Landau level (LLL), Maki and Zotos
constructed a variational Wigner-crystal wavefunction
by antisymmetrizing coherent states localized on a
triangular lattice~\cite{makizotos1983}.
The band $W_0$ constructed above generalizes this
approach to an ideal Chern band: its Wannier functions
form an orthonormal set of localized orbitals centered
at $\mathbf r_0+\tilde{\mathbf a}$, and completely
filling $W_0$ at $\nu=1/3$ gives a natural variational
wavefunction for the $\sqrt3\times\sqrt3$ CDW.
However, the spatial modulation $h_\zeta(\mathbf r)$
modifies both the Wannier functions and the interaction
projected into the ideal band. We therefore investigate
how the crystalline state and its energetics change
with the modulation, and whether the interaction favors
an occupied orbital different from $W_0$.

For the ordinary interaction and the $C_{6z}$-symmetric
HF solutions of the PH-symmetric Hamiltonian studied below, the self-consistent
occupied Hartree--Fock (HF) band is almost entirely contained
within $W_0\oplus W_1$, with only a small admixture
of $C_{\mathrm{id}}$. Nevertheless, the
interaction generates hopping between the $W_0$ and
$W_1$ Wannier orbitals, together with a difference between the
$W_0$ and $W_1$ diagonal energies. For the projected interaction
normal ordered with respect to the empty band, the
resulting hybridization lowers the energy of the CDW
and, in the ordinary-CDW regime, also reduces the
Wannier spread relative to that of $W_0$ alone.
For the PH-symmetric Hamiltonian, an
additional momentum-dependent one-body term changes
the relative orbital energies and, at sufficiently
strong modulation, induces a band inversion at
$\tilde\Gamma$. Together with the symmetry-allowed
$W_0$--$W_1$ hybridization, this inversion changes
the occupied rotation characters. We verify the
resulting Chern number using physical Bloch overlaps. These
results are established below by examining the HF wavefunctions,
their energetics, and their relation to the
analytically constructed bands.

\subsection{Projected interaction Hamiltonian normal ordered
with respect to the empty band}

We consider electrons interacting through a screened Coulomb
potential, projected into the ideal Chern band defined in
Eq.~\eqref{eq:ideal_wavefunction}. In the flat-band limit,
the projected interaction Hamiltonian is
\begin{equation}
\begin{aligned}
    \widehat H_{\mathrm{int}}
    =\frac{1}{2A}
    \sum_{\mathbf k_1,\mathbf k_2,\mathbf k_3,\mathbf k_4
    \in\mathrm{BZ}}
    \sum_{\mathbf q}
    &V(\mathbf q)
    \lambda_{\mathbf q}(\mathbf k_1,\mathbf k_2)
    \lambda_{-\mathbf q}(\mathbf k_3,\mathbf k_4)
    c^\dagger_{\mathbf k_1}
    c^\dagger_{\mathbf k_3}
    c_{\mathbf k_4}
    c_{\mathbf k_2},
\end{aligned}
\label{eq:HF_projected_interaction}
\end{equation}
where $c^\dagger_{\mathbf k}$ creates an electron in the
original ideal-band state $|\psi_{\mathbf k}\rangle$,
and $A$ is the total system area. The momenta
$\mathbf k_i$ belong to the original BZ, while
$\mathbf q$ runs over the allowed physical momentum
transfers on the finite torus. We take
\begin{equation}
    V(\mathbf q)
    =
    \frac{2\pi e^2}{\varepsilon|\mathbf q|}
    \tanh(d_s|\mathbf q|),
    \label{eq:HF_screened_interaction}
\end{equation}
where $\varepsilon$ is the dielectric constant and
$d_s$ is the screening length. The $\mathbf q=0$
value is defined by continuity,
$V(\mathbf0)=2\pi e^2d_s/\varepsilon$.

The form factor
$\lambda_{\mathbf q}(\mathbf k,\mathbf k')$
is given by Eq.~\eqref{eq:idealbandLLLFFrelation}.
In particular, the Fourier coefficients
$w_{\mathbf G}$ of $|h(\mathbf r)|^2$
enter the interaction through the full
momentum-dependent form factors, including
the normalization factors $\mathcal N_{\mathbf k}$.
We retain these factors without approximation
in the calculations below.

Equivalently, introducing the projected density
operator
\begin{equation}
    \widehat\rho_{\mathbf q}
    =
    \sum_{\mathbf k,\mathbf k'\in\mathrm{BZ}}
    \lambda_{\mathbf q}(\mathbf k,\mathbf k')
    c^\dagger_{\mathbf k}c_{\mathbf k'},
    \label{eq:HF_projected_density}
\end{equation}
the interaction can be written as
\begin{equation}
    \widehat H_{\mathrm{int}}
    =
    \frac{1}{2A}
    \sum_{\mathbf q}V(\mathbf q)
    :\widehat\rho_{\mathbf q}
     \widehat\rho_{-\mathbf q}:,
    \label{eq:HF_density_interaction}
\end{equation}
where the colons denote ordinary fermionic
normal ordering with respect to the empty band.
In particular, the $\mathbf q=0$ contribution is
$V(\mathbf0)N_e(N_e-1)/(2A)$, which is constant
at fixed particle number.

\subsection{Hartree--Fock approximation}

We now consider the $\sqrt3\times\sqrt3$
charge-density wave at filling $\nu=1/3$.
Within the Hartree--Fock (HF) approximation,
the many-body state is a Slater determinant
specified by its single-particle density matrix
\begin{equation}
    \gamma_{\mathbf k\mathbf k'}
    =
    \langle c^\dagger_{\mathbf k'}c_{\mathbf k}\rangle,
    \qquad
    \gamma^2=\gamma,
    \qquad
    \operatorname{Tr}\gamma=N_e.
    \label{eq:HF_density_matrix}
\end{equation}
For a Slater determinant, Wick's theorem gives
\begin{equation}
\begin{aligned}
    &\langle
    c^\dagger_{\mathbf k_1}
    c^\dagger_{\mathbf k_3}
    c_{\mathbf k_4}
    c_{\mathbf k_2}
    \rangle\\
    &\quad=
    \gamma_{\mathbf k_2\mathbf k_1}
    \gamma_{\mathbf k_4\mathbf k_3}
    -
    \gamma_{\mathbf k_4\mathbf k_1}
    \gamma_{\mathbf k_2\mathbf k_3}.
\end{aligned}
\end{equation}
The two terms are the Hartree and Fock contributions,
respectively.

We regard the form factors as matrices in the
original-band momentum basis,
$[\lambda_{\mathbf q}]_{\mathbf k\mathbf k'}
=\lambda_{\mathbf q}(\mathbf k,\mathbf k')$.
The expectation value of the projected density is
\begin{equation}
    \rho_{\mathbf q}[\gamma]
    =
    \operatorname{Tr}(\lambda_{\mathbf q}\gamma).
\end{equation}
Using Wick's theorem, the interaction energy of
the Slater determinant becomes
\begin{equation}
\begin{aligned}
    E_{\mathrm{int}}[\gamma]
    =
    \frac{1}{2A}\sum_{\mathbf q}V(\mathbf q)
    \Big[
    &\rho_{\mathbf q}[\gamma]
     \rho_{-\mathbf q}[\gamma]\\
    &-
    \operatorname{Tr}
    \left(
    \lambda_{\mathbf q}\gamma
    \lambda_{-\mathbf q}\gamma
    \right)
    \Big].
\end{aligned}
\label{eq:HF_energy_functional}
\end{equation}
The first term gives the electrostatic energy
of the charge distribution, while the second
is the exchange energy.

The HF single-particle Hamiltonian follows
by varying Eq.~\eqref{eq:HF_energy_functional}
with respect to $\gamma$:
\begin{equation}
    \delta E_{\mathrm{int}}
    =
    \operatorname{Tr}
    \left(h_{\mathrm{HF}}[\gamma]\,
    \delta\gamma\right),
\end{equation}
where
\begin{equation}
\begin{aligned}
    h_{\mathrm{HF}}[\gamma]
    =
    \frac{1}{A}\sum_{\mathbf q}V(\mathbf q)
    \Big[
    &\rho_{-\mathbf q}[\gamma]\lambda_{\mathbf q}\\
    &-\lambda_{\mathbf q}\gamma
     \lambda_{-\mathbf q}
    \Big].
\end{aligned}
\label{eq:HF_single_particle_hamiltonian}
\end{equation}
This expression includes both Hartree and
exchange contributions evaluated using the
same projected form factors as the original
interaction Hamiltonian.

For a $\sqrt3\times\sqrt3$ CDW, translation
symmetry is preserved only with respect to
the enlarged lattice. Consequently, the density
matrix is block diagonal in the reduced momentum
$\tilde{\mathbf k}$, while the three original
momenta $\mathbf k_\alpha
=\tilde{\mathbf k}+\mathbf Q_\alpha$,
$\alpha=0,1,2$, can mix.

At $\nu=1/3$, there is one electron per enlarged
unit cell. We therefore consider an occupied
single-particle state at every $\tilde{\mathbf k}$
of the form
\begin{equation}
    |\psi_{\mathrm{HF},\tilde{\mathbf k}}\rangle
    =
    \sum_{\alpha=0}^{2}
    v_\alpha^{\mathrm{HF}}(\tilde{\mathbf k})
    |\psi_{\mathbf k_\alpha}\rangle,
    \qquad
    \sum_{\alpha=0}^{2}
    |v_\alpha^{\mathrm{HF}}(\tilde{\mathbf k})|^2=1.
    \label{eq:HF_occupied_state}
\end{equation}
Its corresponding rank-one projector is
\begin{equation}
    P_{\mathrm{HF}}(\tilde{\mathbf k})
    =
    |\psi_{\mathrm{HF},\tilde{\mathbf k}}\rangle
    \langle\psi_{\mathrm{HF},\tilde{\mathbf k}}|.
    \label{eq:HF_occupied_projector}
\end{equation}
In the original momentum basis, the full density
matrix is thus
\begin{equation}
\begin{aligned}
    \gamma_{\mathbf k_\alpha,\mathbf k'_\beta}
    =
    \delta_{\tilde{\mathbf k},\tilde{\mathbf k}'}
    v_\alpha^{\mathrm{HF}}(\tilde{\mathbf k})
    \overline{
    v_\beta^{\mathrm{HF}}(\tilde{\mathbf k})
    }.
\end{aligned}
\label{eq:HF_folded_density_matrix}
\end{equation}

The HF Hamiltonian in
Eq.~\eqref{eq:HF_single_particle_hamiltonian}
therefore separates into $3\times3$ matrices
$h_{\mathrm{HF}}(\tilde{\mathbf k})$.
The occupied state is obtained by solving
\begin{equation}
    h_{\mathrm{HF}}(\tilde{\mathbf k})
    v^{\mathrm{HF}}(\tilde{\mathbf k})
    =
    \varepsilon_{\mathrm{HF}}(\tilde{\mathbf k})
    v^{\mathrm{HF}}(\tilde{\mathbf k}),
    \label{eq:HF_self_consistency}
\end{equation}
where $v^{\mathrm{HF}}$ is the normalized eigenvector
of the lowest HF eigenvalue. Since
$h_{\mathrm{HF}}$ itself depends on the occupied
projectors through Eq.~\eqref{eq:HF_single_particle_hamiltonian},
these equations must be solved self-consistently.

The energy of the resulting Slater determinant
is evaluated using the complete functional
in Eq.~\eqref{eq:HF_energy_functional},
rather than by summing the occupied HF eigenvalues.
In particular, for the purely interacting Hamiltonian,
\begin{equation}
    E_{\mathrm{int}}[\gamma]
    =
    \frac12\operatorname{Tr}
    \left(\gamma h_{\mathrm{HF}}[\gamma]\right),
    \label{eq:HF_energy_double_counting}
\end{equation}
where the factor $1/2$ removes the double counting
of the interaction energy.

\subsection{Particle--hole-symmetric Hamiltonian}
\label{subsec:HF_PH_reference}

In addition to the projected interaction
$\widehat H_{\mathrm{int}}$ normal ordered with respect to the empty band, we consider a
particle--hole (PH) symmetric Hamiltonian
defined using a half-filled reference density
matrix in the original ideal band,
$\gamma_{\mathrm{ref}}=\mathbb{1}/2$.
Here $\mathbb{1}$ denotes the projector onto
the complete original band, regarded as the
identity in its momentum basis. The reference
is a translation-invariant Gaussian contraction,
not a particular half-filled Slater determinant.

The HF Hamiltonian evaluated for the completely filled
original band is diagonal in momentum,
\begin{equation}
    [h_{\mathrm{HF}}[\mathbb{1}]]
    _{\mathbf k\mathbf k'}
    =
    \sigma_{\mathbf k}
    \delta_{\mathbf k,\mathbf k'}.
\end{equation}
From Eq.~\eqref{eq:HF_single_particle_hamiltonian},
\begin{equation}
\begin{aligned}
    \sigma_{\mathbf k}
    =
    \frac{1}{A}\sum_{\mathbf q}V(\mathbf q)
    \Big[
    &\lambda_{\mathbf q}(\mathbf k,\mathbf k)
    \sum_{\mathbf p}
    \lambda_{-\mathbf q}(\mathbf p,\mathbf p)\\
    &-
    \sum_{\mathbf p}
    |\lambda_{\mathbf q}(\mathbf k,\mathbf p)|^2
    \Big].
\end{aligned}
\label{eq:HF_filled_band_self_energy}
\end{equation}
The two contributions correspond to the
Hartree and exchange contributions from the filled band.
Importantly, $\sigma_{\mathbf k}$ is generally
momentum dependent because the projected
form factors are not those of a uniform LLL.

Normal ordering relative to the half-filled
reference gives the Hamiltonian
\begin{equation}
    \widehat H^{\mathrm{PH}}_{\mathrm{int}}
    =
    \widehat H_{\mathrm{int}}
    -
    \frac12\sum_{\mathbf k}
    \sigma_{\mathbf k}
    c^\dagger_{\mathbf k}c_{\mathbf k}
    +
    \frac14 E_{\mathrm{full}},
    \label{eq:HF_PH_Hamiltonian}
\end{equation}
where $E_{\mathrm{full}}$ is the interaction
energy of the completely filled original band,
\begin{equation}
    E_{\mathrm{full}}
    =
    E_{\mathrm{int}}[\mathbb{1}]
    =
    \frac12\sum_{\mathbf k}\sigma_{\mathbf k}.
\end{equation}
The last term fixes an additive energy constant.
Equation~\eqref{eq:HF_PH_Hamiltonian} is an exact
operator relation for the projected Hamiltonian.

Consequently, the PH-symmetric Hamiltonian is
equivalent to the ordinary projected interaction
supplemented by the one-body dispersion
\begin{equation}
    \epsilon(\mathbf k)
    =
    -\frac12\sigma_{\mathbf k},
    \label{eq:HF_PH_dispersion}
\end{equation}
with the original-band wavefunctions and form
factors held fixed. The corresponding HF energy
functional is
\begin{equation}
\begin{aligned}
    E^{\mathrm{PH}}_{\mathrm{int}}[\gamma]
    =
    E_{\mathrm{int}}[\gamma]
    -\frac12\sum_{\mathbf k}
    \sigma_{\mathbf k}\gamma_{\mathbf k\mathbf k}
    +\frac14 E_{\mathrm{full}},
\end{aligned}
\label{eq:HF_PH_energy_functional}
\end{equation}
and its self-consistent single-particle Hamiltonian
is
\begin{equation}
    h_{\mathrm{HF}}^{\mathrm{PH}}[\gamma]
    =
    h_{\mathrm{HF}}
    \left[\gamma-\frac12\mathbb{1}\right].
    \label{eq:HF_PH_self_consistency}
\end{equation}
The last equality follows because
$h_{\mathrm{HF}}[\gamma]$ is linear in
$\gamma$. The PH-symmetric energy functional satisfies
$E^{\mathrm{PH}}_{\mathrm{int}}[\mathbb{1}-\gamma]
=E^{\mathrm{PH}}_{\mathrm{int}}[\gamma]$.

We emphasize that
$\widehat H_{\mathrm{int}}$ and
$\widehat H^{\mathrm{PH}}_{\mathrm{int}}$ represent different
Hamiltonians when the one-body term in
Eq.~\eqref{eq:HF_PH_dispersion} is retained.
Their HF solutions and many-body spectra
therefore need not coincide.
For the modulation path in
Eq.~\eqref{eq:modulated_profile_path},
both the interaction matrix elements and
$\sigma_{\mathbf k}$ are evaluated using the
form factors at the corresponding value of
$\zeta$.

\subsection{Hartree--Fock occupied band in the $W_0$, $W_1$, and $C_{\mathrm{id}}$ band basis}
\label{subsec:HF_orbital_decomposition}

We now examine how the self-consistent HF states are
related to the analytically constructed bands $W_0$,
$W_1$, and $C_{\mathrm{id}}$. For the threefold-folded
band, these form a complete orthonormal basis at each
$\tilde{\mathbf k}$, as established in
Eq.~\eqref{eq:folded_band_decomposition}.
The occupied HF state in
Eq.~\eqref{eq:HF_occupied_state} can therefore be written as
\begin{equation}
\begin{aligned}
|\psi_{\mathrm{HF},\tilde{\mathbf k}}\rangle
={}&
a(\tilde{\mathbf k})|W_0(\tilde{\mathbf k})\rangle\\
&+b(\tilde{\mathbf k})|W_1(\tilde{\mathbf k})\rangle\\
&+c(\tilde{\mathbf k})|C_{\mathrm{id}}(\tilde{\mathbf k})\rangle,
\end{aligned}
\label{eq:HF_Wannier_decomposition}
\end{equation}
with $|a|^2+|b|^2+|c|^2=1$.

The overlap of the occupied HF state with $W_0$ is
\begin{equation}
F_0(\tilde{\mathbf k})
=
\operatorname{Tr}
\left[
P_{\mathrm{HF}}(\tilde{\mathbf k})
P_0(\tilde{\mathbf k})
\right]
=
|a(\tilde{\mathbf k})|^2.
\label{eq:HF_W0_fidelity}
\end{equation}
Similarly, its total weight in $W_0\oplus W_1$ is
\begin{equation}
\begin{aligned}
F_{01}(\tilde{\mathbf k})
&=
\operatorname{Tr}
\left[
P_{\mathrm{HF}}(\tilde{\mathbf k})
\left(P_0(\tilde{\mathbf k})+
P_1(\tilde{\mathbf k})\right)
\right]\\
&=|a(\tilde{\mathbf k})|^2+
|b(\tilde{\mathbf k})|^2\\
&=1-|c(\tilde{\mathbf k})|^2.
\end{aligned}
\label{eq:HF_W01_fidelity}
\end{equation}
These quantities directly measure how accurately the
HF wavefunction is described by the analytical bands,
without requiring a choice of phase for the HF eigenstate.

When $F_{01}(\tilde{\mathbf k})>0$, the normalized
projection of the HF state into the two trivial bands is
\begin{equation}
\begin{aligned}
|\psi_{\mathrm{HF},\tilde{\mathbf k}}^{(01)}\rangle
&=
\frac{
\left[P_0(\tilde{\mathbf k})+
P_1(\tilde{\mathbf k})\right]
|\psi_{\mathrm{HF},\tilde{\mathbf k}}\rangle}
{\sqrt{F_{01}(\tilde{\mathbf k})}}\\
&=
\frac{
a(\tilde{\mathbf k})|W_0(\tilde{\mathbf k})\rangle+
b(\tilde{\mathbf k})|W_1(\tilde{\mathbf k})\rangle}
{\sqrt{|a|^2+|b|^2}}.
\end{aligned}
\label{eq:HF_projected_W01_state}
\end{equation}
If $F_{01}$ remains nonzero throughout the sBZ,
the projection can be performed continuously without
changing the Chern number of the occupied band.
To see this, consider the interpolation
\begin{equation}
|\psi_s\rangle
=
\frac{
\left[P_0+P_1+(1-s)P_{\mathrm{id}}\right]
|\psi_{\mathrm{HF}}\rangle}
{\sqrt{F_{01}+(1-s)^2(1-F_{01})}},
\qquad 0\leq s\leq1,
\label{eq:HF_W01_continuous_projection}
\end{equation}
at each momentum. Its norm never vanishes if
$F_{01}>0$. Thus the occupied HF band and its
projection into $W_0\oplus W_1$ have the same
Chern number, even though $W_0$ and $W_1$
individually have zero Chern number.

For the numerical calculations, we use the modulation in
Eq.~\eqref{eq:modulated_profile_path} with the coefficients
$w_{\mathbf G}$ in Table~\ref{tab:modulation_coefficients}.
This is the same modulation used for the metric trace and Berry
curvature in Figs.~\ref{fig:modulation_profile},
\ref{fig:Wannier_B099_endpoints}, and
\ref{fig:Wannier_B099_zeta_sweep}.
We take $\nu=1/3$ and $d_s=2\ell_B$, and measure energies in
$V_0=e^2/(\varepsilon\ell_B)$.
We solve the full $3\times3$ HF problem at each reduced momentum,
then evaluate $F_0$ and $F_{01}$ from the occupied band.
For $\widehat H_{\mathrm{int}}^{\mathrm{PH}}$, we first restrict
the density matrix to preserve $C_{6z}$ about $\mathbf r_0=0$;
solutions that break this symmetry are discussed separately in
Subsec.~\ref{subsec:SI_HF_rotation_breaking}.

\begin{figure}[t]
\centering
\subfloat[Ordinary HF]{\includegraphics[width=0.47\linewidth]{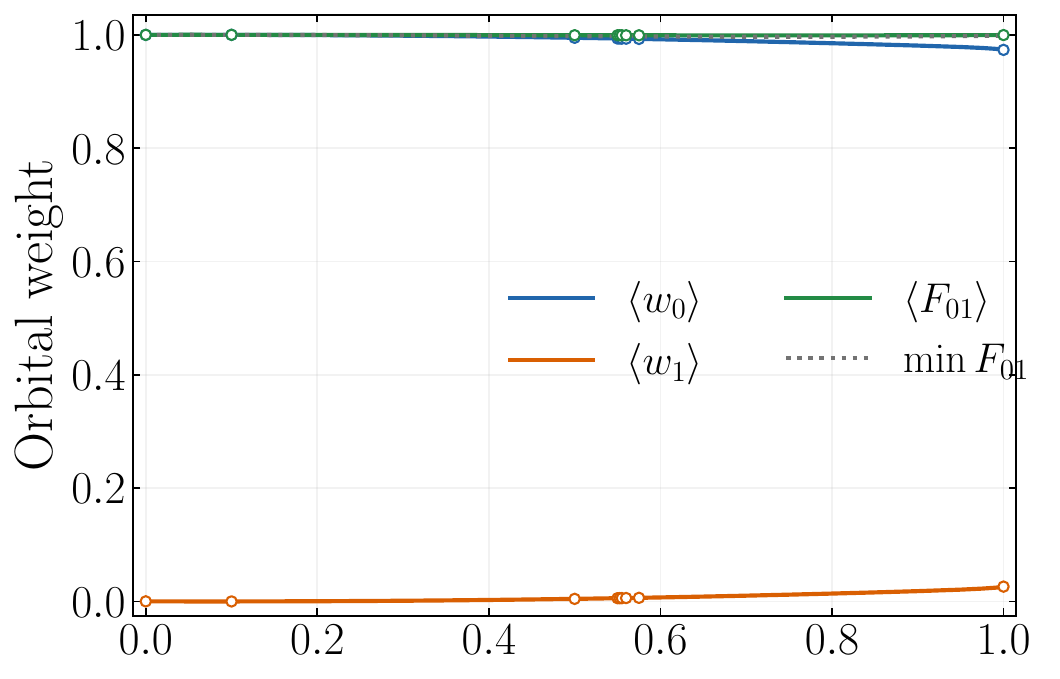}}
\hfill
\subfloat[PH-symmetric case ($C_{6z}$ HF)]{\includegraphics[width=0.47\linewidth]{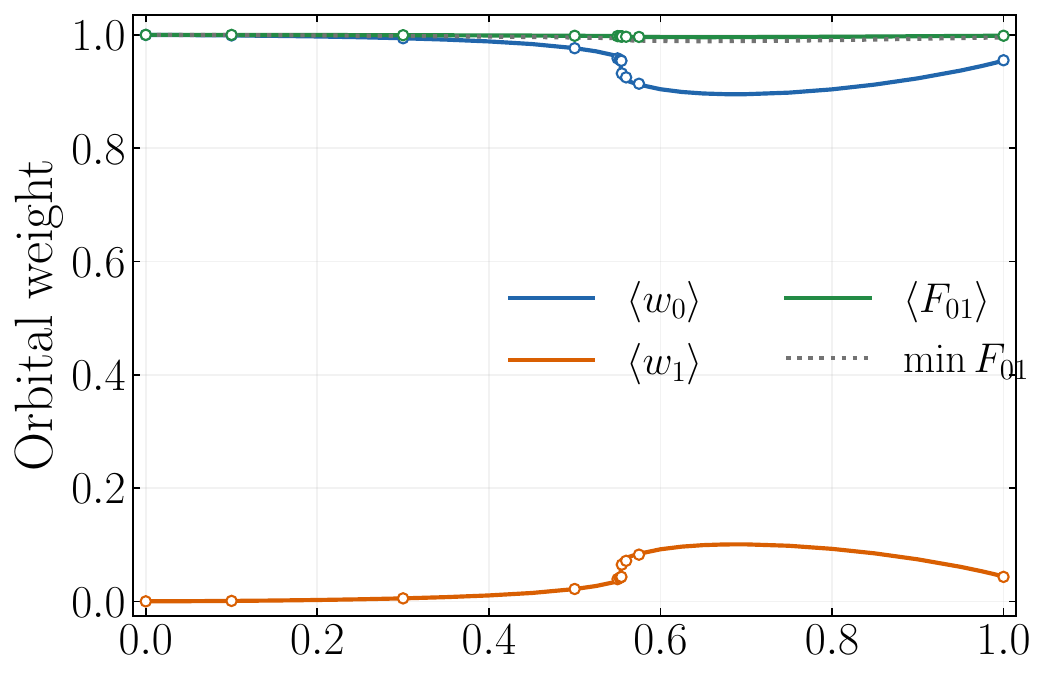}}\\
\subfloat[Ordinary HF, $\zeta=1$]{\includegraphics[width=0.43\linewidth]{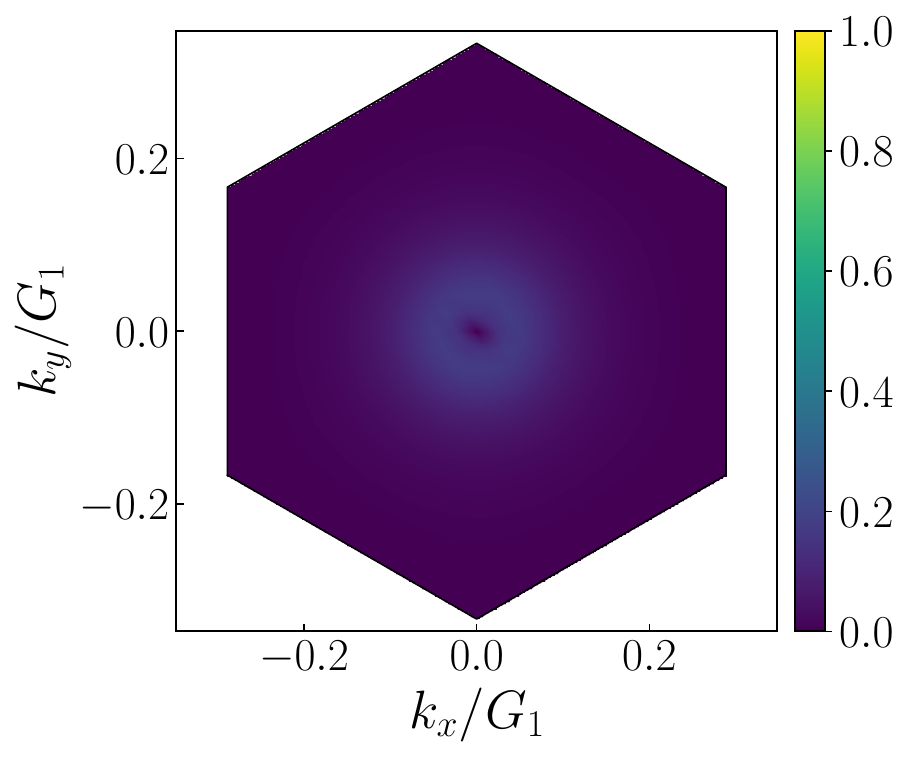}}
\hfill
\subfloat[PH-symmetric case, $\zeta=1$]{\includegraphics[width=0.43\linewidth]{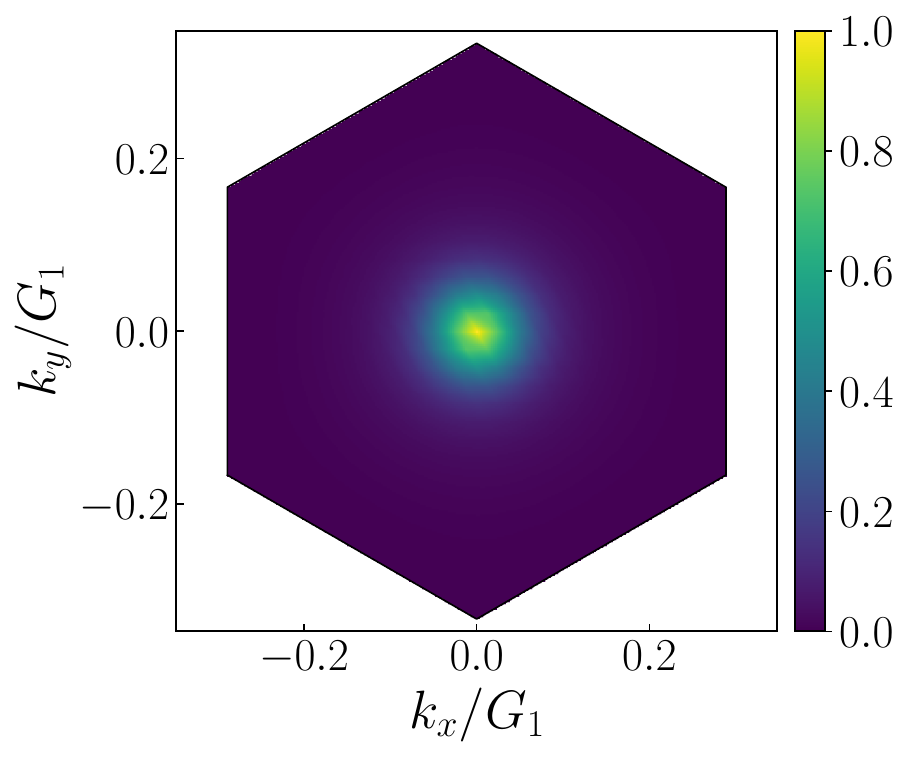}}
\caption{Occupied HF band for the modulation in
Eq.~\eqref{eq:modulated_profile_path} and Table~\ref{tab:modulation_coefficients}.
(a,b) Mean weights in $W_0$ and $W_1$, together with the mean
and minimum $F_{01}$ in Eq.~\eqref{eq:HF_W01_fidelity}.
The plotted $w_0,w_1$ denote $|a|^2,|b|^2$.
Curves use a $12\times12$ reduced-momentum mesh for HF;
open markers use independent $24\times24$ calculations.
(c,d) $W_1$ weights at $\zeta=1$ from the $24\times24$ solutions,
on the same linear scale. The hexagons are the sBZ and $G_1$ is
the shortest original reciprocal-vector magnitude.
Interpolation is used only to display the maps.
The PH state has unit $W_1$ weight at $\tilde\Gamma$, despite
its small sBZ-averaged $W_1$ weight.}
\label{fig:SI_HF_orbital_content}
\end{figure}

Figure~\ref{fig:SI_HF_orbital_content} shows that
$W_0\oplus W_1$ describes the occupied band remarkably well for
both Hamiltonians. The agreement makes it possible to understand
their different HF states using the same two analytically
constructed bands. For $\widehat H_{\mathrm{int}}$, the occupied
band is a smooth admixture of $W_1$ into $W_0$ and has Chern number
zero. For $\widehat H_{\mathrm{int}}^{\mathrm{PH}}$ at large
$\zeta$, the average $W_0$ weight is still close to one, but the
occupied state at $\tilde\Gamma$ is entirely $W_1$.
As we show below, this difference at $\tilde\Gamma$ accompanies
an occupied Chern number $+1$, even though $W_0$ and $W_1$
individually have zero Chern number.
Thus the small weight outside $W_0\oplus W_1$ does not require
the HF band itself to be topologically trivial.

At $\zeta=1$, independent $24\times24$ calculations give
\begin{equation}
\begin{array}{c|ccc|c}
 &\langle |a|^2\rangle&\langle |b|^2\rangle
 &\langle |c|^2\rangle&\min_{\tilde{\mathbf k}}F_{01}\\ \hline
\widehat H_{\mathrm{int}}&0.97344&0.02616&0.000403&0.99857\\
\widehat H_{\mathrm{int}}^{\mathrm{PH}}\ (C_{6z})
 &0.95509&0.04334&0.001565&0.99545
\end{array}
\label{eq:SI_HF_endpoint_weights}
\end{equation}
The averages are over the sBZ, while the last column gives the
smallest sampled weight in $W_0\oplus W_1$.
The momentum maps in Fig.~\ref{fig:SI_HF_orbital_content}(c,d)
resolve the different $\tilde\Gamma$ occupations that are largely
hidden by these averages. Throughout the sampled symmetric PH
solutions, the average $C_{\mathrm{id}}$ weight is at most
$0.414\%$ and $F_{01}$ is at least $0.9888$ at every sampled
momentum. The two-band description is therefore accurate
numerically; $C_{\mathrm{id}}$ has not been excluded from HF.
At $\zeta=0$, the parent band is the uniform LLL, whose projected
interaction is particle--hole symmetric up to a constant at fixed
particle number. Here $\sigma_{\mathbf k}$ is independent of
momentum, so the additional one-body term only shifts the energies in
that particle-number sector. The two Hamiltonians therefore have
the same occupied HF projector for a given CDW translation.

\subsubsection{Rotation symmetry and $W_0$--$W_1$ hybridization.}

We next consider the mixing between $W_0$ and $W_1$
in a $C_{6z}$-symmetric HF solution.
The rotation eigenvalues derived in
Sec.~\ref{sec:Wannier_rotation_symmetry} show that
these two bands have different angular characters.
At $\tilde\Gamma$, their $C_{6z}$ eigenvalues differ
by $e^{-i\pi/3}$; at $\tilde K$ and $\tilde K'$,
their $C_{3z}$ eigenvalues differ by
$e^{-2i\pi/3}$.
Consequently, a rotation-symmetric HF Hamiltonian
cannot mix $W_0$ and $W_1$ at these momenta.

Away from the high-symmetry points, the mixing
is generally nonzero. With the phases fixed by the normalized
projected states in Eqs.~\eqref{eq:W0_definition}
and~\eqref{eq:W1_definition}, the ratio
\begin{equation}
r(\tilde{\mathbf k})
=
\frac{b(\tilde{\mathbf k})}
{a(\tilde{\mathbf k})}
\label{eq:HF_W01_mixing_ratio}
\end{equation}
is independent of the overall phase of the HF
eigenstate wherever $a(\tilde{\mathbf k})\neq0$.
Under the active $C_{6z}$ rotation, it satisfies
\begin{equation}
r(C_{6z}\tilde{\mathbf k})
=
e^{-i\pi/3}r(\tilde{\mathbf k}).
\label{eq:HF_W01_rotation_constraint}
\end{equation}
The same relation holds for the off-diagonal
matrix element
\begin{equation}
h_{10}(\tilde{\mathbf k})
=
\langle W_1(\tilde{\mathbf k})|
h_{\mathrm{HF}}^{\mathrm{PH}}[\gamma]
|W_0(\tilde{\mathbf k})\rangle,
\label{eq:HF_W01_offdiagonal}
\end{equation}
which obeys
$h_{10}(C_{6z}\tilde{\mathbf k})
=e^{-i\pi/3}h_{10}(\tilde{\mathbf k})$.
For the ordinary projected interaction,
$h_{\mathrm{HF}}^{\mathrm{PH}}$ is replaced by
$h_{\mathrm{HF}}$.

The momentum dependence of $h_{10}$ can also
be understood in the localized Wannier basis.
Let $|W_{n,\tilde{\mathbf a}}\rangle$ denote
a Wannier function of band $W_n$ centered at
$\mathbf r_0+\tilde{\mathbf a}$.
The matrix element between the two bands is
\begin{equation}
t_{10}(\tilde{\mathbf a})
=
\langle W_{1,\mathbf0}|
h_{\mathrm{HF}}^{\mathrm{PH}}[\gamma]
|W_{0,\tilde{\mathbf a}}\rangle.
\label{eq:HF_W01_realspace_hopping}
\end{equation}
For $\tilde{\mathbf a}=0$, rotation symmetry gives
\begin{equation}
t_{10}(\mathbf0)
=
e^{i\pi/3}t_{10}(\mathbf0),
\end{equation}
and therefore
\begin{equation}
\boxed{t_{10}(\mathbf0)=0.}
\label{eq:HF_W01_onsite_zero}
\end{equation}
Thus $W_0$ and $W_1$ cannot hybridize at the same
Wannier center in a $C_{6z}$-symmetric state.
Their mixing arises from matrix elements between
different enlarged unit cells.

Let $\tilde{\mathbf a}_j=C_{6z}^j
\tilde{\mathbf a}_0$, $j=0,\ldots,5$, denote
the six nearest-neighbor vectors of the enlarged
lattice. Rotation symmetry requires
\begin{equation}
t_{10}(\tilde{\mathbf a}_j)
=
e^{-ij\pi/3}t_{10}(\tilde{\mathbf a}_0).
\end{equation}
The contribution of these six vectors to the
momentum-dependent mixing is consequently
proportional to
\begin{equation}
f_1(\tilde{\mathbf k})
=
\frac{1}{\sqrt6}
\sum_{j=0}^{5}
e^{-ij\pi/3}
e^{i\tilde{\mathbf k}\cdot\tilde{\mathbf a}_j},
\label{eq:HF_W01_first_harmonic}
\end{equation}
which satisfies
$f_1(C_{6z}\tilde{\mathbf k})
=e^{-i\pi/3}f_1(\tilde{\mathbf k})$.
Hopping to more distant enlarged-lattice sites produces
additional Fourier terms with the same rotation character.

When nearest-neighbor hopping dominates,
the off-diagonal HF matrix element is approximately
proportional to $f_1(\tilde{\mathbf k})$.
If the $W_0$ orbital is also lower in energy
and $|h_{10}|\ll h_{11}-h_{00}$, diagonalizing
$h_{\mathrm{HF}}\big|_{W_0\oplus W_1}$ (or its PH counterpart) gives
\begin{equation}
\frac{b(\tilde{\mathbf k})}{a(\tilde{\mathbf k})}
\simeq
-\frac{h_{10}(\tilde{\mathbf k})}
{h_{11}(\tilde{\mathbf k})-h_{00}(\tilde{\mathbf k})}.
\label{eq:HF_W01_weak_mixing}
\end{equation}
If $h_{11}(\tilde{\mathbf k})-h_{00}(\tilde{\mathbf k})$
varies weakly across the sBZ, this motivates the trial state
\begin{equation}
|\psi_{t,\tilde{\mathbf k}}\rangle
=
\frac{
|W_0(\tilde{\mathbf k})\rangle+
t f_1(\tilde{\mathbf k})|W_1(\tilde{\mathbf k})\rangle}
{\sqrt{1+|t f_1(\tilde{\mathbf k})|^2}},
\label{eq:HF_W01_variational_state}
\end{equation}
where $t$ is a complex variational parameter.
The momentum dependence $f_1$ is obtained from nearest-neighbor
$W_0$--$W_1$ hopping, with its angular dependence fixed by rotation.
We refer to Eq.~\eqref{eq:HF_W01_variational_state} as the trial
with nearest-neighbor mixing. Rotation symmetry also permits
hopping beyond nearest neighbors, so the accuracy of this
restriction must be checked against the HF matrix elements.

\begin{figure}[t]
\centering
\subfloat[Ordinary HF]{\includegraphics[width=0.47\linewidth]{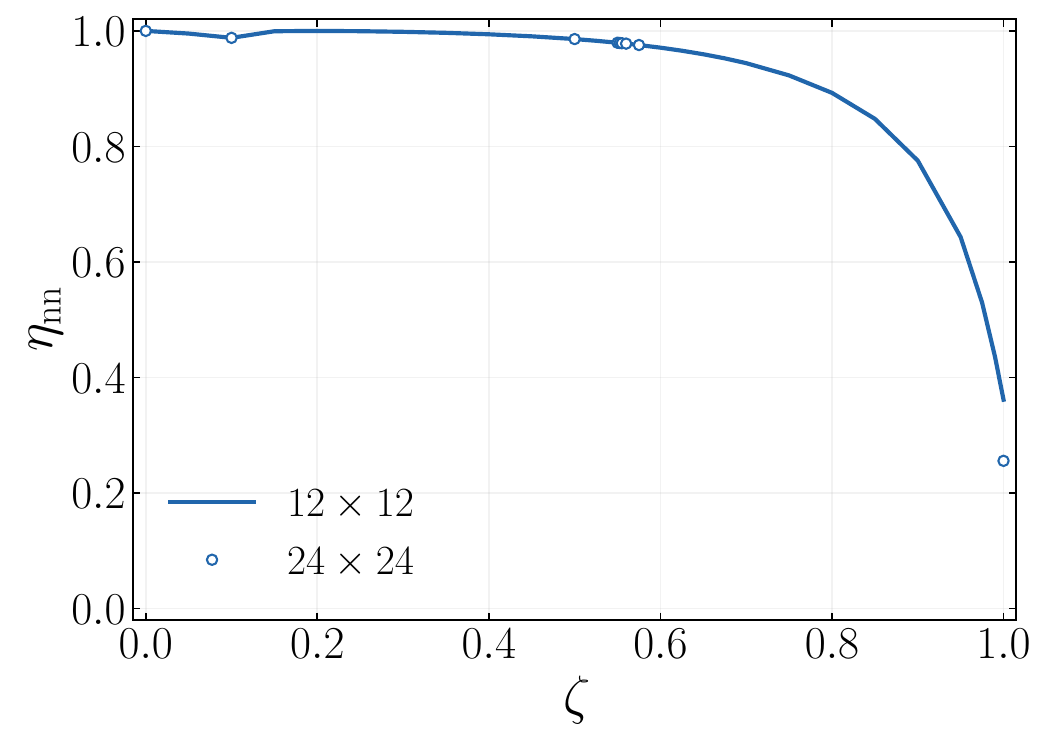}}
\hfill
\subfloat[PH-symmetric case ($C_{6z}$ HF)]{\includegraphics[width=0.47\linewidth]{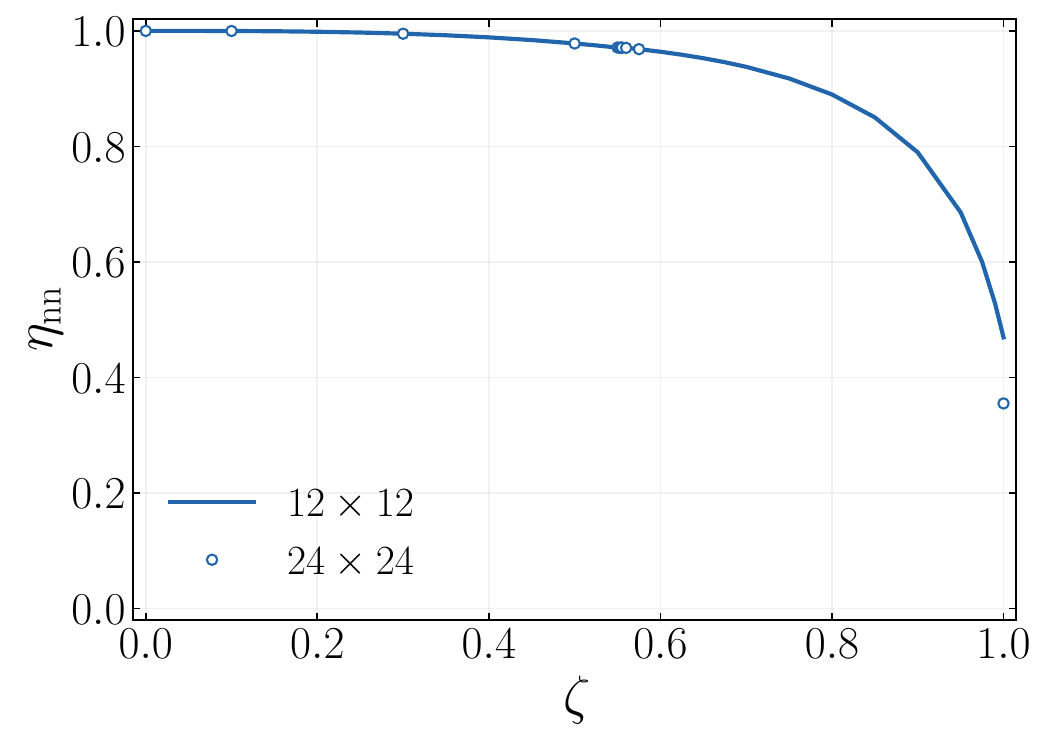}}
\caption{Nearest-neighbor weight $\eta_{\mathrm{nn}}$ defined in
Eq.~\eqref{eq:SI_HF_nearest_neighbor_weight} for the $W_0$--$W_1$
matrix elements.
The modulation is specified by Eq.~\eqref{eq:modulated_profile_path}
and Table~\ref{tab:modulation_coefficients}.
Curves use $12\times12$ HF calculations; open markers use
independent $24\times24$ calculations.
At $\zeta=1$, hopping beyond nearest neighbors carries most of the
weight in the Fourier expansion, although the occupied weight in $W_0\oplus W_1$
remains close to one in Fig.~\ref{fig:SI_HF_orbital_content}.}
\label{fig:SI_HF_hopping_shells}
\end{figure}

Figure~\ref{fig:SI_HF_hopping_shells} tests how much of
$h_{10}$ comes from nearest-neighbor hopping between the
$W_0$ and $W_1$ Wannier functions. We define
\begin{equation}
\eta_{\mathrm{nn}}
=\frac{\displaystyle\sum_{j=0}^5
 |t_{10}(\tilde{\mathbf a}_j)|^2}
 {\displaystyle\sum_{\tilde{\mathbf a}}
 |t_{10}(\tilde{\mathbf a})|^2}.
\label{eq:SI_HF_nearest_neighbor_weight}
\end{equation}
The numerator includes the six nearest-neighbor vectors of
the enlarged lattice; the denominator includes all enlarged-lattice
vectors, including $\tilde{\mathbf a}=0$.
Thus $\eta_{\mathrm{nn}}$ measures the weight of nearest-neighbor
matrix elements in the Fourier expansion of $h_{10}$.
Figure~\ref{fig:SI_HF_hopping_shells} plots this defined ratio;
it is distinct from the occupied-band weight $F_{01}$.
For symmetric PH HF on a $24\times24$ mesh, nearest-neighbor
hopping accounts for $99.98\%$ at $\zeta=0.1$ and $97.82\%$
at $\zeta=0.5$, but only $35.5\%$ at $\zeta=1$.
For ordinary HF at $\zeta=1$, the corresponding fraction is $25.5\%$.

At $\zeta=1$, these hopping fractions vary appreciably with mesh
size: the PH fraction is $46.9\%$ on $12\times12$ and $35.5\%$
on $24\times24$, while the ordinary fraction is $36.1\%$ and
$25.5\%$, respectively.
In contrast, the mean occupied weight in $W_0\oplus W_1$ is
nearly unchanged between these meshes, as shown in
Fig.~\ref{fig:SI_HF_orbital_content}.
The two observations concern different approximations.
The small $C_{\mathrm{id}}$ weight supports retaining $W_0$ and
$W_1$ to describe the occupied band, but it does not justify
keeping only nearest-neighbor matrix elements between their
Wannier functions. Hopping over larger distances is needed to
describe $h_{10}$ accurately at $\zeta=1$.

\subsubsection{Small admixture of $C_{\mathrm{id}}$.}

Figure~\ref{fig:SI_HF_orbital_content} shows that the
occupied HF band has very little weight in
$C_{\mathrm{id}}$, even when $W_0$ and $W_1$ are
substantially mixed. We first discuss how this
behavior is related to the construction of the
three bands and their rotation symmetries.
A more detailed explanation of the small
$C_{\mathrm{id}}$ occupation in the sharp-modulation
limit is given in
Subsec.~\ref{subsec:sharp_peak_Cid}.

Recall that $W_0$ maximizes the wavefunction
amplitude at the chosen position $\mathbf r_0$,
while $W_1$ maximizes the first holomorphic
derivative within the subspace orthogonal to
$W_0$. By construction, every wavefunction in
$C_{\mathrm{id}}$ has both its value and first
holomorphic derivative vanishing at $\mathbf r_0$.
Consequently, $W_0$ and $W_1$ describe the
leading local orbital contributions near the
density maxima. However, the double zero of
$C_{\mathrm{id}}$ does not by itself imply a
small HF occupation. In particular, the HF
Hamiltonian also contains nonlocal exchange
interactions, whose matrix elements cannot
be inferred from the wavefunction zeros alone.

To see what determines the $C_{\mathrm{id}}$
occupation, consider the decomposition of the
occupied HF state in
Eq.~\eqref{eq:HF_Wannier_decomposition}.
For either the ordinary or PH-symmetric
Hamiltonian, let
$h_{nm}(\tilde{\mathbf k})$ denote the matrix
elements of the corresponding self-consistent
HF Hamiltonian in the
$(W_0,W_1,C_{\mathrm{id}})$ basis, and let
$\varepsilon_{\mathrm{HF}}(\tilde{\mathbf k})$
be its occupied eigenvalue.
Projecting the eigenvalue equation onto
$C_{\mathrm{id}}$ gives
\begin{equation}
c(\tilde{\mathbf k})
=
-\frac{
h_{\mathrm{id},0}(\tilde{\mathbf k})
a(\tilde{\mathbf k})
+
h_{\mathrm{id},1}(\tilde{\mathbf k})
b(\tilde{\mathbf k})
}{
h_{\mathrm{id},\mathrm{id}}(\tilde{\mathbf k})
-\varepsilon_{\mathrm{HF}}(\tilde{\mathbf k})
},
\label{eq:HF_Cid_amplitude_identity}
\end{equation}
provided the denominator is nonzero.
Thus the $C_{\mathrm{id}}$ weight depends on
its coupling to the occupied $W_0/W_1$
combination and the corresponding energy
separation, rather than on its diagonal
HF energy alone.

Rotation symmetry constrains these couplings
near $\tilde\Gamma$. From
Table~\ref{tab:Wannier_rotation_eigenvalues},
the $C_{6z}$ eigenvalues of
$W_0$, $W_1$, and $C_{\mathrm{id}}$ at
$\tilde\Gamma$ are
$\xi$, $\xi e^{-i\pi/3}$, and $-\xi$,
respectively.
For a $C_{6z}$-symmetric HF solution,
writing
$\tilde{\mathbf k}=\tilde\Gamma+
\delta\tilde{\mathbf k}$, the lowest
symmetry-allowed orders are
\begin{equation}
\begin{aligned}
h_{10}&=O(|\delta\tilde{\mathbf k}|),\\
h_{\mathrm{id},1}
&=O(|\delta\tilde{\mathbf k}|^2),\\
h_{\mathrm{id},0}
&=O(|\delta\tilde{\mathbf k}|^3).
\end{aligned}
\label{eq:HF_Cid_rotation_orders}
\end{equation}
If the denominator in
Eq.~\eqref{eq:HF_Cid_amplitude_identity}
remains finite near $\tilde\Gamma$, these
constraints imply
$c=O(|\delta\tilde{\mathbf k}|^2)$
or smaller. They therefore explain why
substantial $W_0/W_1$ mixing can occur
near $\tilde\Gamma$ with little
$C_{\mathrm{id}}$ admixture.
The constraints apply to the symmetric
HF solutions, rather than the
rotation-breaking states discussed in
Subsec.~\ref{subsec:SI_HF_rotation_breaking}.

Away from the high-symmetry momenta,
however, rotation symmetry alone does
not suppress the coupling to
$C_{\mathrm{id}}$. In
Subsec.~\ref{subsec:sharp_peak_Cid},
we examine the ordinary HF Hamiltonian
generated by filling $W_0$ and show
that, as the modulation peaks become
narrow, the leading nonlocal Fock
coupling to $C_{\mathrm{id}}$ decreases
as $b^2\log(\ell_B/b)$, where $b$
is the peak width. The energy separation
from the occupied state remains finite,
giving a maximum $C_{\mathrm{id}}$
weight proportional to
$(b/\ell_B)^4\log^2(\ell_B/b)$.
This provides a quantitative explanation
for the suppression of $C_{\mathrm{id}}$
in that limit, beyond the local zero
structure and rotation constraints.
The result concerns the fixed filled-$W_0$
HF Hamiltonian; the small
$C_{\mathrm{id}}$ weight of the
self-consistent solutions at finite
modulation is established numerically
in Fig.~\ref{fig:SI_HF_orbital_content}.

\subsubsection{Chern bands within $W_0\oplus W_1$.}

The small $C_{\mathrm{id}}$ weight does not fix the occupied Chern
number. As we show in Subsec.~\ref{subsec:SI_HF_PH_inversion},
HF can select a Chern band within $W_0\oplus W_1$ for the
PH-symmetric Hamiltonian, even though both analytical bands are
trivial. It is therefore useful to distinguish a general occupied
band in this subspace from the nearest-neighbor mixing trial in
Eq.~\eqref{eq:HF_W01_variational_state}.
For any finite $t$, the coefficient of $W_0$ in that trial is
nonzero throughout the sBZ. Since $W_0$ and $W_1$ admit globally
smooth Bloch states, the displayed normalized combination also
provides a globally smooth Bloch state and has Chern number zero.

A Chern band within $W_0\oplus W_1$, in contrast, cannot have
nonzero projection onto $W_0$ at every momentum.
Its coefficient $a(\tilde{\mathbf k})$ must vanish somewhere,
so $r=b/a$ in Eq.~\eqref{eq:HF_W01_mixing_ratio} is not defined
globally. The occupied projector remains well defined.
For the symmetric PH solution at $\zeta=1$, $a$ vanishes at
$\tilde\Gamma$, where $W_1$ is occupied; $W_0$ remains occupied
at $\tilde K,\tilde K'$.
The fixed-$t$ trial cannot reproduce this occupation at
$\tilde\Gamma$, because $f_1(\tilde\Gamma)=0$.
Thus retaining the two analytical bands and restricting their
mixing to Eq.~\eqref{eq:HF_W01_variational_state} are different
approximations, with different possible Chern numbers.

\subsection{Orbital mixing in the sharp-modulation limit}
\label{sec:sharp_peak_HF}

We now examine why the ordinary charge-density wave (CDW)
at $\nu=1/3$ can lower its energy by mixing $W_0$ and $W_1$,
while its occupation of $C_{\mathrm{id}}$ remains very small.
The preceding sections constructed these three bands directly
from the ideal-band wavefunctions. Here we use that construction
to study a limit in which $|h(\mathbf r)|^2$ is concentrated
within narrow regions around the sixfold centers of the
\emph{primitive} unit cells. The $\sqrt3\times\sqrt3$ enlarged
cell contains three such maxima. We call their positions
$A$, $B$, and $C$, and choose $A=\mathbf r_0$ as the center
of the CDW. The spatial modulation itself still has the
periodicity of the primitive cell; the distinction between
$A$, $B$, and $C$ is made after folding.

We will first calculate the Hartree--Fock (HF) operator
in the state obtained by filling $W_0$. We then diagonalize
this \emph{fixed} operator to determine which additional
orbitals it favors. This calculation is simpler than solving
the self-consistent HF equations and allows us to identify
the separate effects of the local wavefunction zeros,
Hartree and Fock interactions, and the Coulomb repulsion
between different enlarged cells. Its eigenvectors should
not be confused with the occupied bands of a fully
self-consistent HF calculation. 

\subsubsection{The filled-$W_0$ state and the Gaussian width}
\label{subsec:sharp_peak_reference}

At one electron per enlarged cell, let
\begin{equation}
    |\Phi_{W_0}\rangle
    =\prod_{\tilde{\mathbf k}\in\mathrm{sBZ}}
      c^\dagger_{0,\tilde{\mathbf k}}|0\rangle,
    \qquad
    \mathcal P_0(\mathbf r,\mathbf r')
    =\sum_{\tilde{\mathbf p}\in\mathrm{sBZ}}
    W_0(\tilde{\mathbf p},\mathbf r)
    W_0^*(\tilde{\mathbf p},\mathbf r').
    \label{eq:sharp_filled_W0}
\end{equation}
The Bloch states in the sum are normalized over the full
finite system, as in the earlier sections of this SI.
We use $N_c$ for the number of enlarged cells, as defined
previously. When integrating a Bloch density or overlap
only over one enlarged cell below, we multiply the
integral by $N_c$, so that its three primitive-cell
probabilities sum to one. The local Gaussian states
used in the following subsection are already normalized
over their individual peaks.
For the ordinary interaction we use the same screened
Coulomb potential as in the main text,
\begin{equation}
 V(\mathbf q)=\frac{2\pi e^2}{\varepsilon|\mathbf q|}
             \tanh(|\mathbf q|d_s),\qquad
 d_s=2\ell_B,\qquad
 V_0=\frac{e^2}{\varepsilon\ell_B}.
 \label{eq:sharp_screened_coulomb}
\end{equation}
The potential generated by the filled-$W_0$ state is
\begin{align}
 V_H^{(0)}(\mathbf r)
 &=\int d^2r'\,V(\mathbf r-\mathbf r')
               \mathcal P_0(\mathbf r',\mathbf r'),
 \nonumber\\
 \Sigma_F^{(0)}(\mathbf r,\mathbf r')
 &=-V(\mathbf r-\mathbf r')\mathcal P_0(\mathbf r,\mathbf r').
 \label{eq:sharp_fock}
\end{align}
For $a,b\in\{0,1,C\}$, where $C$ in a matrix index denotes
$C_{\mathrm{id}}$, define
\begin{align}
 h^{H,(0)}_{ab}(\tilde{\mathbf k})
 &=\langle W_a(\tilde{\mathbf k})|
            V_H^{(0)}|W_b(\tilde{\mathbf k})\rangle,
 \nonumber\\
 h^{F,(0)}_{ab}(\tilde{\mathbf k})
 &=\langle W_a(\tilde{\mathbf k})|
            \Sigma_F^{(0)}|W_b(\tilde{\mathbf k})\rangle,
 \nonumber\\
 h^{(0)}_{ab}(\tilde{\mathbf k})
 &=h^{H,(0)}_{ab}(\tilde{\mathbf k})
   +h^{F,(0)}_{ab}(\tilde{\mathbf k}).
 \label{eq:sharp_HF_def}
\end{align}
The superscript $(0)$ means that the occupied projector
is always the one in Eq.~\eqref{eq:sharp_filled_W0}.
We do not update $\mathcal P_0$ when diagonalizing $h^{(0)}$.
The physical one-body dispersion of the original ideal
band is zero. The neutralizing background changes
$h^{(0)}$ by a scalar and therefore does not change
the orbital differences or off-diagonal matrix elements
considered below.

The endpoint modulation used in the main text is defined
by Eq.~\eqref{eq:modulated_profile_path}, with
$w_{G_1}=0.99$ and $|h_1(\mathbf r)|^2\geq10^{-3}$.
Its peak has a measured root-mean-square radius
$b_{\mathrm{ref}}=0.0706362\ell_B$ after subtracting
its uniform positive background. We introduce a
separate family of narrower peaks, at fixed $\zeta=1$;
\emph{decreasing $b$ is not the same operation as
changing $\zeta$}.
For a peak of width $b\ll\ell_B$, define normalized
local orbitals
\begin{equation}
 s_b(u)=\frac{e^{-|u|^2/(2b^2)}}{\sqrt\pi b},
 \qquad
 p_b(u)=\frac{u}{b}s_b(u),
 \qquad u=z-z_A.
 \label{eq:sharp_sp_orbitals}
\end{equation}
They obey
$\int d^2u\,|s_b|^2=\int d^2u\,|p_b|^2=1$
and $\int d^2u\,|u|^2|s_b|^2=b^2$.
These are the leading local forms of a nodeless
and a simple-zero wavefunction after multiplication
by the narrow $h(\mathbf r)$ profile. They do not replace
the full ideal-band wavefunctions in the numerical
calculations described below.

\begin{figure}[tbp]
 \centering
 \includegraphics[width=0.94\textwidth]
 {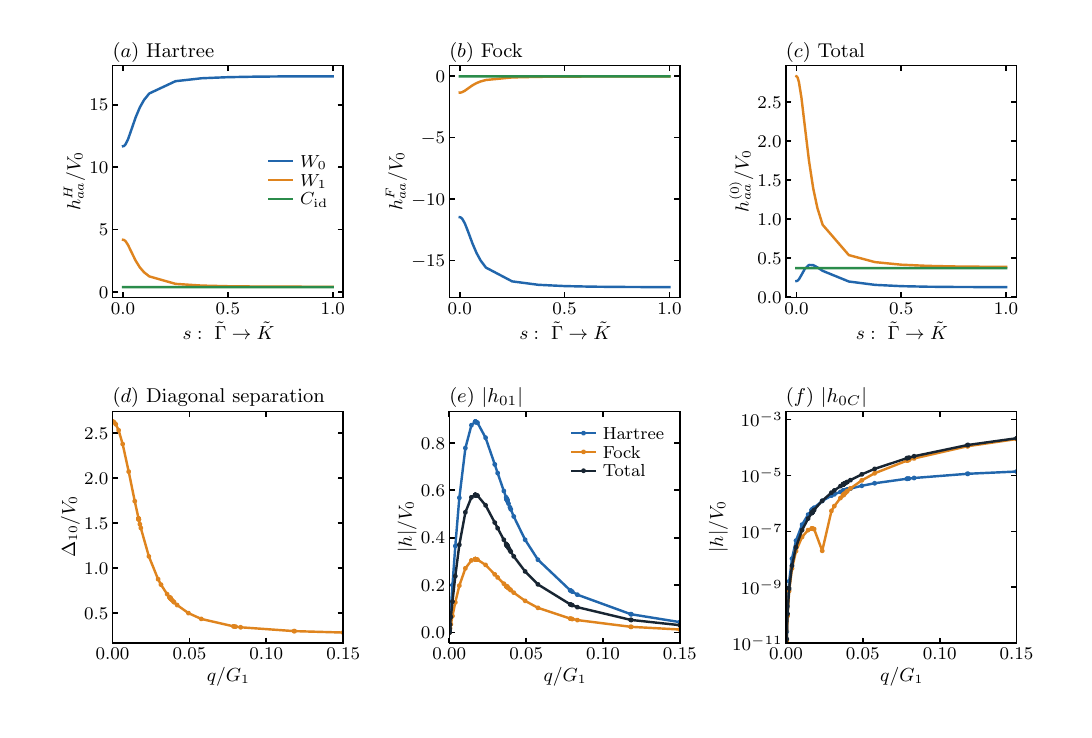}
 \caption{HF matrix elements generated by the filled-$W_0$
 state for the original $w_{G_1}=0.99$ modulation at
 $\zeta=1$. (a)--(c) Diagonal Hartree, Fock, and total
 energies of $W_0$, $W_1$, and $C_{\mathrm{id}}$ along
 $\tilde\Gamma\rightarrow\tilde K$.
 (d) $h_{11}^{(0)}-h_{00}^{(0)}$ near $\tilde\Gamma$.
 (e,f) Hartree, Fock, and total magnitudes of
 $h_{01}^{(0)}$ and $h_{0C}^{(0)}$.
 All energies are in units of $V_0$; the field is not
 self-consistently updated.}
 \label{fig:sharp_frozen_fields}
\end{figure}

The distinct Hartree and Fock contributions at the
reference width are shown in
Fig.~\ref{fig:sharp_frozen_fields}.
In particular, $h^{(0)}_{11}(\tilde\Gamma)$ is large,
but $h^{(0)}_{CC}(\tilde\Gamma)$ is much lower.
On the original $24\times24$ mesh we find
\begin{equation}
 \frac{(h^{(0)}_{00},h^{(0)}_{11},h^{(0)}_{CC})
       (\tilde\Gamma)}{V_0}
 \simeq(0.203,2.829,0.368).
 \label{eq:sharp_endpoint_diagonals}
\end{equation}
Thus, the very small occupation of $C_{\mathrm{id}}$
cannot be explained by claiming that its diagonal
HF energy is always larger than that of $W_1$.
We must also examine the mixing between the bands.

\subsubsection{The three folded wavefunctions near $\tilde\Gamma$}
\label{subsec:sharp_peak_three_states}

A wavefunction in the three-flux enlarged cell has
three zeros of its holomorphic factor, counted with
multiplicity. By construction, $W_1$ has a simple
zero at $A$ and $C_{\mathrm{id}}$ has at least a
double zero there. At $\tilde\Gamma$, the folded
parent states are $\psi_\Gamma,\psi_K,\psi_{K'}$.
The rotation argument in
Sec.~\ref{sec:Wannier_rotation_symmetry} shows that
$W_1(\tilde\Gamma)=\psi_\Gamma$ up to phase.
This state has a simple zero at each of $A,B,C$;
$C_{\mathrm{id}}(\tilde\Gamma)$ has a triple zero
at $A$. Thus the two bands respond differently as the
modulation peaks become narrow.

To see how the response depends on momentum,
write $\tilde{\mathbf k}=\tilde\Gamma+\mathbf q$
and $u=z-z_A$. Near $\tilde\Gamma$, the unfolded
$\Gamma+\mathbf q$ holomorphic factor has the form
\begin{equation}
 f_{\Gamma+\mathbf q}(u)
 \propto u+i\ell_B^2(q_x+iq_y)+\cdots.
 \label{eq:sharp_zero_motion}
\end{equation}
The displacement of its zero is of order $\ell_B^2q$.
It becomes comparable to the spatial width when
$q\sim b/\ell_B^2$. We therefore set
\begin{equation}
 q_b=\frac{b}{\ell_B^2},\qquad
 x=\frac{|\mathbf q|}{q_b},\qquad
 \omega=e^{2\pi i/3}.
 \label{eq:sharp_x_def}
\end{equation}
This is a simultaneous small-$b$, small-$q$ limit:
we first keep $x$ fixed as $b/\ell_B\to0$.
The leading changes of the unfolded $K+\mathbf q$
and $K'+\mathbf q$ states are smaller on this scale,
because their holomorphic factors are nonzero at $A$.
Their momentum-dependent phases and higher local
derivatives are retained in the full numerical
wavefunctions but do not alter the leading three-peak
normalization.

Let $|s_\alpha\rangle$ and $|p_\alpha\rangle$
denote the normalized orbitals of
Eq.~\eqref{eq:sharp_sp_orbitals} centered on the peaks
$\alpha=0,1,2$, identified with $A,B,C$.
For $b\ll\ell_B$ these orbitals have negligible
mutual overlap between different peaks. Choosing a
consistent local phase convention along a momentum ray,
the three folded parent vectors are, to leading order,
\begin{equation}
 \begin{aligned}
 |v_0\rangle&=\frac{1}{\sqrt{3(1+x^2)}}
       \sum_{\alpha=0}^2
       \bigl(|p_\alpha\rangle+ix|s_\alpha\rangle\bigr),\\
 |v_\pm\rangle&=\frac{1}{\sqrt3}
       \sum_{\alpha=0}^2\omega^{\pm\alpha}|s_\alpha\rangle.
 \end{aligned}
 \label{eq:sharp_v_states}
\end{equation}
At $x=0$ these reduce to the $\Gamma,K,K'$ states
in their local forms. The states are mutually
orthonormal at the order retained.

The construction of $W_0$ takes the projection
associated with the value of the holomorphic factor
at $A$; the construction of $W_1$ takes its first
derivative after removing the $W_0$ component.
Carrying out these two steps gives
\begin{equation}
 |W_0\rangle=
 \frac{-ix|v_0\rangle+
       \sqrt{1+x^2}(|v_+\rangle+|v_-\rangle)}
      {\sqrt{2+3x^2}}.
 \label{eq:sharp_W0_local}
\end{equation}
Indeed,
$\langle W_0|v_0\rangle=ix/\sqrt{2+3x^2}$.
Subtracting this component and normalizing yields
\begin{equation}
 |W_1\rangle=
 \sqrt{\frac{2+3x^2}{2(1+x^2)}}
 \left(|v_0\rangle-
        \frac{ix}{\sqrt{2+3x^2}}|W_0\rangle\right).
 \label{eq:sharp_W1_local}
\end{equation}
These formulas include the $A$, $B$, and $C$ components
of all three folded states. Using only the Gaussian
orbital at $A$ would not reproduce the normalization
or the momentum dependence of $W_1$.

For the two amplitudes needed below, direct substitution
gives
\begin{align}
 \langle p_A|W_0\rangle
 &=-\frac{ix}{\sqrt{3(1+x^2)(2+3x^2)}},
 \nonumber\\
 \langle p_A|W_1\rangle
 &=\sqrt{\frac{2}{3(2+3x^2)}}.
 \label{eq:sharp_pA_amplitudes}
\end{align}
The $s_A$ amplitude of $W_1$ vanishes by construction.
We will also need the $s$-orbital amplitudes of $W_0$:
\begin{equation}
 \begin{aligned}
 \langle s_A|W_0\rangle
 &=\sqrt{\frac{2+3x^2}{3(1+x^2)}},\\
 \langle s_B|W_0\rangle
 &=\langle s_C|W_0\rangle
 =-\frac{1}{\sqrt{3(1+x^2)(2+3x^2)}}.
 \end{aligned}
 \label{eq:sharp_W0_s_amplitudes}
\end{equation}
Thus $W_0$ approaches the nodeless orbital at $A$
when $x\gg1$. Its $s_B$ and $s_C$ amplitudes
fall as $-1/(3x^2)$, while its $p_B$ and $p_C$
amplitudes fall as $-i/(3x)$. These small
components will be needed when we calculate the
interaction with $C_{\mathrm{id}}$.
The probability of $W_1$ in the $A$ region is therefore
\begin{equation}
 P_A^{W_1}(x)
 =\frac{2}{3(2+3x^2)},\qquad
 P_A^{W_1}(0)=\frac13.
 \label{eq:sharp_PA1}
\end{equation}
The probability remains appreciable for $|\mathbf q|\sim q_b$
but decreases as $2/(9x^2)$ for $x\gg1$.
At a fixed generic momentum this gives
$P_A^{W_1}=O(b^2)$ in the narrow-peak limit.

A second useful quantity is the \emph{complex} overlap
in the primitive-cell region $\Omega_A$ centered at $A$:
\begin{equation}
 S_{01}^{A}(\tilde{\mathbf k})
 =N_c\int_{\Omega_A}d^2r\,
 W_0^*(\tilde{\mathbf k},\mathbf r)
 W_1(\tilde{\mathbf k},\mathbf r).
 \label{eq:sharp_overlap_A}
\end{equation}
Because $W_1$ has no $s_A$ component, only the two
$p_A$ amplitudes in Eq.~\eqref{eq:sharp_pA_amplitudes}
contribute. Restoring the direction
$\theta=\arg(q_x+iq_y)$,
\begin{equation}
 S_{01}^{A}(x,\theta)
 =ie^{i\theta}
 \frac{\sqrt2\,x}{3(2+3x^2)\sqrt{1+x^2}}
 \label{eq:sharp_S01_A}
\end{equation}
up to the fixed overall band-phase convention.
At $\mathbf q=0$, this overlap vanishes by rotation
symmetry, even though $P_A^{W_1}=1/3$.
It initially grows linearly in $q$, reaches its
maximum at
\begin{equation}
 x^2=\frac{\sqrt{57}-3}{12},
 \label{eq:sharp_x_overlap_max}
\end{equation}
and then decreases as $x^{-2}$.
In this way the same three-peak wavefunction explains
both why $W_0/W_1$ mixing is forbidden at
$\tilde\Gamma$ and why the coupling becomes small
again outside a narrow region around it.

\begin{figure}[tbp]
 \centering
 \includegraphics[width=0.94\textwidth]
 {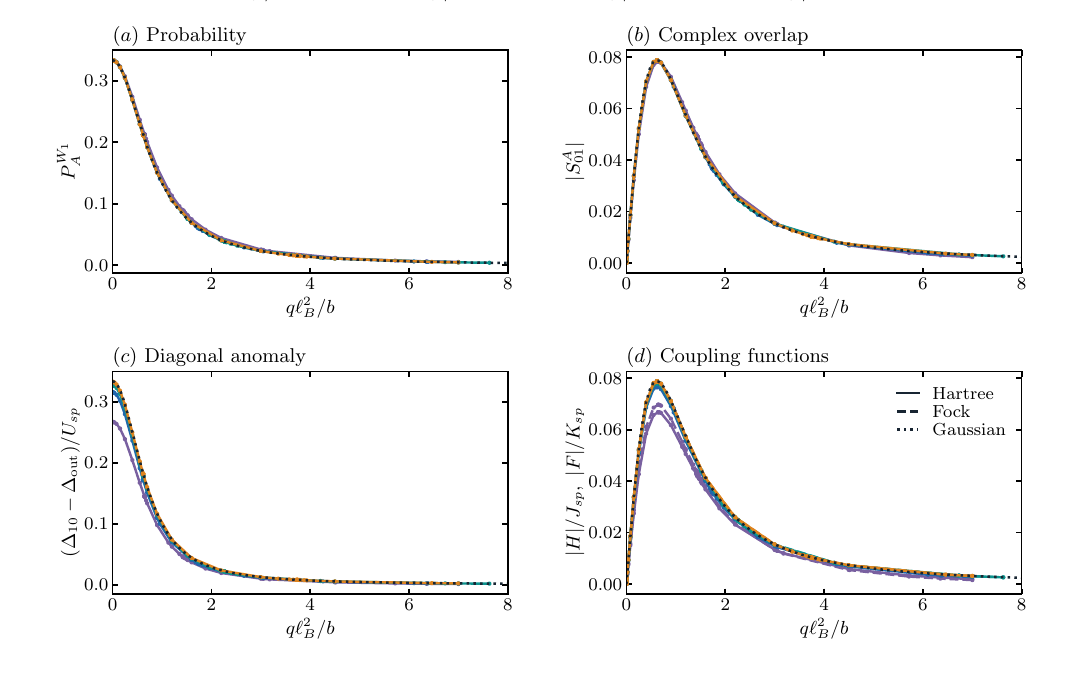}
 \caption{Wavefunction and interaction quantities as the
 Gaussian peaks become narrower. (a) Probability of
 $W_1$ in the primitive cell centered at $A$.
 (b) Magnitude of the complex overlap
 $S_{01}^{A}$. (c,d) Local contribution to
 $h_{11}^{(0)}-h_{00}^{(0)}$ and Hartree/Fock
 contributions to $h_{01}^{(0)}$, compared with the
 three-peak Gaussian expressions.
 The horizontal variable is $|\mathbf q|\ell_B^2/b$;
 the peak width is measured for each modulation profile.
 The dotted analytic curves are not separately fitted at
 each width.}
 \label{fig:sharp_three_peak}
\end{figure}

\subsubsection{Local Hartree and Fock energies}
\label{subsec:sharp_peak_local_interactions}

We next calculate the interaction energy associated
with the two local orbital shapes in
Eq.~\eqref{eq:sharp_sp_orbitals}.
For an occupied $s_b$ orbital and a test $p_b$ orbital,
the direct and exchange integrals are
\begin{align}
 J_{sp}&=\int\frac{d^2Q}{(2\pi)^2}
 V(Q)\rho_s(-\mathbf Q)\rho_p(\mathbf Q),
 \nonumber\\
 K_{sp}&=\int\frac{d^2Q}{(2\pi)^2}
 V(Q)\left|\langle s_b|e^{-i\mathbf Q\cdot\mathbf u}
                         |p_b\rangle\right|^2,
 \label{eq:sharp_JK_def}
\end{align}
where $\rho_s$ and $\rho_p$ are Fourier transforms
of $|s_b|^2$ and $|p_b|^2$. The normalized Gaussian
integrals give
\begin{align}
 \rho_s(\mathbf Q)&=e^{-b^2Q^2/4},
 \nonumber\\
 \rho_p(\mathbf Q)&=
 \left(1-\frac{b^2Q^2}{4}\right)e^{-b^2Q^2/4},
 \nonumber\\
 \left|\langle s_b|e^{-i\mathbf Q\cdot\mathbf u}
                          |p_b\rangle\right|^2
 &=\frac{b^2Q^2}{4}e^{-b^2Q^2/2}.
 \label{eq:sharp_gaussian_FF}
\end{align}
The integrals are dominated by $Q\sim1/b$.
When $b\ll d_s$, the factor $\tanh(Qd_s)$ in
Eq.~\eqref{eq:sharp_screened_coulomb} approaches one
at the contributing momenta. After integrating over
the angle of $\mathbf Q$,
\begin{align}
 J_{sp}&=\frac{e^2}{\varepsilon}\int_0^\infty dQ
 \left(1-\frac{b^2Q^2}{4}\right)e^{-b^2Q^2/2}
 =\frac34\sqrt{\frac\pi2}\frac{e^2}{\varepsilon b},
 \nonumber\\
 K_{sp}&=\frac{e^2}{\varepsilon}\int_0^\infty dQ
 \frac{b^2Q^2}{4}e^{-b^2Q^2/2}
 =\frac14\sqrt{\frac\pi2}\frac{e^2}{\varepsilon b}.
 \label{eq:sharp_JK_integrals}
\end{align}
In particular,
\begin{equation}
 \frac{K_{sp}}{J_{sp}}=\frac13,\qquad
 U_{sp}\equiv J_{sp}-K_{sp}
 =\frac12\sqrt{\frac\pi2}\frac{e^2}{\varepsilon b}.
 \label{eq:sharp_Usp}
\end{equation}
These equations give the leading $b\to0$ values for
the screened Coulomb interaction. At finite $b$,
screening changes $J_{sp}$ and $K_{sp}$ by different
subleading terms, so their ratio is not exactly $1/3$.

The local HF operator generated by an occupied $s_A$
orbital has zero matrix element on that same orbital:
its direct self-interaction cancels Fock exchange.
On the orthogonal local $p_A$ orbital the net interaction
is $U_{sp}$. Hence its leading action on the local
$s/p$ space is
\begin{equation}
 h_{\mathrm{loc}}^{(0)}
 =U_{sp}|p_A\rangle\langle p_A|.
 \label{eq:sharp_local_operator}
\end{equation}
This is an operator statement about the frozen
$W_0$ background, not the variational energy of
an independently occupied $p_A$ electron.

For example, at $\tilde\Gamma$, the $W_0$ Bloch state
has $2/3$ of its probability in the local $s_A$
component, whereas $W_1$ has $1/3$ in $p_A$.
Defining
$J_{ss}=\sqrt{\pi/2}\,e^2/(\varepsilon b)$,
the leading local terms are
\begin{equation}
 \begin{aligned}
 h_{00}^{H,A}&=\frac23J_{ss},
 &\quad h_{00}^{F,A}&=-\frac23J_{ss},\\
 h_{11}^{H,A}&=\frac13J_{sp},
 &h_{11}^{F,A}&=-\frac13K_{sp}.
 \end{aligned}
 \label{eq:sharp_local_diagonals}
\end{equation}
The large $1/b$ terms cancel for $W_0$ but not for
$W_1$. Using the $p_A$ amplitudes in
Eq.~\eqref{eq:sharp_pA_amplitudes} at general $x$,
\begin{align}
 \Delta_{10}^{\mathrm{loc}}(x)
 &\equiv h_{11}^{\mathrm{loc}}-h_{00}^{\mathrm{loc}}
 \nonumber\\
 &=\frac{U_{sp}}{3}
 \frac{2+x^2}{(2+3x^2)(1+x^2)}.
 \label{eq:sharp_Delta_local}
\end{align}
It has a peak of height $U_{sp}/3\propto1/b$ at
$\tilde\Gamma$ and a width proportional to
$q_b=b/\ell_B^2$. In the intermediate region
$q_b\ll q\ll\ell_B^{-1}$ it decreases as
$U_{sp}/(9x^2)$.

The same local operator yields the off-diagonal
matrix elements
\begin{equation}
 \begin{aligned}
 h_{01}^{H,\mathrm{loc}}&=J_{sp}S_{01}^{A},\\
 h_{01}^{F,\mathrm{loc}}&=-K_{sp}S_{01}^{A},\\
 h_{01}^{\mathrm{loc}}&=U_{sp}S_{01}^{A}.
 \end{aligned}
 \label{eq:sharp_h01_local}
\end{equation}
Thus both Hartree and Fock have the same leading
momentum profile, with opposite signs and a ratio
of magnitudes approaching $1/3$.
The separate full-band numerical couplings obey
these limiting powers, without requiring Fock to
be negligible. The local approximation gives
\begin{equation}
 \max_{\tilde{\mathbf k}}|h_{01}^{H,F,(0)}|
 \propto b^{-1},\qquad
 q_{\max|h_{01}|}\propto b,\qquad
 \left|\frac{\partial h_{01}^{H,F}}{\partial q}
 \right|_{q=0}\propto b^{-2},
 \label{eq:sharp_h01_peak_scaling}
\end{equation}
and, within $q_b\ll q\ll\ell_B^{-1}$,
\begin{equation}
 h_{01}^{\mathrm{loc}}\propto\frac{b}{q^2}.
 \label{eq:sharp_h01_tail}
\end{equation}
At a fixed generic momentum the calculated full
coupling also decreases linearly with $b$.
The limiting Gaussian ratio is supported by numerical
fits of the \emph{complex} Hartree and Fock elements to
$S_{01}^{A}$, rather than just by comparing their magnitudes.

\begin{figure}[tbp]
 \centering
 \includegraphics[width=0.94\textwidth]
 {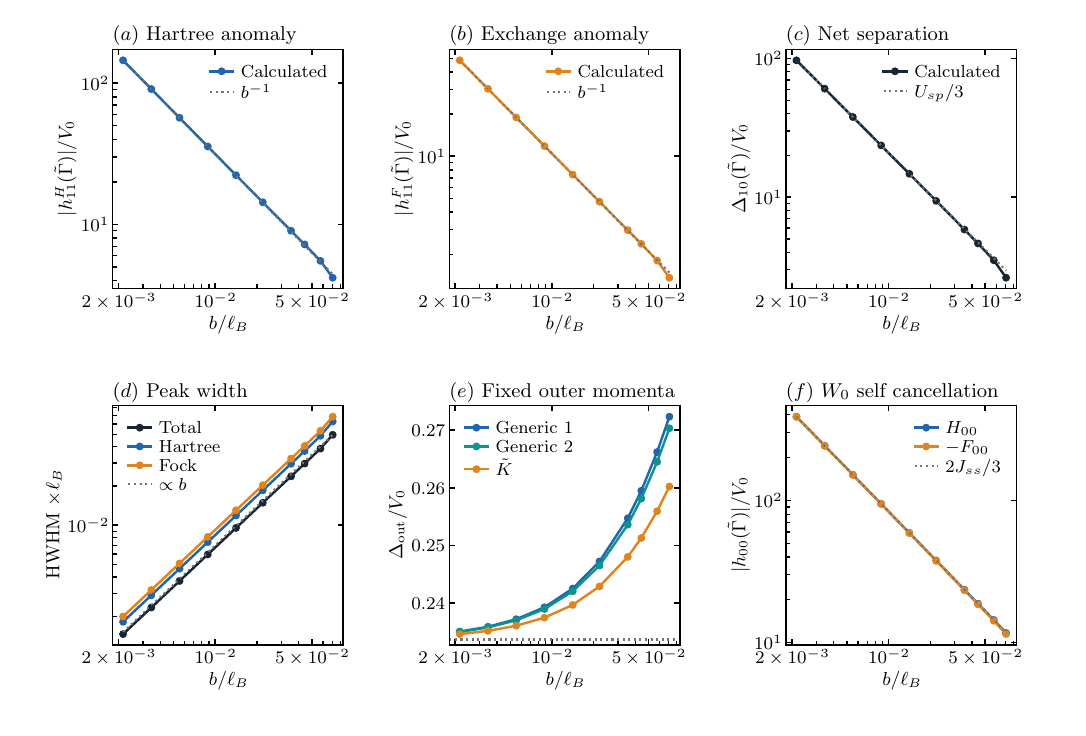}
 \caption{Width dependence of the diagonal HF energies
 generated by the filled-$W_0$ state. (a,b) Local Hartree
 and Fock terms at $\tilde\Gamma$; both grow as $1/b$.
 (c) Their net $W_1-W_0$ difference.
 (d) Momentum width of its $\tilde\Gamma$ peak.
 (e) The finite diagonal difference at fixed momenta
 away from $\tilde\Gamma$.
 (f) Cancellation of the leading $W_0$ Hartree and Fock
 self-interaction. The symbols are numerical results;
 the power laws follow from the Gaussian calculation.}
 \label{fig:sharp_diag_scaling}
\end{figure}

\begin{figure}[tbp]
 \centering
 \includegraphics[width=0.94\textwidth]
 {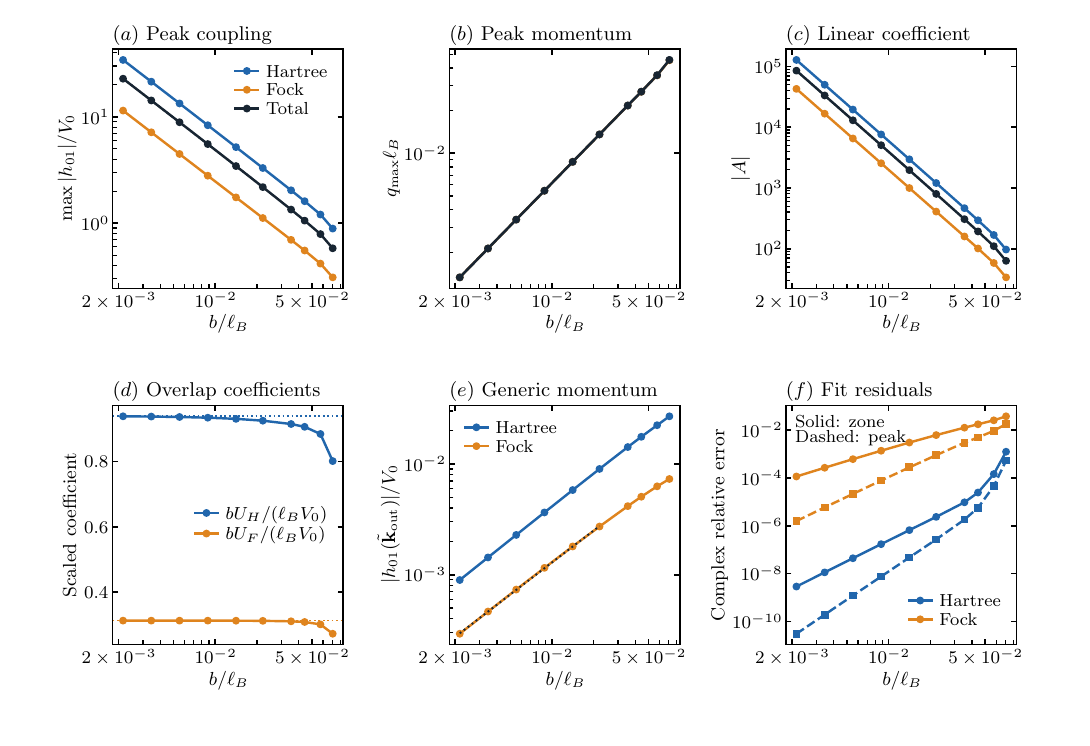}
 \caption{Separate Hartree and Fock contributions to
 $h_{01}^{(0)}$ as the modulation peaks narrow.
 Panels show their maximum magnitudes, the momenta of
 these maxima, the linear coefficients near
 $\tilde\Gamma$, the effective coefficients multiplying
 $S_{01}^{A}$, their fixed-generic-momentum decay,
 and residuals of the complex-overlap fits.
 Hartree and Fock approach the same $q/b$ dependence,
 with limiting ratio $|h_{01}^{F}|/|h_{01}^{H}|=1/3$
 for their leading local contributions.}
 \label{fig:sharp_h01_scaling}
\end{figure}

\subsubsection{The Coulomb energy between different peaks}
\label{subsec:sharp_peak_intersite}

The local calculation is not enough to explain why
$W_1$ mixing becomes weak at generic momentum.
For $q\gg q_b$ the local diagonal difference and
$h_{01}$ both decrease as $b/q^2$; their ratio
would therefore remain finite if no other energy
scale were present.

The occupied $A$ sites form the enlarged triangular
lattice. Let $\tilde{\mathbf a}$ run over its translations,
and let $\mathbf a_1$ connect an $A$ site to a
neighboring $B$ position. In the point-peak limit,
the interaction with charge on other occupied $A$
sites gives the potentials
\begin{equation}
 \begin{aligned}
 V_A^{\mathrm{inter}}&=
       \sum_{\tilde{\mathbf a}\neq\mathbf0}V(\tilde{\mathbf a}),\\
 V_B&=\sum_{\tilde{\mathbf a}}V(\mathbf a_1-\tilde{\mathbf a}),\\
 \delta&=V_B-V_A^{\mathrm{inter}}.
 \end{aligned}
 \label{eq:sharp_delta_lattice}
\end{equation}
The $\tilde{\mathbf a}=\mathbf0$ term is omitted from
$V_A^{\mathrm{inter}}$ because the occupied orbital
cannot interact with itself; that cancellation is
provided by exchange in HF. The sums define the
\emph{frozen-field} difference between the intersite
potential at $B$ and the intersite contribution
for an electron occupying $A$. They are not by
themselves the total fixed-electron-number energy
of removing an electron from one site and inserting
it at another.
The screened interaction in
Eq.~\eqref{eq:sharp_screened_coulomb} gives
\begin{equation}
 (V_A^{\mathrm{inter}},V_B,\delta)/V_0
 =(0.104971,\ 0.338622,\ 0.233651).
 \label{eq:sharp_delta_values}
\end{equation}
In particular, $\delta>0$.

The corresponding matrix elements in the constructed-band
basis can be written directly as
\begin{equation}
 h_{ab}^{\mathrm{inter}}(\tilde{\mathbf k})
 \simeq V_B\delta_{ab}
 -\delta N_c\int_{\Omega_A}d^2r\,
 W_a^*(\tilde{\mathbf k},\mathbf r)
 W_b(\tilde{\mathbf k},\mathbf r).
 \label{eq:sharp_inter_operator}
\end{equation}
The diagonal $W_1-W_0$ contribution is therefore
\begin{equation}
 \Delta_{10}^{\mathrm{inter}}
 =\delta\bigl(P_A^{W_0}-P_A^{W_1}\bigr).
 \label{eq:sharp_delta_PA}
\end{equation}
It also contributes $-\delta S_{01}^{A}$ to
$h_{01}$, but this is smaller than the leading
local term $U_{sp}S_{01}^{A}$ as $b\to0$.
At a fixed generic momentum,
$P_A^{W_0}\to1$ and $P_A^{W_1}\to0$, so
\begin{equation}
 \Delta_{10}\equiv h_{11}^{(0)}-h_{00}^{(0)}
 \longrightarrow\delta>0.
 \label{eq:sharp_Delta_outer}
\end{equation}
The width sweep confirms a limiting separation
close to $0.23365V_0$ at several fixed momenta,
independently of the mixing analysis.
This finite separation is the reason that $W_1$
does \emph{not} remain strongly mixed with $W_0$
at generic momentum.

\subsubsection{The momentum dependence and maximum of the $W_1$ weight}
\label{subsec:sharp_peak_W1_mixing}

Diagonalize the $W_0/W_1$ block of the frozen
HF operator. Define the diagonal difference
$\Delta_{10}=h_{11}^{(0)}-h_{00}^{(0)}$ and the
magnitude of the off-diagonal element
$|h_{01}^{(0)}|$. If the lower eigenstate is
$W_0$-like at $\tilde\Gamma$, its $W_1$ probability is
\begin{equation}
 |b(\tilde{\mathbf k})|^2
 =\frac12\left[1-
 \frac{\Delta_{10}(\tilde{\mathbf k})}
 {\sqrt{\Delta_{10}(\tilde{\mathbf k})^2
         +4|h_{01}^{(0)}(\tilde{\mathbf k})|^2}}\right].
 \label{eq:sharp_two_band_weight}
\end{equation}
Here $b(\tilde{\mathbf k})$ denotes the $W_1$
coefficient in the lower eigenstate; the quantity
$b$ \emph{without} an argument continues to denote
the spatial width of $|h(\mathbf r)|^2$.
We now show why the maximum of this weight
approaches a finite number even though the weight
at every fixed generic momentum vanishes.

For the rest of this subsection, measure lengths in $\ell_B$,
momenta in $1/\ell_B$, and energies in $V_0$, and put
\begin{equation}
 \gamma=\frac12\sqrt{\frac\pi2},
 \qquad U_{sp}=\frac{\gamma}{b}.
 \label{eq:sharp_gamma}
\end{equation}
In the intermediate range $b\ll q\ll1$,
Eqs.~\eqref{eq:sharp_Delta_local},
\eqref{eq:sharp_h01_tail}, and
\eqref{eq:sharp_Delta_outer} give
\begin{equation}
 |h_{01}^{(0)}(q)|\simeq
 \frac{\sqrt2\,\gamma b}{9q^2},\qquad
 \Delta_{10}(q)\simeq
 \delta+\frac{\gamma b}{9q^2}.
 \label{eq:sharp_intermediate_HF}
\end{equation}
These formulas distinguish three momentum scales.

First, $|h_{01}^{(0)}|$ is largest at
$x=\sqrt{(\sqrt{57}-3)/12}$, so its maximum occurs
at $q\propto b$. This is the inner scale over which
$W_1$ loses its enhanced $A$-site probability.

Second, the momentum of \emph{maximum $W_1$ weight}
is different. From the exact local expressions
one obtains, for $b\ll q\ll\sqrt b$,
\begin{equation}
 \frac{|h_{01}^{(0)}|}{\Delta_{10}}
 =\sqrt2\left[
 1-\frac{3b^2}{2q^2}
   -\frac{9\delta q^2}{\gamma b}
   +\cdots\right].
 \label{eq:sharp_ratio_expansion}
\end{equation}
The first correction decreases as $q$ grows, while
the second increases because of the finite intersite
energy. Maximizing the ratio gives
\begin{equation}
 \frac{3b^2}{q^3}
 -\frac{18\delta q}{\gamma b}=0,
 \qquad
 q_{\max|b(\tilde{\mathbf k})|^2}
 \simeq\left(\frac{\gamma}{6\delta}\right)^{1/4}
 b^{3/4}.
 \label{eq:sharp_peak_W1_momentum}
\end{equation}
At this momentum the ratio approaches $\sqrt2$.
Substitution into Eq.~\eqref{eq:sharp_two_band_weight}
then yields
\begin{equation}
 \boxed{
 \max_{\tilde{\mathbf k}}|b(\tilde{\mathbf k})|^2
 =\frac13-\frac49
 \sqrt{\frac{6\delta}{\gamma}}\,\sqrt b+O(b).}
 \label{eq:sharp_max_W1}
\end{equation}
These powers are written with $b$ and $\delta$ in
$\ell_B=V_0=1$ units. Thus the limiting maximum
is $1/3$, although the state at exactly
$\tilde\Gamma$ has zero $W_1$ weight by rotation
symmetry.

Third, the outer radius of substantial mixing
comes from balancing the two terms in
$\Delta_{10}$: $\delta\sim\gamma b/q^2$.
This gives $q_{\mathrm{outer}}\propto\sqrt b$,
parametrically larger than the location of the
maximum of $|h_{01}|$.
To state the boundaries precisely, define
$q_{\mathrm{inner}}$ and $q_{\mathrm{outer}}$ as the two
momenta, on a ray from $\tilde\Gamma$, at which the
$W_1$ weight is half its maximum. In the limit that
the maximum tends to $1/3$, solve
$|b(\tilde{\mathbf k})|^2=1/6$ with the inner
local expression and the outer scaling expression,
respectively. This gives
\begin{equation}
 q_{\mathrm{inner}}\simeq\sqrt{\frac23}\,b,
 \qquad
 q_{\mathrm{outer}}\simeq
 \left[\frac{\gamma}{9\delta}
 \left(4\sqrt{\frac25}-1\right)\right]^{1/2}\sqrt b.
 \label{eq:sharp_annulus_boundaries}
\end{equation}
Here again $q$ and $b$ are measured in magnetic-length
units. Their distinct powers are seen in the numerical
width sweep.
For fixed generic momentum the full coupling tends
to zero while $\Delta_{10}\to\delta>0$, and hence
\begin{equation}
 |b(\tilde{\mathbf k})|^2
 \simeq\frac{|h_{01}^{(0)}(\tilde{\mathbf k})|^2}
                 {\Delta_{10}(\tilde{\mathbf k})^2}
 =O(b^2).
 \label{eq:sharp_W1_generic_decay}
\end{equation}
This is why the $W_1$ mixing does not remain large
throughout the sBZ, even though its maximum approaches
$1/3$.

The corresponding mean weight is different from the
maximum. With $q=\sqrt b\,y$ and
$t=9\delta y^2/\gamma$, the weight in the outer
scaling region is
\begin{equation}
 |b(\tilde{\mathbf k})|^2\simeq
 \frac12\left[1-
 \frac{1+t}{\sqrt{(1+t)^2+8}}\right].
 \label{eq:sharp_outer_weight}
\end{equation}
In the same units, the area of the sBZ is
$2\pi/3$. The change of variables
$y\,dy=\gamma\,dt/(18\delta)$ therefore gives
\begin{align}
 \big\langle|b(\tilde{\mathbf k})|^2\big\rangle_{\mathrm{sBZ}}
 &\simeq\frac{2\pi b}{2\pi/3}
 \frac{\gamma}{18\delta}
 \int_0^\infty dt\,\frac12
 \left[1-\frac{1+t}{\sqrt{(1+t)^2+8}}\right]
 \nonumber\\
 &=\frac{\gamma}{6\delta}\,b,
 \label{eq:sharp_mean_W1}
\end{align}
where the integral equals one.
Thus a finite maximal $W_1$ admixture survives in a
shrinking momentum region, but its average over the
sBZ vanishes linearly with peak width.
The full numerical width sweep verifies both limits
and the distinct momentum powers
$b$, $b^{3/4}$, and $b^{1/2}$.

\begin{figure}[tbp]
 \centering
 \includegraphics[width=0.94\textwidth]
 {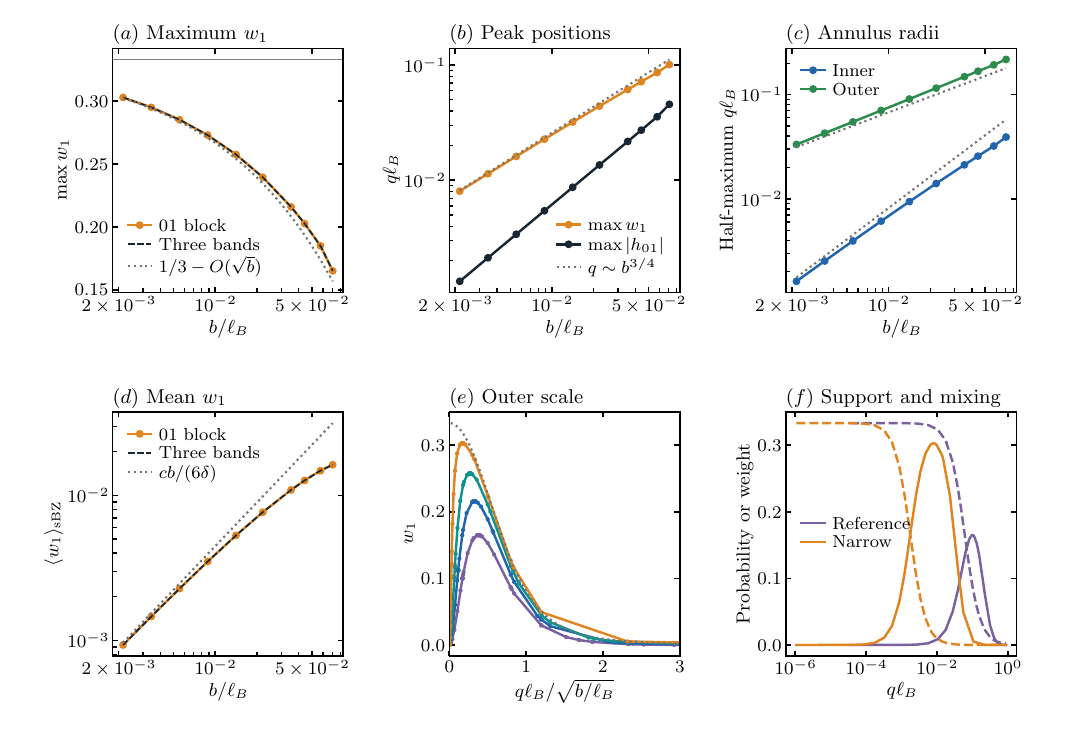}
 \caption{The $W_1$ weight obtained by diagonalizing
 the frozen filled-$W_0$ HF matrix.
 (a) Maximum weight, approaching $1/3$.
 (b,c) Momentum of the maximum and inner/outer widths
 of the mixing annulus.
 (d) sBZ-averaged weight.
 (e,f) Collapse at the outer scale and comparison of the
 real-space $A$-site probability with the orbital mixing.
 The three-band result agrees with the two-band result to
 high numerical accuracy, but only the frozen-field
 calculation is used in these panels. The figure label
 $w_1$ denotes $|b(\tilde{\mathbf k})|^2$.}
 \label{fig:sharp_w1_scaling}
\end{figure}

\subsubsection{Nonlocal exchange and the suppression
of $C_{\mathrm{id}}$ mixing}
\label{subsec:sharp_peak_Cid}

The corresponding calculation for $C_{\mathrm{id}}$
requires the full Hartree and Fock operators.
At generic momentum its holomorphic factor begins
as $(z-z_A)^2$ near $A$; at $\tilde\Gamma$ it begins
as $(z-z_A)^3$. For a narrow Gaussian peak,
these zeros give
\begin{equation}
 P_A^{C_{\mathrm{id}}}
 =\begin{cases}
 O(b^4),&\text{generic fixed }\tilde{\mathbf k},\\
 O(b^6),&\tilde{\mathbf k}=\tilde\Gamma,
 \end{cases}
 \label{eq:sharp_Cid_PA}
\end{equation}
when the uniform background vanishes with $b$.
Multiplying these probabilities by the local
Coulomb scale $1/b$ gives local $A$-peak
contributions to $h_{CC}^{H,(0)}$ and
$h_{CC}^{F,(0)}$ of order $b^3$ and $b^5$,
respectively, in the two momentum cases.
These are \emph{not} the leading corrections to the
full $h_{CC}$: most of the charge in
$C_{\mathrm{id}}$ resides near $B,C$, where it
interacts with the occupied $A$ lattice.
Consequently,
\begin{equation}
 h_{CC}^{(0)}\longrightarrow V_B
 \qquad(b\to0).
 \label{eq:sharp_hCC_limit}
\end{equation}

To find the leading finite-$b$ correction, we must
also consider the occupied $W_0$ states near
$\tilde\Gamma$. At a momentum
$|\tilde{\mathbf p}|$ satisfying
$b/\ell_B^2\ll|\tilde{\mathbf p}|\ll\ell_B^{-1}$,
the local $p$-orbital amplitude of
$W_0(\tilde{\mathbf p})$ at $B$ or $C$ behaves as
\begin{equation}
 \langle p_B|W_0(\tilde{\mathbf p})\rangle
 \sim\frac{b}{3|\tilde{\mathbf p}|\ell_B^2},
 \label{eq:sharp_pB_source}
\end{equation}
up to a momentum-dependent phase. Indeed, the
$p_B$ and $p_C$ components of $W_0$ in
Eq.~\eqref{eq:sharp_pA_amplitudes} are equal to its
$p_A$ component; for
$x=p\ell_B^2/b\gg1$ each has magnitude $1/(3x)$.
Its probability is therefore proportional to
$b^2/(9p^2\ell_B^4)$. Averaging over the occupied momenta then produces a logarithm:
\begin{align}
 n_{p,B}
 &\equiv\frac{1}{A_{\mathrm{sBZ}}}
  \int_{\mathrm{sBZ}}d^2\tilde p\,
  |\langle p_B|W_0(\tilde{\mathbf p})\rangle|^2
 \nonumber\\
 &\simeq\frac{1}{A_{\mathrm{sBZ}}}
 \int_{b/\ell_B^2}^{O(1/\ell_B)}2\pi p\,dp\,
 \frac{b^2}{9p^2\ell_B^4}
 \nonumber\\
 &=\frac{b^2}{3\ell_B^2}
   \log\frac{\ell_B}{b}+O(b^2/\ell_B^2),
 \label{eq:sharp_pB_population}
\end{align}
where $A_{\mathrm{sBZ}}=2\pi/(3\ell_B^2)$.
The logarithm comes from the range of occupied
momenta between the scale of the moving zero
and the original magnetic Brillouin-zone scale.
It is not a consequence of zero counting alone.

\begin{figure}[tbp]
 \centering
 \includegraphics[width=0.94\textwidth]
 {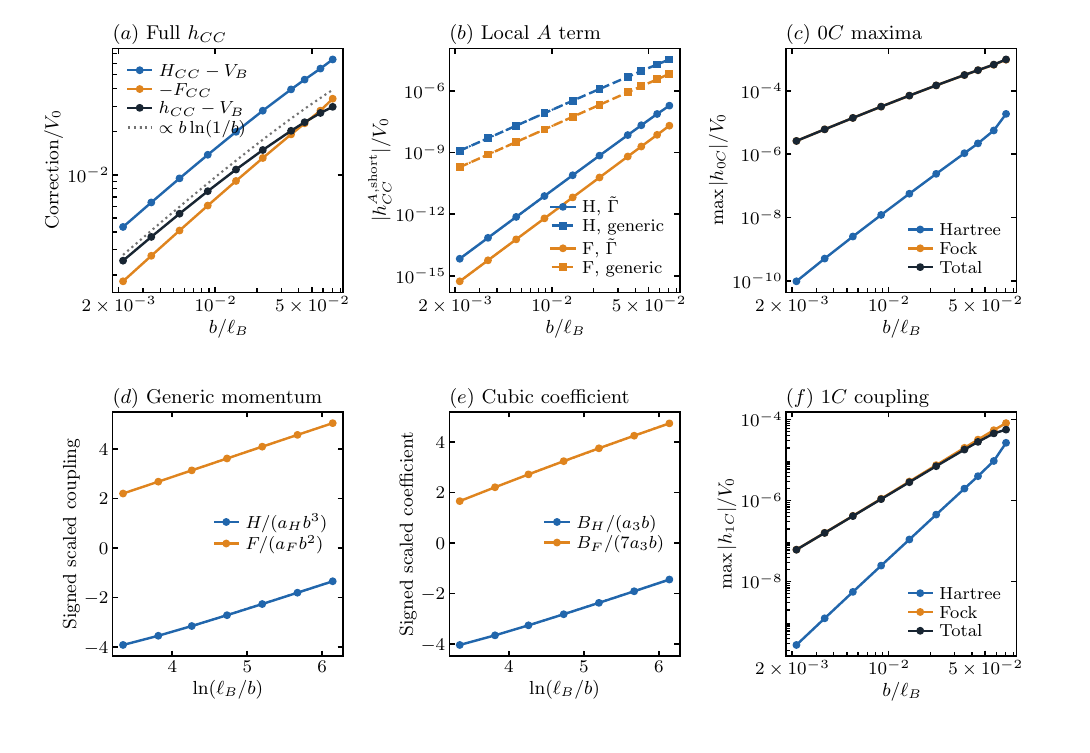}
 \caption{Hartree and Fock contributions involving
 $C_{\mathrm{id}}$ in the frozen filled-$W_0$ field.
 (a) The full $h_{CC}^{(0)}$ tends to the intersite
 potential $V_B$, with a leading $b\log(\ell_B/b)$
 correction. (b) The separately resolved local-$A$
 contributions have higher powers of $b$.
 (c,d) Magnitudes and fixed-momentum scaling of
 $h_{0C}^{H,(0)}$ and $h_{0C}^{F,(0)}$.
 (e) Their symmetry-allowed cubic coefficients near
 $\tilde\Gamma$. (f) The separate $h_{1C}$ coupling,
 which is retained when calculating the occupied
 $C_{\mathrm{id}}$ weight.}
 \label{fig:sharp_Cid_matrix}
\end{figure}

The Coulomb energy of a test orbital near $B$ with
this small occupied $p_B$ population has Hartree
and Fock contributions. Using
Eq.~\eqref{eq:sharp_JK_integrals} and
Eq.~\eqref{eq:sharp_pB_population},
we obtain, in units $\ell_B=V_0=1$,
\begin{equation}
 \begin{aligned}
 h_{CC}^{H,(0)}-V_B
 &\simeq n_{p,B}J_{sp},\\
 h_{CC}^{F,(0)}&\simeq-n_{p,B}K_{sp}.
 \end{aligned}
 \label{eq:sharp_hCC_from_pB}
\end{equation}
There is no additional factor of two from $B$ and
$C$: their occupied $p$ populations are equal,
and the normalized $C_{\mathrm{id}}$ test state
has total probability one distributed over those
regions. Substituting the Gaussian integrals gives
\begin{equation}
 \begin{aligned}
 h_{CC}^{H,(0)}-V_B
 &=\frac14\sqrt{\frac\pi2}\,
       b\log(1/b)+O(b),\\
 h_{CC}^{F,(0)}
 &=-\frac1{12}\sqrt{\frac\pi2}\,
       b\log(1/b)+O(b),\\
 h_{CC}^{(0)}-V_B
 &=\frac16\sqrt{\frac\pi2}\,
       b\log(1/b)+O(b).
 \end{aligned}
 \label{eq:sharp_hCC_log}
\end{equation}
The resolved $A$-peak contributions scale with
higher powers of $b$; the terms in
Eq.~\eqref{eq:sharp_hCC_log} come predominantly
from the $B,C$ part of the occupied $W_0$ projector.
For example, the numerical fits for the local-$A$
Hartree term give powers close to $b^3$ at fixed
generic momentum and $b^5$ at $\tilde\Gamma$.
The local Fock fits give the same powers.
The full $h_{CC}$ has the much larger
$b\log(\ell_B/b)$ correction, as shown in
Fig.~\ref{fig:sharp_Cid_matrix}.

The off-diagonal coupling $h_{0C}^{(0)}$ behaves
differently from $h_{01}^{(0)}$. Its local Hartree
matrix element near $A$ is strongly suppressed by
the double zero of $C_{\mathrm{id}}$.
At fixed generic momentum, keeping the leading terms of the
full Hartree and Fock matrix elements yields
\begin{equation}
 \begin{aligned}
 h_{0C}^{H,(0)}(\tilde{\mathbf k})
 &=O\!\left[V_0\left(\frac b{\ell_B}\right)^3
             \log\frac{\ell_B}{b}\right],\\
 h_{0C}^{F,(0)}(\tilde{\mathbf k})
 &=O\!\left[V_0\left(\frac b{\ell_B}\right)^2
             \log\frac{\ell_B}{b}\right].
 \end{aligned}
 \label{eq:sharp_h0C_scaling}
\end{equation}
The extra power of $b$ in the Hartree term has a
simple origin: the occupied $p$ population at $B,C$
is $O(b^2\log(1/b))$; its local Coulomb field is
$O(b\log(1/b))$, and the relevant off-diagonal
local orbital overlap supplies another $O(b^2)$.
The Fock term is nonlocal in real space and can
connect a test wavefunction near $B$ or $C$
to the occupied $W_0$ amplitude near $A$.
The occupied projector has a small interpeak
coherence in the same momentum range as
Eq.~\eqref{eq:sharp_pB_population}. To see its
origin, use Eq.~\eqref{eq:sharp_W0_s_amplitudes}
for $x=p\ell_B^2/b\gg1$:
\begin{equation}
 \langle s_A|W_0(\tilde{\mathbf p})\rangle
 \langle W_0(\tilde{\mathbf p})|s_B\rangle
 \sim -\frac{b^2}{3p^2\ell_B^4},
 \label{eq:sharp_AB_coherence}
\end{equation}
with the corresponding phase factors on the
other momentum rays. Integrating this contribution
to the occupied projector gives
$O[b^2\log(\ell_B/b)]$.
The Fock operator retains this interpeak coherence:
its real-space kernel in
Eq.~\eqref{eq:sharp_fock} connects the $A$ and $B,C$
regions through the nonlocal interaction.
Thus it can contribute to $h_{0C}$ without the
additional local-overlap factor that suppresses
Hartree. The displayed power follows from the
$1/p^2$ occupied-projector contribution; its
complex coefficient depends on the full folded
wavefunctions and the screened potential. This is why
exchange dominates the small $h_{0C}^{(0)}$
for sufficiently narrow peaks. Unlike the
$h_{01}$ result, this leading Fock term cannot
be obtained from a single $s/p$ interaction at $A$.

Rotation symmetry provides a further, independent
restriction at $\tilde\Gamma$:
\begin{equation}
 h_{0C}^{(0)}(\tilde\Gamma+\mathbf q)
 =O(q^3).
 \label{eq:sharp_h0C_cubic}
\end{equation}
The coefficient of this cubic term has a different
small-$b$ limit from a matrix element at fixed
generic momentum. The numerical analysis finds
leading coefficients proportional to
$b\log(1/b)$, with both Hartree and Fock terms.
These two limits must not be interchanged.

For completeness, the local calculation of these
cubic coefficients compares the HF energies of
$s_b$ and $p_b$ test orbitals in a small
\emph{occupied $p_b$} background. Defining
$J_{pp}$ and $K_{pp}$ as the corresponding direct
and exchange integrals, the Gaussian results are
\begin{equation}
 J_{pp}=K_{pp}
 =\frac{11}{16}\sqrt{\frac\pi2}
  \frac{e^2}{\varepsilon b}.
 \label{eq:sharp_Jpp}
\end{equation}
The Hartree and Fock differences between a test
$s_b$ orbital and a test $p_b$ orbital are
\begin{equation}
 \begin{aligned}
 J_{sp}-J_{pp}&=\frac1{16}
       \sqrt{\frac\pi2}\frac{e^2}{\varepsilon b},\\
 -K_{sp}+K_{pp}&=\frac7{16}
       \sqrt{\frac\pi2}\frac{e^2}{\varepsilon b}.
 \end{aligned}
 \label{eq:sharp_sp_vs_p}
\end{equation}
The first subtraction compares two Hartree
orbital energies. In the second, Fock contributes
with a negative sign, so subtracting its value
for the $p_b$ test orbital gives
$(-K_{sp})-(-K_{pp})$.
Both differences are positive. Multiplying these
local differences by the small $p_B$ occupation
and the momentum-dependent constructed-band
amplitudes gives the cubic $h_{0C}$ terms.
More explicitly, the rotation-allowed expansion has
two cubic angular terms,
\begin{align}
 \frac{h^{X,(0)}_{0C}(\tilde\Gamma+\mathbf q)}{V_0}
 &=B_+^X(b)\left(\frac{q_x+iq_y}{G_1}\right)^3
  +B_-^X(b)\left(\frac{q_x-iq_y}{G_1}\right)^3
  +O(q^5),
 \label{eq:sharp_h0C_cubic_components}
\end{align}
where $X=H,F$. The leading logarithm occurs in the first of
these two cubic angular terms, with coefficients of the form
\begin{equation}
 \begin{aligned}
 B_+^H(b)&=A_3\frac b{\ell_B}\log\frac{\ell_B}{b}
                 +O(b/\ell_B),\\
 B_+^F(b)&=7A_3\frac b{\ell_B}\log\frac{\ell_B}{b}
                 +O(b/\ell_B).
 \end{aligned}
 \label{eq:sharp_h0C_cubic_coefficients}
\end{equation}
The common complex coefficient $A_3$ contains the
momentum-dependent LLL overlap; the factor of seven
comes from the two local $s/p$ energy contrasts in
Eq.~\eqref{eq:sharp_sp_vs_p}.
These leading cubic Hartree and Fock terms therefore
reinforce each other, unlike the leading local
$h_{01}$ terms. The coefficient of the other cubic angular term
has no leading $b\log(\ell_B/b)$ contribution.
The numerical calculation retains the complete
nonlocal interpeak Fock matrix element; the two
Gaussian contrasts alone do not determine $A_3$.
Because the terms of order $b/\ell_B$ can be large
at the accessible widths, the leading logarithmic
coefficient should not be inferred from a single
finite-width ratio.

The smallness of $h_{0C}$ does not by itself prove
that $C_{\mathrm{id}}$ has a negligible occupation,
because $W_1$ can also couple to $C_{\mathrm{id}}$.
Let the lower eigenstate of the frozen $W_0/W_1$
block be
\begin{equation}
 |\phi_-\rangle=a_-|W_0\rangle+b_-|W_1\rangle,
 \qquad E_-^{01}=\langle\phi_-|h^{(0)}|\phi_-\rangle.
 \label{eq:sharp_phi_minus}
\end{equation}
Its coupling and diagonal separation from
$C_{\mathrm{id}}$ are
\begin{equation}
 v_C=h_{C0}^{(0)}a_-+h_{C1}^{(0)}b_-,
 \qquad
 \Delta_C=h_{CC}^{(0)}-E_-^{01}.
 \label{eq:sharp_Cid_gap_coupling}
\end{equation}
In the sharp-peak calculation the occupied
$W_0/W_1$ state remains below $C_{\mathrm{id}}$.
The smallest separation approaches
\begin{equation}
 \min_{\tilde{\mathbf k}}\Delta_C
 \longrightarrow\frac{2\delta}{3}
 \simeq0.15577V_0.
 \label{eq:sharp_Cid_gap}
\end{equation}
The $2/3$ factor follows from the $A$-region
weight of the lower local $W_0/W_1$ state in the
inner annulus. Since the gap stays finite and
$|v_C|$ decreases as
$b^2\log(\ell_B/b)$, the leading occupation is
\begin{equation}
 |c(\tilde{\mathbf k})|^2
 \simeq\frac{|v_C(\tilde{\mathbf k})|^2}
              {\Delta_C(\tilde{\mathbf k})^2}
 \label{eq:sharp_Cid_pert}
\end{equation}
where the occupied state is isolated from the
other two unperturbed eigenstates. The actual
three-band calculation, rather than this formula,
is used where perturbation theory is not justified.
The numerical width sweep finds
\begin{equation}
 \boxed{
 \max_{\tilde{\mathbf k}}|c(\tilde{\mathbf k})|^2,
 \quad
 \big\langle|c(\tilde{\mathbf k})|^2\big\rangle_{\mathrm{sBZ}}
 \propto\left(\frac b{\ell_B}\right)^4
 \log^2\!\frac{\ell_B}{b}.}
 \label{eq:sharp_Cid_weight_scaling}
\end{equation}
The logarithm is inherited from nonlocal Fock exchange,
not from the double zero of $C_{\mathrm{id}}$ alone.
In contrast with $\max|b(\tilde{\mathbf k})|^2\to1/3$,
even the \emph{maximum} $C_{\mathrm{id}}$ weight vanishes
as the peaks become narrow.

\begin{figure}[tbp]
 \centering
 \includegraphics[width=0.94\textwidth]
 {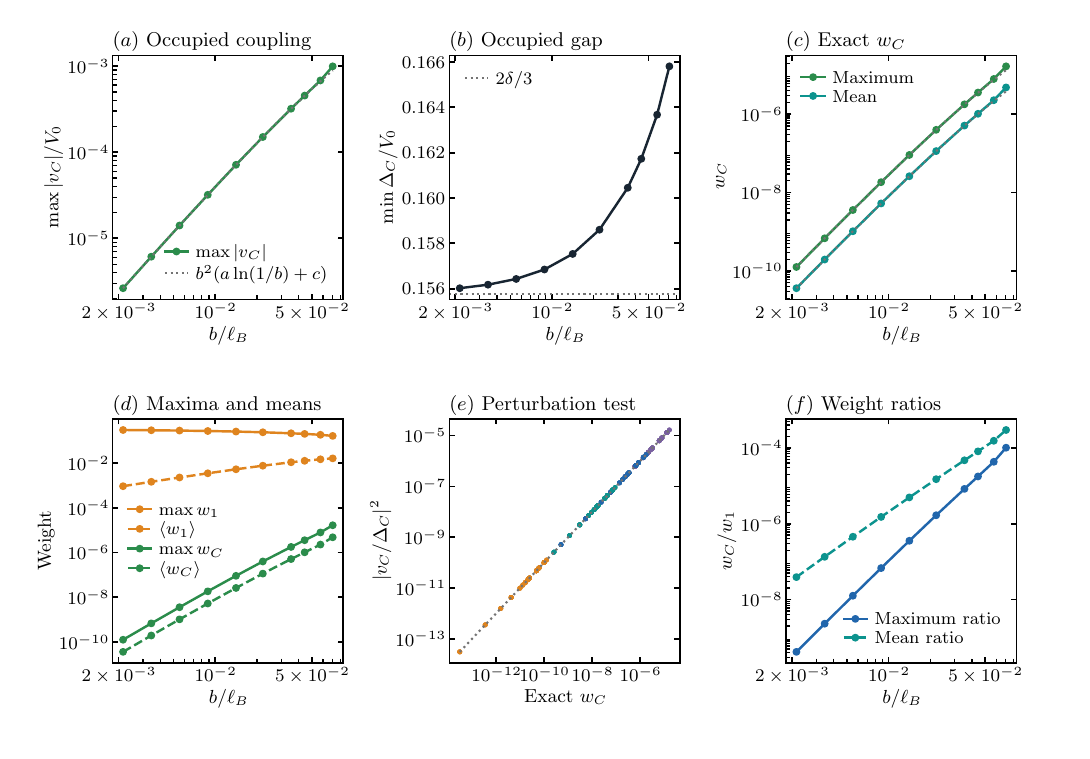}
 \caption{Numerical test of the $C_{\mathrm{id}}$
 occupation in the frozen filled-$W_0$ HF Hamiltonian.
 Panels show the coupling $|v_C|$, the positive
 separation $\Delta_C$, the exact maximum and mean
 $C_{\mathrm{id}}$ weights, the perturbative comparison
 where valid, and their ratios to the corresponding
 $W_1$ weights. The maximum and mean
 $C_{\mathrm{id}}$ occupations decrease as
 $b^4\log^2(\ell_B/b)$ in the decreasing-background
 sharp-peak limit. The figure label $w_C$ denotes
 $|c(\tilde{\mathbf k})|^2$.}
 \label{fig:sharp_Cid_weights}
\end{figure}

\subsubsection{Numerical width sweep and its range of validity}
\label{subsec:sharp_peak_checks}

The analytical formulas concern a limit with a
vanishing uniform background. To test them without
changing the original modulation path in
Eq.~\eqref{eq:modulated_profile_path}, the numerical
calculation uses the following separate deformation.
Write the endpoint modulation as
\begin{equation}
 f_{\mathrm{ref}}(\mathbf r)
 =|h_1(\mathbf r)|^2
 =m_0+(1-m_0)p_{\mathrm{ref}}(\mathbf r),
 \qquad m_0=10^{-3},
 \label{eq:sharp_pref}
\end{equation}
where $p_{\mathrm{ref}}$ is positive and has mean
one over a primitive unit cell. Define the normalized
periodic Gaussian-peak profile
\begin{equation}
 g_{\beta}(\mathbf r)
 =\frac{2\ell_B^2}{\beta^2}
 \sum_{\mathbf R\in\Lambda_{\mathrm{prim}}}
 \exp\!\left[-\frac{|\mathbf r-\mathbf R|^2}{\beta^2}\right]
 \label{eq:sharp_gbeta}
\end{equation}
with one peak at each primitive-cell sixfold center.
The prefactor makes its primitive-cell mean unity
because the primitive-cell area is $2\pi\ell_B^2$.
For $0<t\le1$ set
\begin{equation}
 \begin{aligned}
 p_t(\mathbf r)&=t^{12}p_{\mathrm{ref}}(\mathbf r)
                  +(1-t^{12})g_{t b_{\mathrm{ref}}}(\mathbf r),\\
 m_t&=m_0t^{12},\\
 |h_t(\mathbf r)|^2&=m_t+(1-m_t)p_t(\mathbf r).
 \end{aligned}
 \label{eq:sharp_width_family}
\end{equation}
At $t=1$ this is the original endpoint profile.
As $t$ decreases, its peaks become narrower and
its positive background decreases. In all plots
$b$ is the \emph{measured} RMS radius of the
nonuniform part of the peak, rather than simply
$t b_{\mathrm{ref}}$. The constructed bands and
the frozen filled-$W_0$ projector are recalculated
for every width. The numerical HF matrix elements
use the complete folded ideal-band wavefunctions
and the screened Coulomb interaction; the local
Gaussian states of Eq.~\eqref{eq:sharp_sp_orbitals}
are used to derive and interpret their limiting
behavior, not as a replacement for the full bands.

\begin{figure}[tbp]
 \centering
 \includegraphics[width=0.94\textwidth]
 {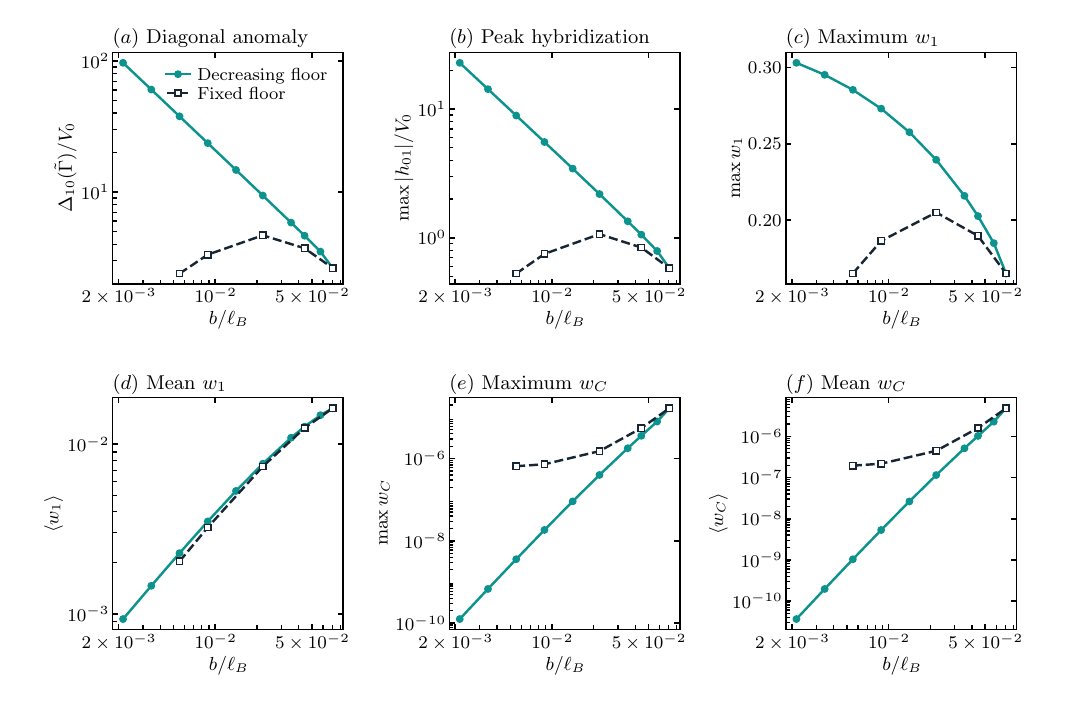}
 \caption{Effect of the positive background in
 $|h(\mathbf r)|^2$. The decreasing-background
 family of Eq.~\eqref{eq:sharp_width_family}
 (solid) approaches the Gaussian power laws, whereas
 keeping the original $10^{-3}$ background fixed
 (dashed) cuts off those laws at sufficiently narrow
 peaks. Panels compare the diagonal $W_1$ anomaly,
 maximum $|h_{01}|$, maximum and sBZ-averaged
 $W_1$ and $C_{\mathrm{id}}$ weights.
 The two calculations coincide at the original profile.}
 \label{fig:sharp_floor}
\end{figure}

For comparison, a second calculation keeps the
background fixed at $m_t=m_0$. In this case the
positive background eventually dominates the norm
of a wavefunction with zeros at all the narrow peaks.
The asymptotic powers derived above are then cut
off, as illustrated in Fig.~\ref{fig:sharp_floor}.
The two families agree at $t=1$ but have different
$b\to0$ limits.

For orientation, the frozen-field numerical results
include
\begin{center}
\begin{tabular}{c|ccc}
$b/\ell_B$ & $\max |b(\tilde{\mathbf k})|^2$
& $\langle|b(\tilde{\mathbf k})|^2\rangle_{\mathrm{sBZ}}$
& $\max|c(\tilde{\mathbf k})|^2$\\
\hline
$0.070636$ & $0.16498$ & $1.63\times10^{-2}$ & $1.67\times10^{-5}$\\
$0.014127$ & $0.25762$ & $5.30\times10^{-3}$ & $9.13\times10^{-8}$\\
$0.002156$ & $0.30304$ & $9.30\times10^{-4}$ & $1.26\times10^{-10}$
\end{tabular}
\end{center}
For an additional quantitative comparison, the
following exponents are obtained from unconstrained
power-law fits over the decreasing-background widths
$0.00216\ell_B\leq b\leq0.01413\ell_B$:
\begin{table}[h]
\caption{Leading sharp-peak behaviors and effective fitted
powers in the ordinary frozen filled-$W_0$ calculation.
The last row contains a logarithm, so its fitted
power is not its asymptotic exponent.}
\label{tab:sharp_peak_powers}
\begin{ruledtabular}
\begin{tabular}{lcc}
Quantity & Expected behavior & Fitted power \\
\hline
$\Delta_{10}(\tilde\Gamma)$ & $b^{-1}$ & $-1.0017$ \\
$\max|h_{01}^{H,(0)}|$ & $b^{-1}$ & $-1.0044$ \\
$\max|h_{01}^{F,(0)}|$ & $b^{-1}$ & $-1.0001$ \\
$q_{\max|h_{01}^{H,(0)}|}$ & $b$ & $0.9999$ \\
$q_{\mathrm{inner}}$ & $b$ & $0.9370$ \\
$q_{\max|b(\tilde{\mathbf k})|^2}$ & $b^{3/4}$ & $0.7341$ \\
$q_{\mathrm{outer}}$ & $b^{1/2}$ & $0.5333$ \\
$\langle |b(\tilde{\mathbf k})|^2\rangle_{\mathrm{sBZ}}$
 & $b$ & $0.9270$ \\
$\max|c(\tilde{\mathbf k})|^2$
 & $b^4\log^2(\ell_B/b)$ & $3.5030$ \\
\end{tabular}
\end{ruledtabular}
\end{table}
The fitted powers for the two annulus radii and the
sBZ-averaged weight converge more slowly than those
for the sharply localized $h_{01}$ peak.

The approach of the maximum $W_1$ weight to $1/3$
is therefore visible, but the limiting value itself
has not been reached numerically. The deficit
$1/3-\max |b(\tilde{\mathbf k})|^2$ has a fitted
exponent close to $1/2$. The leading $C_{\mathrm{id}}$
weight has a logarithmic factor: pure-power fits over
finite width windows need not give an exponent of four.
The figures show the raw width dependence as well as
the predicted asymptotic forms.

At very small $b$, a fixed finite momentum mesh
assigns finite weight to the exceptional folded
$\tilde\Gamma$ state even when its momentum-space
region has become narrower than the mesh spacing.
The numerical scaling analysis therefore resolves
the occupied-projector integration adaptively,
separately from the momenta at which the HF matrix
is evaluated. The short-distance Coulomb contribution
is integrated with a converged local expansion of
the full LLL wavefunctions, while the remaining
interaction is kept in the original projected
matrix elements. 
These controls are necessary to interpret the
$b\to0$ powers, but they do not alter the
operator definition in Eq.~\eqref{eq:sharp_HF_def}.

In summary, the zero structure determines why
$W_1$ can retain appreciable weight at the preferred
$A$ sites only near $\tilde\Gamma$, while
$C_{\mathrm{id}}$ does not acquire a comparable
region. The Gaussian Hartree and Fock calculation
then explains the rise and fall of $W_0/W_1$
hybridization. A positive intersite energy
$\delta$ keeps $W_1$ separated from $W_0$ at
generic momentum, while the nonlocal Fock coupling
to $C_{\mathrm{id}}$ decreases as
$b^2\log(\ell_B/b)$. These results give distinct
sharp-peak limits for the largest orbital weights:
$\max|b(\tilde{\mathbf k})|^2\to1/3$ and
$\max|c(\tilde{\mathbf k})|^2\propto
b^4\log^2(\ell_B/b)$. They describe the orbital
response of the frozen filled-$W_0$ state and do
not assume that the same limiting powers hold
after self-consistent HF optimization.

\paragraph{Extension to general $N$.}
The preceding analysis can be extended to an
$N$-fold enlarged unit cell containing $N$
equivalent narrow density maxima $A,B,\ldots$. We first
explain why $W_1(\tilde\Gamma)$ approaches
the unfolded $\Gamma$ state in the sharp-peak
limit, even though the two states need not
coincide exactly at finite peak width for
general $N$.

At $\tilde\Gamma$, let the $N$ folded parent
states be $\psi_{\mathbf k_\alpha}$, with
$\mathbf k_0=\Gamma$. Their normalized
wavefunctions can be written as
\begin{equation}
\psi_{\mathbf k_\alpha}^{(b)}(\mathbf r)
=
\mathcal N_{\mathbf k_\alpha}^{(b)}
h_b(\mathbf r)
f_{\mathbf k_\alpha}(z)
e^{-|z|^2/(4\ell_B^2)},
\end{equation}
where $h_b$ denotes the modulation profile
with peak width $b$.

For the triangular LLL geometry considered
here, the unfolded $\Gamma$ state has a
simple zero at every primitive-cell maximum.
Writing their positions as $z_j$, we have
\begin{equation}
f_\Gamma(z_j)=0,
\qquad
f_\Gamma'(z_j)\neq0.
\end{equation}
The other $N-1$ folded parent states have
nonzero values at these positions. Near
a maximum, with $u=z-z_j$, their leading
holomorphic factors are therefore
\begin{equation}
\begin{aligned}
f_\Gamma(z_j+u)
&=f_\Gamma'(z_j)u+O(u^2),\\
f_{\mathbf k_\alpha}(z_j+u)
&=f_{\mathbf k_\alpha}(z_j)+O(u),
\qquad \alpha\geq1.
\end{aligned}
\end{equation}

The zero of $f_\Gamma$ has an important
consequence for normalization. When
$|h_b|^2$ is concentrated within peaks
of width $b\ll\ell_B$, the unnormalized
probability of the $\Gamma$ state is
suppressed by $(b/\ell_B)^2$ relative to
that of the other folded states. Assuming
that the background contribution remains
subleading, their normalization factors obey
\begin{equation}
\mathcal N_\Gamma^{(b)}
\propto\frac{\ell_B}{b},
\qquad
\mathcal N_{\mathbf k_\alpha}^{(b)}
=O(1),\quad \alpha\geq1.
\label{eq:sharp_general_N_normalization}
\end{equation}
Thus, the normalized $\Gamma$ state has
finite weight in the narrow peaks despite
its simple zeros: its local wavefunction
approaches a normalized $p$-like orbital,
whereas the other folded states approach
combinations of normalized $s$-like orbitals.

We now apply the construction of
Eqs.~\eqref{eq:W1_definition} and
\eqref{eq:recursive_derivative_functional}.
At the chosen center $z_A=z_0$, define
\begin{equation}
a_\alpha=
\mathcal N_{\mathbf k_\alpha}^{(b)}
f_{\mathbf k_\alpha}(z_A),
\qquad
d_\alpha=
\mathcal N_{\mathbf k_\alpha}^{(b)}
f'_{\mathbf k_\alpha}(z_A).
\end{equation}
The common factors multiplying these
coefficients in the evaluation and
derivative-evaluation vectors are omitted,
since they cancel upon normalization.

Because $a_0=0$, the projected
position-evaluation state, and hence $W_0$,
has no component along $\psi_\Gamma$:
\begin{equation}
\langle\psi_\Gamma^{(b)}
|W_0(\tilde\Gamma)\rangle=0.
\label{eq:sharp_general_N_W0_Gamma}
\end{equation}
This orthogonality is exact at every $b$.

The derivative-evaluation vector, on the
other hand, contains a $\Gamma$ component
with coefficient
\begin{equation}
d_0=\mathcal N_\Gamma^{(b)}
f'_\Gamma(z_A)\propto b^{-1},
\end{equation}
whereas the remaining coefficients satisfy
\begin{equation}
d_\alpha=O(\ell_B^{-1}),
\qquad \alpha\geq1.
\end{equation}
The difference arises from the normalization
enhancement in
Eq.~\eqref{eq:sharp_general_N_normalization};
the derivatives of the unmodulated
holomorphic factors themselves remain
finite as $b\to0$.

To see explicitly what happens upon
orthogonalization, introduce the
$(N-1)$-component vectors
$\mathbf a=(a_1,\ldots,a_{N-1})^T$ and
$\mathbf d=(d_1,\ldots,d_{N-1})^T$.
After removing the $W_0$ component, the
remaining derivative coefficients are
\begin{equation}
\mathbf d_\perp=
\left(
\mathbb 1-
\frac{\mathbf a\mathbf a^\dagger}
{\mathbf a^\dagger\mathbf a}
\right)\mathbf d.
\label{eq:sharp_general_N_dperp}
\end{equation}
Since $W_0$ is orthogonal to $\psi_\Gamma$,
this projection leaves $d_0$ unchanged.
Consequently, the normalized $W_1$ state
satisfies
\begin{equation}
\left|
\langle W_1(\tilde\Gamma)|
\psi_\Gamma^{(b)}\rangle
\right|^2
=
\frac{|d_0|^2}
{|d_0|^2+\|\mathbf d_\perp\|^2}.
\label{eq:sharp_general_N_overlap}
\end{equation}
For fixed $N$, we have
$|d_0|^2\propto b^{-2}$, whereas
$\|\mathbf d_\perp\|^2=O(\ell_B^{-2})$.
It follows that
\begin{equation}
\boxed{
1-
\left|
\langle W_1(\tilde\Gamma)|
\psi_\Gamma^{(b)}\rangle
\right|^2
=
O\!\left(\frac{b^2}{\ell_B^2}\right).
}
\label{eq:sharp_general_N_Gamma_limit}
\end{equation}
Thus $W_1(\tilde\Gamma)$ approaches the
unfolded $\Gamma$ state as $b/\ell_B\to0$.
For $N=3$, rotation symmetry makes this
identification exact even at finite width.

Because $\psi_\Gamma$ is an eigenstate of
primitive translations, its density has
equal integrated probability in all $N$
primitive cells. Equation
\eqref{eq:sharp_general_N_Gamma_limit}
therefore gives
\begin{equation}
\boxed{
P_A^{W_1}(\tilde\Gamma)
\longrightarrow\frac1N.
}
\label{eq:sharp_general_N_PA}
\end{equation}
This result concerns the real-space
probability of $W_1$ and does not rely
on the HF approximation.

We next extend the local HF calculation.
As in the threefold case, define
$x=|\mathbf q|\ell_B^2/b$, where
$\tilde{\mathbf k}=\tilde\Gamma+\mathbf q$.
The leading local wavefunctions give
\begin{equation}
P_A^{W_1}(x)
=
\frac{N-1}{N(N-1+Nx^2)}.
\label{eq:sharp_general_N_PA_x}
\end{equation}
Evaluating the local Hartree and Fock
matrix elements generated by filling
$W_0$, we obtain, for $N\geq3$,
\begin{equation}
\frac{|h_{01}^{\mathrm{loc}}|}
{h_{11}^{\mathrm{loc}}-h_{00}^{\mathrm{loc}}}
\longrightarrow
\frac{\sqrt{N-1}}{N-2}
\label{eq:sharp_general_N_HF_ratio}
\end{equation}
in the intermediate regime
$1\ll x\ll\sqrt{\ell_B/b}$, where
the leading local terms dominate the
finite intersite energy differences.

The corresponding $W_1$ weight in the
lower eigenstate of this two-orbital
HF Hamiltonian is
\begin{equation}
\begin{aligned}
p_1
&=
\frac12\left[
1-
\frac{h_{11}-h_{00}}
{\sqrt{(h_{11}-h_{00})^2+4|h_{01}|^2}}
\right]\\
&\longrightarrow
\frac12\left[
1-\frac{N-2}{N}
\right]
=\frac1N.
\end{aligned}
\label{eq:sharp_general_N_HF_weight}
\end{equation}
Thus the local calculation establishes
a region near $\tilde\Gamma$ in which
the $W_1$ admixture remains finite as
$b/\ell_B\to0$. For $N=3$, the full
momentum-dependent calculation confirms
that $1/3$ is also the limiting maximum.
For general $N$, identifying $1/N$
with the global maximum additionally
requires excluding stronger mixing
elsewhere in the sBZ.

Finally, the higher bands
$W_2,\ldots,W_{N-1}=C_{\mathrm{id}}$
have zeros of order at least two at
the chosen center. Their local coupling
to $W_0$ is consequently suppressed.
As in the threefold calculation, the
leading nonlocal exchange coupling
arises from the small coherence of the
filled-$W_0$ projector between distinct
density maxima, which scales as
$(b/\ell_B)^2\log(\ell_B/b)$.
Provided the corresponding HF energy
separations remain finite, this gives
higher-band admixtures of order
$(b/\ell_B)^4\log^2(\ell_B/b)$.
The distinction between the finite
$W_1$ admixture and the suppressed
higher-band contributions therefore
persists in the general $N$-peak
sharp-modulation model.

\subsection{Variational energy and Wannier spread for the ordinary interaction}
\label{subsec:SI_HF_energy_spread}

We now ask whether the energy gained by mixing $W_0$ and $W_1$
is associated with more localized Wannier functions.
In the Wigner-crystal picture, localized orbitals centered on
different sites reduce the probability of finding two electrons
close together; this motivates coherent-state variational
wavefunctions such as that of Maki and Zotos~\cite{makizotos1983}.
For a given CDW lattice, this picture suggests that a narrower
Wannier function may lower the repulsive interaction energy.
The full Hartree and exchange energies, however, depend on more
than its second moment. We test the relation directly by varying
the same mixing parameter $t$ in
Eq.~\eqref{eq:HF_W01_variational_state} in two separate calculations.
First, we minimize $E_{\mathrm{int}}[\gamma_t]$ in
Eq.~\eqref{eq:HF_energy_functional}, where $\gamma_t$ fills
$|\psi_{t,\tilde{\mathbf k}}\rangle$ from
Eq.~\eqref{eq:HF_W01_variational_state} at every reduced momentum.
We also separately minimize the Wannier spread of this band,
using Eq.~\eqref{eq:modulated_Wannier_spread} and optimizing
its smooth Bloch phase. We allow both real and imaginary parts
of $t$ to vary and denote the two optima by $t_E$ and $t_\Omega$.

The interaction-energy preference for mixing can be understood
by varying the filled-$W_0$ state,
$\gamma_{t=0}=\bigoplus_{\tilde{\mathbf k}}P_0(\tilde{\mathbf k})$.
Writing $P_t=|\psi_{t,\tilde{\mathbf k}}\rangle
\langle\psi_{t,\tilde{\mathbf k}}|$ at each reduced momentum,
the normalization in Eq.~\eqref{eq:HF_W01_variational_state}
first changes the projector at second order, so
\begin{equation}
P_t-P_0
=t f_1|W_1\rangle\langle W_0|
+t^*f_1^*|W_0\rangle\langle W_1|+O(|t|^2).
\label{eq:HF_trial_projector_first_order}
\end{equation}
Using $\delta E_{\mathrm{int}}
=\operatorname{Tr}(h_{\mathrm{HF}}[\gamma]\delta\gamma)$
from Eq.~\eqref{eq:HF_single_particle_hamiltonian}, we obtain
\begin{equation}
\frac{E_{\mathrm{int}}[\gamma_t]
-E_{\mathrm{int}}[\gamma_{t=0}]}{N_e}
=2\operatorname{Re}\!\left[
t^*\left\langle
f_1^*(\tilde{\mathbf k})
\langle W_1(\tilde{\mathbf k})|
h_{\mathrm{HF}}[\gamma_{t=0}]
|W_0(\tilde{\mathbf k})\rangle
\right\rangle_{\mathrm{sBZ}}\right]+O(|t|^2).
\label{eq:HF_trial_energy_linear}
\end{equation}
At $\nu=1/3$, there is one occupied state per reduced
momentum, so the normalized sBZ average gives the energy per
electron. Both $f_1$ and the off-diagonal matrix element
transform by $e^{-i\pi/3}$, and their product in this average
is rotation invariant. If
$\langle f_1^*(\tilde{\mathbf k})
\langle W_1(\tilde{\mathbf k})|h_{\mathrm{HF}}[\gamma_{t=0}]
|W_0(\tilde{\mathbf k})\rangle\rangle_{\mathrm{sBZ}}\ne0$,
filled $W_0$ is not stationary. Denoting the phase of this
average by $\phi$, choosing $t=|t|e^{i(\phi+\pi)}$ makes the
linear change in interaction energy negative.
The Hamiltonian in Eq.~\eqref{eq:HF_trial_energy_linear} is
evaluated at filled $W_0$, before this mixing is allowed.

For a quadratic estimate, consider $\operatorname{Re}t=0$
(the composite mirror--time-reversal symmetry $M_xT$ of our
model sends $t\mapsto-t^*$ with the phases used here, and the
energy minima over complex $t$ preserve this symmetry within
numerical precision). The trial coefficient is then
$i(\operatorname{Im}t)f_1$, while $t$ retains its complex
definition in Eq.~\eqref{eq:HF_W01_variational_state}.
Along this direction, write
\begin{equation}
\frac{E_{\mathrm{int}}[\gamma_t]}{N_e}
=\frac{E_{\mathrm{int}}[\gamma_{t=0}]}{N_e}
+2J_1(\zeta)\operatorname{Im}t
+\kappa_1(\zeta)(\operatorname{Im}t)^2+O(|t|^3).
\label{eq:HF_trial_energy_quadratic}
\end{equation}
Here $J_1$ and $\kappa_1$ are one half of the first and second
derivatives, respectively, of the energy per electron with
respect to $\operatorname{Im}t$ at $t=0$, holding
$\operatorname{Re}t=0$. In particular,
\begin{equation}
J_1(\zeta)=\operatorname{Im}\left\langle
f_1^*\langle W_1|
h_{\mathrm{HF}}[\gamma_{t=0}]|W_0\rangle
\right\rangle_{\mathrm{sBZ}}.
\label{eq:HF_trial_energy_J1}
\end{equation}
The curvature must be evaluated from the complete Slater
energy in Eq.~\eqref{eq:HF_energy_functional}; its second
derivative includes the change of $h_{\mathrm{HF}}[\gamma_t]$
with $\gamma_t$ and is not a fixed diagonal HF splitting.
For $\kappa_1>0$, the minimum along this direction is
estimated by
\begin{equation}
t\simeq-i\frac{J_1}{\kappa_1},\qquad
\frac{E_{\mathrm{int}}[\gamma_t]
-E_{\mathrm{int}}[\gamma_{t=0}]}{N_e}
\simeq-\frac{J_1^2}{\kappa_1}.
\label{eq:HF_trial_energy_directional_minimum}
\end{equation}
The approximation requires small enough
$|t|$ for the higher terms to be negligible and describes
only the energy gain within the trial family.

Orthogonality of the Wannier functions,
$\langle W_{1,\mathbf0}|W_{0,\tilde{\mathbf a}}\rangle=0$,
does not require
$\langle W_{1,\mathbf0}|h_{\mathrm{HF}}[\gamma_{t=0}]
|W_{0,\tilde{\mathbf a}}\rangle$ to vanish.
Hartree and exchange involve interaction-weighted orbital
products and transition densities at nonzero momentum,
rather than just the unweighted spatial overlap.
Rotation symmetry still makes the total on-site matrix
element vanish, as in Eq.~\eqref{eq:HF_W01_onsite_zero},
while permitting the intercell mixing represented by $f_1$.

The modulation dependence of $t_E$ is also measured relative
to analytical bands that change with $\zeta$.
Equation~\eqref{eq:numerical_v} gives
$v_{0,\alpha}(\tilde{\mathbf k};\mathbf r_0;\zeta)
\propto\mathcal N_{\tilde{\mathbf k}+\mathbf Q_\alpha}(\zeta)
\overline{\psi^{\mathrm{LLL}}_{\tilde{\mathbf k}+\mathbf Q_\alpha}
(\mathbf r_0)}$.
The common factor $|h_\zeta(\mathbf r_0)|$ cancels upon
normalization, but the momentum-dependent
$\mathcal N_{\mathbf k}$ reweights the folded components
differently. Band $W_1$ changes as well, including through
its orthogonalization against the changed $W_0$.
The projected interaction simultaneously changes through the
normalized form factors in
Eq.~\eqref{eq:idealbandLLLFFrelation}.
The preferred mixing therefore depends on $J_1(\zeta)$ and
$\kappa_1(\zeta)$ for these orbitals.
Greater localization of $W_0$ alone does not imply less
$W_0/W_1$ mixing or determine how $t_E$ varies with $\zeta$.

\begin{figure}[t]
\centering
\subfloat[Energy reduction]{\includegraphics[width=0.47\linewidth]{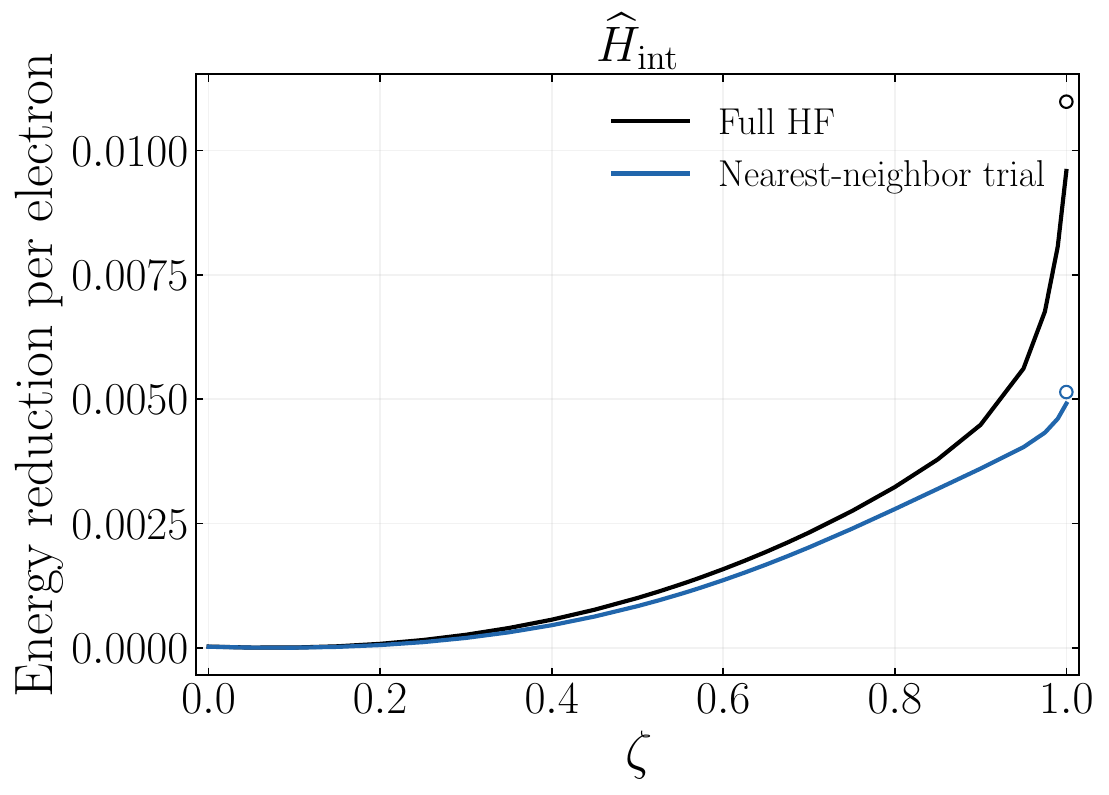}}
\hfill
\subfloat[Spread reduction]{\includegraphics[width=0.47\linewidth]{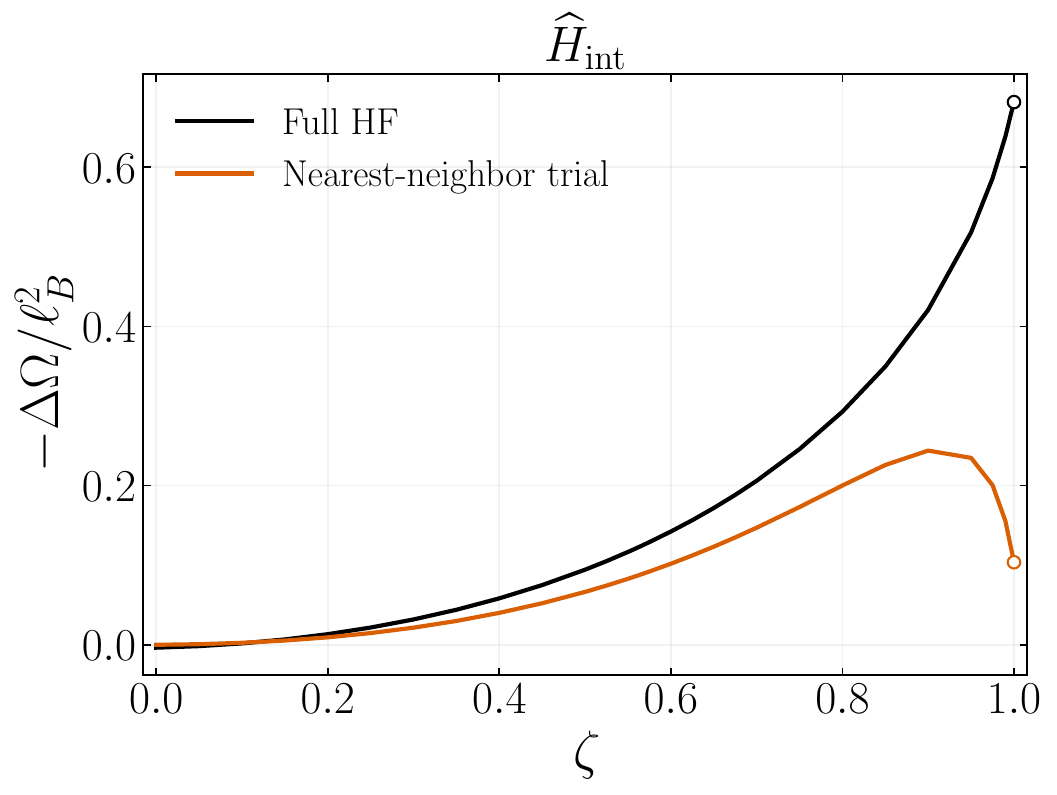}}
\caption{Effect of $W_0$--$W_1$ mixing for
$\widehat H_{\mathrm{int}}$, with the modulation in
Eq.~\eqref{eq:modulated_profile_path} and Table~\ref{tab:modulation_coefficients}.
(a) Reduction of the complete Slater energy per electron relative
to filled $W_0$, in units of $V_0$.
(b) Spread reduction $-\Delta\Omega/\ell_B^2$, where
$\Delta\Omega=\Omega-\Omega_{W_0}$. The nearest-neighbor trial minimizes energy in (a)
and spread in (b), so the two curves use different values of $t$.
Curves use $12\times12$ momentum sums for the energy and a
$48\times48$ mesh for the analytical trial Wannier functions.
Open markers at $\zeta=1$ use $24\times24$ energy sums and
$96\times96$ trial Wannier functions.
Full-HF spreads use the respective self-consistent mesh and are
checked by direct real-space reconstruction.}
\label{fig:SI_HF_energy_spread}
\end{figure}

Figure~\ref{fig:SI_HF_energy_spread}(a) compares the interaction
energy gained relative to filling $W_0$ alone.
At small $\zeta$, the nearest-neighbor trial gives nearly the
same reduction as full HF, while their difference grows at larger
$\zeta$. This trend is consistent with
Fig.~\ref{fig:SI_HF_hopping_shells}(a): nearest-neighbor hopping
accounts for nearly all of $h_{10}$ at small modulation, but
hopping over larger distances becomes important as $\zeta$
increases. The restricted mixing in
Eq.~\eqref{eq:HF_W01_variational_state} consequently captures a
smaller fraction of the full HF energy reduction at strong modulation.
At $\zeta=1$, evaluation on a $24\times24$ reduced-momentum mesh gives
\begin{equation}
\frac{E_{\mathrm{int}}[W_0]}{N_e}=0.0727092V_0,\qquad
\frac{E_{\mathrm{int}}[\gamma_{t_E}]}{N_e}=0.0675672V_0,\qquad
\frac{E_{\mathrm{int}}[\gamma_{\mathrm{HF}}]}{N_e}=0.0617280V_0.
\label{eq:SI_HF_ordinary_energy_comparison}
\end{equation}
Here $\gamma_{\mathrm{HF}}$ is obtained by minimizing over the
full three-band density matrix, rather than only over $t$.
The nearest-neighbor mixing trial therefore captures $46.8\%$
of the full HF energy reduction relative to $W_0$.
The energy minimum occurs at $|t_E|=0.1564$ on the $12\times12$
mesh and $|t_E|=0.1602$ on $24\times24$.
The quoted trial energies and $t_E$ are therefore finite-mesh estimates.

For the spread comparison, define
$\Delta\Omega=\Omega-\Omega_{W_0}$, so a reduction is represented
by $-\Delta\Omega>0$ in Fig.~\ref{fig:SI_HF_energy_spread}(b).
The minimum-energy and minimum-spread Wannier functions are different. On a $96\times96$ mesh used to evaluate the trial
Wannier functions at $\zeta=1$, the energy-minimizing value $t_E$
gives $\Omega_{\psi_{t_E}}=1.1848\ell_B^2$, slightly larger than
$\Omega_{W_0}=1.1804\ell_B^2$.
Minimizing the spread instead gives $|t_\Omega|=0.07848$ and
$\Omega_{\psi_{t_\Omega}}=1.0766\ell_B^2$.
Increasing this mesh to $192\times192$ changes the latter spread
by about $2\times10^{-5}\ell_B^2$.
By comparison, direct reconstruction of the Wannier function from
the $24\times24$ HF solution gives $0.49853\ell_B^2$.
The reduction produced by the nearest-neighbor trial is therefore
only $15.2\%$ of the reduction obtained from full HF
[Fig.~\ref{fig:SI_HF_energy_spread}(b)].
The full HF Wannier function is narrower than that of $W_0$, but
within the restricted trial family, lowering the interaction
energy does not necessarily narrow the Wannier function.

To check whether the restricted trial nevertheless reproduces
the HF wavefunction, we make a separate comparison: we choose
$t$ to maximize the sBZ average of
$|\langle\psi_{\mathrm{HF},\tilde{\mathbf k}}|
\psi_{t,\tilde{\mathbf k}}\rangle|^2$.
This best fit has mean squared overlap $0.9908$ and minimum
$0.8803$ at $\zeta=1$.
It is a fit to the one-particle HF states, distinct from either
energy or spread minimization.
A good average overlap can coexist with the much poorer spread
comparison above: an overlap measures a norm, whereas the
Wannier spread weights the probability at distance $r$ by $r^2$.
A small probability far from the Wannier center can therefore
contribute little to the norm but appreciably to the spread.
Likewise, the sBZ average can hide momenta where the trial is
less accurate, as indicated by the smaller minimum overlap.
The spreads must also be distinguished from
$\langle\operatorname{tr}g\rangle_{\mathrm{sBZ}}$, as in
Eq.~\eqref{eq:modulated_spread_metric_difference}.

\subsection{Orbital inversion in the PH-symmetric Hamiltonian and the occupied Chern band}
\label{subsec:SI_HF_PH_inversion}

\begin{figure}[t]
\centering
\subfloat[Ordinary HF]{\includegraphics[width=0.47\linewidth]{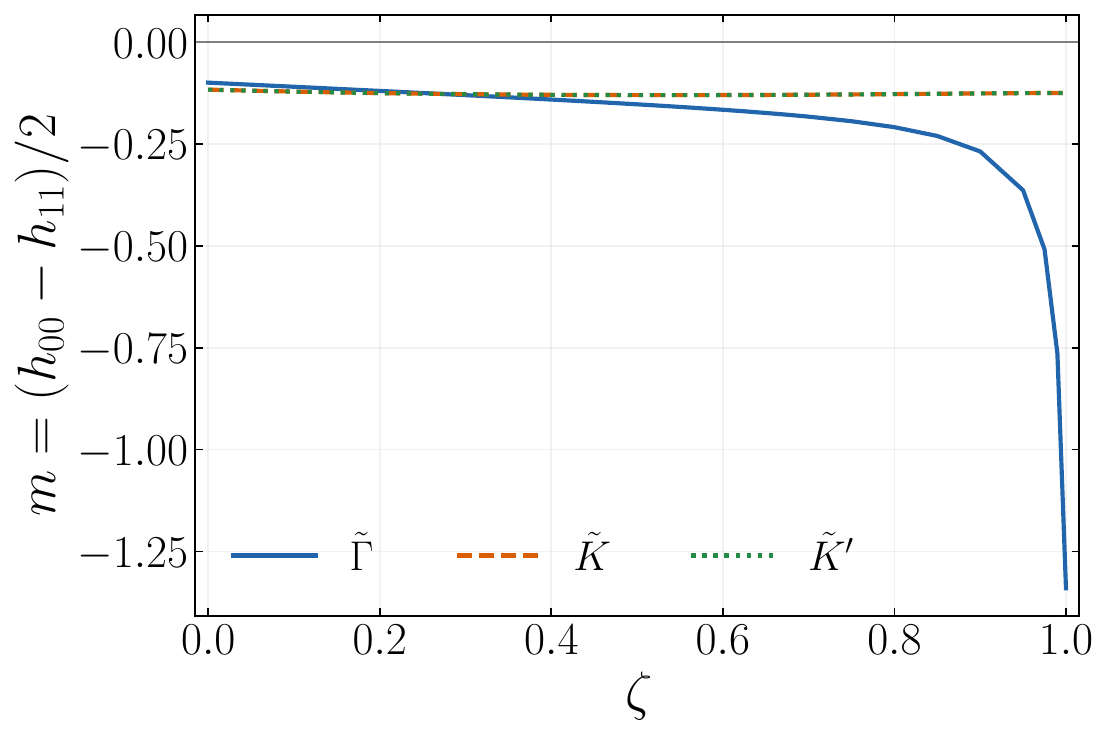}}
\hfill
\subfloat[PH-symmetric case ($C_{6z}$ HF)]{\includegraphics[width=0.47\linewidth]{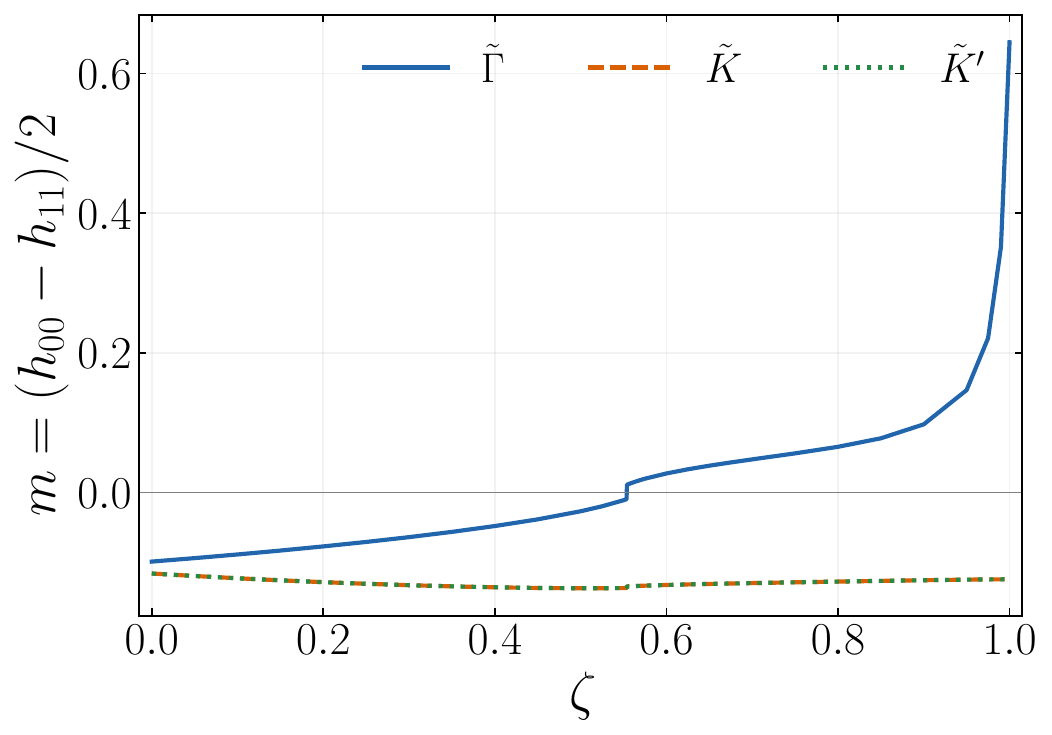}}\\
\subfloat[Chern number, PH-symmetric case]{\includegraphics[width=0.57\linewidth]{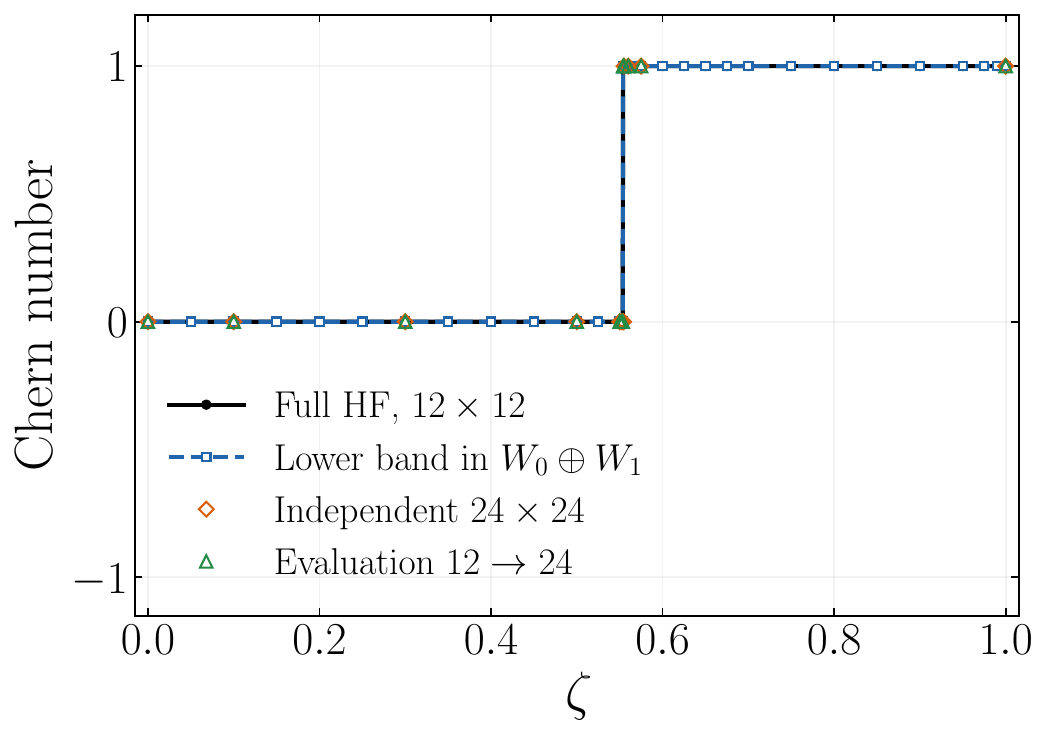}}
\caption{Orbital energies and Chern number for the modulation in
Eq.~\eqref{eq:modulated_profile_path} and Table~\ref{tab:modulation_coefficients}.
(a,b) $m=(h_{00}-h_{11})/2$ at $\tilde\Gamma,\tilde K,\tilde K'$,
in units of $V_0$, for the two Hamiltonians calculated at the same
$\zeta$. Curves use $12\times12$ HF meshes.
(c) Chern numbers of the full occupied HF band and the lower
band of $h_{\mathrm{HF}}^{\mathrm{PH}}\big|_{W_0\oplus W_1}$,
with independent $24\times24$ calculations. The legend's $12\to24$ points evaluate the
Hamiltonian of a fixed $12\times12$ density matrix at more
momenta; they are not independent $24\times24$ HF solutions.
The energy crossing responsible for the finite-mesh transition
is examined in Fig.~\ref{fig:SI_HF_transition_branches}.}
\label{fig:SI_HF_PH_mass}
\end{figure}

For the $C_{6z}$-symmetric HF solutions of the PH-symmetric Hamiltonian,
Fig.~\ref{fig:SI_HF_PH_mass}(c) shows that the occupied HF band
has Chern number zero at small $\zeta$ and Chern number $+1$
above a transition near $\zeta\simeq0.55$.
Nevertheless, the band remains almost entirely within
$W_0\oplus W_1$ throughout this range
[Fig.~\ref{fig:SI_HF_orbital_content}(b)].
The change of Chern number therefore takes place within the same
two analytical bands. We first explain the PH state at large
$\zeta$ and compare it with the trivial state of
$\widehat H_{\mathrm{int}}$ at the same $\zeta$.
We then examine how the trivial and Chern HF states exchange
energetic preference near the transition.
We use their self-consistent Hamiltonians,
$h_{\mathrm{HF}}[\gamma_0]$ and
$h_{\mathrm{HF}}^{\mathrm{PH}}[\gamma_{\mathrm{PH}}]$,
and their $W_0,W_1$ matrix elements introduced above.
For either Hamiltonian, define
\begin{equation}
m(\tilde{\mathbf k})=\frac{h_{00}(\tilde{\mathbf k})-
 h_{11}(\tilde{\mathbf k})}{2},\qquad
h\big|_{W_0\oplus W_1}
=\begin{pmatrix}h_{00}&h_{10}^*\\h_{10}&h_{11}\end{pmatrix}.
\label{eq:SI_HF_orbital_mass}
\end{equation}
At $\tilde\Gamma$, $\tilde K$, and $\tilde K'$, the three
analytical bands have different rotation eigenvalues, so their
off-diagonal matrix elements vanish in a $C_{6z}$-symmetric
Hamiltonian. When $C_{\mathrm{id}}$ lies above $W_0$ and $W_1$,
negative $m$ means $W_0$ is occupied and positive $m$ means
$W_1$ is occupied.

Figure~\ref{fig:SI_HF_PH_mass} shows the two cases separately.
At $\zeta=1$ on independent $24\times24$ meshes, the mass at
$\tilde\Gamma$ is $-1.3403V_0$ for $h_{\mathrm{HF}}[\gamma_0]$
and $+0.6436V_0$ for
$h_{\mathrm{HF}}^{\mathrm{PH}}[\gamma_{\mathrm{PH}}]$.
At $\tilde K$ and $\tilde K'$, the masses are negative for both,
approximately $-0.1245V_0$ and $-0.1244V_0$, respectively.
The ordinary occupied band therefore has $W_0$ character at all
three momenta. The PH occupied band instead has $W_1$ character
at $\tilde\Gamma$ and $W_0$ character at $\tilde K,\tilde K'$.
Its rotation eigenvalues are consistent with a Chern number
that differs by one from that of the ordinary occupied band.
Computing the Chern number from the physical Bloch-state overlaps,
including the phases relating states at opposite BZ boundaries,
gives $0$ for the ordinary occupied band and $+1$ for the PH band.
Diagonalizing $h_{\mathrm{HF}}^{\mathrm{PH}}\big|_{W_0\oplus W_1}$
gives lower and upper bands with Chern numbers $(+1,-1)$.
These bands are obtained from the full three-band HF solution;
the density matrix has not been minimized again within only two
bands. No finite Wannier spread is assigned to the occupied
Chern band.

The opposite signs of $m(\tilde\Gamma)$ can be understood from
the additional dispersion $-\sigma_{\mathbf k}/2$ in
Eq.~\eqref{eq:HF_PH_dispersion}.
Because $h_{\mathrm{HF}}$ is linear in the density matrix,
\begin{equation}
h_{\mathrm{HF}}^{\mathrm{PH}}[\gamma_{\mathrm{PH}}]
-h_{\mathrm{HF}}[\gamma_0]
=-\frac12\operatorname{diag}_{\mathbf k}\sigma_{\mathbf k}
+h_{\mathrm{HF}}[\gamma_{\mathrm{PH}}-\gamma_0].
\label{eq:SI_HF_PH_field_difference}
\end{equation}
The first term is the additional dispersion at the same $\zeta$;
the second accounts for the different self-consistent density
matrices. As established in
Sec.~\ref{sec:Wannier_rotation_symmetry},
$W_1(\tilde\Gamma)=\psi_\Gamma$ up to its phase, while
$W_0(\tilde\Gamma)$ and $C_{\mathrm{id}}(\tilde\Gamma)$ are
combinations of $\psi_K$ and $\psi_{K'}$.
Since $\sigma_K=\sigma_{K'}$, the additional term at this momentum
is, in the order $(W_0,W_1,C_{\mathrm{id}})$,
\begin{equation}
-\frac12\operatorname{diag}_{\mathbf k}\sigma_{\mathbf k}
\bigg|_{\tilde\Gamma}
=-\frac12\begin{pmatrix}
\sigma_K&0&0\\0&\sigma_\Gamma&0\\0&0&\sigma_K
\end{pmatrix},\qquad
\Delta m_{\tilde\Gamma}^{\mathrm{disp}}
=\frac{\sigma_\Gamma-\sigma_K}{4}.
\label{eq:SI_HF_PH_Gamma_mass_shift}
\end{equation}
Here $\Gamma,K,K'$ label momenta of the original band.
In this additional term, the energies of $W_1$ and $W_0$ at
$\tilde\Gamma$ are $-\sigma_\Gamma/2$ and $-\sigma_K/2$.
Thus if $\sigma_\Gamma>\sigma_K$, this term assigns the lower
energy to $W_1$. The full orbital ordering also includes
$h_{\mathrm{HF}}[\gamma_{\mathrm{PH}}]$.

On the $C_{6z}$-symmetric $N_s=27$, $N_e=9$ cluster used for ED
below, at $\zeta=1$ the three contributions to the PH mass are
\begin{equation}
m_{\mathrm{PH}}(\tilde\Gamma)
=\big[-1.34254+1.78135+0.33509\big]V_0
=0.77390V_0.
\label{eq:SI_HF_PH_finite_cluster_mass_split}
\end{equation}
The first is $m(\tilde\Gamma)$ for
$h_{\mathrm{HF}}[\gamma_0]$, the second is
$(\sigma_\Gamma-\sigma_K)/4$, and the third is the contribution
of $h_{\mathrm{HF}}[\gamma_{\mathrm{PH}}-\gamma_0]$ in
Eq.~\eqref{eq:SI_HF_PH_field_difference}.
These numbers refer to the 27-orbital cluster, rather than the
independent $24\times24$ HF mesh above.
The extra dispersion is already sufficient to reverse the mass
at the ordinary density matrix; self-consistency increases it further.

We can also separate the roles of $h_{00}-h_{11}$ and $h_{10}$
by comparing the two converged Hamiltonians on this cluster.
Keeping $h_{10}$ from $h_{\mathrm{HF}}[\gamma_0]$ and replacing
$h_{00}-h_{11}$ by its value in
$h_{\mathrm{HF}}^{\mathrm{PH}}[\gamma_{\mathrm{PH}}]$ gives lower
and upper $W_0\oplus W_1$ bands with Chern numbers $(+1,-1)$.
Replacing only $h_{10}$ instead gives $(0,0)$.
These tests show that the different orbital energies are decisive
for the Chern band at $\zeta=1$.
Before examining the energy crossing, we explain the origin of
the large $\sigma_\Gamma-\sigma_K$ that produces the mass shift.

\subsubsection{Hartree and exchange contributions to $\sigma_\Gamma-\sigma_K$.}
\label{subsec:SI_HF_spatial_sigma}

Equation~\eqref{eq:SI_HF_PH_Gamma_mass_shift} relates the relative
$W_0,W_1$ energies at $\tilde\Gamma$ to
$\sigma_\Gamma-\sigma_K$ in the original band.
We now explain why this difference is large and positive for
the modulation in Eq.~\eqref{eq:modulated_profile_path} at
$\zeta=1$. The self-energy $\sigma_{\mathbf k}$ in
Eq.~\eqref{eq:HF_filled_band_self_energy} is calculated with the
original band completely filled. It does not depend on the
$\nu=1/3$ HF density matrix.
Let $D_{\mathbf k}$ denote its Hartree contribution and
$X_{\mathbf k}$ its positive exchange magnitude, so that
$\sigma_{\mathbf k}=D_{\mathbf k}-X_{\mathbf k}$.
On the same $N_s=27$ cluster used above, we obtain
\begin{equation}
\begin{array}{c|rrr}
\mathbf k&D_{\mathbf k}/V_0&X_{\mathbf k}/V_0&\sigma_{\mathbf k}/V_0\\ \hline
\Gamma&12.50346&4.28320&8.22026\\
K,K'&17.94805&16.85319&1.09486
\end{array}
\label{eq:SI_HF_sigma_Hartree_exchange}
\end{equation}
The larger $\sigma_\Gamma$ is not due to a larger Hartree term:
$D_\Gamma$ is smaller than $D_K$.
Rather, exchange cancels much less of the Hartree contribution
at $\Gamma$ than at $K$:
\begin{equation}
\sigma_\Gamma-\sigma_K
=\big[-5.44459-(-12.56999)\big]V_0
=7.12540V_0.
\label{eq:SI_HF_sigma_contrast}
\end{equation}

The difference in cancellation follows from the spatial shapes
of the original-band wavefunctions.
For two normalized orbitals $\psi_{\mathbf k}$ and
$\psi_{\mathbf p}$, let $D_{\mathbf k\mathbf p}$ and
$X_{\mathbf k\mathbf p}$ be their direct and exchange interaction
matrix elements. Symmetry under $\mathbf r\leftrightarrow\mathbf r'$
gives the exact identity
\begin{equation}
\begin{aligned}
D_{\mathbf k\mathbf p}-X_{\mathbf k\mathbf p}
=\frac12\int_A d^2r\,d^2r'\,V(\mathbf r-\mathbf r')
\big|&\psi_{\mathbf k}(\mathbf r)\psi_{\mathbf p}(\mathbf r')\\
&-\psi_{\mathbf p}(\mathbf r)\psi_{\mathbf k}(\mathbf r')\big|^2.
\end{aligned}
\label{eq:SI_HF_antisymmetrized_pair}
\end{equation}
Summing over all $\mathbf p$ in the filled original band gives
$\sigma_{\mathbf k}$.

For the coefficients in Table~\ref{tab:modulation_coefficients},
$|h_{\zeta=1}(\mathbf r)|^2$ has one sharp peak per original
unit cell, as shown in Fig.~\ref{fig:modulation_profile}.
Near the peak at $\mathbf r=0$, an LLL wavefunction with
$\psi_{\mathbf k}^{\mathrm{LLL}}(0)\ne0$ has a nonzero constant
leading term. The corresponding ideal-band wavefunction is
therefore, to this order,
\begin{equation}
\psi_{\mathbf k}(\mathbf r)
\simeq\mathcal N_{\mathbf k}
\psi_{\mathbf k}^{\mathrm{LLL}}(0)\,
 h_{\zeta=1}(\mathbf r).
\label{eq:SI_HF_local_nonzero_orbital}
\end{equation}
For two such orbitals, the leading term of the antisymmetrized
amplitude in Eq.~\eqref{eq:SI_HF_antisymmetrized_pair} is
\begin{equation}
\begin{aligned}
&\psi_{\mathbf k}(\mathbf r)\psi_{\mathbf p}(\mathbf r')
 -\psi_{\mathbf p}(\mathbf r)\psi_{\mathbf k}(\mathbf r')\\
&\quad\simeq\mathcal N_{\mathbf k}\mathcal N_{\mathbf p}
 \Big[\psi_{\mathbf k}^{\mathrm{LLL}}(0)
       \psi_{\mathbf p}^{\mathrm{LLL}}(0)
      -\psi_{\mathbf p}^{\mathrm{LLL}}(0)
       \psi_{\mathbf k}^{\mathrm{LLL}}(0)\Big]
 h_{\zeta=1}(\mathbf r)h_{\zeta=1}(\mathbf r')=0.
\end{aligned}
\label{eq:SI_HF_local_nonzero_cancellation}
\end{equation}
Thus two wavefunctions with the same local dependence
$h_{\zeta=1}(\mathbf r)$ have cancelling direct and exchange
contributions at this order. Their global Bloch-state orthogonality
does not prevent them from being locally proportional.

The original $\Gamma$ orbital has a simple zero at the peak,
$\psi_\Gamma^{\mathrm{LLL}}(0)=0$, with nonzero holomorphic
derivative, as discussed in Sec.~\ref{sec:Wannier_rotation_symmetry}.
Its local expansion instead gives
\begin{equation}
\psi_\Gamma(\mathbf r)
\simeq\mathcal N_\Gamma
 \partial_z\psi_\Gamma^{\mathrm{LLL}}(0)\,
 z h_{\zeta=1}(\mathbf r).
\label{eq:SI_HF_local_Gamma_orbital}
\end{equation}
Pairing it with an orbital satisfying
Eq.~\eqref{eq:SI_HF_local_nonzero_orbital} yields
\begin{equation}
\begin{aligned}
&\psi_\Gamma(\mathbf r)\psi_{\mathbf p}(\mathbf r')
 -\psi_{\mathbf p}(\mathbf r)\psi_\Gamma(\mathbf r')\\
&\quad\simeq\mathcal N_\Gamma\mathcal N_{\mathbf p}
 \partial_z\psi_\Gamma^{\mathrm{LLL}}(0)
 \psi_{\mathbf p}^{\mathrm{LLL}}(0)\,
 (z-z')h_{\zeta=1}(\mathbf r)h_{\zeta=1}(\mathbf r').
\end{aligned}
\label{eq:SI_HF_local_Gamma_pair}
\end{equation}
This amplitude vanishes at $\mathbf r=\mathbf r'$ but need not
vanish for two distinct positions within the same peak.
The $z h_{\zeta=1}$ dependence of $\psi_\Gamma$ therefore prevents
the cancellation between locally proportional wavefunctions
that occurs for $K$ and most other momenta.

We test this local argument using the exact wavefunctions and
interaction on the torus with $N_s=27$ original unit cells.
There are 27 peaks of $|h_{\zeta=1}(\mathbf r)|^2$ on this torus.
For each peak $j$, let $\chi_j(\mathbf r)$ be a smooth radial
function centered on that peak, with $0\leq\chi_j\leq1$.
It equals one in the interior and decreases to zero over a radial
interval of width $0.1\ell_B$. The supports of different
$\chi_j$ do not overlap,
and $\chi(\mathbf r)=\sum_j\chi_j(\mathbf r)$.
The symmetric pair weights
\begin{equation}
\begin{aligned}
\chi_{\mathrm{same}}(\mathbf r,\mathbf r')
 &=\sum_j\chi_j(\mathbf r)\chi_j(\mathbf r'),\\
\chi_{\mathrm{different}}(\mathbf r,\mathbf r')
 &=\chi(\mathbf r)\chi(\mathbf r')-\chi_{\mathrm{same}}(\mathbf r,\mathbf r'),\\
\chi_{\mathrm{exterior}}(\mathbf r,\mathbf r')
 &=1-\chi(\mathbf r)\chi(\mathbf r')
\end{aligned}
\label{eq:SI_HF_spatial_partition}
\end{equation}
satisfy $\chi_{\mathrm{same}}+\chi_{\mathrm{different}}
+\chi_{\mathrm{exterior}}=1$.
Inserting each weight into Eq.~\eqref{eq:SI_HF_antisymmetrized_pair}
and summing over the 27 internal momenta gives
\begin{equation}
\begin{aligned}
\sigma_{\mathbf k}^{(s)}
={}&\frac12\sum_{\mathbf p\in\mathrm{BZ}}
\int_A d^2r\,d^2r'\,V(\mathbf r-\mathbf r')
\chi_s(\mathbf r,\mathbf r')\\
&\quad\times\left|
\psi_{\mathbf k}(\mathbf r)\psi_{\mathbf p}(\mathbf r')
-\psi_{\mathbf p}(\mathbf r)\psi_{\mathbf k}(\mathbf r')
\right|^2,
\qquad s=\mathrm{same},\mathrm{different},\mathrm{exterior}.
\end{aligned}
\label{eq:SI_HF_windowed_self_energy}
\end{equation}
Consequently,
$\sigma_{\mathbf k}=\sigma_{\mathbf k}^{(\mathrm{same})}
+\sigma_{\mathbf k}^{(\mathrm{different})}
+\sigma_{\mathbf k}^{(\mathrm{exterior})}$ exactly.
The first term has both electron positions near the same maximum,
the second has them near different maxima, and the third contains
the remaining contributions.

\begin{figure}[t]
\centering
\includegraphics[width=0.96\linewidth]{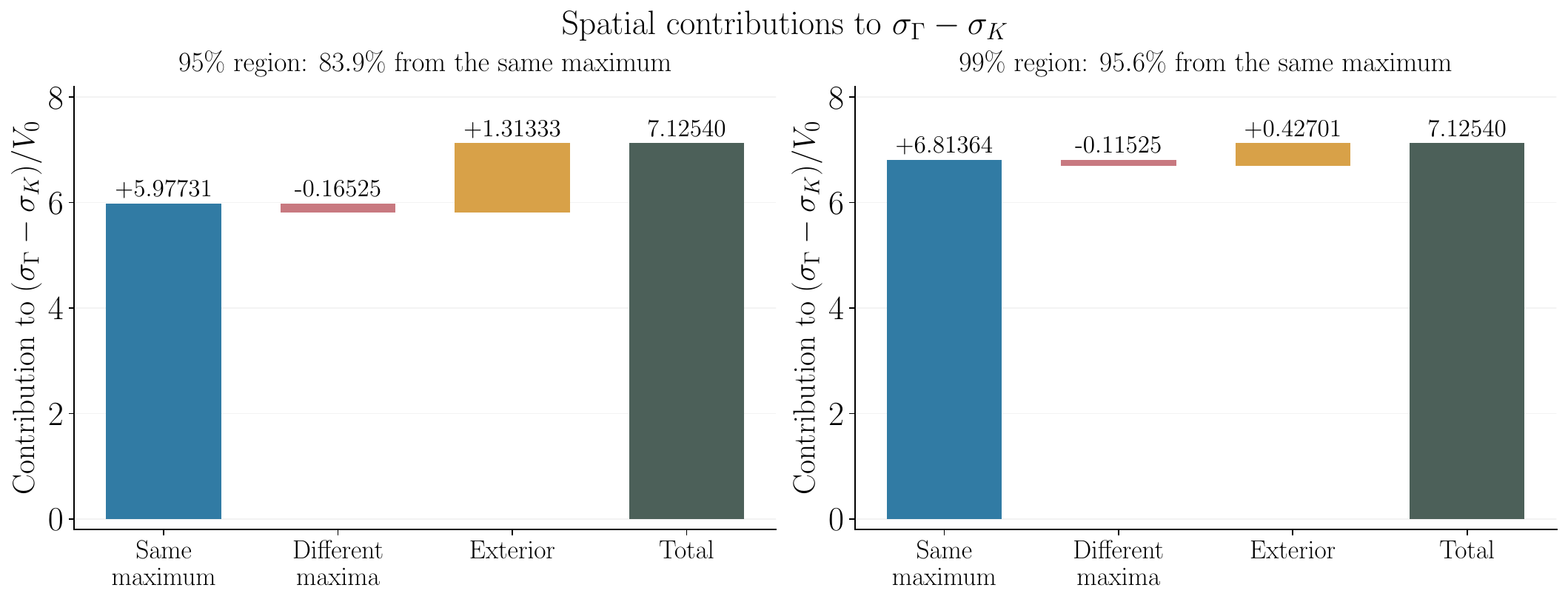}
\caption{Spatial contributions to $\sigma_\Gamma-\sigma_K$ on
the $N_s=27$ torus at $\zeta=1$, in units of $V_0$.
The modulation is given by Eq.~\eqref{eq:modulated_profile_path}
and Table~\ref{tab:modulation_coefficients}.
Left and right panels use $0.95$ and $0.99$ in the weighted-integral
condition Eq.~\eqref{eq:SI_HF_window_weight_definition}.
The contributions from positions near the same maximum, different
maxima, and the exterior are calculated with
Eq.~\eqref{eq:SI_HF_windowed_self_energy}.
Their sum equals the full interaction result.
Most of the difference arises when both electron positions are
near the same maximum, for either choice of region.}
\label{fig:SI_HF_spatial_contrast}
\end{figure}

We choose the widths of the $\chi_j$ so that $99\%$ of the
modulation above its constant $10^{-3}$ floor lies in these
regions. Explicitly, the condition is
\begin{equation}
\frac{\displaystyle\int_A d^2r\,\chi(\mathbf r)
 \left[|h_{\zeta=1}(\mathbf r)|^2-10^{-3}\right]}
 {\displaystyle\int_A d^2r\,
 \left[|h_{\zeta=1}(\mathbf r)|^2-10^{-3}\right]}
=0.99.
\label{eq:SI_HF_window_weight_definition}
\end{equation}
For this choice, $\sigma_\Gamma^{(\mathrm{same})}=7.11960V_0$
and $\sigma_K^{(\mathrm{same})}=0.30595V_0$.
Their difference accounts for $95.6\%$ of the full
$\sigma_\Gamma-\sigma_K$
(Fig.~\ref{fig:SI_HF_spatial_contrast}).
The contributions from different maxima and from the exterior
are $-0.11525V_0$ and $+0.42701V_0$.
Choosing narrower regions by replacing $0.99$ with $0.95$ in
Eq.~\eqref{eq:SI_HF_window_weight_definition} gives a still
dominant $83.9\%$ from the same maximum.
The numerical attribution depends on the chosen regions,
while their sum is the same full self-energy difference.

We also compare the shapes of the exact wavefunctions within
one region, independently of the interaction.
For a fixed peak $j$, the squared overlap after restriction
and normalization is
\begin{equation}
\frac{\left|\int_A d^2r\,\chi_j(\mathbf r)
 \psi_{\mathbf k}^*(\mathbf r)\psi_{\mathbf p}(\mathbf r)\right|^2}
 {\left[\int_A d^2r\,\chi_j|\psi_{\mathbf k}|^2\right]
  \left[\int_A d^2r\,\chi_j|\psi_{\mathbf p}|^2\right]}.
\label{eq:SI_HF_local_shape_overlap}
\end{equation}
We hold $\mathbf k=K$ fixed and evaluate this expression for
each of the 25 distinct momenta $\mathbf p$ other than $K$
and $\Gamma$ in the 27-orbital cluster.
The average over those 25 squared overlaps is $0.9961$ when
the regions satisfy Eq.~\eqref{eq:SI_HF_window_weight_definition}.
These wavefunctions are therefore nearly proportional within
the selected peak, despite being orthogonal over the whole torus.
For $\mathbf p=\Gamma$, evaluated separately with the same
$\mathbf k=K$ and $\chi_j$, the overlap is zero in this
rotation-symmetric region.
The $\mathbf p=\Gamma$ term supplies $89.9\%$ of the small
same-maximum contribution to $\sigma_K$.
The exact spatial integrals and overlaps thus support the local
cancellation mechanism. The constant and linear expansions above
explain its origin; their quantitative accuracy as replacements
for the full wavefunctions in the interaction sum has not been determined.

The quantum metric gives a related qualitative observation,
but does not determine the full exchange contribution.
For original-band cell-periodic states and infinitesimal
$\mathbf q$,
\begin{equation*}
|\langle u(\mathbf k+\mathbf q)|u(\mathbf k)\rangle|^2
=1-g_{\mu\nu}(\mathbf k)q_\mu q_\nu+\cdots.
\end{equation*}
The larger metric at $\Gamma$ means that this overlap decreases
more rapidly near $\Gamma$ than near $K$.
Since $X_{\mathbf k}$ is a positive exchange magnitude and
$\sigma_{\mathbf k}=D_{\mathbf k}-X_{\mathbf k}$, reduced
overlap tends to reduce $X_\Gamma$ and hence increase
$\sigma_\Gamma$. The small-$\mathbf q$ argument therefore has
the same qualitative sign as the measured exchange difference.
However, $X_{\mathbf k}$ in
Eq.~\eqref{eq:HF_filled_band_self_energy} sums the full form
factors over all allowed physical momentum transfers, including
finite momenta and reciprocal-lattice transfers.
The metric fixes only the infinitesimal-$\mathbf q$ behavior
of the overlap and does not determine these other contributions.
Refining the momentum mesh resolves the small-$\mathbf q$ region
more accurately but does not remove the contributions from larger
momenta. A quantitative account of $\sigma_\Gamma-\sigma_K$
therefore requires the full normalized form factors and the
Hartree contribution, rather than the metric alone.

\subsubsection{Energy crossing between the trivial and Chern HF states.}

A change of occupied Chern number need not occur through a
continuous closing of the self-consistent HF gap.
The lowest-energy Slater determinant may instead switch between
two distinct, gapped HF solutions.
To distinguish these possibilities, we follow the trivial
($C=0$) and Chern ($C=+1$) solutions separately near
$0.550\leq\zeta\leq0.560$.
We start from the converged trivial solution below the transition,
where $W_0$ is occupied at $\tilde\Gamma$, and increase $\zeta$
in small steps. At each step, we recompute the form factors and
$\sigma_{\mathbf k}$, use the preceding density matrix to
initialize HF, and iterate Eq.~\eqref{eq:HF_PH_self_consistency}.
We separately start from the Chern solution above the transition,
where $W_1$ is occupied at $\tilde\Gamma$, and decrease $\zeta$
in the same way. Continuing each solution in both directions
checks that it can be obtained on either side of the energy crossing.
The converged density matrix in each case occupies the actual
lowest band of its own $h_{\mathrm{HF}}^{\mathrm{PH}}[\gamma]$;
the $\tilde\Gamma$ occupation is not held fixed at the crossing.

Both solutions coexist in the tested interval on independent
$18\times18$ and $24\times24$ meshes.
We evaluate their complete energies using
Eq.~\eqref{eq:HF_PH_energy_functional}, including its additive
$E_{\mathrm{full}}/4$, and locate the $\zeta_*$ at which the two
energies are equal. At a given $\zeta$ and mesh,
$E_{\mathrm{full}}/4$ is independent of which of the two HF
density matrices is used. Figure~\ref{fig:SI_HF_transition_branches} shows that the
trivial state has lower energy below $\zeta_*$ and the Chern
state has lower energy above it, while both HF gaps remain finite.
An independent $36\times36$ calculation confirms the same
energy crossing and finite gaps
(Table~\ref{tab:SI_HF_transition_mesh}).

At the crossings on the $18$, $24$, and $36$ meshes, both
solutions are local minima even when variations that break
$C_{6z}$ are allowed within the same enlarged unit cell.
The stability tests are described in
Subsec.~\ref{subsec:SI_HF_rotation_breaking}.
At the reported energy crossings, the minimum direct
single-particle gap between the occupied lowest band and the
next higher band of each self-consistent
$h_{\mathrm{HF}}^{\mathrm{PH}}$ occurs at $\tilde\Gamma$,
where $C_{\mathrm{id}}$ lies higher than
$W_0$ and $W_1$, and symmetry forbids their mixing.
Thus, defining the direct gap at $\tilde\Gamma$ as $\Delta_C$,
$\Delta_{C=0}=-2m_{C=0}(\tilde\Gamma)$ for the trivial solution
and $\Delta_{C=1}=2m_{C=1}(\tilde\Gamma)$ for the Chern solution. Both indirect gaps are also positive.
The two masses at $\tilde\Gamma$ therefore satisfy
\begin{equation}
m_{C=1}-m_{C=0}
=\frac{\Delta_{C=0}+\Delta_{C=1}}{2}.
\label{eq:SI_HF_mass_jump_gap}
\end{equation}
The occupied projector jumps between two gapped local minima
when their energies cross. The HF transition is therefore first
order on the $18$, $24$, and $36$ meshes studied.
There is no conflict with the requirement that a continuously
varying occupied band close its gap to change its Chern number:
here the selected $h_{\mathrm{HF}}^{\mathrm{PH}}[\gamma]$ and its
occupied projector are discontinuous at $\zeta_*$.
The decrease of $m_{C=1}-m_{C=0}$ and of the two HF gaps with
mesh refinement raises the possibility that the discontinuity
vanishes in the thermodynamic limit, yielding a continuous
transition. The available sizes, however, do not distinguish
this possibility from a weak first-order transition with a
small but nonzero discontinuity.

\par\medskip\noindent
\begin{minipage}{\linewidth}
\makeatletter\def\@captype{figure}\makeatother
\centering
\includegraphics[width=0.47\linewidth]{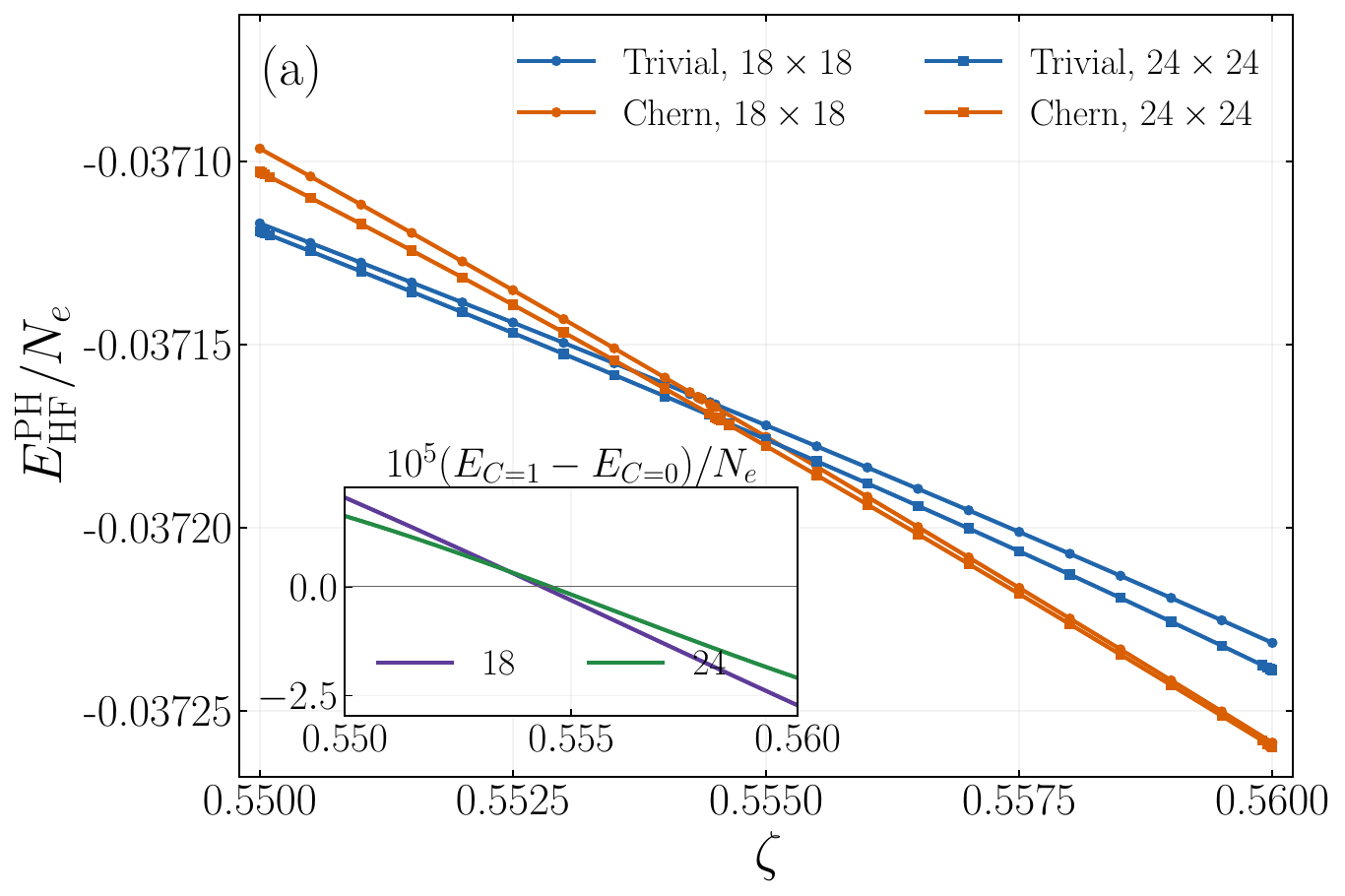}
\hfill
\includegraphics[width=0.47\linewidth]{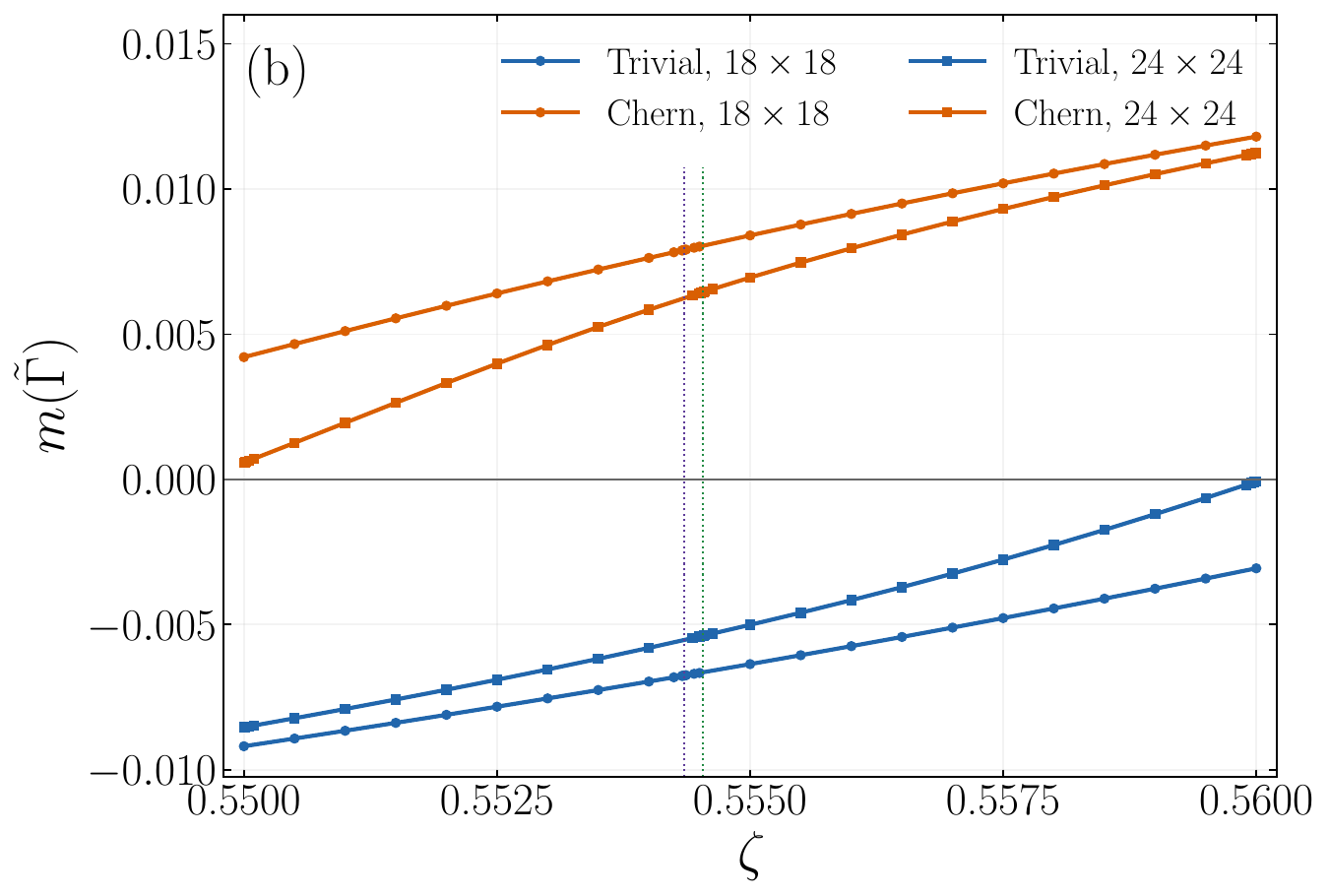}
\caption{Separate HF calculations for the trivial ($C=0$) and
Chern ($C=+1$) states on $18\times18$ and $24\times24$ meshes.
(a) Complete Slater energies per electron; the inset shows
$10^5(E_{C=1}-E_{C=0})/N_e$.
(b) Their masses at $\tilde\Gamma$, in units of $V_0$.
The trivial state occupies $W_0$ at $\tilde\Gamma$ and has negative
mass; the Chern state occupies $W_1$ there and has positive mass.
Both retain finite gaps at equal energy
(Table~\ref{tab:SI_HF_transition_mesh}).
The curves are calculated with $C_{6z}$ symmetry imposed;
stability against rotation-breaking variations is discussed in
Subsec.~\ref{subsec:SI_HF_rotation_breaking}.}
\label{fig:SI_HF_transition_branches}
\end{minipage}\par\medskip

\par\medskip\noindent
\begin{minipage}{\linewidth}
\makeatletter\def\@captype{table}\makeatother
\caption{Energy crossings between the $C_{6z}$-symmetric trivial and
Chern HF states. An $L\times L$ mesh has $L^2$ reduced momenta.
The mass jump and gaps are in units of $V_0$.}
\label{tab:SI_HF_transition_mesh}
\begin{ruledtabular}
\begin{tabular}{ccccc}
$L$&$\zeta_*$&$m_{C=1}-m_{C=0}$&$\Delta_{C=0}$&$\Delta_{C=1}$\\
\hline
12&0.553794&0.020612&0.019255&0.021968\\
18&0.554347&0.014656&0.013515&0.015797\\
24&0.554533&0.011833&0.010775&0.012891\\
36&0.554664&0.009273&0.008225&0.010322
\end{tabular}
\end{ruledtabular}
\end{minipage}\par\medskip

\subsection{Exact diagonalization and comparison with Hartree--Fock}
\label{subsec:SI_ED_PH_endpoint}

We test the HF crystals across modulation by diagonalizing both
$\widehat H_{\mathrm{int}}$ and
$\widehat H_{\mathrm{int}}^{\mathrm{PH}}$
[Eq.~\eqref{eq:HF_PH_Hamiltonian}] on the same
$C_{6z}$-symmetric torus with $N_s=27$
original-band orbitals and $N_e=9$ electrons.
We use the fixed Fourier profile in
Table~\ref{tab:modulation_coefficients}, with
$w_{G_1}=0.99$, the interpolation in
Eq.~\eqref{eq:modulated_profile_path}, and the
screened interaction in Eq.~\eqref{eq:HF_screened_interaction}.
The normalization factors, form factors, and
$\sigma_{\mathbf k}$ are recomputed at each $\zeta$.
At zero twist we scan $\zeta=0,0.05,\ldots,1$,
refining to spacing $0.01$ near the changes below.
At least six low-energy eigenstates are retained
in each of the 27 many-body momentum sectors.
Writing the globally ordered energies as
$E_1\leq E_2\leq\cdots$, we record the splitting
$\delta E_3=E_3-E_1$ and the gap
$\Delta_3=E_4-E_3$.

For comparison, we perform two self-consistent HF
calculations on the same 27 orbitals, corresponding
to nine reduced momenta. The full HF calculation
allows mixing among $W_0$, $W_1$, and
$C_{\mathrm{id}}$, whereas the two-band HF
calculation restricts the occupied state to
$W_0\oplus W_1$.
To specify the latter calculation, define
\begin{equation}
P_{01}(\tilde{\mathbf k})
=P_0(\tilde{\mathbf k})+P_1(\tilde{\mathbf k}).
\end{equation}
At each reduced momentum, the occupied two-band
state $|\phi_{01}(\tilde{\mathbf k})\rangle$
belongs to the range of $P_{01}$ and satisfies
\begin{equation}
P_{01}h_{\mathrm{HF}}[\gamma_{01}]P_{01}
|\phi_{01}\rangle
=\varepsilon_{01}|\phi_{01}\rangle,
\label{eq:SI_ED_two_band_HF}
\end{equation}
where $\gamma_{01}$ is the density matrix
formed by filling these same two-band states
at all reduced momenta. For the PH-symmetric Hamiltonian,
$h_{\mathrm{HF}}$ is replaced by
$h_{\mathrm{HF}}^{\mathrm{PH}}$, including its
prescribed one-body dispersion.
Thus the two-band HF field is determined
self-consistently within the restricted
variational space, rather than obtained by
taking the $W_0/W_1$ block of the converged
three-band HF Hamiltonian.

Several initial conditions and continuation in
both directions of $\zeta$ are used to identify
the lowest complete Slater energy.
PH HF uses an idempotent Slater projector
constrained to preserve physical $C_{6z}$
symmetry about the chosen center.
The selected ordinary HF solutions also preserve
$C_{6z}$. The rotation restriction applies to
the PH HF calculation; ED retains all momentum
sectors and rotation eigenvalues.
Unrestricted PH HF solutions are discussed in
Subsec.~\ref{subsec:SI_HF_rotation_breaking}.

\begin{figure}[p]
\centering
\includegraphics[width=0.96\linewidth]
{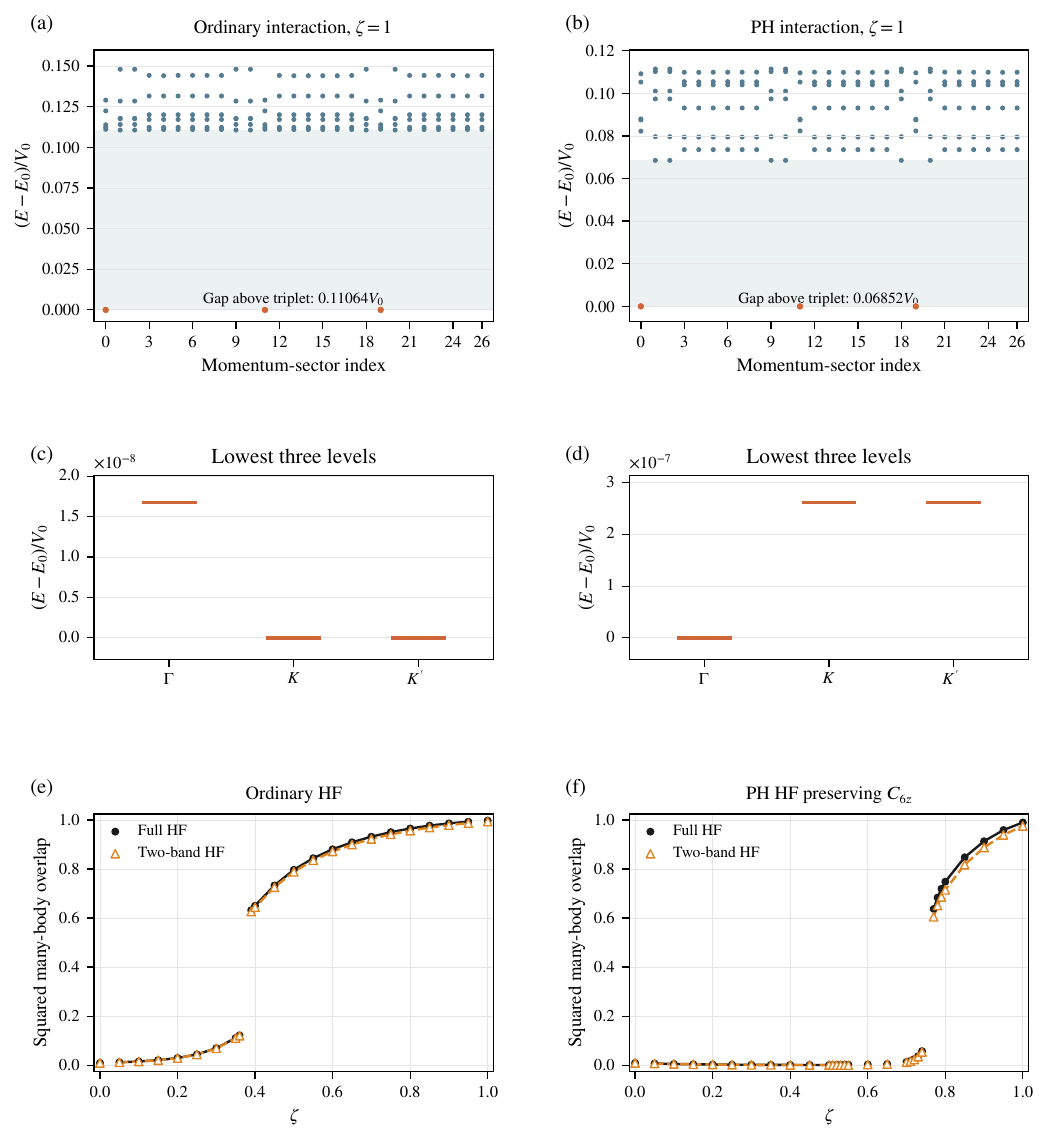}
\caption{ED spectra and comparison with HF for
the ordinary (left column) and PH-symmetric (right column)
Hamiltonians on the $N_s=27$, $N_e=9$ torus,
for the modulation in
Eq.~\eqref{eq:modulated_profile_path} and
Table~\ref{tab:modulation_coefficients}.
(a),(b) Six lowest levels in every momentum
sector at $\zeta=1$, relative to the lowest
energy $E_0$ of the corresponding Hamiltonian,
in units of $V_0$.
The shaded regions mark the gaps above the triplets.
(c),(d) Enlarged views of the $\Gamma,K,K'$
triplets, with the indicated $10^{-8}$ and
$10^{-7}$ energy scales, respectively.
(e),(f) Zero-twist squared many-body projection
weights in Eq.~\eqref{eq:SI_ED_ground_triplet_weight}
for the full three-band HF determinant (filled
circles) and the independently self-consistent
two-band HF determinant restricted to
$W_0\oplus W_1$ (open triangles).
The PH HF calculations preserve $C_{6z}$;
ED retains all momentum sectors and rotation
eigenvalues.
Points with $E_3=E_4$ are omitted.
Connecting lines are broken at level
reorderings and HF branch changes.}
\label{fig:SI_ED_PH_spectrum}
\end{figure}

At $\zeta=1$, both Hamiltonians have a nearly
degenerate triplet at total momenta $\Gamma,K,K'$,
as shown in Fig.~\ref{fig:SI_ED_PH_spectrum}(a)--(d).
For the ordinary interaction, its splitting is
$1.67\times10^{-8}V_0$ and its gap to the fourth
state among all momentum sectors is $0.11064V_0$.
For the PH-symmetric Hamiltonian, the corresponding values
are $2.62\times10^{-7}V_0$ and $0.06852V_0$.
The triplet momenta match the three inequivalent
CDW translations. We test the charge order using
the density correlations averaged over the
three states,
\begin{equation}
S(\mathbf Q)=\frac13\sum_{a=1}^{3}
\langle\Psi_a|\widehat\rho_{-\mathbf Q}
\widehat\rho_{\mathbf Q}|\Psi_a\rangle,
\label{eq:SI_ED_structure_factor}
\end{equation}
where $|\Psi_a\rangle$ are the three lowest ED
states and $\mathbf Q$ is a
$\sqrt3\times\sqrt3$ CDW ordering wavevector.
We find $S(\mathbf Q)/N_e=7.6789$ for the
ordinary interaction and $6.7517$ for the
PH-symmetric interaction.
An individual momentum eigenstate has
$\langle\widehat\rho_{\mathbf Q}\rangle=0$,
as required by translation symmetry.
For the PH triplet, three linear combinations
instead have
$|\langle\widehat\rho_{\mathbf Q}\rangle|/N_e
=0.8639$, with phases separated by $2\pi/3$;
translation cycles these three charge-ordered
states.

We determine the Hall response from
twisted-boundary ED, recomputing the form factors
and $\sigma_{\mathbf k}$ at each twist.
The overlaps include the change of the
original-band Bloch wavefunctions and their
reciprocal-boundary sewing, as well as the ED
coefficients. No rotation symmetry is imposed
at generic twists, and the lowest states are
checked among all momentum sectors.
At $\zeta=1$, the ordinary interaction gives
total Chern number $0$.
For PH at $\zeta=1$, each of the three
conserved-momentum ground states has Chern
number $+1$, and their combined subspace has
total Chern number $3$.
The integers agree for twist-angle spacings
$\pi$ and $\pi/2$, with finite gaps above
the three states at every sampled twist.
A PH twist mesh refined to 45 nodes also
resolves the summed Berry phases and reproduces
the sum of the sector Chern numbers.
For three translation-related CDW states, the
Hall response is the total Chern number divided
by three. The ordinary crystal thus has zero
Hall response, whereas the PH crystal has
$\sigma_{xy}=(3/3)e^2/h=e^2/h$.
The PH results at $\zeta=1$ support an integer
Hall CDW on this cluster.

We next compare the many-body wavefunctions.
We construct one Slater determinant from the
occupied full three-band HF states and another
from the independently self-consistent two-band
HF states defined in Eq.~\eqref{eq:SI_ED_two_band_HF}.
Both determinants are obtained without using
the ED eigenstates in their optimization.
For a normalized determinant $|\Phi\rangle$,
its squared projection into the lowest
three-state ED subspace is
\begin{equation}
\langle\Phi|P_{\mathrm{GS}}|\Phi\rangle
=\sum_{a=1}^{3}|\langle\Psi_a|\Phi\rangle|^2,
\qquad
P_{\mathrm{GS}}=\sum_{a=1}^{3}
|\Psi_a\rangle\langle\Psi_a|.
\label{eq:SI_ED_ground_triplet_weight}
\end{equation}
All three ED states are selected by energy
across all momentum sectors; the projector is
uniquely defined when $E_3<E_4$.

At $\zeta=1$, the full HF determinant has
squared norm $1/3$ in each of the three
ground-state momentum sectors for both
Hamiltonians. The full HF results and the
corresponding independently optimized
two-band results are compared below.
All energies quoted below are per electron, obtained from complete
Slater expectation values rather than sums of occupied HF
eigenvalues.
\begin{equation}
\begin{array}{c|cc|cc}
 &\multicolumn{2}{c|}{\text{ordinary}}
 &\multicolumn{2}{c}{\text{PH}}\\
\text{trial}
 &\langle\Phi|P_{\mathrm{GS}}|\Phi\rangle
 &\langle\widehat H_{\mathrm{int}}\rangle/(N_e V_0)
 &\langle\Phi|P_{\mathrm{GS}}|\Phi\rangle
 &\langle\widehat H_{\mathrm{int}}^{\mathrm{PH}}
 \rangle/(N_e V_0)\\ \hline
\text{full HF}
 &0.997617&0.564021
 &0.990041&-1.026271\\
\text{two-band HF}
 &0.993703&0.564830
 &0.975681& -1.023328
\end{array}
\label{eq:SI_ED_HF_many_body_comparison}
\end{equation}
The full HF energy per electron is $0.000928V_0$ above the
mean triplet energy per electron for the ordinary interaction
and $0.004818V_0$ above it for the PH-symmetric Hamiltonian.
The squared many-body overlaps must be distinguished
from the mean single-particle weight $F_{01}$ in
Eq.~\eqref{eq:HF_W01_fidelity}: a determinant
overlap involves all occupied orbitals together.
For PH at $\zeta=1$, the full HF result also
persists away from zero twist. After projection
onto a momentum sector and normalization there,
the squared overlaps between ED and full HF
exceed $0.9900$ at the sampled twists.

Figure~\ref{fig:SI_ED_PH_spectrum}(e),(f)
shows how the full and two-band HF projection
weights evolve with $\zeta$.
At $\zeta=0$, the PH correction is a constant
at fixed particle number, and both Hamiltonians
give the same ED projector, excitation spectrum,
and corresponding HF solutions.
The three ED ground states lie at $\Gamma$;
the full HF weight is approximately $0.0092$,
$S(\mathbf Q)/N_e=0.4431$, and the total
Chern number is $1$.
Together, these results are consistent with a
$\nu=1/3$ FCI on this cluster.

For the ordinary interaction, the full HF
weight rises from $0.1215$ at $\zeta=0.36$,
where all three lowest states lie at $\Gamma$,
to $0.6321$ at $\zeta=0.39$, where their
momenta are $\Gamma,K,K'$.
At the intermediate sampled points
$\zeta=0.37,0.38$, two $\Gamma$ states lie
below the degenerate $K,K'$ pair, so
$E_3=E_4$ and no unique three-dimensional
lowest subspace exists.
Their four-state projection weights are
retained separately and omitted from the
three-state curves.
The growing charge correlations accompany
a full HF weight of $0.7967$ at $\zeta=0.5$.
The total many-body Chern number is $1$
at $\zeta=0.3$ and $0$ at $\zeta=0.5$,
consistent with a change from the FCI
toward the trivial crystal on this finite torus.

For the PH-symmetric Hamiltonian, the crystal weights
remain small to larger $\zeta$: the full HF
weight at $\zeta=0.5$ is only
$6.25\times10^{-4}$.
In the full HF calculation on the same nine
reduced momenta, the selected $\tilde\Gamma$
orbital changes from $W_0$ at $\zeta=0.52$
to $W_1$ at $\zeta=0.53$, while the three
lowest ED states remain at $\Gamma$.
The ED momentum rearrangement occurs later:
the full HF weight is $0.05745$ at
$\zeta=0.74$, with three $\Gamma$ states,
and $0.6373$ at $\zeta=0.77$, with a
$\Gamma,K,K'$ triplet.
At $\zeta=0.75,0.76$, two $\Gamma$ states
and the $K,K'$ pair again give a four-state
lowest subspace; these points are omitted.
The representative twist calculations give
total Chern number $1$ at $\zeta=0.7$
and $3$ at $\zeta=0.8$.
The ED change is therefore distinct from
the earlier HF orbital inversion.
The independently optimized two-band weights
are displayed alongside the full HF weights
in Fig.~\ref{fig:SI_ED_PH_spectrum}(e),(f).

At ordinary $\zeta=0.39$ and PH
$\zeta=0.77$, $\Delta_3<\delta E_3$:
the weights are well-defined projections
into the lowest three states, which do not
yet form a nearly degenerate, isolated triplet.
The spectra, charge correlations, and
representative Chern calculations identify
changes on this cluster; an overlap threshold
does not define a phase boundary.
Thermodynamic transition points, their order,
and many-body gaps require additional
system sizes.

\subsection{Rotation-symmetry breaking in HF solutions of the PH-symmetric Hamiltonian}
\label{subsec:SI_HF_rotation_breaking}

\begin{figure}[t]
\centering
\includegraphics[width=0.65\linewidth]{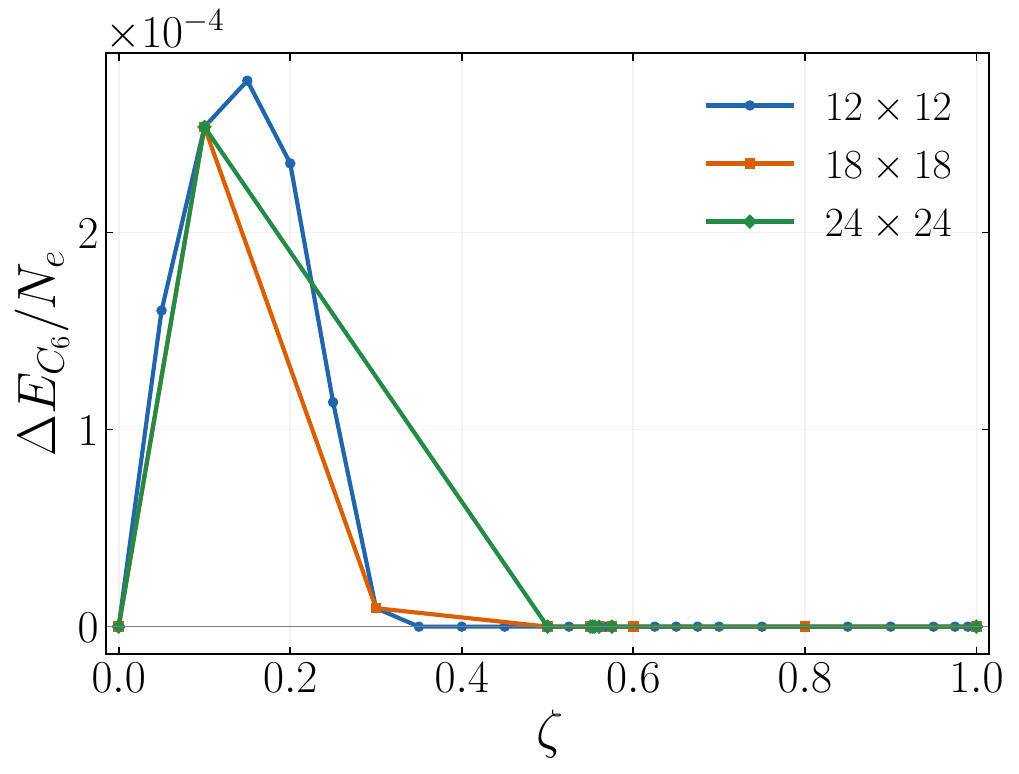}
\caption{Energy cost per electron of imposing $C_{6z}$ on the
HF state of the PH-symmetric Hamiltonian, in units of $V_0$.
$\Delta E_{C_6}$ is the symmetric energy minus the unrestricted
energy at the same $\zeta$ and on the same mesh.
The modulation is specified by Eq.~\eqref{eq:modulated_profile_path}
and Table~\ref{tab:modulation_coefficients}.
Rotation breaking lowers the energy at weak modulation;
the local stability of the two states at the topological
transition is tested separately in the text.}
\label{fig:SI_HF_rotation_cost}
\end{figure}

The HF calculations for the PH-symmetric Hamiltonian above preserve $C_{6z}$.
We finally examine how this restriction affects the energy and
orbital content by solving HF without imposing the rotation
constraint at the same $\zeta$ and on the same momentum mesh.
Figure~\ref{fig:SI_HF_rotation_cost} shows the difference between
the lowest symmetric and unrestricted energies found.
At $\zeta=0$ and at the tested large-$\zeta$ points, including
$\zeta=1$, the unrestricted solution preserves $C_{6z}$.
The descriptions above therefore apply there without imposing
the rotation constraint. In the weak-modulation region at
nonzero $\zeta$, the unrestricted solution breaks $C_{6z}$ and
can have slightly lower energy and substantially different
orbital weights.
For example, at $\zeta=0.1$ on $12\times12$, its mean
$C_{\mathrm{id}}$ weight is $0.289$, compared with
$1.30\times10^{-4}$ for the symmetric solution.
The symmetric energy exceeds the unrestricted energy by
$2.54\times10^{-4}V_0$ per electron.
Independent $18\times18$ and $24\times24$ calculations reproduce
this energy difference at the same $\zeta$.
The largest sampled difference is $2.77\times10^{-4}V_0$ per
electron near $\zeta=0.15$ on $12\times12$.
Thus the accurate description by $W_0\oplus W_1$ throughout the
modulation range applies to the symmetric PH solutions;
it does not extend to the unrestricted weak-modulation states.

Near the trivial--Chern energy crossing, we test local stability
more directly by evaluating the second derivative of the full
Slater energy with respect to mixing the occupied orbital with
either empty orbital at every reduced momentum.
The variations are normalized by
$\sum_{\tilde{\mathbf k}}\|\delta v(\tilde{\mathbf k})\|^2=1$
and may break $C_{6z}$ while retaining the enlarged unit cell.
At the $18$, $24$, and $36$ crossings, the smallest eigenvalues
of this real second-derivative matrix are positive for both
states. The pairs for the trivial and Chern states are
$(0.00350,0.00923)$, $(0.00546,0.01029)$, and
$(0.00716,0.00749)$ in units of $V_0$, respectively.
These results establish local minima against rotation-breaking
orbital variations within the threefold CDW ansatz.
On $L=12$, the trivial crossing state instead has a negative
value, $-9.68\times10^{-4}V_0$, so it is stable only with the
rotation constraint imposed.
Some continuations away from the crossing also become unstable
to rotation breaking. The finite-mesh coexistence of two local
minima is therefore established at the $18$, $24$, and $36$
crossings, without a claim of stability against orders requiring
larger unit cells or a determination of all phase boundaries.

\end{document}